\documentclass{article}
\usepackage[utf8]{inputenc}
\usepackage{authblk}
\usepackage[margin=1in]{geometry}
\usepackage[titletoc,title]{appendix}
\usepackage[dvipsnames,table,xcdraw]{xcolor}
\usepackage{color}
\usepackage{setspace}
\usepackage{amsmath}

\usepackage{amsmath,amsfonts,amssymb,amsthm,mathtools,bm}
\usepackage{algorithm2e}
\SetKwComment{Comment}{/* }{ */}
\RestyleAlgo{ruled}

\usepackage{graphicx,float}
\usepackage{subcaption}  
\usepackage{booktabs}
\usepackage{booktabs,multirow}
\usepackage{mathrsfs}
\usepackage[colorlinks=true, pdfborder={0 0 0}, linkcolor=red]{hyperref}

\usepackage[style=authoryear,date=year,maxcitenames=2,maxbibnames=20,giveninits,url=false,doi=false,isbn=false,eprint=false,backend=biber,uniquename=false,uniquelist=false,dashed=false]{biblatex}
\bibliography{main}
\usepackage{wasysym}
\usepackage{lipsum}

\allowdisplaybreaks
\def\One{\mathbf{1}}

\def\III{\text I}

\def\A{\mathcal A}

\def\D{\mathcal D}

\def\F{\mathcal F}

\def\H{\mathcal H}
\def\I{\mathcal I}

\def\L{\mathcal L}
\def\Cov{\mathrm{Cov}}

\def\P{\mathcal P}
\def\var{\mathrm{Var}}

\def\W{\mathcal W}

\def\BB{\mathbb B}
\def\EE{\mathbb E}
\def\II{\mathbb I}
\def\NN{\mathbb N}
\def\PP{\mathbb P}
\def\RR{\mathbb R}
\def\XX{\mathbb X}
\def\ZZ{\mathbb Z}

\def\bbell{\boldsymbol \ell}

\newtheorem{assumption}{Assumption}
\newtheorem{theorem}{Theorem}

\newtheorem{corollary}{Corollary}
\newtheorem{lemma}{Lemma}
\newtheorem{remark}{Remark}

\title{\textbf{One Scalar Suffices: Multiscale Change-Point Detection in High Dimensions}}
\author[1,$\ast$,$\dagger$]{Jiaqi Li}
\author[2,$\ast$]{Hangcen Zou}
\author[3]{Michel Ferreira Cardia Haddad}
\author[2]{Likai Chen}

\affil[1]{Department of Statistics, Rice University}
\affil[2]{Department of Statistics and Data Science, Washington University in St. Louis}
\affil[3]{Department of Business Analytics and Applied Economics, Queen Mary University of London}

\begin{document}

\maketitle
\begin{NoHyper}
{\renewcommand\thefootnote{$\ast$}\footnotetext{Joint first authors.}}
{\renewcommand\thefootnote{$\dagger$}\footnotetext{Corresponding author. Email: jiaqi.li@rice.edu}}
\end{NoHyper}

\begin{abstract}
This paper proposes an adaptive moving sum (A-MOSUM) procedure for detecting changes at multiple scales in high-dimensional time series. The moving sum (MOSUM) method is widely used for multiple change-point detection, but its performance depends critically on the choice of window size. Short windows help distinguish closely spaced changes, while long windows help detect weak, isolated changes. The proposed procedure aggregates MOSUM statistics across components using an $\ell^2$-norm and takes the maximum over locations and bandwidths. A central challenge is to account for temporal and cross-sectional dependence in calibrating the multiscale maximum. We establish a Gaussian approximation under weak dependence and show that, after componentwise standardization, a single scalar adjustment suffices to calibrate the entire multiscale scan. With sufficiently many time series, cross-sectional averaging enables accurate calibration even for short temporal windows. We develop a feasible calibration procedure and establish its asymptotic validity and power. For the oracle procedure, we establish consistency of the estimated number and locations of change points and derive uniform error bounds for the estimated jump sizes. We illustrate the proposed method through simulation studies and an analysis of COVID-19 data across age groups in Brazil.

\vspace{1cm}

\end{abstract}

\section{Introduction}\label{sec_intro}

Since the seminal work of \textcite{page_continuous_1954}, change-point analysis has found widespread applications in neuroscience (\cite{tagliazucchi2014decoding}), public health (\cite{jiang2023time}), and economics (\cite{chen2020dynamic}), among other fields. A fundamental challenge in multiple change-point detection arises when changes occur at different scales, with considerable variation in both jump sizes and spacings between consecutive change points. For example, distinguishing two large, closely spaced changes may require a short observation window, while detecting a small, isolated change may require a much longer one. Consequently, a single window size may be inadequate for detecting all changes in a time series. This challenge is further complicated in high-dimensional settings, where one must account for both temporal and cross-sectional dependence.

\begin{figure}[!htbp]
\centering
\includegraphics[width=\textwidth]{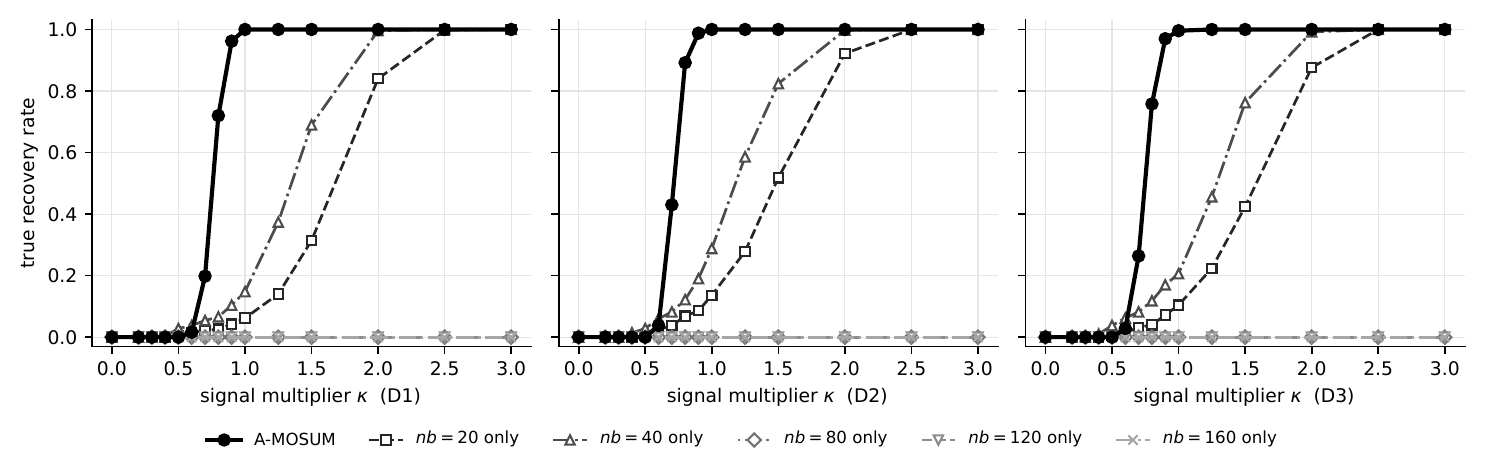}
\caption{Proportion of replications in which all three changes were
recovered by A-MOSUM and by the same procedure restricted to a single
window size $nb$. The mean has two changes that are 40 observations apart
and a weaker, isolated change. The standardized jumps are
$\kappa(0.40,-0.40,0.15)$, and A-MOSUM scans $nb\in\{20,40,80,120,160\}$.
The panels correspond to the dependence designs D1--D3 in
Section~\ref{sec_simulation}, with $n=800$, $p=400$ and 500 replications
for each design and each $\kappa$.}
\label{fig:sim-kappa}
\end{figure}

To address this challenge, this paper proposes an adaptive moving sum (A-MOSUM) procedure, which scans over temporal locations and a range of window sizes. Our main finding is that, after componentwise standardization, a single scalar determined by the long-run correlations suffices to calibrate the entire multiscale scan under both temporal and cross-sectional dependence. Moreover, with sufficiently many component series, cross-sectional averaging permits short temporal windows, which are essential for resolving closely spaced changes. Figure~\ref{fig:sim-kappa} illustrates this benefit in the simulation study of Section~\ref{sec_simulation} with two closely spaced changes and a weaker, isolated change. At the baseline signal strength $\kappa=1$, the best single window size recovered all three changes in at most 29\% of the replications, while A-MOSUM recovered them in at least 99\% of the replications.

Multiscale methods examine the data over intervals of varying lengths (\cite{frick2014multiscale}, \cite{fryzlewicz_wild_2014}, \cite{pein_heterogeneous_2017}, \cite{dette_multiscale_2020}). The moving sum (MOSUM) method compares the sample means in two adjacent windows, with the bandwidth determining the length of each window. Scanning over several bandwidths raises two issues. A test for the presence of a change must account for dependence across locations and bandwidths induced by overlapping windows. \textcite{messer_multiple_2014} addressed this issue for renewal processes by calibrating the maximum over locations and window sizes, with window sizes proportional to the observation period. Estimating the number and locations of changes poses a different problem because the same change can be detected at several scales. \textcite{meier_mosum_2021} merged candidate change points in order of increasing bandwidth, while \textcite{cho_two-stage_2022} pruned candidates using a localized Schwarz criterion and established consistency under a signal condition that pairs each jump with its own spacing. \textcite{levajkovic_multiscale_2023} traced paths in the time--bandwidth plane to locate changes. These procedures are designed for a single sequence. They do not address the aggregation of evidence across components or the cross-sectional dependence, both of which affect the calibration of a multiscale scan in high dimensions.

In high-dimensional time series, the choice of bandwidth also depends on how a change is distributed across components. Methods for combining evidence across components include thresholded cumulative sum (CUSUM) statistics (\cite{cho2015multiple}), the double CUSUM statistic (\cite{cho2016change}), sparse projection (\cite{wang_samworth_2018}), and tests that adapt to sparsity (\cite{enikeeva_high-dimensional_2019}). A maximum over componentwise statistics is sensitive to a large jump in any one series (\cite{jirak2015uniform}, \cite{yu_finite_2021}, \cite{chen_inference_2022}). When many components undergo small changes, an $\ell^2$ statistic can accumulate evidence across components even if the jumps have opposite signs (\cite{horvath2012change}, \cite{chan2013darling}). For multiple changes, they are combined with binary segmentation or with a moving window of one size. Consider two changes with equally large standardized jumps in each affected series. A shorter window may suffice to detect the change that affects more series. Thus, the appropriate bandwidth depends jointly on the magnitude, spacing and cross-sectional extent of each change, all of which are generally unknown and may vary from one change point to another.

Several authors have considered multiscale change-point detection in high dimensions. \textcite{zhang_detecting_2010} scanned intervals of varying lengths for simultaneous changes in multiple sequences, while \textcite{chen_high-dimensional_2020} considered a range of jump sizes for online detection in high dimensions. \textcite{pilliat_optimal_2023} combined tests across locations and scales and derived minimax detection rates for high-dimensional mean changes under independent Gaussian noise. These three works assume observations that are independent over time and across components. More recently, \textcite{bai_complex_2026} developed a multiscale procedure for detecting asynchronous jumps in high-dimensional time series under nonstationary temporal and cross-sectional dependence. \textcite{bastian_change_2026} developed multiscale procedures based on maximum-norm statistics for detecting and localizing sparse and asynchronous changes. Both approaches aggregate evidence across components through maximization. Our focus is on dense changes, for which individual componentwise jumps may be too small to detect reliably, while their cumulative effect can be substantial, and on calibrating the scan under temporal and cross-sectional dependence.

For dense changes, $\ell^2$-type statistics have been calibrated under dependence in several ways. \textcite{wang2022inference} avoided estimating long-run variances through a self-normalized U-statistic. \textcite{li_l2_2024} developed $\ell^2$-based MOSUM inference under temporal and cross-sectional dependence, and their two-way procedure also scans over spatial neighborhoods to accommodate spatially clustered changes. They approximated the null distribution at one bandwidth by that of the maximum of a Gaussian vector with a prescribed covariance structure. With one bandwidth, the window must be shorter than the smallest spacing, so that a weak, isolated change has to be detected with the short window dictated by the closest pair of changes. \textcite{wu_quadratic_2026} developed a Gaussian quadratic approximation for Euclidean MOSUM statistics at one window length that accommodates strong cross-sectional dependence. In Sections~7 and~9, Wu identified joint calibration across bandwidths and the treatment of short windows as important unresolved problems. Both issues are central to multiscale change-point detection. Short windows are essential for resolving closely spaced changes, while scanning over a range of window sizes requires accounting for the joint behavior of the statistics across scales. We address both problems under weak cross-sectional dependence.

We now describe the A-MOSUM procedure, which is designed for detecting multiple change points in high-dimensional time series under weak temporal and cross-sectional dependence. At each location and bandwidth, we aggregate standardized MOSUM contrasts across components using an $\ell^2$-norm. We test for the presence of changes by taking the maximum of the resulting centered scores over locations and bandwidths. To estimate the change points, we scan from shorter to longer windows, allowing different changes to be detected at different scales. As the bandwidth increases, we progressively exclude regions affected by previously detected changes to avoid identifying the same change at multiple scales. This allows the procedure to resolve closely spaced changes using short windows while retaining the ability to detect weak, isolated changes using longer windows.

Our contributions are threefold. First, we show that, after componentwise standardization, \emph{a single scalar adjustment suffices to calibrate the entire multiscale scan} under weak temporal and cross-sectional dependence. Specifically, we approximate the null distribution of the oracle maximum by that of the same scan applied to independent standard Gaussian observations, rescaled by $\sqrt{\chi_n}=\{\operatorname{tr}(R^2)/p\}^{1/2}$, where $R$ is the long-run correlation matrix of the $p$ noise series. To leading order, the covariance between any two window statistics is $\chi_n$ times the corresponding covariance under i.i.d.\ standard Gaussian noise. Even under independent observations, overlapping windows induce dependence among MOSUM statistics across both locations and bandwidths. A Gaussian approximation established separately at each bandwidth does not characterize this joint dependence. To the best of our knowledge, this is the first Gaussian approximation for the maximum of $\ell^2$-aggregated MOSUM statistics jointly over temporal locations and bandwidths under both temporal and cross-sectional dependence. We derive a finite-sample error bound for this Gaussian approximation. By exploiting cross-sectional averaging, we allow the shortest window length to grow only polylogarithmically in the number of observations, provided the number of components is sufficiently large.

Second, we establish \emph{theoretical guarantees for multiscale change-point detection and estimation that account for the local characteristics of individual changes}. Our analysis of the oracle procedure pairs each change point's local spacing with the squared magnitude of its standardized jump. This distinction is particularly important when the smallest jump and the shortest spacing occur at different locations. In such cases, a signal condition combining the smallest jump with the shortest spacing can be unnecessarily restrictive. The resulting local signal condition need only hold at one change point for the test to have asymptotic power one. For estimation, we impose it at every change point and use a suitably growing threshold. We establish consistency of the estimated number of changes and derive uniform error bounds for the estimated locations and jump sizes.

Third, we construct \emph{a feasible test using capped normalization and a direct estimate of the scalar adjustment}. Estimating the normalization constants is complicated by the potential presence of multiple changes, as windows containing changes can inflate the estimated variability of the MOSUM contrasts. We introduce a capped normalization to limit their influence and develop an estimator of $\chi_n$ that avoids estimating the full long-run correlation matrix. We establish conditions under which the feasible test attains its nominal significance level asymptotically and detects changes with probability tending to one. Neither result requires that a preliminary scan estimates the change points consistently.

The rest of the paper is organized as follows. Section~\ref{sec_adaptive_mosum} introduces the A-MOSUM algorithm and gives testing and estimation results for a single time series. Section~\ref{sec_hd_adaptive_mosum} presents our main results on calibration, power and change-point estimation for high-dimensional time series. Section~\ref{sec_implement} develops the feasible high-dimensional test. Section~\ref{sec_simulation} investigates the finite-sample performance of A-MOSUM in simulations, Section~\ref{sec_application} analyzes COVID-19 data across age groups in Brazil, and Section~\ref{sec_discussion} concludes with a discussion. Appendix~\ref{app:details} gives implementation details and additional simulation results. Appendix~\ref{app:univariate} establishes the univariate Gaussian approximation and proves the power and estimation results for a single series. Appendix~\ref{app:hd-proofs} contains the high-dimensional proofs.

We now introduce some notation.
For a vector $v=(v_1,\ldots,v_d)\in\RR^d$, write
$|v|_q=(\sum_{i=1}^d |v_i|^q)^{1/q}$ for $0<q<\infty$ and
$|v|_{\infty}=\max_{1\le i\le d}|v_i|$. For $s>0$ and a random vector $X\in\RR^d$, we say $X\in\L^s$ if $\lVert X\rVert_s=[\EE(|X|_2^s)]^{1/s}<\infty$. We denote the centering operator by $\EE_0(\cdot)$, i.e., $\EE_0(X)=X-\EE(X)$. For two positive number sequences $(a_n)$ and $(b_n)$, we say $a_n=O(b_n)$ or $a_n\lesssim b_n$ (resp. $a_n\asymp b_n$) if there exists a constant $C>0$ such that $a_n/b_n\le C$ (resp. $1/C\le a_n/b_n\le C$) for all large $n$, and say $a_n=o(b_n)$ or $b_n\gg a_n$ if $a_n/b_n\rightarrow0$ as $n\rightarrow\infty$. We set $(X_n)$ and $(Y_n)$ to be two sequences of random variables. Write $X_n=O_{\PP}(Y_n)$ if for any $\epsilon>0$, there exists $C>0$ such that $\PP(|X_n/Y_n|\le C)>1-\epsilon$ for all large $n$, and say $X_n=o_{\PP}(Y_n)$ if $X_n/Y_n\rightarrow 0$ in probability as $n\rightarrow\infty$.

\section{The Adaptive MOSUM Algorithm}\label{sec_adaptive_mosum}

We use a single time series to illustrate how A-MOSUM scans from short
to long windows and avoids counting the same change at several scales.
The high-dimensional procedure in Section~\ref{sec_hd_adaptive_mosum}
uses the same scan and removal rules with a score that aggregates
evidence across components.

\subsection{\texorpdfstring{Model Setup}{Model Setup}}
\label{subsec_univariate_detection}

Consider observations $Y_1,\ldots,Y_n$ generated from the univariate
time-series model
\begin{equation}
\label{eq_Y_1d}
    Y_t=\mu(t/n)+\epsilon_t,
    \qquad t=1,\ldots,n,
\end{equation}
where $\{\epsilon_t\}_{t\in\ZZ}$ is a centered stationary noise process and
$\mu:[0,1]\to\RR$ is the mean function. Specifically,
we write
\begin{equation}
\label{eq_mu_1d}
    \mu(u)
    =
    \mu_0+
    \sum_{k=1}^K
    \gamma_k\One_{\{u>u_k\}},
    \qquad
    0<u_1<\cdots<u_K<1,
\end{equation}
where $\mu_0\in\RR$ is the baseline mean, $u_k$ is the normalized
location of the $k$-th change point, and $\gamma_k\neq0$ is its jump
size. The number of change points, denoted by $K=K_n$, is allowed to
increase with the sample size under the alternative hypothesis.
For each normalized change-point location $u_k$, define the corresponding
observation-index location by $\tau_k=\lfloor nu_k\rfloor$,
$k=1,\ldots,K$.
We use $u_k$ when describing change points on the normalized interval
$[0,1]$ and $\tau_k$ when stating estimation results in observation-index
units.

Our first objective is to test whether the mean function is constant, that is,
$\mathscr H_0:K=0$, against the alternative $\mathscr H_A:K\ge1$,
under which $\mu(\cdot)$ contains at least one change point. When breaks are present, our second objective is to identify their number,
locations, and jump sizes.

For $K\ge1$, set $\tau_0=0$ and $\tau_{K+1}=n$. Define the
local spacing at the $k$th break by
\begin{equation}
    \label{def:Delta_k}
    \Delta_k=\min\{\tau_k-\tau_{k-1},\tau_{k+1}-\tau_k\},
    \qquad 1\le k\le K.
\end{equation}

Small jumps may require larger bandwidths, while closely spaced breaks require
smaller ones. Since a single bandwidth may miss some breaks, we propose an
adaptive MOSUM procedure that scans over multiple bandwidths and selects
a suitable scale for each break.

\subsection{Multiscale Detection Algorithm}
\label{subsec_univariate_algorithm}

For a candidate bandwidth $b\in(0,1/2)$ with $nb\in\NN$, define the
right- and left-window averages at $i\in\mathcal I_b$ by
\begin{equation}
\label{eq_window_means_1d}
    \bar Y_{i,b}^+
    =
    \frac{1}{nb}\sum_{t=i+1}^{i+nb}Y_t,
    \qquad
    \bar Y_{i,b}^-
    =
    \frac{1}{nb}\sum_{t=i-nb+1}^{i}Y_t,
\end{equation}
where $\mathcal I_b=\{nb,nb+1,\ldots,n-nb\}$ is the set of admissible locations.
We estimate the local jump by $\hat J_{i,b}=\bar Y_{i,b}^+-\bar Y_{i,b}^-$.
In particular, if the two windows centered at $\tau_k$ contain no other
change point, then the deterministic component of
$\hat J_{\tau_k,b}$ is equal to $\gamma_k$.

We scan over a set of candidate bandwidths
$\H=\H_n=\{b_1,\ldots,b_H\}\subset\{m/n:m\in\NN,\ 1\le m<n/2\}$,
where $H=|\H|$. Write $\underline b_{\H}=\min\H$ and $\overline b_{\H}=\max\H$ for the smallest and largest candidate bandwidths, respectively.
For the power and estimation
results, we scan every integer window size from $m_n\in\NN$ up to
but excluding $n/2$. This gives the exhaustive grid
\begin{equation}
    \label{def:exh}
    \H_{\mathrm{exh}}=\{m/n:m\in\NN,\ m_n\le m<n/2\}.
\end{equation}

For $b\in\H$ and $i\in\mathcal I_b$, define the scaled squared-gap
statistic $V_{i,b}=(nb/2)\hat J_{i,b}^2$.
The null centering constant is
$c_b=\EE_{\mathscr H_0}(V_{i,b}/\sigma^2)$,
where $\sigma^2=\sum_{h\in\ZZ}\Cov(\epsilon_0,\epsilon_h)$ is the
long-run variance of the noise process. We assume $0<\sigma^2<\infty$
and treat $\sigma^2$ and $c_b$ as known.
We define the adaptive MOSUM statistic as
\begin{equation}
\label{eq_T_1d}
    T(\H)=\max_{b\in\H}\max_{i\in\mathcal I_b} T_{i,b},
    \qquad
    T_{i,b}=\frac{V_{i,b}}{\sigma^2}-c_b.
\end{equation}
Under $\mathscr H_A$, we expect $T_{\tau_k,b}$ to exceed a threshold
$\omega$ when the change at $\tau_k$ is sufficiently strong and the
bandwidth $b$ is suitably chosen. Since both the break locations and
the appropriate bandwidths are unknown, we scan $T_{i,b}$ over all
$b\in\H$ and $i\in\mathcal I_b$. We reject $\mathscr H_0$ if
$T(\H)>\omega$.

The same break can also cause $T_{i,b}$ to exceed $\omega$ at nearby
locations. Indeed, if $\tau_k$ is the only break in the two windows
centered at $i$ and $|i-\tau_k|<nb$, then
$\EE T_{i,b}=\{nb\gamma_k^2/(2\sigma^2)\}\{1-|i-\tau_k|/(nb)\}^2$.
Thus, the expected score remains close to its peak when
$|i-\tau_k|$ is small relative to $nb$. A single break can produce
a cluster of exceedances, and such clusters can recur at several
bandwidths. To avoid reporting multiple locations for the same break,
we combine the scan with a removal procedure (Algorithm~\ref{algo_1d}).

We scan the bandwidths in increasing order,
$b_{(1)}<\cdots<b_{(H)}$. Short windows help separate nearby breaks,
while longer windows accumulate evidence for weaker, more isolated
breaks. At each bandwidth $b$, we retain as candidates all eligible
centers $i$ with $T_{i,b}>\omega$. At the smallest bandwidth, all
centers in $\mathcal I_{b_{(1)}}$ are eligible.

In the \emph{inner removal} step, if the candidate set is nonempty, we select the
candidate $\hat\tau$ with the largest score. We record the location
$\hat\tau$, the estimated jump $\hat J_{\hat\tau,b}$ and the bandwidth
$b$. We then remove all
candidates in $D_{\hat\tau,nb}=\{t\in\ZZ:|t-\hat\tau|\le nb\}$.
We repeat this selection and removal at the same bandwidth until
no candidates remain.

In the \emph{outer removal} step, before scanning a larger bandwidth $b$, we
exclude all centers within $nb$ observations of any previously detected
break. If we have detected $k$ breaks, the new candidate set is
$\{i\in\mathcal I_b\setminus\bigcup_{r=1}^kD_{\hat\tau_r,nb}:T_{i,b}>\omega\}$.
We use the new window size $nb$ as the removal radius because wider
windows can include a previously detected break from farther away.
We apply inner removal to this candidate set and continue through
all bandwidths, even if a particular bandwidth yields no detections.
The total number of recorded locations gives the estimate $\hat K$.

Figure~\ref{fig_sim_multiscale} illustrates the two steps in the $(i,b)$
plane. For a break detected at $(\hat\tau,\hat b)$, inner removal excludes
the centers in $[\hat\tau-n\hat b,\hat\tau+n\hat b]$ at bandwidth $\hat b$.
At each larger bandwidth $b$, outer removal widens the exclusion interval
to $[\hat\tau-nb,\hat\tau+nb]$. Together these intervals form the inverted
trapezoid bounded by the blue lines.

\begingroup
\setstretch{1.05}
\SetAlgoVlined
\begin{algorithm}[H]
   \small
   \caption{Change-point localization by A-MOSUM}
   \label{algo_1d}
   \KwData{Observations $Y_1,\ldots,Y_n$; ordered bandwidths
           $b_{(1)}<\cdots<b_{(H)}$; local statistics $T_{i,b}$;
           threshold $\omega$}
   \KwResult{$\hat K$ and triples
             $(\hat\tau_k,\hat\gamma_k,\hat b_k)$,
             $k=1,\ldots,\hat K$, in detection order}
   $k\gets0$\;
   \For{$h=1,\ldots,H$, with $b\gets b_{(h)}$,}{
       $\mathcal A_h\gets
         \bigl\{i\in\mathcal I_b\setminus
         \bigcup_{r=1}^{k}D_{\hat\tau_r,nb}:
         T_{i,b}>\omega\bigr\}$
         \Comment*[r]{outer removal}
       \While{$\mathcal A_h\neq\varnothing$}{
           $k\gets k+1$;\quad
           $\hat\tau_k\gets\arg\max_{i\in\mathcal A_h}T_{i,b}$;\quad
           $\hat\gamma_k\gets
             \bar Y_{\hat\tau_k,b}^{+}-\bar Y_{\hat\tau_k,b}^{-}$;\quad
           $\hat b_k\gets b$\;
           $\mathcal A_h\gets
             \mathcal A_h\setminus D_{\hat\tau_k,nb}$
             \Comment*[r]{inner removal}
       }
   }
   $\hat K\gets k$\;
\end{algorithm}
\endgroup

\begingroup
\setstretch{1.15}
\begin{figure}[!htbp]
    \centering
    \includegraphics[width=0.7\linewidth]{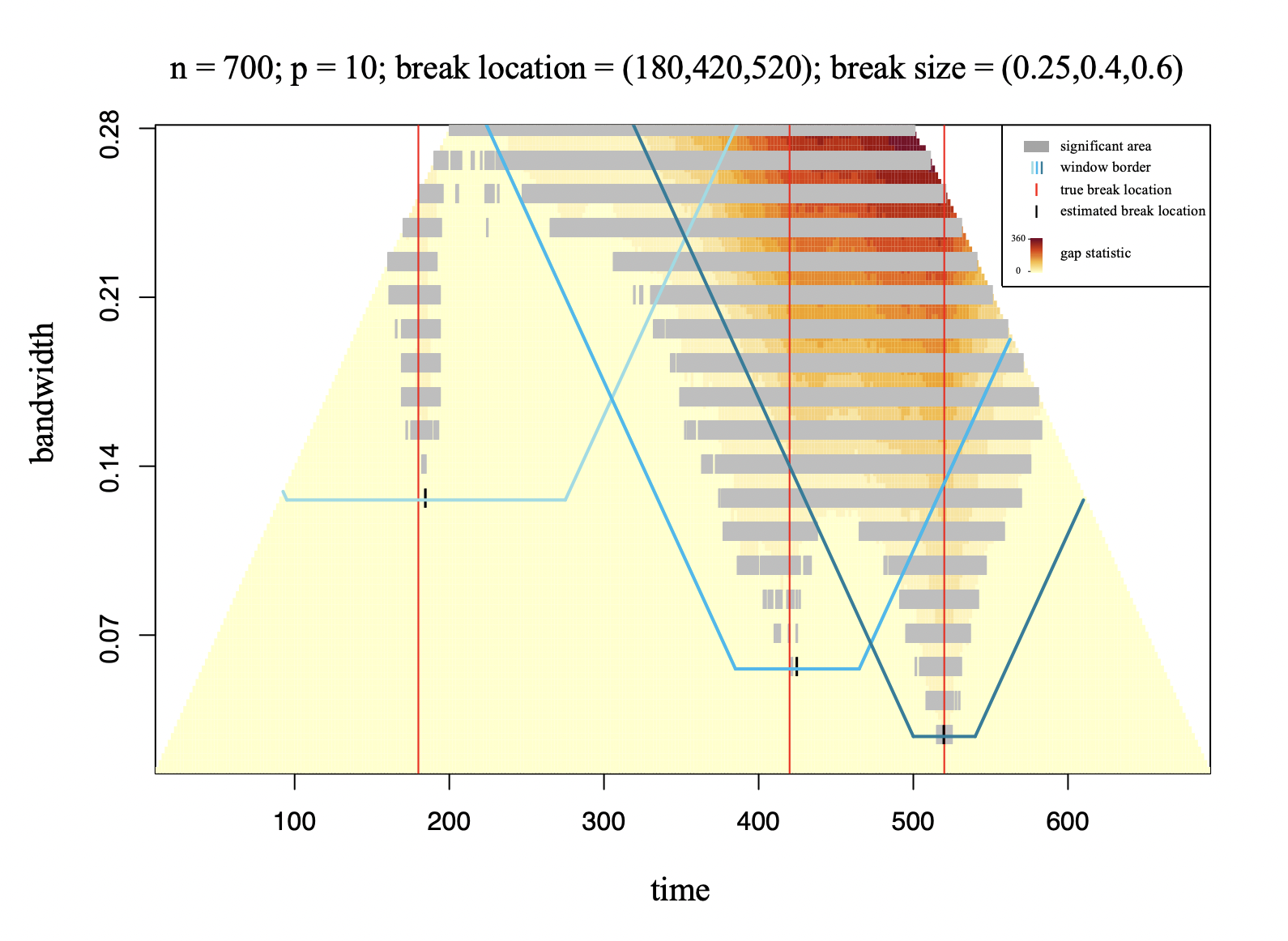}  

    \caption{Bandwidth selection in a ten-dimensional example using the statistic of Section~\ref{sec_hd_adaptive_mosum}. Red lines mark true breaks, black ticks mark estimates at their selected bandwidths, and gray regions indicate scores above the threshold. Blue lines trace the exclusion boundaries.}
    \label{fig_sim_multiscale}
\end{figure}
\endgroup

The same removal rules apply when we scan several series jointly.
Figure~\ref{fig_sim_multiscale} illustrates the two steps for ten series
with three breaks. The scan first detects
the break at time 520. The break at time 420 lies outside the resulting
trapezoid and is detected next, also at a small bandwidth. As the bandwidth
increases, the two trapezoids widen. The weaker break at time 180 remains
outside both and is detected when its score exceeds the threshold at a
larger bandwidth.

\subsection{\texorpdfstring{Theoretical Guarantees for a Single Series}{Theoretical Guarantees for a Single Series}}
\label{subsec_univariate_estimation}

The univariate results complement the high-dimensional theory in
Section~\ref{sec_hd_adaptive_mosum}. In high dimensions, the Gaussian
approximation relies on averaging across components. For a single
series, we use a strong approximation of the noise partial sums over time.

Suppose that the stationary noise has a finite moment of order $q>2$
and satisfies the weak temporal dependence condition of
Appendix~\ref{app:univariate} (Assumptions~\ref{asm_moment_1d}
and~\ref{asm_dep_1d}).
Let $Z_1,\ldots,Z_n$ be i.i.d.\ standard normal random variables. Replacing
$Y_t/\sigma$ by $Z_t$ in the window contrast of \eqref{eq_T_1d} gives
$G_{i,b}=(nb/2)(\bar Z_{i,b}^+-\bar Z_{i,b}^-)^2-c_b$,
where the window averages are defined as in \eqref{eq_window_means_1d}.
The Gaussian counterpart of $T(\H)$ is
\begin{equation}
\label{eq_G_1d}
    G(\H)
    =
    \max_{b\in\H}
    \max_{i\in\mathcal I_b}
    G_{i,b}.
\end{equation}

\begin{theorem}[Gaussian approximation for univariate A-MOSUM]
\label{thm_GA_1d}
Suppose that Assumptions~\ref{asm_moment_1d} and~\ref{asm_dep_1d} hold for
some $q>2$. Assume further that
\begin{equation}
\label{eq_thm_GA_o1_1d}
    \frac{
        n^{2/q}\log(nH)
    }{
        n\underline b_{\H}
    }
    \longrightarrow0
\end{equation}
as $n\to\infty$.
Under $\mathscr H_0$, an extension of the underlying probability space
supports a stationary sequence satisfying
$(\epsilon_t^c)_{t\in\ZZ}\overset{\D}{=}(\epsilon_t)_{t\in\ZZ}$
and an i.i.d.\ Gaussian sequence $Z_1,\ldots,Z_n$ with mean zero and
variance one. Let $T^c(\H)$ be the statistic in \eqref{eq_T_1d} constructed
from $Y_t^c=\mu_0+\epsilon_t^c$. Then
\begin{equation}
\label{eq_GA_rate_1d}
    |T^c(\H)-G(\H)|=o_{\PP}(r_n),
    \qquad
    r_n=\frac{n^{1/q}\sqrt{\log(nH)}}{\sqrt{n\underline b_{\H}}}.
\end{equation}
Under \eqref{eq_thm_GA_o1_1d}, $r_n\to0$. Moreover,
\[
    \sup_{x\in\RR}\bigl|\PP_{\mathscr H_0}\{T(\H)\le x\}
    -\PP\{G(\H)\le x\}\bigr|\longrightarrow0.
\]
\end{theorem}

The Gaussian approximation in Theorem~\ref{thm_GA_1d} justifies using
the $(1-\alpha)$-quantile of $G(\H)$ as a common testing threshold
across all locations and bandwidths.
For a single window length $G$, \textcite{eichinger_mosum_2018}
required $n^{2/(2+\nu)}\log n/G\to0$, where $\nu>0$ is the exponent in
their invariance principle. Condition~\eqref{eq_thm_GA_o1_1d} has the
same form with $2+\nu=q$, so that scanning jointly over $H$ bandwidths
costs only the factor $H$ inside the logarithm.

For power and estimation, we use the exhaustive grid
$\H_{\mathrm{exh}}$ in~\eqref{def:exh} with minimum window size
$m_n$ satisfying
\begin{equation}
    \label{eq_mn_exhaustive}
    n^{2/q}\log n \ll m_n \ll n.
\end{equation}
For fixed $q$, the lower bound on $m_n$ grows polynomially in $n$.
When the dimension is sufficiently large, Theorem~\ref{thm_GA_hd}
allows $m_n$ to grow only polylogarithmically.

To calibrate the test, we use the same Gaussian realization for all
locations and bandwidths in~\eqref{eq_G_1d}. Let $\omega_\alpha$ be
the $(1-\alpha)$-quantile of $G(\H_{\mathrm{exh}})$. For fixed $\alpha\in(0,1)$, Theorem~\ref{thm_GA_1d}
gives $\PP_{\mathscr H_0}\{T(\H_{\mathrm{exh}})>\omega_\alpha\}
=\alpha+o(1)$. If $K\ge1$ and $\min_k\Delta_k\ge m_n$,
Corollary~\ref{cor_power_1d} shows that the power tends to one whenever
$\max_{1\le k\le K}\Delta_k\gamma_k^2/\sigma^2\gg\log n$.
For testing, only one break needs to satisfy this signal condition.
To recover all changes, we impose it at every break and use a
growing threshold.

\begin{theorem}[Consistency of univariate A-MOSUM]
\label{thm_consistent_1d}
Suppose that Assumptions~\ref{asm_moment_1d} and~\ref{asm_dep_1d} hold
and that $m_n$ satisfies~\eqref{eq_mn_exhaustive}. Let $K\ge1$ and
$\min_k\Delta_k\ge(1+\eta)m_n$ for some fixed $\eta>0$.
Apply Algorithm~\ref{algo_1d} with the score in~\eqref{eq_T_1d},
$\H=\H_{\mathrm{exh}}$ and a threshold $\omega$ satisfying
\[
    \log n\ll\omega\ll
    \min_{1\le k\le K}\frac{\Delta_k\gamma_k^2}{\sigma^2}.
\]
For each estimate $\hat\tau_k$, let $k^*$ index the nearest true
change point, breaking ties in favor of the smaller index.
Then, with probability tending to one, $\hat K=K$ and the
matching $k\mapsto k^*$ is one-to-one. Moreover, uniformly over the
estimated change points,
\[
    |\hat\tau_k-\tau_{k^*}|
    =O_{\PP}\left(
        \frac{\log n}{\gamma_{k^*}^2}
        +\frac{n^{1/q}}{|\gamma_{k^*}|}
    \right).
\]
\end{theorem}

Theorem~\ref{thm_consistent_1d} pairs each squared jump $\gamma_k^2$
with the spacing $\Delta_k$ at the same break. A global condition
such as that in \textcite[Assumption~3.3]{fryzlewicz_wild_2014}
combines the smallest spacing with the smallest squared jump, even
when they occur at different breaks. For example, two large, closely
spaced jumps and a small, isolated jump can each satisfy the local
condition even when
$(\min_k\Delta_k)(\min_k\gamma_k^2)/\sigma^2=o(\log n)$.
Short windows separate the two large jumps, while longer windows
accumulate evidence for the isolated jump.
\textcite{cho_two-stage_2022} established consistency under a
local condition of this type for a two-stage procedure with pruning.
Theorem~\ref{thm_consistent_1d} attains it with a single scan from
shorter to longer windows and one threshold.

The localization bound in Theorem~\ref{thm_consistent_1d} also
depends on the jump size at the individual break. The first term is the usual Gaussian localization rate. The second comes from the $o_{\PP}(n^{1/q})$
error in the strong approximation of the noise partial sums.
A sharper bound on local increments under suitable sub-Gaussian
assumptions can give the rate $O_{\PP}\{\log(n)/\gamma_{k^*}^2\}$.
We next consider the estimated jump sizes.

\begin{corollary}[Jump size estimation for univariate A-MOSUM]
\label{cor_jump_1d}
Under the conditions of Theorem~\ref{thm_consistent_1d}, with the
same matching,
\[
    \max_{1\le k\le K}|\hat\gamma_k-\gamma_{k^*}|
    =O_{\PP}\left(\sqrt{\frac{\log n}{m_n}}\right).
\]
\end{corollary}

By~\eqref{eq_mn_exhaustive}, the bound in
Corollary~\ref{cor_jump_1d} tends to zero,
so the jump estimates are uniformly consistent. Appendix~\ref{app:univariate}
gives the proofs of Theorem~\ref{thm_consistent_1d} and
Corollary~\ref{cor_jump_1d}.

\section{Adaptive MOSUM for High-Dimensional Time Series}\label{sec_hd_adaptive_mosum}

In the high-dimensional setting, each change point has both a temporal
location and a spatial pattern. Calibrating the A-MOSUM statistic requires
accounting for temporal dependence within each component series and
spatial dependence across components.

\subsection{\texorpdfstring{The $\ell^2$-Aggregated A-MOSUM Statistic}{The l2-Aggregated A-MOSUM Statistic}}\label{subsec_hd_model}

We view a high-dimensional time series as a collection of component
series indexed by locations in a feature space. Let $(\XX,\rho)$ be
a metric space, where $\bbell\in\XX$ identifies a component and
$\rho(\bbell,\bbell')$ is the distance between locations $\bbell$ and $\bbell'$.
This formulation accommodates physical spatial locations as well as
structured features, such as age groups. We consider the
\textit{spatio-temporal} random field
$\{Y_t(\bbell):t\in\ZZ,\ \bbell\in\XX\}$.

For the theoretical development below, we take $\XX=\ZZ^v$,
with fixed $v\ge1$, and use the Euclidean distance
$\rho(\bbell,\bbell')=|\bbell-\bbell'|_2$.
The locations need not represent physical spatial coordinates.
We use distances between locations to describe cross-sectional dependence.
Let $\L_n\subseteq\ZZ^v$ denote the finite set of observed locations.
We extend the univariate model~\eqref{eq_Y_1d} to the component series
on $\L_n$ by writing
\begin{equation}
    \label{eq_model}
    Y_t(\bbell)=\mu_{\bbell}(t/n)+\epsilon_t(\bbell),
    \qquad t=1,\ldots,n,\quad \bbell\in\L_n,
\end{equation}
where the noise is centered and satisfies Assumption~\ref{asm_finite_moment_hd}.
With the change-point locations $u_k$ of Section~\ref{subsec_univariate_detection},
the mean at location $\bbell$ is
\begin{equation}
    \label{eq_trend}
    \mu_{\bbell}(u)
    = \mu_{0,\bbell}
      + \sum_{k=1}^{K}\gamma_{k,\bbell}\One_{\{u>u_k\}},
    \qquad u\in[0,1],\quad \bbell\in\L_n.
\end{equation}
Here $\mu_{0,\bbell}$ is the baseline mean and
$\gamma_k=(\gamma_{k,\bbell})_{\bbell\in\L_n}$ is the nonzero jump
vector at $u_k$. Individual entries may be zero, so the set of
affected components can vary across breaks.

We test whether all component means are constant over time,
\begin{equation}
    \label{eq_null_hd}
    \mathscr H_0: K=0,
    \qquad\text{against}\qquad
    \mathscr H_A: K\ge1.
\end{equation}
When changes are present, we estimate their number, locations,
and jump vectors.

For $b\in\H$ and $i\in\mathcal I_b$, let $\bar Y_{i,b}^\pm(\bbell)$
denote the window averages in~\eqref{eq_window_means_1d} for component
$\bbell$. Define its contrast and scaled squared gap by
\begin{equation}
    \label{eq_J_hat}
    \hat J_{i,b}(\bbell)
    = \bar Y_{i,b}^+(\bbell)-\bar Y_{i,b}^-(\bbell),
    \qquad
    V_{i,b}(\bbell)=\frac{nb}{2}\hat J_{i,b}^2(\bbell).
\end{equation}
We standardize $V_{i,b}(\bbell)$ by the component's long-run variance
\begin{equation}
    \label{eq_longrun_var}
    \sigma^2(\bbell)
    = \sum_{h=-\infty}^{\infty}
      \Cov\{\epsilon_0(\bbell),\epsilon_h(\bbell)\}.
\end{equation}
We assume that this series converges absolutely and that
$0<\sigma^2(\bbell)<\infty$ for every $\bbell\in\L_n$.
The corresponding null centering constant is
$c_b(\bbell)=\EE_{\mathscr H_0}\{V_{i,b}(\bbell)/\sigma^2(\bbell)\}$.

We sum the component scores at each $(i,b)$ before maximizing over
time and bandwidth. The high-dimensional A-MOSUM statistic is
\begin{equation}
    \label{eq_T}
    T(\H)=\max_{b\in\H}\max_{i\in\mathcal I_b}T_{i,b},
    \qquad
    T_{i,b}
    = \frac{1}{\sqrt{|\L_n|}}
      \sum_{\bbell\in\L_n}
      \left\{\frac{V_{i,b}(\bbell)}{\sigma^2(\bbell)}-c_b(\bbell)\right\}.
\end{equation}
Algorithm~\ref{algo_1d} uses the score $T_{i,b}$ in~\eqref{eq_T} with
the same inner and outer removal rules. At each detection
$(\hat\tau_k,\hat b_k)$, it records the jump vector
$\hat\gamma_k=(\hat J_{\hat\tau_k,\hat b_k}(\bbell))_{\bbell\in\L_n}$.

At a change point $\tau_k\in\mathcal I_b$, if the two windows
contain no other change, then
\[
    \EE(T_{\tau_k,b})
    = \frac{nb}{2\sqrt{|\L_n|}}
      \sum_{\bbell\in\L_n}
      \frac{\gamma_{k,\bbell}^2}{\sigma^2(\bbell)}.
\]
The signal therefore accumulates across affected components, even
when their jumps have opposite signs. Under the null, cross-sectional
dependence among the squared gaps affects the variability of their
sum and hence the calibration of $T(\H)$.

For the theoretical development in this section, we treat
$\sigma^2(\bbell)$ and $c_b(\bbell)$ as known.
Section~\ref{sec_implement} introduces a feasible version of the statistic.

\subsection{Temporal and Cross-Sectional Dependence}
\label{subsec_hd_dependent}
We introduce a spatio-temporal dependence structure for the noise field
in~\eqref{eq_model}. At time $t$, the noise in each component may depend
on current and past innovations at its own location and elsewhere.
Components observed at different times may thus depend on the same
innovation at different lags. The form of this dependence may vary
across locations. When each component depends only on its own local
innovation sequence, the component series are cross-sectionally
independent and may still exhibit temporal dependence.

We begin by specifying the noise representation and its
temporal dependence structure. Let $\{\eta_{i,\bm s}:i\in\ZZ,\bm s\in\ZZ^v\}$ be an
i.i.d.\ innovation field. 
Suppose that
\begin{equation}
    \epsilon_t(\bbell)
    =g_{\bbell}\bigl(
        \eta_{t-k,\bbell-\bbell'}:
        k\ge0,\ \bbell'\in\ZZ^v
    \bigr),
    \qquad t\in\ZZ,\quad \bbell\in\L_n,
    \label{eq_innovation_field}
\end{equation}
where each $g_{\bbell}$ is a measurable
function such that $\epsilon_t(\bbell)$ is well defined, centered,
and satisfies the moment condition in Assumption~\ref{asm_finite_moment_hd}. Since the innovation field is
i.i.d.\ and the maps $g_{\bbell}$ do not vary with $t$, the noise field
is jointly stationary in time. The maps may vary with $\bbell$, allowing
the dependence structure to differ across locations.

In~\eqref{eq_innovation_field}, replace the time-zero innovations
$\{\eta_{0,\bm s}:\bm s\in\ZZ^v\}$ by an independent copy of this
collection. Denote the resulting noise at time $t$ and location
$\bbell$ by $\epsilon_t^*(\bbell)$. For $q\ge2$, define the temporal
functional dependence coefficient at lag $t\ge0$ by
$\theta_{t,\bbell,q}=\|\epsilon_t(\bbell)-\epsilon_t^*(\bbell)\|_q$
for $\bbell\in\L_n$.

\begin{assumption}[Finite moment]
    \label{asm_finite_moment_hd}
There exists a fixed $q\ge8$ such that
$\|\epsilon_0(\bbell)\|_q<\infty$ for every $n$
and $\bbell\in\L_n$.
\end{assumption}
Note that the summands of $T_{i,b}$ in~\eqref{eq_T} are quadratic in the noise.
Hence, Assumption~\ref{asm_finite_moment_hd} ensures that the squared contrasts
$V_{i,b}(\bbell)$ have finite moments of order $q/2\ge4$.

\begin{assumption}[Temporal dependence]
    \label{asm_nonli_temp_dep}
Let $q$ be as in Assumption~\ref{asm_finite_moment_hd}.
There exist constants $c_1>0$ and $\beta>1$, independent
of $n$ and $\bbell$, such that, for every $n$ and
integer $h\ge0$,
\[
    \max_{\bbell\in\L_n}
    \frac{1}{\sigma(\bbell)}
    \sum_{k=h}^{\infty}\theta_{k,\bbell,q}
    \le c_1(1\vee h)^{-\beta}.
\]
\end{assumption}
In the terminology of \textcite{zhang_gaussian_2017},
Assumption~\ref{asm_nonli_temp_dep} uniformly bounds the
dependence-adjusted norms of the standardized component series
$\{\epsilon_t(\bbell)/\sigma(\bbell)\}_{t\in\ZZ}$.

The temporal coefficient $\theta_{k,\bbell,q}$ measures the effect of
replacing the innovations at all locations at time zero. To measure cross-sectional dependence, we adapt the random-field coupling
of \textcite{el_machkouri_central_2013} and obtain $\epsilon_k^{[0,z]}(\bbell)$
from $\epsilon_k(\bbell)$ by replacing only $\eta_{0,z}$ with an
independent copy. For $k\ge0$ and $u\in\ZZ^v$, define
\begin{equation}
 d_q(k,u)=\sup_n\sup_{\bbell\in\L_n}
 \frac{\|\epsilon_k(\bbell)
       -\epsilon_k^{[0,\bbell-u]}(\bbell)\|_q}{\sigma(\bbell)}.
 \label{tf:primitive-coefficient}
\end{equation}

\textcite[Section~2.10]{stein1999kriging} gives examples of spatial
covariance functions that decrease with the distance between locations.
Motivated by this decay with distance, we consider the combined influence
of innovations far from $\bbell$. At each temporal lag $k$, we take the
$\ell^2$ norm of $d_q(k,u)$ over all $u$ with $|u|_2\ge m$. We require
the sum of these norms over all lags to decay polynomially in $m$.
For a related spatial decay condition in the two-way MOSUM setting,
see \textcite{li_l2_2024}.

\begin{assumption}[Spatial dependence]
\label{asm_nonli_sec_dep}
For the same $q\ge8$ as in Assumption~\ref{asm_finite_moment_hd}, there
exist constants $C<\infty$ and $\xi>\max(1,v/2)$ such that, for every
$m\ge0$,
\begin{equation}
 \sum_{k\ge0}
 \left\{\sum_{\substack{u\in\ZZ^v,\ |u|_2\ge m}}d_q(k,u)^2\right\}^{1/2}
 \le C(1\vee m)^{-\xi}.
 \label{tf:spatial-condition}
\end{equation}
\end{assumption}
For fixed $k$ and $u$, replacing $\eta_{0,\bbell-u}$ may change
$\epsilon_k(\bbell)$ by different amounts at different locations.
We measure each change in $L^q$ and divide it by the local long-run
standard deviation $\sigma(\bbell)$. The coefficient $d_q(k,u)$ is
the supremum of these values over all $n$ and all $\bbell\in\L_n$.

\subsection{\texorpdfstring{Gaussian Calibration of the Multiscale Maximum}{Gaussian Calibration of the Multiscale Maximum}}\label{subsec_hd_calibration}

To calibrate $T(\H)$ under $\mathscr H_0$, we apply the same multiscale
scan to independent standard Gaussian noise. Using the same noise
realization for all centers and bandwidths preserves the dependence
induced by overlapping windows. To account for cross-sectional
dependence, we rescale the resulting statistic by a factor determined
by the long-run correlations between components.

Under $\mathscr H_0$, let $T^z(\H)$ denote $T(\H)$ in~\eqref{eq_T}
with the standardized noise $X_t(\bbell)=\epsilon_t(\bbell)/\sigma(\bbell)$
replaced by i.i.d.\ standard Gaussian variables $Z_t(\bbell)$. Specifically, we have
\begin{equation}
    T^z(\H)
    =\max_{b\in\H}\max_{i\in\mathcal I_b}
    \frac{1}{\sqrt{|\L_n|}}
    \sum_{\bbell\in\L_n}
    \left[
        \frac{nb}{2}
        \bigl\{\bar Z_{i,b}^+(\bbell)
               -\bar Z_{i,b}^-(\bbell)\bigr\}^2-1
    \right].
    \label{eq_Tz}
\end{equation}
In~\eqref{eq_T}, each squared gap $V_{i,b}(\bbell)$ is already
standardized by the long-run variance $\sigma^2(\bbell)$, which
accounts for temporal dependence through the sum of the
autocovariances at location $\bbell$. In~\eqref{eq_Tz},
applying the same MOSUM construction to a single realization of the
Gaussian noise preserves the dependence induced by overlapping windows
across centers and bandwidths. The Gaussian inputs are independent
across locations, so the remaining adjustment is for cross-sectional
dependence. To incorporate this dependence, we rescale $T^z(\H)$ by
$\sqrt{\chi_n}$, where the long-run correlation matrix $R$ and the
factor $\chi_n$ are defined by
\begin{equation}
    R_{\bbell\bbell'}=
    \frac{\sum_{h\in\ZZ}
    \Cov\{\epsilon_0(\bbell),\epsilon_h(\bbell')\}}
    {\sigma(\bbell)\sigma(\bbell')},
    \qquad
    \chi_n=\frac{\operatorname{tr}(R^2)}{|\L_n|}.
    \label{tf:R-chi}
\end{equation}
The entry $R_{\bbell\bbell'}$ measures the long-run correlation
between the noise series at locations $\bbell$ and $\bbell'$,
accounting for their cross-covariances at all temporal lags.
By the definition of $\sigma^2(\bbell)$ in~\eqref{eq_longrun_var},
each diagonal entry $R_{\bbell\bbell}$ equals one. Thus
$\chi_n=1+|\L_n|^{-1}\sum_{\bbell\ne\bbell'}R_{\bbell\bbell'}^2$.
Under cross-sectional independence, $\chi_n=1$. Long-run correlations
of either sign increase $\chi_n$ through their squared magnitudes.
Under the dependence assumptions in Section~\ref{subsec_hd_dependent},
the series defining $R_{\bbell\bbell'}$ converges absolutely and
$\chi_n$ is uniformly bounded in $n$.
The cross-sectional adjustment requires estimating only $\chi_n$
(Section~\ref{subsec_chi}), avoiding estimation of the full covariance
matrix of the window statistics $T_{i,b}$.

Theorem~\ref{thm_GA_hd} gives a finite-sample bound on the error of
approximating the null distribution of $T(\H)$ by the distribution of
$\sqrt{\chi_n}\,T^z(\H)$. Let
$\mathcal A_n=\{(i,b):b\in\H,\ i\in\mathcal I_b\}$ index the windows
in the scan.

\begin{theorem}[Gaussian approximation with cross-sectional dependence]
\label{thm_GA_hd}
Suppose Assumptions~\ref{asm_finite_moment_hd},
\ref{asm_nonli_temp_dep}, and~\ref{asm_nonli_sec_dep} hold. Write
\begin{equation}
 |\mathcal A_n|=\sum_{b\in\H}|\mathcal I_b|\le nH,\quad
 D=|\mathcal A_n|^{4/q}\log(e|\mathcal A_n|),\quad
 \nu=v\left(1+\frac{1}{2\xi-v}\right).
 \label{tf:scan-size}
\end{equation}
Define
\[
 M_\xi=
 \begin{cases}
 D^{\max\{q/(q-4),\,v/(2\xi-v)\}}, & \xi\ne v(1-2/q),\\[2pt]
 \{D\log^2(e|\mathcal A_n|)\}^{q/(q-4)}, & \xi=v(1-2/q).
 \end{cases}
\]
Under $\mathscr H_0$ in~\eqref{eq_null_hd}, for every $n$,
\begin{equation}
 \sup_{u\in\RR}\left|\PP\{T(\H)\le u\}
              -\PP\{\sqrt{\chi_n}\,T^z(\H)\le u\}\right|
 \lesssim \mathcal R^{\mathrm{dep}}(\H),
 \label{tf:dimension-bound}
\end{equation}
where
\[
 \mathcal R^{\mathrm{dep}}(\H)
 =
 \left(\frac{M_\xi}{|\L_n|}\right)^{1/\{4+2\nu(1+2/q)\}}
 +\left\{\frac{\log^2(2nH)}
 {(n\underline b_{\H})^{(2\xi-v)/(2\xi+v)}}\right\}^{1/3}.
\]
The constant depends only on $q$, $v$, $c_1$, $\beta$, and the constants
$C$ and $\xi$ in Assumption~\ref{asm_nonli_sec_dep}.
\end{theorem}

Theorem~\ref{thm_GA_hd} covers cross-sectional independence as a special
case. Under cross-sectional independence, the Gaussian approximation bound
can be further sharpened. Specifically, consider the
\emph{own-column} representation
$\epsilon_t(\bbell)=g_{\bbell}(\eta_{t-k,\bbell}:k\ge0)$
in~\eqref{eq_innovation_field}. Each component then depends only on its
own innovation column. Mutually independent component processes admit
such a representation with the same temporal dependence coefficients
$\theta_{k,\bbell,q}$ (Remark~\ref{rem:own-column}).

\begin{corollary}[Gaussian approximation with cross-sectional independence]
\label{cor_GA_indep}
Suppose that Assumptions~\ref{asm_finite_moment_hd}
and~\ref{asm_nonli_temp_dep} hold and that the noise has own-column
dependence. Then Assumption~\ref{asm_nonli_sec_dep} holds, $\chi_n=1$,
and, under $\mathscr H_0$ in~\eqref{eq_null_hd}, for every $n$,
\[
 \sup_{u\in\RR}\left|\PP\{T(\H)\le u\}
              -\PP\{T^z(\H)\le u\}\right|
 \lesssim \mathcal R^{\mathrm{ind}}(\H),
\]
where
\[
 \mathcal R^{\mathrm{ind}}(\H)
 =
 \left(\frac{D^{q/(q-4)}}{|\L_n|}\right)^{1/4}
 +\left\{\frac{\log^2(2nH)}{n\underline b_{\H}}\right\}^{1/3}.
\]
Here $D$ is defined in~\eqref{tf:scan-size}.
The implicit constant depends only on $q$, $v$, $c_1$ and $\beta$.
\end{corollary}

\begin{remark}[Dimension and bandwidth requirements]
\label{rem:dimension-bandwidth}
The bound $\mathcal R^{\mathrm{dep}}(\H)$ in Theorem~\ref{thm_GA_hd}
tends to zero if
\begin{equation}
 M_\xi=o(|\L_n|),\qquad
 \log^{2(2\xi+v)/(2\xi-v)}(2nH)=o(n\underline b_{\H}).
 \label{tf:dimension-conditions}
\end{equation}
Under cross-sectional independence, the bound
$\mathcal R^{\mathrm{ind}}(\H)$ in Corollary~\ref{cor_GA_indep}
tends to zero if
\begin{equation}
 D^{q/(q-4)}=o(|\L_n|),\qquad
 \log^2(2nH)=o(n\underline b_{\H}).
 \label{eq_thm_GA_o1_indep}
\end{equation}
The bandwidth requirements above allow the shortest window length to grow polylogarithmically in $n$, provided the corresponding dimension requirement is satisfied. In contrast, the Gaussian quadratic approximation of \textcite{wu_quadratic_2026} accommodates strong cross-sectional dependence and requires substantially
longer windows under the sufficient conditions derived therein.
For example, under geometric decay, the bound in Corollary~4.1 of
\textcite{wu_quadratic_2026} vanishes if
$|\L_n|n^{2/3}\log^{17/3}n=o(nb)$.
Cross-sectional independence further relaxes our bandwidth requirement.
In this case and for one bandwidth $b$, our requirements read
$\log^2(2n)=o(nb)$ and $n^{4/(q-4)}\log^{q/(q-4)}n=o(|\L_n|)$. The former
coincides with that of \textcite[Theorem~2.1]{li_l2_2024}, and the
latter has the same polynomial form as theirs, with the exponent
$4/(q-4)$ in place of $4/(q-2)$.
To compare the dimension requirements in~\eqref{tf:dimension-conditions}
and~\eqref{eq_thm_GA_o1_indep}, we consider the following three cases.
\begin{enumerate}
\renewcommand{\labelenumi}{\textup{(\roman{enumi})}}
\item When $\xi>v(1-2/q)$, spatial dependence decays fast enough that
$M_\xi=D^{q/(q-4)}$. The dimension terms in $\mathcal R^{\mathrm{dep}}(\H)$
and $\mathcal R^{\mathrm{ind}}(\H)$ are then
$(D^{q/(q-4)}/|\L_n|)^{1/\{4+2\nu(1+2/q)\}}$ and
$(D^{q/(q-4)}/|\L_n|)^{1/4}$, respectively. Both exponents are fixed and positive, so each term tends
to zero if and only if $D^{q/(q-4)}=o(|\L_n|)$. Thus,
\eqref{tf:dimension-conditions} and~\eqref{eq_thm_GA_o1_indep} impose
the same dimension requirement,
$|\mathcal A_n|^{4/(q-4)}\log^{q/(q-4)}(e|\mathcal A_n|)=o(|\L_n|)$.
Since $1/\{4+2\nu(1+2/q)\}<1/4$, the dimension term converges to zero
more slowly under dependence.
When $v=1$, Assumption~\ref{asm_nonli_sec_dep} gives $\xi>1$, so this case applies
for every $q\ge8$.

\item When $\xi<v(1-2/q)$, slower spatial decay increases the number of
locations required for a given scan size. The first condition
in~\eqref{tf:dimension-conditions} becomes
$|\mathcal A_n|^{4v/\{q(2\xi-v)\}}\log^{v/(2\xi-v)}(e|\mathcal A_n|)=o(|\L_n|)$.

\item At the boundary $\xi=v(1-2/q)$, the two exponents in the maximum
defining $M_\xi$ coincide. Summing over spatial scales contributes an
additional logarithmic factor, giving
$|\mathcal A_n|^{4/(q-4)}\log^{3q/(q-4)}(e|\mathcal A_n|)=o(|\L_n|)$.
\end{enumerate}
\end{remark}

\begin{remark}[Dimension under sub-Gaussian tails]
\label{rem:subgaussian-dimension}
Under the additional sub-Gaussian conditions in Corollary~\ref{cor:subgaussian-GA}
(Appendix~\ref{app:thm5}), the dimension requirements
in~\eqref{tf:dimension-conditions} and~\eqref{eq_thm_GA_o1_indep}
can be replaced, respectively, by
$\log^{3(1+\nu)}(e|\mathcal A_n|)\log^3(e|\L_n|)=o(|\L_n|)$ and
$\log^3(e|\mathcal A_n|)\log^3(e|\L_n|)=o(|\L_n|)$.
Thus, in both cases, the dependence on the number of scanned windows
$|\mathcal A_n|$ changes from polynomial to logarithmic.
The conditions on the shortest window length
$n\underline b_{\H}=\min_{b\in\H}nb$ are unchanged.
\end{remark}

To calibrate the test at a fixed significance level $\alpha\in(0,1)$,
define the $(1-\alpha)$-quantile of $T^z(\H)$ by
$\omega_{\alpha,n}=\inf\{u\in\RR:\PP\{T^z(\H)\le u\}\ge1-\alpha\}$.
We can approximate this quantile by simulating $T^z(\H)$.
The oracle threshold is
\begin{equation}
 \omega_n=\sqrt{\chi_n}\,\omega_{\alpha,n}.
 \label{tf:oracle-threshold}
\end{equation}
Under the assumptions of Theorem~\ref{thm_GA_hd},
\eqref{tf:dimension-conditions} ensures that
$\PP_{\mathscr H_0}\{T(\H)>\omega_n\}=\alpha+o(1)$.
Under Corollary~\ref{cor_GA_indep}, $\chi_n=1$ and
\eqref{eq_thm_GA_o1_indep} gives the same conclusion with
$\omega_n=\omega_{\alpha,n}$. Both statements use the continuity
of the distribution of $T^z(\H)$. Section~\ref{sec_implement} treats
feasible calibration when $\chi_n$ is estimated.

We next establish the power of the test with the oracle threshold
in~\eqref{tf:oracle-threshold}.
Recall the local spacings $\Delta_k$ defined in~\eqref{def:Delta_k}.
For the power result below and the estimation results in
Section~\ref{subsec_hd_estimation}, we use the exhaustive bandwidth grid
$\H_{\mathrm{exh}}$ in~\eqref{def:exh} with minimum window size $m_n=o(n)$.
Let $\Lambda$ denote the diagonal matrix of long-run standard deviations,
\begin{align}
\label{def:sd_matrix}
\Lambda = \text{diag} (\sigma (\bbell): \bbell \in \L_n).
\end{align}

\begin{corollary}[Testing power with cross-sectional dependence]
\label{cor_power_hd}
Suppose that Assumptions~\ref{asm_finite_moment_hd}--\ref{asm_nonli_sec_dep}
hold and that the dimension and bandwidth requirements in
\eqref{tf:dimension-conditions} are satisfied for $\H=\H_{\mathrm{exh}}$
with $m_n=o(n)$.
Assume that $K\ge1$ and $\min_{1\le k\le K}\Delta_k\ge m_n$.
If
\[
    \max_{1\le k\le K}
    \Delta_k |\Lambda^{-1}\gamma_k|_2^2
    \gg
    \sqrt{|\L_n|\log n},
\]
then, for every fixed significance level $\alpha\in(0,1)$,
\[
    \PP\!\left\{
        T(\H_{\mathrm{exh}})>\omega_n
    \right\}\longrightarrow1,
\]
where
$\omega_n=\sqrt{\chi_n}\,\omega_{\alpha,n}$
is the oracle critical value in~\eqref{tf:oracle-threshold},
evaluated with $\H=\H_{\mathrm{exh}}$.
\end{corollary}

\subsection{Multiscale Change-Point Estimation}
\label{subsec_hd_estimation}

We now turn to estimating the number of change points, their locations,
and the corresponding jump sizes. The signal condition in
Corollary~\ref{cor_power_hd} need only hold at one change point.
To recover all change points, we require sufficient signal at every
break and enough separation for the shortest windows to isolate each change.

\begin{assumption}[Break separation]
\label{asm_break_separation_hd}
Assume that $K\ge1$ and $\min_{1\le k\le K}\Delta_k\ge(1+\eta)m_n$
for some fixed $\eta>0$.
\end{assumption}

\begin{assumption}[Minimum break size]
\label{asm_min_break_indep}
Assume that
\[
    \min_{1\le k\le K}
    \Delta_k|\Lambda^{-1}\gamma_k|_2^2
    \gg \sqrt{|\L_n|\log n}.
\]
\end{assumption}

\textcite[Theorem~2.2]{li_l2_2024} require a common bandwidth $b$ satisfying
\[
    nb\ll\min_k\Delta_k
    \qquad\text{and}\qquad
    nb\min_k|\Lambda^{-1}\gamma_k|_2^2\gg\sqrt{|\L_n|\log n}.
\]
Assumption~\ref{asm_min_break_indep} pairs each jump with its own spacing,
allowing a weak, isolated change to be detected at a larger bandwidth.

For dense changes in i.i.d.\ $N(0,I_{|\L_n|})$ noise with $|\L_n|\gg\log n$,
the minimax detection boundary for $\Delta_k|\gamma_k|_2^2$ at a fixed
error probability is of order $\sqrt{|\L_n|\log(n/\Delta_k)}$
\parencite[Sections~3 and~5]{pilliat_optimal_2023}.
When $\Delta_k\le n^{1-\epsilon}$ for some fixed $\epsilon>0$, this
boundary is of order $\sqrt{|\L_n|\log n}$. For consistent estimation,
Assumption~\ref{asm_min_break_indep} requires the standardized signal
at every break to exceed $\sqrt{|\L_n|\log n}$ by a diverging factor.

\begin{assumption}[Delocalization]
\label{asm_delocal}
Assume that
\[
    \varkappa=\max_{1\le k\le K}
    \frac{\sqrt{|\L_n|}\,|\Lambda^{-1}\gamma_k|_\infty}
         {|\Lambda^{-1}\gamma_k|_2}=O(1).
\]
\end{assumption}

While Assumption~\ref{asm_min_break_indep} controls the total squared
size of each standardized jump, Assumption~\ref{asm_delocal} limits the
proportion of this quantity contributed by any single component.
For example, if each standardized jump has $s$ nonzero entries of equal
magnitude, then $\varkappa=\sqrt{|\L_n|/s}$. Hence, Assumption~\ref{asm_delocal}
requires that a nonvanishing fraction of the components undergo a change.
Remark~\ref{rem:delocal} shows how this requirement can be relaxed.

For consistent estimation, it suffices to establish uniform stochastic
bounds for the noise terms, without approximating their joint distribution.
Consequently, we need only the first condition
in~\eqref{tf:dimension-conditions}, namely the dimension requirement
$M_\xi=o(|\L_n|)$.
Note that the exhaustive grid contains $|\mathcal A_n|\asymp n^2$ windows.
Hence, when $\xi>v(1-2/q)$, this requirement reads
$n^{8/(q-4)}\log^{q/(q-4)}n=o(|\L_n|)$, which allows $|\L_n|\asymp n$
only if $q>12$.

\begin{theorem}[Consistency with cross-sectional dependence]
\label{thm_consistency_dep}
Apply Algorithm~\ref{algo_1d} with $T_{i,b}$ in~\eqref{eq_T},
$\H=\H_{\mathrm{exh}}$ and $m_n=o(n)$.
Suppose that Assumptions~\ref{asm_finite_moment_hd}--\ref{asm_delocal}
hold and that $M_\xi=o(|\L_n|)$.
Choose the threshold~$\omega$~such~that
\[
    \sqrt{\log n}\ll\omega\ll
    \min_{1\le k\le K}
    \frac{\Delta_k|\Lambda^{-1}\gamma_k|_2^2}
         {\sqrt{|\L_n|}}.
\]
For each estimated change $\hat\tau_k$, define
$k^*=\arg\min_{1\le j\le K}|\hat\tau_k-\tau_j|$, breaking ties in favor of the smaller index.
Then $\PP(\hat K=K)\to1$ and
\begin{equation}
    \label{eq:hd_loc_bound}
    \max_{1\le k\le K}
    \frac{
        |\hat\tau_k-\tau_{k^*}|
        |\Lambda^{-1}\gamma_{k^*}|_2^2
    }{
        1+|\L_n|/\bigl(n\hat b_k|\Lambda^{-1}\gamma_{k^*}|_2^2\bigr)
    }
    =O_{\PP}(\log n).
\end{equation}
\end{theorem}

Theorem~\ref{thm_consistency_dep} shows that the localization error at each change
point is governed by its own standardized jump $\Lambda^{-1}\gamma_{k^*}$.
If, in addition,
$m_n\min_{1\le j\le K}|\Lambda^{-1}\gamma_j|_2^2\gtrsim|\L_n|$, then the
denominator in~\eqref{eq:hd_loc_bound} is bounded since
$n\hat b_k\ge m_n$, and we obtain
$\max_{1\le k\le K}|\hat\tau_k-\tau_{k^*}|
|\Lambda^{-1}\gamma_{k^*}|_2^2=O_{\PP}(\log n)$.
This bound has the same form as the first term in
Theorem~\ref{thm_consistent_1d}, with $\gamma_{k^*}^2$ replaced by the
aggregated squared jump $|\Lambda^{-1}\gamma_{k^*}|_2^2$.

We next consider the estimated jump vectors. Let
$\bar c_b=\{2/(nb)\}\sum_{\bbell\in\L_n}c_b(\bbell)$.

\begin{corollary}[Jump size estimation with cross-sectional dependence]
\label{cor_jump_hd}
Under the conditions of Theorem~\ref{thm_consistency_dep}, with the
same matching,
\[
    \max_{1\le k\le K}
    \left|
        \bigl|\Lambda^{-1}
        (\hat\gamma_k-\gamma_{k^*})\bigr|_2^2
        -\bar c_{\hat b_k}
    \right|
    =
    O_{\PP}\left\{
        \frac{\sqrt{|\L_n|\log n}}
             {n\underline b_{\H}}
    \right\}.
\]
\end{corollary}

For fixed $i$ and $b$, $\bar c_b$ is the expected squared $\ell^2$ norm
of the standardized noise contrast. Corollary~\ref{cor_jump_hd} bounds
the deviation of
the squared error of each standardized jump estimate from
$\bar c_{\hat b_k}$. When the noise is independent over time,
$\bar c_b=2|\L_n|/(nb)$, which need not vanish as the dimension grows.
Thus Corollary~\ref{cor_jump_hd} alone does not imply
$\ell^2$-consistency of the standardized jump estimates.

\begin{remark}[Relaxing the delocalization condition]
\label{rem:delocal}
All conclusions of Theorem~\ref{thm_consistency_dep} and
Corollary~\ref{cor_jump_hd} remain valid if we
replace the bound $\varkappa=O(1)$ in Assumption~\ref{asm_delocal} and
the dimension requirement $M_\xi=o(|\L_n|)$ by
$\varkappa^2M_\xi=o(|\L_n|)$.
In the equal-magnitude example following Assumption~\ref{asm_delocal},
this condition reduces to $M_\xi=o(s)$. The proof is given in
Appendix~\ref{app:consistency-dep}.
\end{remark}

\begin{remark}[Cross-sectionally independent components]
\label{rem:indep-power-consistency}
Under the conditions of Corollary~\ref{cor_GA_indep}, $\chi_n=1$ and
the oracle threshold is $\omega_n=\omega_{\alpha,n}$. In
Corollary~\ref{cor_power_hd}, the dimension and bandwidth requirements
can be replaced by those in~\eqref{eq_thm_GA_o1_indep}.

Since each component depends only on its own innovations,
Assumption~\ref{asm_nonli_sec_dep} holds for arbitrarily large $\xi$.
Taking $\xi>v(1-2/q)$ gives $M_\xi=D^{q/(q-4)}$ by the definition in
Theorem~\ref{thm_GA_hd}. For estimation, the dimension requirement in
Theorem~\ref{thm_consistency_dep} therefore reduces to
$D^{q/(q-4)}=o(|\L_n|)$. Cross-sectional independence of the noise
places no restriction on how concentrated the jumps are. Thus, the
condition in Remark~\ref{rem:delocal} retains the factor $\varkappa^2$
and becomes $\varkappa^2 D^{q/(q-4)}=o(|\L_n|)$.
\end{remark}

\section{Implementation}\label{sec_implement}
The test in Section~\ref{sec_hd_adaptive_mosum} involves the long-run
variances $\sigma^2(\bbell)$ and the centering constants $c_b(\bbell)$
in~\eqref{eq_T}, as well as the cross-sectional factor $\chi_n$
in~\eqref{tf:R-chi}. We estimate each product $\sigma^2(\bbell)c_b(\bbell)$
directly. We also estimate $\chi_n$ when the components are dependent.
Under cross-sectional independence, $\chi_n=1$.

Two difficulties arise. First, even small estimation errors can
accumulate across components in an $\ell^2$-type statistic and distort
the size of the test. If the $p=|\L_n|$ summands in~\eqref{eq_T} have
an average bias of $d$ after substitution, the null mean at $(i,b)$
shifts by $\sqrt p\,d$, even for independent components. Second,
breaks in the mean can inflate variance estimates and induce spurious
correlations across components. Their unknown locations prevent us
from excluding the affected windows in advance.

Section~\ref{subsec_capped} introduces a capped average to estimate
the null mean of $V_{i,b}(\bbell)$. Section~\ref{subsec_chi} uses a
preliminary scan to exclude windows affected by breaks when estimating
$\chi_n$.
Section~\ref{subsec_GA_implement_dep} establishes a Gaussian
approximation for the implemented statistic and introduces a centered
threshold that accounts for the mean shift due to capping. It also
establishes the power of the feasible test.
Appendix~\ref{sec:sim-implementation} gives computational details.

\subsection{Capped Normalization}
\label{subsec_capped}

For each bandwidth $b$ and component $\bbell$, let
$v_b(\bbell)=\EE_{\mathscr H_0}V_{i,b}(\bbell)=\sigma^2(\bbell)c_b(\bbell)$.
By stationarity, this null mean does not depend on $i$.
Dividing the summand for component $\bbell$ in~\eqref{eq_T} by $c_b(\bbell)$ gives
$V_{i,b}(\bbell)/v_b(\bbell)-1$.
This rescaling preserves the zero null mean of each summand at every
bandwidth. We can therefore normalize and center $V_{i,b}(\bbell)$
by estimating $v_b(\bbell)$ directly.

A natural estimator of $v_b(\bbell)$ is the time average
$\bar V_b(\bbell)=|\mathcal I_b|^{-1}\sum_{i\in\mathcal I_b}V_{i,b}(\bbell)$.
This average is unbiased under the null. When $|i-\tau_k|<nb$,
the contrast $\hat J_{i,b}(\bbell)$ uses observations from both sides
of the break at $\tau_k$. Large values of $V_{i,b}(\bbell)$ at these
centers can inflate $\bar V_b(\bbell)$ and mask the change.
This issue has been widely discussed in the change-point literature
\parencite[see, e.g.,][]{jirak2015uniform,meier_mosum_2021,chen_inference_2022,mcgonigle_robust_2023,li_l2_2024}.

Existing remedies include local variance estimators
\parencite{meier_mosum_2021}, sample splitting at a preliminary
change-point estimate \parencite{jirak2015uniform} and robust
M-estimation from block means \parencite{chen_inference_2022}. We cap the
squared contrasts themselves, which requires neither a preliminary
estimate nor an additional tuning parameter. \textcite{wang_tuning_2021}
proposed a data-driven truncation rule for estimating the mean of
i.i.d.\ observations. We adapt this idea to dependent data.
For each bandwidth $b$ and component $\bbell$,
we choose the cap $\hat\varsigma_b(\bbell)>0$ to solve
\begin{equation}\label{imp:cap}
 \frac1{|\mathcal I_b|}\sum_{i\in\mathcal I_b}
 \min\left\{\frac{V_{i,b}(\bbell)^2}{\hat\varsigma_b(\bbell)^2},1\right\}
 =\sqrt b,
\end{equation}
and estimate $v_b(\bbell)$ by the capped average
\begin{equation}\label{eq_hat_vb}
 \hat v_b(\bbell)
 =\frac1{|\mathcal I_b|}\sum_{i\in\mathcal I_b}
   \min\{V_{i,b}(\bbell),\hat\varsigma_b(\bbell)\}.
\end{equation}
If \eqref{imp:cap} has no unique positive solution, set
\(\hat\varsigma_b(\bbell)=+\infty\), so that
\eqref{eq_hat_vb} reduces to $\bar V_b(\bbell)$.

To motivate the choice of $\sqrt b$ in~\eqref{imp:cap}, suppose we cap
$U=V_{i,b}(\bbell)/v_b(\bbell)$ at $a$. For each break $\tau_k$,
at most $2nb-1$ centers satisfy $|i-\tau_k|<nb$. Their contribution
to the average of $\min\{U,a\}$ is therefore $O(ba)$ as $b\to0$.
For an unaffected window, the expected loss from capping is
$\EE(U-a)_+\le a^{-3}\EE U^4$, where $\EE U^4$ is uniformly bounded
for large $nb$ under Assumptions~\ref{asm_finite_moment_hd}
and~\ref{asm_nonli_temp_dep} (Appendix~\ref{app:implementation}).
Taking $a=b^{-1/4}$ balances the two bounds at order $b^{3/4}$.
For a finite solution, \eqref{imp:cap} sets the cap at $b^{-1/4}$ times
the root mean square of the capped values in~\eqref{eq_hat_vb}.
Each $V_{i,b}(\bbell)$ at or above the cap contributes one to the sum
in~\eqref{imp:cap}, so at most a fraction $\sqrt b$ of the values are capped.
The resulting statistic is
\begin{equation}\label{imp:statistic}
 \hat T(\H)=\max_{b\in\H}\max_{i\in\mathcal I_b}\hat T_{i,b},
 \qquad
 \hat T_{i,b}=\frac1{\sqrt p}\sum_{\bbell\in\L_n}
 \left\{\frac{V_{i,b}(\bbell)}{\hat v_b(\bbell)}-1\right\},
\end{equation}
where a summand is set to zero if its denominator vanishes.
We obtain $\hat T^z(\H)$ by applying
\eqref{imp:cap}--\eqref{imp:statistic} to i.i.d.\ standard Gaussian
observations.

For $\hat v_b(\bbell)>0$, the time average of the summand for
component $\bbell$
in~\eqref{imp:statistic} is $\bar V_b(\bbell)/\hat v_b(\bbell)-1$.
This average is zero without capping and becomes positive whenever
capping reduces the denominator. Remark~\ref{rem_GA_centered}
accounts for this shift in the Gaussian reference.

\subsection{Estimating the Cross-Sectional Factor}
\label{subsec_chi}

By Theorem~\ref{thm_GA_hd}, cross-sectional dependence affects the
Gaussian reference only through the scale factor $\sqrt{\chi_n}$.
We can thus calibrate the test using i.i.d.\ Gaussian noise and an
estimate of the single quantity $\chi_n$ in~\eqref{tf:R-chi}.
In comparison, the calibration of \textcite{wu_quadratic_2026}
simulates from a Gaussian vector with an estimated covariance matrix of
all $np$ observations.

Fix an estimation bandwidth $b_0\in\H$. For $i\in\I_{b_0}$, let
$R^{(b_0)}$ denote the correlation matrix of
$\{\hat J_{i,b_0}(\bbell)\}_{\bbell\in\L_n}$ under the noise process,
where $\hat J_{i,b_0}(\bbell)$ is defined in~\eqref{eq_J_hat}.
We target the finite-window factor
\begin{equation}
 \chi_n^{(b_0)}=\frac{\operatorname{tr}\{(R^{(b_0)})^2\}}{p}
 =1+\frac1p\sum_{\bbell\neq\bbell'}\bigl(R^{(b_0)}_{\bbell\bbell'}\bigr)^2,
 \label{chi:target}
\end{equation}
which converges to $\chi_n$ as $nb_0\to\infty$.
Even if a correlation estimate is unbiased, squaring it introduces a bias
equal to its variance. Since~\eqref{chi:target} sums over $p(p-1)$ ordered
pairs and divides by $p$, a bias of order $b_0$ per pair leads to a total
bias of order $p b_0$.

To reduce this bias, we consider de-diagonalization.
\textcite{chen_wu_trends_2019} used a similar idea to address a different problem.
For a set of retained windows $\W\subseteq\I_{b_0}$ and
a gap $\mathfrak g\ge0$, let
$\mathcal Q(\W)=\{(i,i')\in\W^2:|i-i'|\ge2nb_0+\mathfrak g\}$ and
\begin{equation}
 \hat\Pi_{\bbell\bbell'}(\W)=\frac1{|\mathcal Q(\W)|}
 \sum_{(i,i')\in\mathcal Q(\W)}
 \hat J_{i,b_0}(\bbell)\hat J_{i,b_0}(\bbell')
 \hat J_{i',b_0}(\bbell)\hat J_{i',b_0}(\bbell'),
 \qquad \bbell,\bbell'\in\L_n .
 \label{chi:Pi}
\end{equation}
In~\eqref{chi:Pi}, we omit the diagonal and near-diagonal terms with
$|i-i'|<2nb_0+\mathfrak g$. Keeping the centers at least $2nb_0$ apart
ensures that $\hat J_{i,b_0}(\bbell)$ and $\hat J_{i',b_0}(\bbell)$
use disjoint sets of observations. The additional gap $\mathfrak g$
helps reduce the dependence between the two cross-products.
For a radius $r_\chi>0$, the estimator is
\begin{equation}
 \hat\chi_n(\W)=\max\Biggl\{1,\ 1+\frac1p
 \sum_{\substack{\bbell\neq\bbell'\\|\bbell-\bbell'|_2\le r_\chi}}
 \frac{\hat\Pi_{\bbell\bbell'}(\W)}
      {\{\hat\Pi_{\bbell\bbell}(\W)\hat\Pi_{\bbell'\bbell'}(\W)\}^{1/2}}
 \Biggr\}.
 \label{chi:estimator}
\end{equation}
We set $\hat\chi_n(\W)=1$ if $\mathcal Q(\W)$ is empty or any
denominator in~\eqref{chi:estimator} vanishes.
We retain nearby pairs because correlations decay with distance under
Assumption~\ref{asm_nonli_sec_dep}. The ratio in~\eqref{chi:estimator}
estimates a squared correlation by normalizing the estimated squared
covariance. De-diagonalization can make this ratio negative, so we
impose the lower bound $\chi_n\ge1$ on the final estimate.
By the Cauchy--Schwarz inequality applied to the sum over
$\mathcal Q(\W)$ in~\eqref{chi:Pi}, each ratio in~\eqref{chi:estimator}
lies in $[-1,1]$, which gives, for every $\W$,
\begin{equation}
 1\le\hat\chi_n(\W)\le\bar\chi_n,
 \qquad
 \bar\chi_n=1+\bigl|\{u\in\ZZ^v:0<|u|_2\le r_\chi\}\bigr|.
 \label{chi:upper}
\end{equation}

When $|i-\tau_k|<nb_0$, the contrast uses data from both sides of the
break and can distort the numerator and denominator in~\eqref{chi:estimator}.
We use a pilot scan at $b_0$ to identify and exclude such windows. Let
\begin{equation}
 \W_{\mathrm{pilot}}=\I_{b_0}\setminus\bigcup_{k=1}^{\hat K_0}
 \{i:|i-\hat\tau^0_k|<nb_0\},
 \label{chi:pilot-set}
\end{equation}
where $\hat\tau^0_1,\ldots,\hat\tau^0_{\hat K_0}$ are the pilot estimates.
We set
\begin{equation}
 \hat\chi_n^{\mathrm{cap}}=\hat\chi_n(\W_{\mathrm{cap}}),
 \qquad
 \W_{\mathrm{cap}}=
 \begin{cases}
  \W_{\mathrm{pilot}}, & |\W_{\mathrm{pilot}}|\ge|\I_{b_0}|/2,\\
  \I_{b_0}, & \text{otherwise.}
 \end{cases}
 \label{chi:cap}
\end{equation}
That is, we use all windows if the pilot scan discards more than half
of them. This safeguard ensures that $\hat\chi_n^{\mathrm{cap}}$ is
always computed from at least half of the windows. Since each pilot
detection removes fewer than $2nb_0$ windows, the safeguard is inactive
whenever $4nb_0\hat K_0\le|\I_{b_0}|$.
Using all windows in~\eqref{chi:estimator} can inflate the pilot
threshold and mask large changes. We therefore set the threshold
using a preliminary estimate of $\chi_n$ based on a capped average
of the squared pilot statistics.
If the pilot detects no changes,
$\hat\chi_n^{\mathrm{cap}}=\hat\chi_n(\I_{b_0})$.
Appendix~\ref{sec:sim-implementation} gives the pilot procedure
(Algorithm~\ref{algo_chi}) and tuning parameters.

\subsection{Gaussian Approximation for the Implemented Statistic}
\label{subsec_GA_implement_dep}\label{subsec_centered_threshold}

Under the null hypothesis, Theorem~\ref{thm_GA_hd} gives a Gaussian
approximation for $T(\H)/\sqrt{\chi_n}$. We now extend this result to
$\hat T(\H)/\sqrt{\hat\chi_n}$ with the capped estimates in~\eqref{eq_hat_vb}.

For an estimator $\hat\chi_n$ of $\chi_n$ and $\delta>0$, write
\begin{align}
 \mathcal R^{\mathrm{cap}}_n
 &=\sqrt p\,\overline b_{\H}^{3/4}\sqrt{\log(enH)},
 \label{imp:R-cap}\\
 \mathcal R^{\chi}_n(\delta)
 &=\delta\log(enH)+\PP\{|\hat\chi_n-\chi_n|>\delta\}.
 \label{imp:R-chi}
\end{align}

\begin{theorem}[Gaussian approximation for the implemented statistic]
\label{thm_GA_implement_dep}
Suppose Assumptions~\ref{asm_finite_moment_hd},
\ref{asm_nonli_temp_dep}, and~\ref{asm_nonli_sec_dep} hold.
Let $\hat\chi_n\ge1$ be any estimator of $\chi_n$, possibly computed
from the same data as $\hat T(\H)$. Under $\mathscr H_0$
in~\eqref{eq_null_hd}, for every $n$ and every $\delta>0$,
\begin{equation}
 \sup_{x\in\RR}\left|\PP\left\{\frac{\hat T(\H)}{\sqrt{\hat\chi_n}}\le x\right\}
   -\PP\{T^z(\H)\le x\}\right|
 \lesssim \mathcal R^{\mathrm{dep}}(\H)
   +\mathcal R^{\mathrm{cap}}_n+\mathcal R^{\chi}_n(\delta),
 \label{imp:dep-bound}
\end{equation}
where $\mathcal R^{\mathrm{dep}}(\H)$ is the oracle bound in
Theorem~\ref{thm_GA_hd} and $T^z(\H)$ is defined in~\eqref{eq_Tz}.
The implicit constant depends only on the same quantities as in
Theorem~\ref{thm_GA_hd}.
\end{theorem}

The proof is given in Appendix~\ref{app:implementation-dep}.
The term $\mathcal R^{\mathrm{cap}}_n$ reflects the accumulation of
small biases across components. A bias of order $b^{3/4}$ in each
summand of~\eqref{imp:statistic} can shift the mean of $\hat T_{i,b}$
by an amount of order $\sqrt p\,b^{3/4}$. The factor $\sqrt{\log(enH)}$ arises
when we translate this shift into a bound on the distribution of the
maximum.
This accumulation can occur even under cross-sectional independence.
In that case, we take $\hat\chi_n\equiv1$ and let $\delta\downarrow0$.
Using Corollary~\ref{cor_GA_indep} in place of Theorem~\ref{thm_GA_hd}
then gives the sharper bound
$\mathcal R^{\mathrm{ind}}(\H)+\mathcal R^{\mathrm{cap}}_n$.
We highlight that Theorem~\ref{thm_GA_implement_dep} applies to
the statistic computed from the data and does not assume known long-run
variances.

\begin{remark}[Dimension and bandwidth requirements for the feasible statistic]
\label{rem:feasible-dimension}
The oracle approximation imposes a lower bound on $p=|\L_n|$.
The accumulated bias from capping imposes an upper bound.
Suppose $\log(enH)|\hat\chi_n-\chi_n|\to0$ in probability, so that
$\mathcal R_n^\chi(\delta_n)\to0$ for some $\delta_n>0$.
By~\eqref{tf:dimension-conditions} and~\eqref{imp:R-cap},
the bound in~\eqref{imp:dep-bound} then tends to zero if and only if
\[
 M_\xi\ll p\ll\frac{1}{\overline b_{\H}^{3/2}\log(enH)},
 \qquad
 \log^{2(2\xi+v)/(2\xi-v)}(2nH)\ll n\underline b_{\H}.
\]
For a given grid, a dimension sequence satisfying both bounds on $p$
exists precisely when
$M_\xi\,\overline b_{\H}^{3/2}\log(enH)=o(1)$.
For example, suppose $H$ is bounded or grows at most as a power of $\log n$,
$p\asymp n^a$ and $\overline b_{\H}\asymp n^{-d}$ with $0<d<1$.
Since $|\mathcal A_n|\asymp nH$, substituting $M_\xi$ from
Theorem~\ref{thm_GA_hd} into the bounds on $p$ gives
$\max[4/(q-4),\,4v/\{q(2\xi-v)\}]<a<3d/2$.
Since $q\ge8$, such $a$ and $d$ exist if and only if
$\xi>v/2+4v/(3q)$. When $q=8$ and $v=2$, this requires $\xi>4/3$,
while Assumption~\ref{asm_nonli_sec_dep} allows any $\xi>1$.

Under cross-sectional independence, we take $\hat\chi_n\equiv1$.
By~\eqref{eq_thm_GA_o1_indep}, the lower bound becomes
$D^{q/(q-4)}\ll p$ and the shortest window need only satisfy
$\log^2(2nH)\ll n\underline b_{\H}$. The upper bound on $p$ is unchanged.

For a given $p$, this upper bound requires
$n\overline b_{\H}=o\!\left(n/\{p\log(enH)\}^{2/3}\right)$.
The exhaustive grid in~\eqref{def:exh} has $\overline b_{\H}\to1/2$,
so~\eqref{imp:dep-bound} does not establish asymptotic size control for that grid.
As $b$ increases towards $1/2$, fewer windows remain to estimate the
normalization constant $v_b(\bbell)$. At the largest bandwidth on this grid,
$|\I_b|=n-2nb+1$ is just two for odd $n$ and three for even $n$.
\end{remark}

For $\hat\chi_n^{\mathrm{cap}}$ in~\eqref{chi:cap}, take
$\mathfrak g=nb_0$ and $r_\chi^v\asymp\log(enH)$.
Under Assumptions~\ref{asm_finite_moment_hd}--\ref{asm_nonli_sec_dep}
and the dimension and bandwidth conditions in
Remark~\ref{rem:feasible-dimension},
Appendix~\hyperref[impd:chi-consistency]{\ref*{app:implementation-dep}}
shows that $\log(enH)|\hat\chi_n^{\mathrm{cap}}-\chi_n|\to0$ in probability
under $\mathscr H_0$. Note that the safeguard in~\eqref{chi:cap}
gives $|\W_{\mathrm{cap}}|\ge|\I_{b_0}|/2$, so that no condition on the
pilot scan is required. The same conclusion holds for any gap
$0\le\mathfrak g\lesssim nb_0$.

By~\eqref{imp:dep-bound}, the test that rejects when
$\hat T(\H)>\sqrt{\hat\chi_n}\,\omega_{\alpha,n}$ has asymptotic size
$\alpha$ whenever the bound in Theorem~\ref{thm_GA_implement_dep}
vanishes. Here $\omega_{\alpha,n}$ is the $(1-\alpha)$-quantile of
$T^z(\H)$ defined in Section~\ref{subsec_hd_calibration}.

\begin{remark}[Centered threshold]
\label{rem_GA_centered}
In the simulations, we use a centered threshold to account for the
upward shift that capping can introduce in finite samples.
We apply the same capped normalization to i.i.d.\ standard Gaussian
data. For sufficiently small $\overline b_{\H}$, the mean
$\mu_b^z=|\I_b|^{-1}\sum_{i\in\I_b}\EE\hat T_{i,b}^z$
is finite for each $b\in\H$.
With the law of each component series held fixed, cross-sectional
dependence can change the variance of the sum without changing its mean.
We therefore rescale only the deviations from $\mu_b^z$. For $\chi\ge1$, define
\begin{equation}
 T^{\mathrm{ce}}(\chi)=\max_{b\in\H}\max_{i\in\I_b}
 \left\{\mu_b^z+\sqrt{\chi}\bigl(\hat T_{i,b}^z-\mu_b^z\bigr)\right\},
 \qquad
 \omega_\alpha^{\mathrm{ce}}(\chi)
 =\inf\left\{u\in\RR:\PP\{T^{\mathrm{ce}}(\chi)>u\}\le\alpha\right\},
 \label{imp:centered-reference}
\end{equation}
where the probability is over the Gaussian data. We reject $\mathscr H_0$ when
\begin{equation}
 \hat T(\H)>\hat\omega_\alpha,
 \qquad
 \hat\omega_\alpha=\omega_\alpha^{\mathrm{ce}}\bigl(\hat\chi_n^{\mathrm{cap}}\bigr).
 \label{chi:final}
\end{equation}
For fixed $\alpha\in(0,1)$, this test has asymptotic size $\alpha$
whenever the bound in~\eqref{imp:dep-bound} tends to zero with
$\hat\chi_n=\hat\chi_n^{\mathrm{cap}}$
(Appendix~\hyperref[impd:centered-proof]{\ref*{app:implementation-dep}}).
Appendix~\ref{sec:sim-implementation} describes how we approximate
$\hat\omega_\alpha$ by Monte Carlo simulation and use it in
Algorithm~\ref{algo_1d}.
\end{remark}

We now establish the power of the feasible test. Recall the local
spacings $\Delta_k$ in~\eqref{def:Delta_k}, the matrix $\Lambda$
in~\eqref{def:sd_matrix} and the centered threshold
$\omega_\alpha^{\mathrm{ce}}(\cdot)$ in~\eqref{imp:centered-reference}.

\begin{theorem}[Power of the feasible test]
\label{thm_power_feasible}
Suppose Assumptions~\ref{asm_finite_moment_hd}--\ref{asm_nonli_sec_dep}
hold, $\mathcal R^{\mathrm{dep}}(\H)+\mathcal R^{\mathrm{cap}}_n\to0$
and $1\le K\lesssim\log(enH)$. Let $\hat\chi_n$ be any estimator with
$1\le\hat\chi_n\le\bar\chi_n$ for a deterministic sequence $\bar\chi_n$,
for instance $\hat\chi_n^{\mathrm{cap}}$ with $\bar\chi_n$
in~\eqref{chi:upper}. If
\begin{equation}
 \max_{1\le k\le K}\ \max_{b\in\H:\,nb\le\Delta_k}
 nb\,|\Lambda^{-1}\gamma_k|_2^2
 \gg\sqrt{\bar\chi_n\,|\L_n|\log(enH)},
 \label{imp:power-signal}
\end{equation}
where the maximum over an empty set is zero, then, for every fixed
significance level $\alpha\in(0,1)$,
\[
 \PP\bigl\{\hat T(\H)>\omega_\alpha^{\mathrm{ce}}(\hat\chi_n)\bigr\}
 \longrightarrow1 .
\]
\end{theorem}

The proof is given in Appendix~\ref{app:power-feasible}.
Theorem~\ref{thm_power_feasible} shows that the feasible test detects a
change as soon as one bandwidth in the grid isolates this change with
sufficient signal. Different from Corollary~\ref{cor_power_hd}, the
result applies to the implemented statistic with the capped
normalization, the estimated cross-sectional factor and the centered
threshold. Moreover, it holds on grids with $\overline b_{\H}\to0$, for
which Theorem~\ref{thm_GA_implement_dep} provides size control. The
condition on $K$ allows the number of changes to increase slowly. It
ensures that the fraction of windows affected by the changes stays below
the capping fraction $\sqrt b$ in~\eqref{imp:cap}, and that the resulting
inflation of the capped averages is negligible after aggregation over
the components.

We highlight that Theorem~\ref{thm_power_feasible} requires no condition
on the pilot scan under the alternative. The reason is that
$\hat\chi_n^{\mathrm{cap}}\le\bar\chi_n$ by~\eqref{chi:upper} regardless
of the retained windows, and that the cap in~\eqref{imp:cap} limits the
inflation of $\hat v_b(\bbell)$ by the changes to the relative order
$Kb^{3/4}$ regardless of the jump sizes
(Lemma~\ref{impd:lemma-contaminated}). Under cross-sectional
independence, we take $\hat\chi_n\equiv1$ and $\bar\chi_n=1$, and the
proof applies with $\mathcal R^{\mathrm{ind}}(\H)$ in place of
$\mathcal R^{\mathrm{dep}}(\H)$. Then
\eqref{imp:power-signal} coincides with the signal condition of
Corollary~\ref{cor_power_hd} when $nb\asymp\Delta_k$ and
$\log(enH)\asymp\log n$, that is, with the order of the minimax detection
boundary discussed after Assumption~\ref{asm_min_break_indep}. Note that
$nb\asymp\Delta_k$ requires $\Delta_k\lesssim n\overline b_{\H}$. For a
change with larger spacing, the longest window in the grid is shorter
than $\Delta_k$, and~\eqref{imp:power-signal} is stronger than the oracle
condition by the factor $\Delta_k/(n\overline b_{\H})$. For
$\hat\chi_n^{\mathrm{cap}}$ with $r_\chi^v\asymp\log(enH)$, we have
$\bar\chi_n\asymp\log(enH)$ and~\eqref{imp:power-signal} is stronger by
the factor $\sqrt{\log(enH)}$. The proof shows that $\bar\chi_n$ can be
replaced by one whenever $\hat\chi_n=O_{\PP}(1)$ under the alternative.

Theorem~\ref{thm_consistency_dep} establishes the estimation
guarantees for the oracle statistic. For the feasible procedure,
Remark~\ref{rem_GA_centered} and Theorem~\ref{thm_power_feasible} provide
size control and power, and we investigate its estimation performance
through the simulation study in Section~\ref{sec_simulation}.
\section{Simulation Study}\label{sec_simulation}

In this section, we investigate the finite-sample performance of A-MOSUM.
We consider the empirical size of the feasible test under temporal and
cross-sectional dependence, and the recovery of changes at different scales
in comparison with two existing methods and with single-bandwidth versions
of the procedure. We also investigate the effect of the signal strength,
the fraction of affected components and the tuning parameters.

We first evaluate the empirical size of A-MOSUM using the centered
threshold in~\eqref{chi:centered}. In the oracle calibration, we use the population value
of $\chi_n^{(b_0)}$ in~\eqref{chi:target} and retain the capped estimates
$\hat v_b(\bbell)$ in~\eqref{imp:statistic}. The five noise designs in
Appendix~\ref{app:sim-details} combine serial dependence with spatial
dependence on a line (D1) or a lattice (D2, D2$'$, D3 and D4).
For each design, we generate 10,000 null samples with $n=500$ and $p=400$.
We take $nb_0=30$ and scan window sizes $nb\in\{30,40,50\}$.

\begin{table}[!htbp]
\centering
\begin{tabular}{llccc}
\toprule
 & & & \multicolumn{2}{c}{Empirical size} \\
\cmidrule(lr){4-5}
Design & Noise model & $\chi_n^{(b_0)}$ & Oracle & Estimated \\
\midrule
D1 & Spatial moving average & 2.67 & 0.0332 & 0.0419 \\
D2 & Gaussian lattice, range 1 & 1.91 & 0.0371 & 0.0462 \\
D2$'$ & Gaussian lattice, range 2 & 5.77 & 0.0899 & 0.1246 \\
D3 & Spatial autoregression & 2.31 & 0.0451 & 0.0562 \\
D4 & Space--time autoregression & 3.74 & 0.0422 & 0.0553 \\
\bottomrule
\end{tabular}
\small
\caption{Empirical size of A-MOSUM at the 5\% level over 10,000 null
replications per design, with $n=500$, $p=400$ and $nb\in\{30,40,50\}$.
Both calibrations use the same capped statistic. The centered threshold
uses $\chi_n^{(b_0)}$ in the oracle column and $\hat\chi_n^{\mathrm{cap}}$
in the estimated column.}
\label{tab:oracle-size}
\end{table}

With the estimated factor, empirical size ranged from 4.19\% to 5.62\%
in D1, D2, D3 and D4 (Table~\ref{tab:oracle-size}). In all five designs,
$\hat\chi_n^{\mathrm{cap}}$ underestimated $\chi_n^{(b_0)}$ on average,
lowering the mean critical value. In D1, D2 and D4, empirical size was
closer to 5\% with the estimated factor than with the oracle factor.
In D2$'$, where spatial dependence was
strongest, the oracle calibration already rejected too often, and
estimating the factor raised the rejection rate from 8.99\% to 12.46\%.

To identify the source of this distortion, we repeated the experiment
with the true normalization $v_b(\bbell)$, the true factor
$\chi_n^{(b_0)}$ and no capping. The resulting test rejected in 24.6\% of
the D2$'$ samples and in 5.3\% to 12.1\% of the samples in the other four
designs. When the Gaussian reference was simulated with the true
cross-sectional correlation matrix in place of the scalar rescaling, the
rejection rates were 3.2\% in D2$'$ and between 2.7\% and 4.5\% in the
other designs. These results suggest that the scalar approximation is the
main source of over-rejection in D2$'$ at this dimension.
Note that the ratio $p/\chi_n^{(b_0)}$ is 69
in D2$'$, compared with 107 to 209 in the other designs. Intuitively, the
scalar rescaling matches the variance of the aggregated statistic but not
its skewness, which is larger under strong cross-sectional dependence.
We therefore recommend caution when $p/\hat\chi_n^{\mathrm{cap}}$ is small.

We next assess the ability of A-MOSUM to detect two closely spaced
changes of opposite signs and a weaker, isolated change in the same
series. We generate $n=800$
observations of dimension $p=400$. Under the null, the mean is constant.
Under the alternative, the mean of each component changes by
$0.40$, $-0.40$ and $0.18$ times its long-run standard deviation
at times $150$, $190$ and $650$, respectively.
A-MOSUM scans window sizes $nb\in\{20,40,75\}$.

We compare A-MOSUM using $\hat\chi_n^{\mathrm{cap}}$ with two methods
under D1, D2 and D3.
DC-BS is the double CUSUM binary segmentation procedure of \textcite{cho2016change}.
SNSeg\_HD-trim combines the high-dimensional self-normalized segmentation
procedure of \textcite{sun2024snseg} with the trimming rule of \textcite{wang2022inference}.
The lag-one autocorrelation is $0.50$ in D1 and D2 and about $0.13$ in D3.
Spatial dependence is strongest in D1 ($\chi_n=2.67$), followed by
D3 ($\chi_n=2.31$) and D2 ($\chi_n=1.91$).
Appendix~\ref{app:sim-details} gives the noise models, tuning parameters
and results for individual change points.

A method recovers all three changes if it reports exactly
three change points and the ordered estimates satisfy
$|\hat\tau_k-\tau_k|<\Delta_k/2$ for all $k$, with tolerances $20$, $20$ and $75$.

\begin{table}[!htbp]
\centering
\small
\begin{tabular}{lcccccc}
\toprule
 & \multicolumn{3}{c}{Empirical size} & \multicolumn{3}{c}{True recovery rate} \\
\cmidrule(lr){2-4}\cmidrule(lr){5-7}
Method & D1 & D2 & D3 & D1 & D2 & D3 \\
\midrule
A-MOSUM & 0.04 & 0.04 & 0.05 & 0.96 & 1.00 & 1.00 \\
DC-BS & 0.00 & 0.00 & 0.00 & 0.57 & 0.67 & 0.72 \\
SNSeg\_HD-trim (0.01, 0.1) & 0.14 & 0.16 & 0.14 & 0.22 & 0.29 & 0.15 \\
SNSeg\_HD-trim (0.01, 0.2) & 0.06 & 0.13 & 0.07 & 0.00 & 0.00 & 0.00 \\
SNSeg\_HD-trim (0.02, 0.1) & 0.13 & 0.19 & 0.08 & 0.00 & 0.00 & 0.00 \\
\bottomrule
\end{tabular}
\caption{Empirical size at the 5\% nominal level and true recovery rate
for $n=800$ and $p=400$.
For each design, we use 6,000 null replications for A-MOSUM and the
first 100 for the other methods. All methods use the same 100 replications
under the alternative. DC-BS uses the bootstrap calibration in
\texttt{hdbinseg} with $q=0.05$ and $B=200$. The pairs for
SNSeg\_HD-trim denote $(\eta,\theta)$.}
\label{tab:A1-size}\label{tab:A1-recovery}
\end{table}

At the 5\% nominal level, the empirical sizes of A-MOSUM were 4.02\%,
4.15\% and 5.00\% in D1, D2 and D3, respectively
(Table~\ref{tab:A1-size}). In the first 100 null replications per design,
A-MOSUM rejected 6, 6 and 5 times, respectively, while DC-BS never
rejected in any of the three designs. The rejection rates of
SNSeg\_HD-trim ranged from 6\% to 19\% across designs and tuning choices.

Under the alternative, A-MOSUM recovered all three changes in
96--100\% of replications, compared with 57--72\% for DC-BS and
at most 29\% for SNSeg\_HD-trim (Table~\ref{tab:A1-recovery}).
DC-BS located the isolated change more accurately than A-MOSUM
but missed both edges of the bump in 35\%, 20\% and 3\% of replications
in D1, D2 and D3, respectively. It reported more than three changes in
8\%, 13\% and 25\% of replications, respectively.
A-MOSUM detected both edges of the bump in every replication,
using $nb=20$ in 599 of the 600 detections across the three designs.
For the isolated change, $nb=75$ accounted for 50--67\% of detections
(Table~\ref{tab:A1-bw}).

Next, we investigate the effect of signal strength and the benefit
of combining bandwidths. In the remaining three experiments, we reduce
the third standardized jump to $0.15$ and use the wider grid
$nb\in\{20,40,80,120,160\}$ as the baseline. We multiply all three
jumps by a common factor $\kappa$ and use 500 replications for each
design and each $\kappa$ in the signal strength experiment.
We compare A-MOSUM with the same procedure restricted to a single
bandwidth, that is,
$\H=\{b\}$ with its own Gaussian reference and the same estimate
$\hat\chi_n^{\mathrm{cap}}$. Similar to the two-way MOSUM of
\textcite{li_l2_2024}, each of these versions uses one window size.
As shown in Figure~\ref{fig:sim-kappa} in Section~\ref{sec_intro}, the recovery rate of A-MOSUM was
at most 0.04 for $\kappa\le0.6$, between 0.72 and 0.89 at $\kappa=0.8$,
and at least 0.996 for all $\kappa\ge1$. At $\kappa=1$, even the best
single bandwidth recovered all three changes in fewer than 30\% of the
replications. With this bandwidth ($nb=40$), recovery rates ranged from
0.15 to 0.29 across designs and first exceeded 0.99 at $\kappa=2$,
since a short window requires a strong signal to detect the
isolated change. The windows with $nb\ge80$ never separated the two
changes that are 40 observations apart.
Appendix~\ref{app:sim-details} reports the results for the individual
changes.

The $\ell^2$ aggregation targets changes that affect many components.
To assess this, we let only a fraction $s/p$ of the components shift and
hold the $\ell^2$ norm of each standardized jump vector fixed. At
$\kappa=1$, the recovery rate was at least 0.95 for $s/p\ge0.25$. It
decreased to 0.24--0.48 at $s/p=0.1$ and to 0.02--0.06 at $s/p=0.05$
(Figure~\ref{fig:sim-density} in Appendix~\ref{app:sim-details}). The
reason is that the jumps of the affected components are larger by the
factor $\sqrt{p/s}$. At the largest bandwidths, the windows within $nb$
of a change exceed the capping fraction $\sqrt b$ in~\eqref{imp:cap}, so
that the capped averages of these components are inflated and mask the
weak change.

Finally, we examine how the tuning parameters affect recovery
(Table~\ref{tab:sim-sensitivity} in
Appendix~\ref{app:sim-details}). For $nb_0\in\{20,40\}$, radii $r_\chi$
between one third and about three times the default, and a grid with nine
bandwidths, the recovery rate at $\kappa=1$ was at least 0.997.
With $nb_0=80$, the windows within
$nb_0$ of the three changes cover more than half of $\I_{b_0}$, and the
recovery rate at $\kappa=0.8$ decreased from 0.73 and 0.90 to 0.59 and
0.63 in D1 and D2, respectively. We therefore recommend
$b_0=\underline b_{\H}$. With this choice, the safeguard
in~\eqref{chi:cap} was not active in any of our replications.
\section{Real Data Analysis: COVID-19}\label{sec_application}

In this section, we apply A-MOSUM to cycle threshold values of
COVID-19 tests in Brazil. The reverse transcription polymerase chain
reaction (RT-PCR) test is the reference procedure for detecting
SARS-CoV-2. Its cycle threshold ($Ct$) value is a proxy for the viral
load of a patient, where a lower $Ct$ value indicates a higher viral load
in the sample \parencite{wu2026mixed}. Structural breaks in the time series of $Ct$ values are of
epidemiological interest, since they may reflect changes in the
transmission dynamics of an epidemic
\parencite{tom2020interpret,kutta2025detection}. Since the severity of
COVID-19 depends on age \parencite{turke2021five}, we investigate the
temporal dynamics of $Ct$ values by age.

The data set comprises 338,149 RT-PCR test results collected in
Brazil between May 2020 and April 2022, which span $n=724$ calendar days.
The ages range from $0$ to $116$, and samples above age $90$ are less
frequent. Note that not every age is observed on every day. We therefore
compute 7-day average $Ct$ values for each age and aggregate the ages into
$p=17$ groups, which consist of the ages below $16$, fifteen groups of
four consecutive ages from $16$ to $75$, and the ages above $75$. The
group means form the component series, and we index them by age group
on a line, that is, $v=1$.
\begin{figure}[htbp!]
\centering
\begin{subfigure}{1\textwidth}
    \caption{Overall.}
    \setlength{\unitlength}{\dimexpr\linewidth/2200\relax}
    \begin{picture}(2200,560)
        \put(0,0){\includegraphics[width=\linewidth]{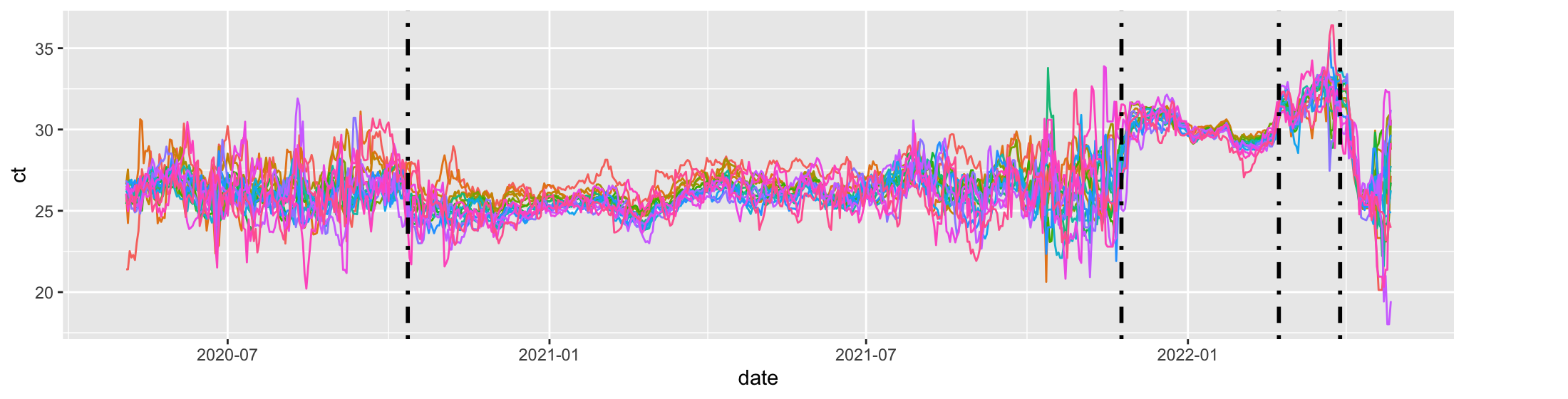}}
        \multiput(949.73,84)(0,62.60){8}{\rule{5.69\unitlength}{5.69\unitlength}}
        \multiput(949.73,106.76)(0,62.60){7}{\rule{5.69\unitlength}{22.76\unitlength}}
    \end{picture}
\end{subfigure}\\
\hspace{-32pt}
\begin{subfigure}{0.46\textwidth}
    \caption{Neighborhood 1.}\includegraphics[width=1\linewidth]{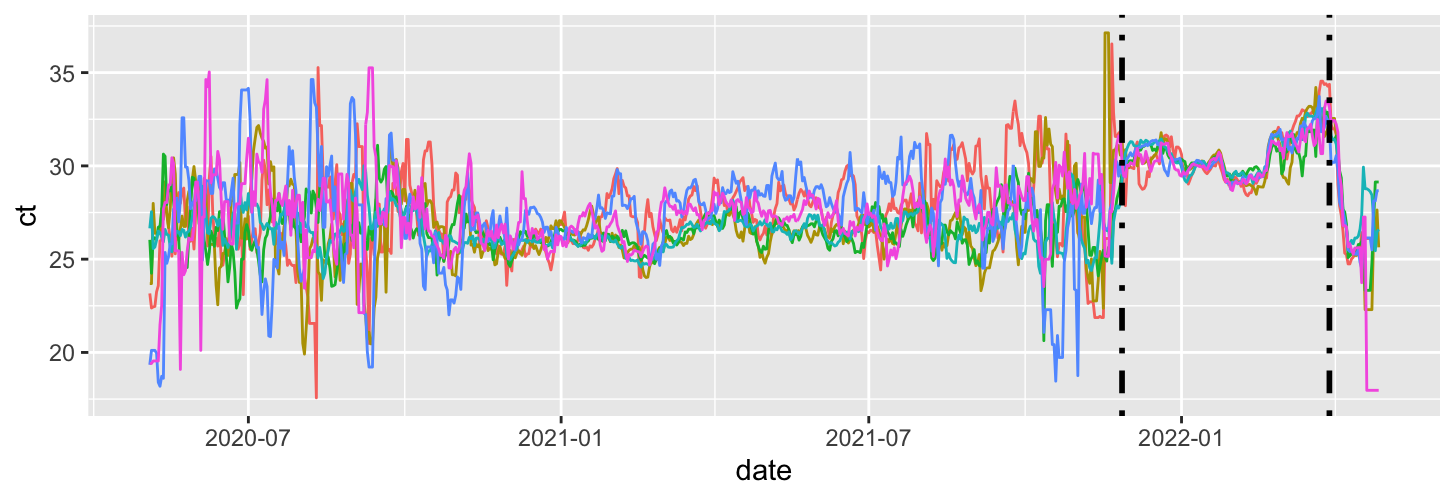}
\end{subfigure}
\hspace{-8pt}
\begin{subfigure}{0.46\textwidth}
    \caption{Neighborhood 2.}
    \includegraphics[width=1\linewidth]{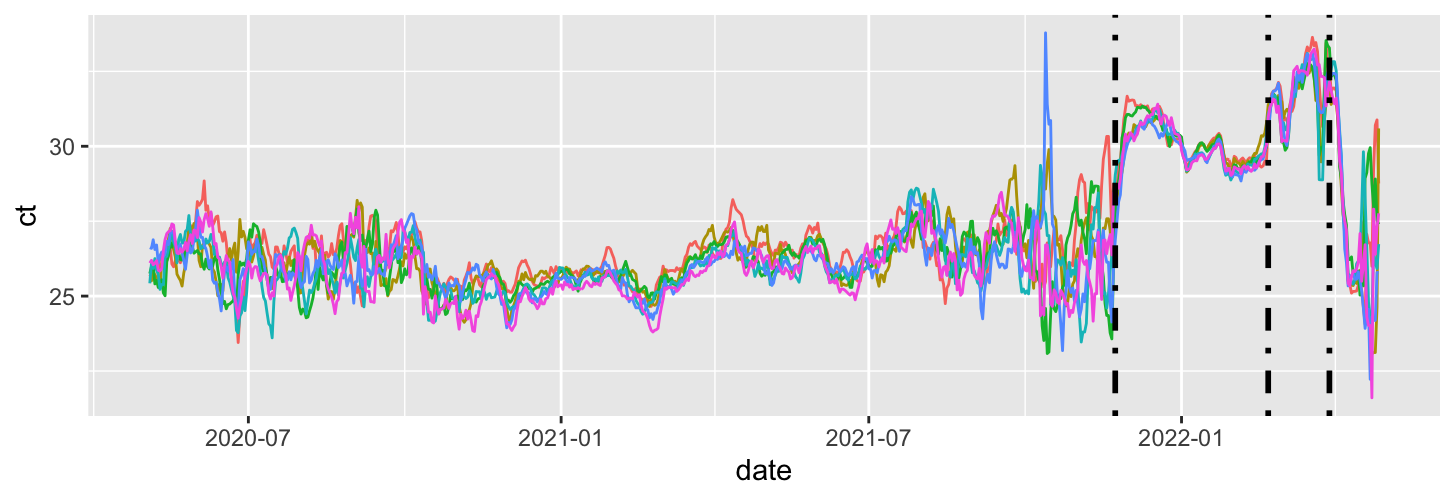}
\end{subfigure}
\\
\hspace{-32pt}
\begin{subfigure}{0.46\textwidth}
    \caption{Neighborhood 3.}
    \includegraphics[width=1\linewidth]{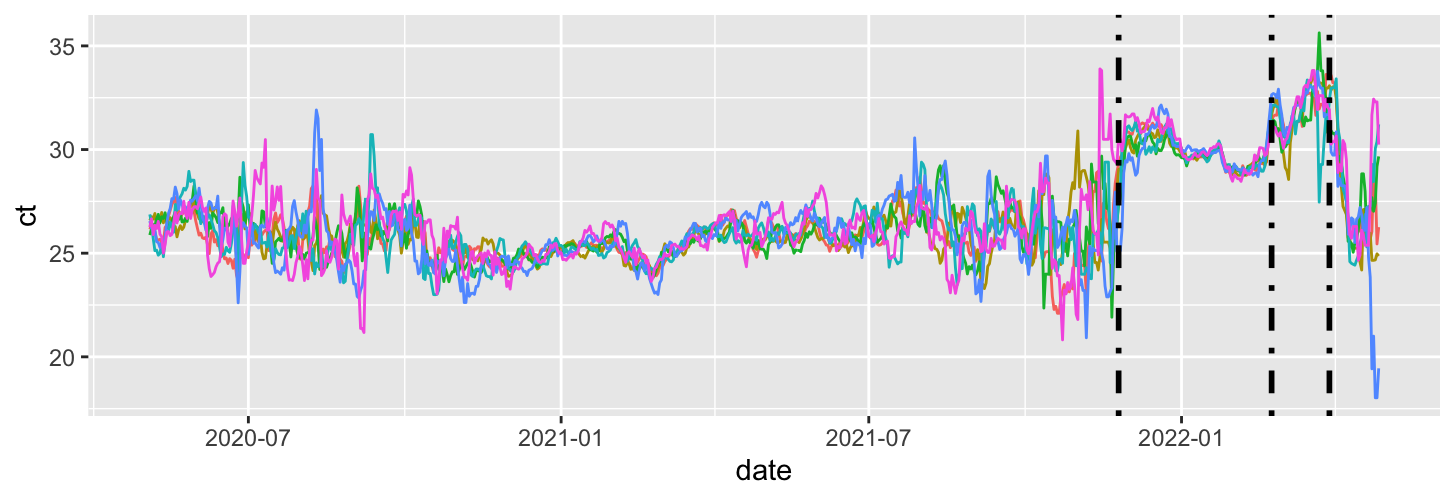}
\end{subfigure}
\hspace{-8pt}
\begin{subfigure}{0.46\textwidth}
    \caption{Neighborhood 4.}
    \includegraphics[width=1\linewidth]{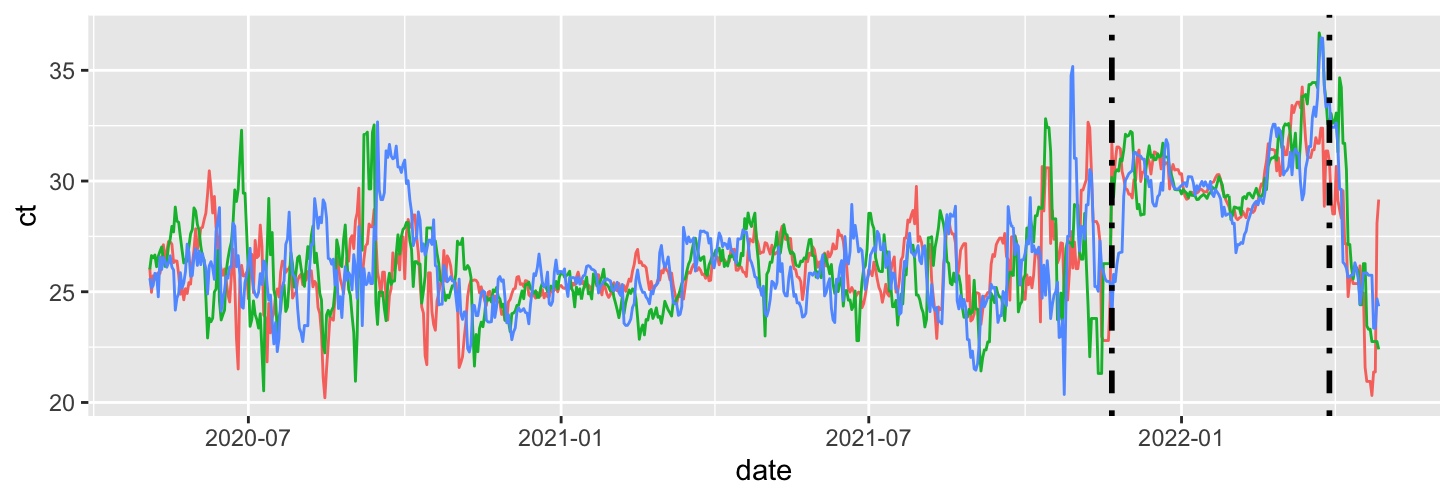}
\end{subfigure}
\caption{Top: Overall results using the A-MOSUM algorithm. Bottom: Results for individual age-structured neighborhoods using the A-MOSUM. All identified change points are indicated by vertical black dashed lines.}
\label{fig:covid}
\end{figure}

We first apply A-MOSUM with the capped normalization of
Section~\ref{sec_implement} to all age-based time series jointly, using
window sizes of 30, 40, 50, and 60 days. The joint analysis detects five
change points on 2020-10-12, 2021-03-16, 2021-11-24, 2022-02-22, and
2022-03-29. The vertical black dashed lines in Figure~\ref{fig:covid}(a)
mark these dates.

To detect changes confined to particular age groups, we extend A-MOSUM
to age-based neighborhoods following the two-way MOSUM procedure of
\textcite{li_l2_2024}. We form four neighborhoods of adjacent age
groups. Neighborhoods~1--3 each cover an age span of 24 years, and
Neighborhood~4 contains the ages 72 and above.
Table~\ref{tbl:covid_age_nbd} and Figure~\ref{fig:covid}(b)--(e) report
the results obtained with the same window sizes. The sets of detected
change points differ across neighborhoods.

\begin{table}[htbp!]
\centering
\begin{tabular}{cll}
\toprule
Neighborhood & Age range & Detected change points\\
\midrule
1 & $\text{age}<24$ & 2021-11-27, 2022-03-29  \\
2 & $24\le\text{age}<48$ & 2021-11-23, 2022-02-21, 2022-03-29 \\
3 & $48\le\text{age}<72$ & 2021-11-25, 2022-02-23, 2022-03-29 \\
4 & $72\le\text{age}$ & 2021-11-21, 2022-03-29 \\
\bottomrule
\end{tabular}
\caption{Change points detected by A-MOSUM within the age-structured neighborhoods.}
\label{tbl:covid_age_nbd}
\end{table}

The detected change points cluster in four periods. Only the joint
analysis detects the changes in October 2020 and March 2021.
All four neighborhoods show a change in late November 2021.
In the final period, from mid-February to late March 2022, all four
neighborhoods show a change on 2022-03-29. The two middle age groups
(ages 24--47 and 48--71) also show changes on 2022-02-21 and
2022-02-23, respectively.

The October 2020 change point preceded the first detections of the
Gamma (P.1) and Alpha (B.1.1.7) variants in Brazil later that year
\parencite{scovino2022sarscov2,agenciabrasil2020novo,levi2021dynamics}.
Gamma emerged in Manaus in late 2020 and became predominant in
Brazil in early 2021 \parencite{faria2021genomics,levi2021dynamics, matsuda2026density}.

The change point on 2021-03-16 occurred near the peak of Brazil's
second wave. Among hospitalized patients who required advanced
respiratory support, the number with symptom onset in a given week
peaked during March 7--13 \parencite{bastos2021brazil}. By the end
of March, intensive care unit occupancy exceeded 90\% in most
Brazilian states
\parencite{lancetmicrobe2021brazil}. Although Gamma infections have been
associated with lower $Ct$ values \parencite{naveca2021covid,faria2021genomics},
we observe a slight increase in $Ct$ values after this change point.
As an epidemic subsides, a larger proportion of individuals who
test positive are sampled later in their infection, when $Ct$ values
tend to be higher \parencite{hay2021estimating}. This shift in sampling
times may have partly offset the lower $Ct$ values associated with Gamma.

The changes in late November 2021 occurred shortly before the first
reported cases of the Omicron variant in South America
\parencite{eltiempo2021omicron}. The changes in February and March 2022
coincided with a sharp decline in reported cases in Brazil between
February and April 2022 \parencite{nytimes2021brazilcases}.

\section{\texorpdfstring{Discussion}{Discussion}}\label{sec_discussion}

In this paper, we proposed A-MOSUM for multiscale change-point
detection in high-dimensional time series and showed that a single scalar
suffices to calibrate the scan over all locations and bandwidths under
weak temporal and cross-sectional dependence. We conclude with some
remarks on the scope of the procedure and on possible extensions.

The $\ell^2$ aggregation is designed for changes that affect many
components. Section~\ref{sec_simulation} shows that the recovery rate
decreases markedly when the same signal is concentrated on one tenth of
the components. For such changes, the procedures based on componentwise
maxima or sparse projections discussed in the introduction are more
suitable. Changes confined to a group of neighboring components can be
handled by aggregating within neighborhoods as in \textcite{li_l2_2024},
which we adopt in Section~\ref{sec_application}. Moreover, the scalar
calibration relies on cross-sectional averaging. When
$p/\chi_n$ is small, as in design D2$'$, the test can over-reject. In
Section~\ref{sec_simulation}, a reference based on the full long-run
correlation matrix $R$ was closer to the nominal level in this design,
and a feasible version of such a reference would be of interest.

On the theoretical side, Theorem~\ref{thm_consistency_dep} concerns
the oracle statistic on the exhaustive grid, while for the feasible
procedure we establish size control and power on grids with
$\overline b_{\H}\to0$. The consistency of the feasible localization, in
which the capped averages exclude the windows near previously detected
changes, remains open. Finally, our results assume locations on the
lattice $\ZZ^v$ and cross-sectional dependence that decays at a
polynomial rate as in Assumption~\ref{asm_nonli_sec_dep}. Extending the
joint calibration across bandwidths to the strong cross-sectional
dependence considered by \textcite{wu_quadratic_2026} is an interesting
direction for future research.

\section*{\texorpdfstring{Data Availability}{Data Availability}}

The COVID-19 data analyzed in Section~\ref{sec_application}
come from a private collection and are not publicly available. They are
available from the authors upon reasonable request. The code for A-MOSUM
and for reproducing the simulation results in
Section~\ref{sec_simulation} will be made publicly available.

{\emergencystretch=3em\printbibliography}

\clearpage

\begin{appendix}

\begingroup
  \pdfbookmark[1]{Supplementary Material}{supplement}
  \begin{center}
    {\Large\bfseries Supplementary Material\par}
  \end{center}
  \medskip
  \hypersetup{hidelinks,linktoc=all}
  \edef\SavedTOCDepth{\the\value{tocdepth}}
  \setcounter{tocdepth}{-1}
  \addtocontents{toc}{\protect\setcounter{tocdepth}{3}}
  \large
  \tableofcontents
  \setcounter{tocdepth}{\SavedTOCDepth}
\endgroup

\section{Implementation and Simulation Details}\label{app:details}
\subsection{Implementation Details}\label{sec:sim-implementation}

This subsection describes how we use the capped normalization
in~\eqref{eq_hat_vb} during change-point estimation, compute
$\hat\chi_n^{\mathrm{cap}}$ in~\eqref{chi:cap} and the centered threshold
$\hat\omega_\alpha$ in~\eqref{chi:final}, and choose the tuning parameters
for the simulation study in Section~\ref{sec_simulation}.

\paragraph{Capped normalization alongside change-point detection.}
\label{rem:cap-practice}
Suppose Algorithm~\ref{algo_1d} has detected $\hat\tau_1,\ldots,\hat\tau_k$
before scanning bandwidth $b$. Windows affected by a detected change
point $\hat\tau_r$ have centers satisfying $|i-\hat\tau_r|<nb$.
Their energies can inflate $\hat v_b(\bbell)$. We therefore obtain the
cap $\hat\varsigma_b(\bbell)$ from~\eqref{imp:cap} using all windows, but
average only over the centers retained after outer removal,
\[
 \mathcal I_b^\circ=\mathcal I_b\setminus\bigcup_{r=1}^kD_{\hat\tau_r,nb}.
\]
If $\mathcal I_b^\circ=\varnothing$, we skip bandwidth $b$. Otherwise, we set
\[
 \hat v_b(\bbell)=\frac1{|\mathcal I_b^\circ|}\sum_{i\in\mathcal I_b^\circ}
 \min\{V_{i,b}(\bbell),\hat\varsigma_b(\bbell)\},
\]
with the uncapped average over $\mathcal I_b^\circ$ if~\eqref{imp:cap} has
no unique positive solution. The cap then does not depend on earlier
detections, and the average excludes the affected windows.
Without detections, $\mathcal I_b^\circ=\mathcal I_b$
and the estimator reduces to~\eqref{eq_hat_vb}, the form analyzed in
Section~\ref{subsec_GA_implement_dep}; $\hat T^z(\H)$ always uses all
windows.

\paragraph{Capped scale estimates.}
The pilot threshold is set with the capping device
of~\eqref{imp:cap}--\eqref{eq_hat_vb}. For $V_1,\ldots,V_N\ge0$ and
$\lambda\in(0,1)$, let $\hat\varsigma_\lambda(V)$ be the positive root of
$N^{-1}\sum_{i=1}^N\min\{V_i^2/\tau^2,1\}=\lambda$, with
$\hat\varsigma_\lambda(V)=+\infty$ if there is no unique positive root, and
define the capped average
$\hat v_\lambda(V)=N^{-1}\sum_{i=1}^N\min\{V_i,\hat\varsigma_\lambda(V)\}$.
With $V_i=V_{i,b}(\bbell)$ and $\lambda=\sqrt b$, these
reduce to~\eqref{imp:cap} and~\eqref{eq_hat_vb}. The capped average is
scale equivariant, that is, $\hat v_\lambda(cV)=c\,\hat v_\lambda(V)$
for every $c>0$. It is also robust to a small fraction of arbitrarily
large inputs. Indeed, if at least a fraction $1-\epsilon$ of the inputs
are bounded by $M$, where $\epsilon<\lambda$, then any finite positive
solution satisfies
\[
 \hat\varsigma_\lambda(V)\le M\sqrt{\frac{1-\epsilon}{\lambda-\epsilon}}.
\]
Thus, the capped average remains bounded regardless of the magnitude
of the remaining inputs whenever the cap is finite.

\paragraph{Pilot detection.}
The pilot step operates on robust window energies. For $i\in\I_{b_0}$, define
\begin{equation}
 \tilde e_i=E_i-\operatorname*{med}_{j\in\I_{b_0}}E_j,
 \qquad
 E_i=\frac1{\sqrt p}\sum_{\bbell\in\L_n}
 \left\{\frac{V_{i,b_0}(\bbell)}{\hat s(\bbell)}-1\right\},
 \qquad
 \hat s(\bbell)=\frac{\operatorname*{med}_{i\in\I_{b_0}}V_{i,b_0}(\bbell)}{0.455},
 \label{chi:energy}
\end{equation}
where $0.455$ is the approximate median of the $\chi^2_1$ distribution.
We set the corresponding summand in $E_i$ to zero whenever
$\hat s(\bbell)=0$, as in Section~\ref{subsec_capped}. The resulting
$\tilde e_i$ is a centered analogue of $T_{i,b_0}$ that is robust to
change points. For calibration, generate $N_{\mathrm{MC}}$ data sets
of i.i.d.\ $\mathcal N(0,1)$
observations of size $n\times p$, and compute their energies $\tilde e_i^{z}$
by~\eqref{chi:energy}. Let $\tilde\omega_{\alpha_0}$ be the empirical
$(1-\alpha_0)$-quantile of $\max_{i}\tilde e_i^{z}$, and let $\hat v_\lambda^z$
be the average of $\hat v_\lambda(\{(\tilde e_i^{z})^2\}_{i})$ over the data
sets. The estimator $\hat\chi_n^{\mathrm{cap}}$ is then computed by
Algorithm~\ref{algo_chi}.

\begin{algorithm}[!htbp]
 \caption{One-pass capped estimation of $\chi_n$}
 \label{algo_chi}
 \KwData{$Y_t(\bbell)$, $t\le n$, $\bbell\in\L_n$; $b_0$,
         $\mathfrak g$, $r_\chi$, $\lambda$; Gaussian reference
         $\tilde\omega_{\alpha_0}$, $\hat v_\lambda^z$}
 \KwResult{$\hat\chi_n^{\mathrm{cap}}$}
 Compute $\tilde e_i$ in~\eqref{chi:energy} for $i\in\I_{b_0}$\;
 $\tilde\chi\gets\hat v_\lambda(\{\tilde e_i^2\}_{i\in\I_{b_0}})/\hat v_\lambda^z$
 and $\hat c\gets\tilde\chi^{1/2}\,\tilde\omega_{\alpha_0}$\;
 Run Algorithm~\ref{algo_1d} with $\H=\{b_0\}$, statistics $\tilde e_i$
 and threshold $\hat c$, obtaining
 $\hat\tau^0_1,\ldots,\hat\tau^0_{\hat K_0}$\;
 $\W_{\mathrm{cap}}\gets\I_{b_0}\setminus\bigcup_{k=1}^{\hat K_0}
 \{i:|i-\hat\tau^0_k|<nb_0\}$\;
 \lIf{$|\W_{\mathrm{cap}}|<|\I_{b_0}|/2$}{$\W_{\mathrm{cap}}\gets\I_{b_0}$}
 $\hat\chi_n^{\mathrm{cap}}\gets\hat\chi_n(\W_{\mathrm{cap}})$
 by~\eqref{chi:Pi}--\eqref{chi:estimator}\;
\end{algorithm}

The pilot threshold is motivated by the Gaussian approximation in
Theorem~\ref{thm_GA_hd}, under which cross-sectional dependence enters
through the scale factor $\chi_n^{1/2}$. If the same scaling holds
approximately for the centered pilot energies $(\tilde e_i)_i$ under
$\mathscr H_0$, scale equivariance suggests using the ratio of the two
capped averages to estimate $\chi_n$ for pilot calibration. Capping
limits the influence of large energies from windows affected by a
change point and helps prevent large jumps from inflating the pilot threshold.
We use the preliminary estimate $\tilde\chi$ only to set $\hat c$.
The final estimate $\hat\chi_n^{\mathrm{cap}}$ is computed from the
retained windows by~\eqref{chi:Pi}--\eqref{chi:estimator} and coincides
with the all-window estimator $\hat\chi_n(\I_{b_0})$ if the pilot
detects no changes or discards more than half of the windows.

\paragraph{Monte Carlo computation of the centered threshold.}
The centring constants and the quantile in~\eqref{imp:centered-reference}
are computed from Gaussian data sets. For $r=1,\ldots,N_{\mathrm{MC}}$,
compute $\hat T_{i,b}^{z,(r)}$ from i.i.d.\ $\mathcal N(0,1)$ data of size
$n\times p$, let $M_b^{(r)}=\max_{i\in\I_b}\hat T_{i,b}^{z,(r)}$, and let
$\hat\mu_b^z$ be the average of $\hat T_{i,b}^{z,(r)}$ over $i$ and $r$.
For $\chi\ge1$, define
\begin{equation}
 \widehat\omega_\alpha^{\mathrm{ce}}(\chi)=
 \widehat{\mathrm Q}_{1-\alpha}\Bigl\{\max_{b\in\H}
 \bigl[\hat\mu_b^z+\chi^{1/2}\bigl(M_b^{(r)}-\hat\mu_b^z\bigr)\bigr]
 :r\le N_{\mathrm{MC}}\Bigr\},
 \label{chi:centered}
\end{equation}
where $\widehat{\mathrm Q}_{1-\alpha}$ is the empirical
$(1-\alpha)$-quantile. Since $t\mapsto\mu_b+\chi^{1/2}(t-\mu_b)$ is
increasing, the maximum over $i$ in~\eqref{imp:centered-reference} may be
taken first, so~\eqref{chi:centered} is the Monte Carlo approximation of
$\omega_\alpha^{\mathrm{ce}}(\chi)$ with $\mu_b^z$ estimated by
$\hat\mu_b^z$. For $\chi=1$, it is the empirical $(1-\alpha)$-quantile of
$\hat T^z(\H)$. The implemented threshold is
$\widehat\omega_\alpha^{\mathrm{ce}}(\hat\chi_n^{\mathrm{cap}})$. All
Gaussian quantities depend only on $(n,p,\H)$ and can be computed once,
from the same data sets as the pilot reference.

\paragraph{Tuning parameters.}
In practice we take $b_0=\underline b_{\H}$, $\mathfrak g=nb_0$,
$\lambda=1/2$, $\alpha_0=0.05$ and $N_{\mathrm{MC}}=1000$. A small
radius $r_\chi$ can introduce substantial downward bias by excluding
correlated pairs, whereas a large radius can increase the variance of
the estimator by including many weakly correlated pairs. We therefore
err on the large side when choosing $r_\chi$.

\subsection{Simulation Details and Additional Results}\label{app:sim-details}\label{sec:sim-A1-n800}

Write $X_{\ell,t}=\mu_{\ell,t}+e_{\ell,t}$ and let
$\sigma(\ell)$ denote the long-run standard deviation of $e_{\ell,t}$.
In D1, D2 and D2$'$, $e_t=0.5e_{t-1}+\xi_t$
with a burn-in of 300 observations. In D1 and D3, the $\eta_{j,t}$ are
i.i.d.\ standardized $t_9$ variables.

\paragraph{D1.}
For sites on a line, we set
$\xi_{\ell,t}=\sum_{u=-60}^{60}c_u\eta_{\ell+u,t}$ with $c_u=(1+|u|/2)^{-2.5}$
and $j=-59,\ldots,p+60$. Then $\sigma(\ell)=2(\sum_u c_u^2)^{1/2}$.
We use a two-sided version of the spatial moving average in
\textcite{cho2016change} (see also \cite{jirak2015uniform,elmachkouri2013central}).

\paragraph{D2 and D2$'$.}
On a $20\times20$ lattice with sites $s_\ell$, we generate independent
$\xi_t\sim N_p(0,\Sigma)$ with $\Sigma_{\ell\ell'}=\exp(-\|s_\ell-s_{\ell'}\|_2/a)$,
giving $\sigma(\ell)=2$. We adapt \textcite[eq.~(22)]{zhao2024composite}
with AR coefficient $0.5$ and range $a=1$ in D2 and $a=2$ in D2$'$.

\paragraph{D3.}
On the same lattice, let $W$ be the row-standardized rook-contiguity matrix
and $S=(I_p-0.7W)^{-1}$. We use spatial autoregression
(\cite{anselin1988spatial,kelejian1999generalized,lee2004asymptotic,pesaran2011large})
with $\xi_t=S\eta_t$ and scales $\psi_\ell$ equally spaced on $[0.5,0.9]$,
\[
 e_{\ell,t}=\psi_\ell\sum_{j=0}^{1499}(j+1)^{-3}\xi_{\ell,t-j},
 \qquad \sigma(\ell)=\psi_\ell\Big(\sum_{j=1}^{1500}j^{-3}\Big)
 \{(SS^\top)_{\ell\ell}\}^{1/2}.
\]

\paragraph{D4.}
With $W$ as in D3 and independent $\eta_t\sim N_p(0,I_p)$, we generate
the space--time autoregression
\[
 (I_p-0.3W)e_t=(0.4I_p+0.2W)e_{t-1}+\eta_t
\]
and discard the first 300 observations.

\paragraph{Size under the null ($n=500$).}
We apply both calibrations in Table~\ref{tab:oracle-size} to the
same 10,000 null samples within each design. We use $nb_0=\mathfrak g=30$
and a common set of 20,000 Gaussian reference samples for the pilot and
the centered threshold in~\eqref{chi:centered} across all five designs.
For Algorithm~\ref{algo_chi}, we set $r_\chi=15$ in D1 and $r_\chi=6$
on the lattice. The oracle factor $\chi_n^{(b_0)}$ equals $\chi_n$ in
D1, D2, D2$'$ and D3. In D4 the two differ, with $\chi_n^{(b_0)}=3.74$
and $\chi_n=4.54$.
On the same samples, ignoring spatial dependence by setting $\chi=1$
gave rejection rates of 63.20\%, 33.38\%, 99.49\%, 58.60\% and 80.04\%
in D1, D2, D2$'$, D3 and D4, respectively.

\paragraph{Comparison with other methods ($n=800$).}
For Table~\ref{tab:A1-size}, we chose the window sizes in a separate
pilot study. We fixed the first two at 20 and 40 and varied the largest
from 60 to 90 in steps of five. We selected 75 to keep the rejection
rates close to 5\% across D1--D3 and used fresh samples for the comparison.
A-MOSUM uses Algorithm~\ref{algo_chi} with $nb_0=\mathfrak g=20$,
$r_\chi=15$ in D1 and $r_\chi=6$ in D2 and D3. We use the same 12,000
Gaussian reference samples for the pilot statistic and the centered
threshold in~\eqref{chi:centered}.

For DC-BS (\cite{cho2016change}), we use \texttt{dcbs.alg} in the
R package \texttt{hdbinseg} (version 1.0.3) with $q=0.05$, $B=200$
and all other arguments at their default values. For each sample,
the procedure sets the threshold at the 95th percentile of the
200 bootstrap statistics.

SNSeg\_HD (\cite{sun2024snseg}) extends the nested-window
procedure of \textcite{zhao2022segmenting} to high-dimensional means.
We implement SNSeg\_HD-trim by applying the trimming rule of
\textcite{wang2022inference} to both the U-statistic and its
self-normalizer. We exclude pairs at most $\eta n$ observations apart.
On each side of a candidate split, the window length is a multiple of
$h=40$ and at least $3\eta n+4$. The total length is at least
$6\eta n+7+\lfloor\theta n\rfloor$. For each $(\eta,\theta)$ in
Table~\ref{tab:A1-size}, we compute the scan maximum on each of 1,000
i.i.d.\ standard Gaussian data sets of the same dimensions and use
the 95th percentile of these maxima as the threshold.

DC-BS detected the isolated change in every replication, with a mean
absolute error of 1.10--1.68 observations, compared with 1.79--2.33
for A-MOSUM (Table~\ref{tab:A1-loc}). With $(\eta,\theta)=(0.02,0.1)$,
SNSeg\_HD-trim returned three estimates in 65--79\% of replications
but never matched all three changes.

\begin{table}[!htbp]
\centering
\small
\setlength{\tabcolsep}{4pt}
\begin{tabular}{llccccccc}
\toprule
 & & \multicolumn{3}{c}{Detection rate} & \multicolumn{4}{c}{Localization error (observations)} \\
\cmidrule(lr){3-5}\cmidrule(lr){6-9}
Noise & Method & $\tau_1=150$ & $\tau_2=190$ & $\tau_3=650$ & $\tau_1=150$ & $\tau_2=190$ & $\tau_3=650$ & All \\
\midrule
D1 & A-MOSUM & 1.00 & 1.00 & 0.96 & 0.01 & 0.08 & 1.79 & 0.61 \\
 & DC-BS & 0.65 & 0.65 & 1.00 & 0.05 & 3.12 & 1.68 & 1.63 \\
 & SNSeg\_HD-trim (0.01, 0.1) & 0.48 & 0.62 & 1.00 & 8.19 & 5.13 & 8.38 & 7.38 \\
 & SNSeg\_HD-trim (0.01, 0.2) & 0.00 & 0.34 & 1.00 & -- & 12.47 & 9.71 & 10.41 \\
 & SNSeg\_HD-trim (0.02, 0.1) & 0.21 & 0.34 & 1.00 & 14.76 & 11.47 & 10.94 & 11.57 \\
\midrule
D2 & A-MOSUM & 1.00 & 1.00 & 1.00 & 0.06 & 0.03 & 2.33 & 0.81 \\
 & DC-BS & 0.80 & 0.80 & 1.00 & 0.05 & 2.11 & 1.10 & 1.09 \\
 & SNSeg\_HD-trim (0.01, 0.1) & 0.51 & 0.67 & 1.00 & 8.63 & 3.45 & 7.14 & 6.35 \\
 & SNSeg\_HD-trim (0.01, 0.2) & 0.00 & 0.32 & 1.00 & -- & 10.66 & 8.85 & 9.29 \\
 & SNSeg\_HD-trim (0.02, 0.1) & 0.34 & 0.20 & 1.00 & 15.18 & 10.25 & 10.00 & 11.18 \\
\midrule
D3 & A-MOSUM & 1.00 & 1.00 & 1.00 & 0.31 & 0.27 & 2.24 & 0.94 \\
 & DC-BS & 0.97 & 0.97 & 1.00 & 0.32 & 1.45 & 1.38 & 1.05 \\
 & SNSeg\_HD-trim (0.01, 0.1) & 0.37 & 0.58 & 1.00 & 11.70 & 5.64 & 8.83 & 8.43 \\
 & SNSeg\_HD-trim (0.01, 0.2) & 0.00 & 0.30 & 1.00 & -- & 12.00 & 9.79 & 10.30 \\
 & SNSeg\_HD-trim (0.02, 0.1) & 0.30 & 0.27 & 1.00 & 16.13 & 10.96 & 10.48 & 11.64 \\
\bottomrule
\end{tabular}
\caption{Detection rates and mean absolute localization errors for the
100 alternative replications in Table~\ref{tab:A1-size}. We match each
change to its nearest estimate if the distance is less than $\Delta_k/2$.
We average errors over matched estimates and pool all matches in the
last column. A dash indicates that the method never detected the change.}
\label{tab:A1-loc}
\end{table}

\begin{table}[!htbp]
\centering
\small
\begin{tabular}{llcccc}
\toprule
 & & \multicolumn{3}{c}{Window size $nb$} & Detected \\
\cmidrule(lr){3-5}
Noise & Change & 20 & 40 & 75 & (of 100) \\
\midrule
D1 & $\tau_1=150$ & 100 & 0 & 0 & 100 \\
 & $\tau_2=190$ & 100 & 0 & 0 & 100 \\
 & $\tau_3=650$ & 0 & 32 & 64 & 96 \\
\midrule
D2 & $\tau_1=150$ & 100 & 0 & 0 & 100 \\
 & $\tau_2=190$ & 100 & 0 & 0 & 100 \\
 & $\tau_3=650$ & 0 & 50 & 50 & 100 \\
\midrule
D3 & $\tau_1=150$ & 99 & 1 & 0 & 100 \\
 & $\tau_2=190$ & 100 & 0 & 0 & 100 \\
 & $\tau_3=650$ & 1 & 46 & 53 & 100 \\
\bottomrule
\end{tabular}
\caption{Number of detections by window size for A-MOSUM in the 100
alternative replications per design in Table~\ref{tab:A1-size}. Each
matched estimate is counted at the window size at which it was accepted.}
\label{tab:A1-bw}
\end{table}

We now give the details of the three additional experiments in
Section~\ref{sec_simulation}. The baseline standardized jumps are
$(0.40,-0.40,0.15)$ at times $150$, $190$ and $650$. We use $n=800$,
$p=400$ and 4,000 Gaussian reference samples. Unless otherwise specified,
we take $nb\in\{20,40,80,120,160\}$, $nb_0=\mathfrak g=20$, $r_\chi=15$
in D1 and $r_\chi=6$ on the lattice, with 2,000 null replications and
500 replications under each alternative. The samples are independent
of those used for Table~\ref{tab:A1-size}.
Table~\ref{tab:sim-single} compares A-MOSUM with its single-bandwidth
versions at $\kappa=1$. The two shortest windows detected both edges of
the bump in every replication but found the isolated change in at most
29\% of the replications. The longest window detected the isolated change
in at least 99\% of the replications but almost never the first edge of
the bump. Moreover, the single-bandwidth scans with $nb=20$ and $nb=40$
had empirical sizes between 7.3\% and 14.5\%.

\begin{table}[!htbp]
\centering
\small
\begin{tabular}{llccccc}
\toprule
 & & & & \multicolumn{3}{c}{Detection rate} \\
\cmidrule(lr){5-7}
Noise & Method & Size & Recovery & $\tau_1=150$ & $\tau_2=190$ & $\tau_3=650$ \\
\midrule
D1 & A-MOSUM & 0.009 & 1.000 & 1.000 & 1.000 & 1.000 \\
 & $nb=20$ only & 0.107 & 0.062 & 1.000 & 1.000 & 0.062 \\
 & $nb=40$ only & 0.085 & 0.148 & 1.000 & 1.000 & 0.148 \\
 & $nb=80$ only & 0.045 & 0.000 & 0.482 & 0.422 & 0.466 \\
 & $nb=120$ only & 0.016 & 0.000 & 0.382 & 0.374 & 0.902 \\
 & $nb=160$ only & 0.009 & 0.000 & 0.000 & 0.134 & 0.990 \\
\midrule
D2 & A-MOSUM & 0.015 & 1.000 & 1.000 & 1.000 & 1.000 \\
 & $nb=20$ only & 0.090 & 0.136 & 1.000 & 1.000 & 0.138 \\
 & $nb=40$ only & 0.073 & 0.288 & 1.000 & 1.000 & 0.288 \\
 & $nb=80$ only & 0.038 & 0.000 & 0.462 & 0.442 & 0.588 \\
 & $nb=120$ only & 0.015 & 0.000 & 0.384 & 0.380 & 0.958 \\
 & $nb=160$ only & 0.016 & 0.000 & 0.014 & 0.226 & 1.000 \\
\midrule
D3 & A-MOSUM & 0.008 & 0.996 & 1.000 & 1.000 & 0.996 \\
 & $nb=20$ only & 0.145 & 0.104 & 1.000 & 1.000 & 0.106 \\
 & $nb=40$ only & 0.094 & 0.206 & 1.000 & 1.000 & 0.206 \\
 & $nb=80$ only & 0.049 & 0.000 & 0.450 & 0.428 & 0.516 \\
 & $nb=120$ only & 0.017 & 0.000 & 0.370 & 0.392 & 0.934 \\
 & $nb=160$ only & 0.007 & 0.000 & 0.008 & 0.206 & 0.990 \\
\bottomrule
\end{tabular}
\caption{A-MOSUM and its single-bandwidth versions at $\kappa=1$, with
$n=800$ and $p=400$. Empirical size at the 5\% nominal level over 2,000
null replications, and true recovery rate and detection rate of each
change over 500 replications.}
\label{tab:sim-single}
\end{table}

\begin{figure}[!htbp]
\centering
\includegraphics[width=\textwidth]{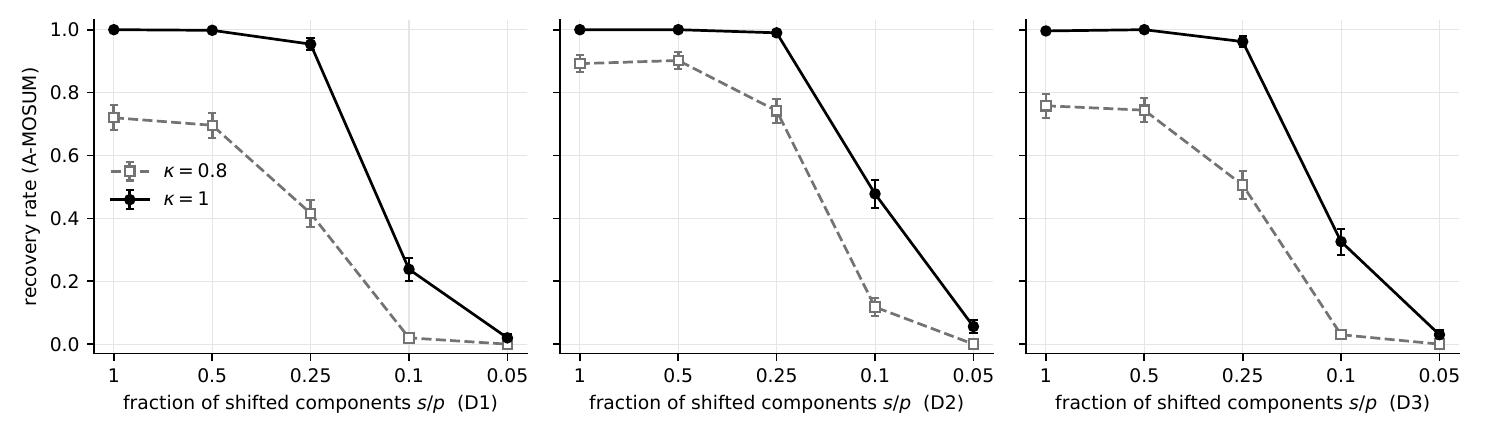}
\caption{True recovery rate of A-MOSUM when a fraction $s/p$ of the
components shifts, with the $\ell^2$ norm of each standardized jump vector
held fixed. The bars are 95\% confidence intervals over 500
replications.}
\label{fig:sim-density}
\end{figure}

For the experiment on the fraction of affected components, we draw
one random subset of $s$ components in each replication, which is shared
by the three changes. Each of these components shifts by
$\kappa\sqrt{p/s}$ times the baseline jumps given above, so
that the $\ell^2$ norm of each standardized jump vector does not depend on
$s$. Figure~\ref{fig:sim-density} reports the recovery rates. For
Table~\ref{tab:sim-sensitivity}, we change one tuning parameter at a time
and use 1,000 null replications and 300 replications under each
alternative.

\begin{table}[!htbp]
\centering
\small
\begin{tabular}{lcccccc}
\toprule
 & \multicolumn{3}{c}{D1} & \multicolumn{3}{c}{D2} \\
\cmidrule(lr){2-4}\cmidrule(lr){5-7}
 & & \multicolumn{2}{c}{Recovery} & & \multicolumn{2}{c}{Recovery} \\
\cmidrule(lr){3-4}\cmidrule(lr){6-7}
Configuration & Size & $\kappa=0.8$ & $\kappa=1$ & Size & $\kappa=0.8$ & $\kappa=1$ \\
\midrule
Default & 0.010 & 0.733 & 1.000 & 0.019 & 0.900 & 1.000 \\
$nb_0=40$ & 0.010 & 0.727 & 0.997 & 0.018 & 0.893 & 1.000 \\
$nb_0=80$ & 0.010 & 0.590 & 0.997 & 0.019 & 0.627 & 0.937 \\
$r_\chi=5$ (D1), $3$ (D2) & 0.010 & 0.740 & 1.000 & 0.018 & 0.900 & 1.000 \\
$r_\chi=40$ (D1), $10$ (D2) & 0.009 & 0.733 & 1.000 & 0.018 & 0.893 & 1.000 \\
Nine bandwidths & 0.011 & 0.763 & 1.000 & 0.019 & 0.920 & 1.000 \\
\bottomrule
\end{tabular}
\caption{Sensitivity of A-MOSUM to the tuning parameters, with $n=800$
and $p=400$. The default uses $nb_0=20$, $r_\chi=15$ in D1 and $r_\chi=6$
in D2, and $nb\in\{20,40,80,120,160\}$. The grid with nine bandwidths is
$nb\in\{20,30,40,60,80,100,120,140,160\}$. Empirical size at the 5\%
nominal level over 1,000 null replications and true recovery rate over
300 replications.}
\label{tab:sim-sensitivity}
\end{table}

\counterwithin{assumption}{section}
\counterwithin{theorem}{section}
\counterwithin{corollary}{section}
\counterwithin{remark}{section}
\counterwithin{lemma}{section}
\section{Univariate A-MOSUM Results and Proofs}\label{app:univariate}

We study Algorithm~\ref{algo_1d} for the univariate model
\eqref{eq_Y_1d}--\eqref{eq_mu_1d} with the score in~\eqref{eq_T_1d}.
We treat $\sigma^2$ and $c_b$ as known. We give the dependence
assumptions and power result used in Section~\ref{subsec_univariate_estimation}
and prove the univariate results.

\subsection{Gaussian Calibration and Power}
\label{subsec_univariate_calibration}

Following \textcite{wu_nonlinear_2005}, write the stationary noise as
$\epsilon_t=g(\F_t)$, $t\in\ZZ$, where $g$ is measurable and
$\F_t=(\ldots,\eta_{t-1},\eta_t)$ consists of i.i.d.\ innovations.
Let $\epsilon_{t,\{0\}}$ be the value of $\epsilon_t$ obtained by replacing
$\eta_0$ with an independent copy. For $q\geq2$, define the functional
dependence coefficient and its cumulative tail by
\begin{equation}
\label{eq_functional_dependence_1d}
    \theta_{t,q}=\|\epsilon_t-\epsilon_{t,\{0\}}\|_q,
    \qquad
    \Theta_{m,q}=\sum_{j=m}^{\infty}\theta_{j,q},
    \qquad t,m\geq0.
\end{equation}
Here $\theta_{t,q}$ measures the effect of $\eta_0$ on $\epsilon_t$, and
$\Theta_{0,q}<\infty$ characterizes short-range dependence. We assume
throughout that $\sigma^2\geq c_\sigma$ for some constant $c_\sigma>0$.

\begin{assumption}[Finite moment]
\label{asm_moment_1d}
For some $q>2$, the stationary noise satisfies $\EE(\epsilon_0)=0$ and
$\|\epsilon_0\|_q<\infty$.
\end{assumption}

\begin{assumption}[Weak temporal dependence]
\label{asm_dep_1d}
For the moment order $q$ in Assumption~\ref{asm_moment_1d}, assume that
$\Theta_{m,q}$ satisfies the decay condition of \textcite[Corollary~2.1]{berkes_kmt_2014}
with $p=q$. The explicit rates are given in \eqref{eq_decay_rates_1d}
in Appendix~\ref{app:ga_1d_proof}.
\end{assumption}

\begin{remark}[Bandwidth candidate set]
\label{rmk_bandwidth_candidate}
Condition \eqref{eq_thm_GA_o1_1d} places a lower bound on the smallest
candidate window. When $q=4$, the condition is equivalent to
\[
    \frac{
        n\underline b_{\H}^2
    }{
        \log^2(nH)
    }
    \longrightarrow\infty.
\]
Thus, $n\underline b_{\H}$ cannot grow too slowly. A larger moment
index $q$ permits smaller candidate windows.

The number of candidate bandwidths enters the approximation condition
only through $\log(nH)$ and therefore incurs a mild statistical cost.
Its computational cost nevertheless generally increases with $H$.
The largest bandwidth may be of constant order, subject to
$\overline b_{\H}<1/2$, so the largest window
$n\overline b_{\H}$ may be of order $n$.
\end{remark}

For $\alpha\in(0,1)$, define the Gaussian critical value
\begin{equation}
\label{eq_threshold_1d}
    \omega_\alpha
    =
    \inf
    \left\{
        r\in\RR:
        \PP\{G(\H)\leq r\}
        \geq1-\alpha
    \right\}.
\end{equation}
The test rejects $\mathscr H_0$ when $T(\H)>\omega_\alpha$.
Each coordinate entering $G(\H)$ is a shifted square of a standard
normal variable. Their finite maximum has a continuous distribution,
so Theorem~\ref{thm_GA_1d} gives
$\PP_{\mathscr H_0}\{T(\H)>\omega_\alpha\}=\alpha+o(1)$ for each fixed
$\alpha\in(0,1)$.

For the exhaustive grid~\eqref{def:exh}, $H\le n$ and $\min\H=m_n/n$,
so~\eqref{eq_mn_exhaustive} implies~\eqref{eq_thm_GA_o1_1d}.

\begin{corollary}[Testing power]
\label{cor_power_1d}
Suppose Assumptions~\ref{asm_moment_1d} and~\ref{asm_dep_1d} hold.
Let the minimum window size $m_n$ satisfy
$n^{2/q}\log n\ll m_n\ll n$ as in~\eqref{eq_mn_exhaustive}, and assume
$\min_{1\le k\le K}\Delta_k\ge m_n$. If
\begin{equation}
\label{eq_power_signal_1d}
    \max_{1\le k\le K}\frac{\Delta_k\gamma_k^2}{\sigma^2}\gg\log n,
\end{equation}
then $\PP\{T(\H_{\mathrm{exh}})>\omega_\alpha\}\to1$ as $n\to\infty$
for every fixed $\alpha\in(0,1)$, with $\omega_\alpha$ calibrated
to $G(\H_{\mathrm{exh}})$.
\end{corollary}

\subsection{Proofs of the Univariate Results}

For any series $X_t$, let $\bar X_{i,b}^+$ and $\bar X_{i,b}^-$ denote its right- and left-window averages as in~\eqref{eq_window_means_1d}.

\subsubsection{Proof of Theorem~\ref{thm_GA_1d}}
\label{app:ga_1d_proof}

For the cumulative dependence measure $\Theta_{m,q}=\sum_{j=m}^\infty\theta_{j,q}$,
Assumption~\ref{asm_dep_1d} requires the following decay rates as $m\to\infty$
\parencite[Corollary~2.1]{berkes_kmt_2014}.
\begin{equation}
\label{eq_decay_rates_1d}
\Theta_{m,q}=
\begin{cases}
O\bigl(m^{-1}(\log m)^{-1/q}\bigr), & 2<q<4,\\
O\bigl(m^{-1}(\log m)^{-A}\bigr), & q=4,\quad A>3/2,\\
O\bigl(m^{-c_q}(\log m)^{-A}\bigr), & q>4,\quad A>\tfrac23(1/q+1+c_q),
\end{cases}
\end{equation}
where $c_q=\{q^2-4+(q-2)\sqrt{q^2+20q+4}\}/(8q)$ for $q>4$.

\begin{lemma}[Strong invariance principle]\label{lemma_kmt}
Suppose that Assumptions \ref{asm_moment_1d} and \ref{asm_dep_1d} hold. Then, for the stationary noise $\epsilon_t=g(\F_t)$, there exists a (richer) probability space $(\Omega^c,\A^c,\PP^c)$ on which we can define random variables $\epsilon_t^c$ with the partial sum process $S_i^c = \sum_{t=1}^i\epsilon_t^c$ and a standard Brownian motion $\BB^c(\cdot)$, such that $(\epsilon_t)_{t\in\ZZ}\overset{\D}{=}(\epsilon_t^c)_{t\in\ZZ}$ and for $q>2$,
\begin{equation}
    \max_{i\le n}\big|S_i^c - \sigma\BB^c(i)\big| = o_{\mathrm{a.s.}}\{n^{1/q}\}, \quad \text{in }(\Omega^c,\A^c,\PP^c).
\end{equation}
\end{lemma}

Lemma \ref{lemma_kmt} directly follows Corollary 2.1 in \textcite{berkes_kmt_2014}, and thus the proof is omitted. 

\begin{proof}[Proof of Theorem \ref{thm_GA_1d}]
Work on the coupled space of Lemma~\ref{lemma_kmt}. Define
\[
    Y_t^c=\mu_0+\epsilon_t^c,
    \qquad
    Z_t=\BB^c(t)-\BB^c(t-1),
    \qquad t=1,\ldots,n.
\]
Then $\{Z_t\}$ is i.i.d.\ $N(0,1)$. Let
\[
    R_n=\max_{0\leq j\leq n}
    \left|\sum_{t=1}^j\epsilon_t^c-\sigma\sum_{t=1}^jZ_t\right|.
\]
Lemma~\ref{lemma_kmt} gives $R_n=o_\PP(n^{1/q})$. With
\[
    \Delta_\epsilon^c(i,b)
      =\bar\epsilon_{i,b}^{c+}-\bar\epsilon_{i,b}^{c-},
    \qquad
    \Delta_Z(i,b)=\bar Z_{i,b}^+-\bar Z_{i,b}^-,
\]
the partial-sum representation of the window averages yields, uniformly
over $b\in\H$ and $i\in\mathcal I_b$,
\begin{equation}
\label{eq:gap_coupling_1d}
    |\Delta_\epsilon^c(i,b)-\sigma\Delta_Z(i,b)|
    \leq\frac{4R_n}{nb}
    =o_\PP\left(\frac{n^{1/q}}{nb}\right).
\end{equation}
A Gaussian union bound over at most $nH$ window gaps gives
\begin{equation}
\label{eq:gaussian_gap_max_1d}
    \max_{b\in\H}\max_{i\in\mathcal I_b}\sqrt{nb/2}\,|\Delta_Z(i,b)|
    =O_\PP\{\sqrt{\log(nH)}\}.
\end{equation}
Because the constant mean cancels from each gap, the inequality
$|\max_a x_a-\max_a y_a|\leq\max_a|x_a-y_a|$ and
$|x^2-y^2|\leq2|y||x-y|+|x-y|^2$ imply
\begin{align*}
|T^c(\H)-G(\H)|
&=o_\PP\left\{
    \frac{n^{1/q}\log^{1/2}(nH)}
         {(n\underline b_\H)^{1/2}}
  \right\}
  +o_\PP\left(\frac{n^{2/q}}{n\underline b_\H}\right).
\end{align*}
Under \eqref{eq_thm_GA_o1_1d}, the second term is of smaller order than
the first, proving \eqref{eq_GA_rate_1d}.

For the distributional conclusion, let $U$ and $W$ have entries
$U_{i,b}=\sqrt{nb/2}\,\Delta_\epsilon^c(i,b)/\sigma$ and
$W_{i,b}=\sqrt{nb/2}\,\Delta_Z(i,b)$, respectively.
Every $W_{i,b}$ is standard normal. By \eqref{eq:gap_coupling_1d},
$\|U-W\|_\infty=o_\PP(d_n)$ with $d_n=n^{1/q}/\sqrt{n\underline b_{\H}}$.
For a given $x$, both sublevel events are empty if $x+c_b<0$ for some $b$.
Otherwise, let $h_x$ have entries $\sqrt{x+c_b}$ for each $(i,b)$,
repeated for both signs. Then $\{G(\H)\le x\}=\{(W,-W)\le h_x\}$
coordinatewise, and the same identity holds for $T^c(\H)$ with $U$ in
place of $W$.

On $\{\|U-W\|_\infty\le d_n\}$, the event $\{T^c(\H)\le x\}$ lies
between the two Gaussian rectangles with thresholds $h_x-d_n\One$ and
$h_x+d_n\One$. The signed vector $(W,-W)$ has at most $2nH$ coordinates,
all with unit variance. The Gaussian rectangle bound in
\textcite[Lemma~1, (15)]{chernozhukov2026sharp}, applied with
thresholds $h_x$, shift $d_n$, and no added noise, bounds the
difference between these probabilities by $C d_n\sqrt{\log(2nH)}$
uniformly in $x$. Since $T^c(\H)$ has the null law of $T(\H)$,
\[
    \sup_{x\in\RR}\bigl|\PP_{\mathscr H_0}\{T(\H)\le x\}
    -\PP\{G(\H)\le x\}\bigr|
    \le \PP\{\|U-W\|_\infty>d_n\}
       +C d_n\sqrt{\log(2nH)}=o(1)
\]
by \eqref{eq_thm_GA_o1_1d}. Finally, $G(\H)$ has no atoms, since it is
the maximum of finitely many variables $W_{i,b}^2-c_b$ with continuous
distributions.
\end{proof}

\subsubsection{Proof of Corollary \ref{cor_power_1d}}

\begin{proof}[Proof of Corollary \ref{cor_power_1d}]
Write $m=nb$ and
$\Delta_\epsilon(i,b)=\bar\epsilon_{i,b}^+-\bar\epsilon_{i,b}^-$.
Let $P_s X=\EE(X\mid\F_s)-\EE(X\mid\F_{s-1})$. Replacing $\eta_s$
by an independent copy gives $\|P_s\epsilon_t\|_2\le\theta_{t-s,2}$
for $s\le t$. By orthogonality of the projections and
Assumptions~\ref{asm_moment_1d} and~\ref{asm_dep_1d},
\[
    \sum_{h\in\ZZ}|\Cov(\epsilon_0,\epsilon_h)|
    \le \sum_{h\in\ZZ}\sum_{j\ge\max(0,-h)}
        \theta_{j,2}\theta_{j+h,2}
    =\Theta_{0,2}^2<\infty.
\]
The weights $w_t$ in $\Delta_\epsilon(i,b)=\sum_{t\in\ZZ}w_t\epsilon_t$
satisfy $\sum_t w_t^2=2/m$. Since $|\sum_t w_tw_{t+h}|\le 2/m$
by Cauchy--Schwarz, we obtain, uniformly in $b$,
\[
    \var\{\Delta_\epsilon(i,b)\}\le \frac{2}{m}\Theta_{0,2}^2,
    \qquad
    0\le c_b=\frac{m}{2\sigma^2}\var\{\Delta_\epsilon(i,b)\}
    \le \frac{\Theta_{0,2}^2}{\sigma^2}\le C.
\]
Moreover, on the coupled space in the proof of
Theorem~\ref{thm_GA_1d}, \eqref{eq:gap_coupling_1d} and a Gaussian union
bound give
\begin{equation}
\label{eq:noise_gap_power_1d}
    \max_{b\in\H_{\mathrm{exh}}}
    \max_{i\in\mathcal I_b}
    \frac{nb}{\sigma^2}\Delta_\epsilon(i,b)^2
    =O_\PP(\log n).
\end{equation}
Indeed, the Gaussian part is $O_\PP\{\log(nH)\}=O_\PP(\log n)$,
whereas the squared coupling remainder is
$o_\PP(n^{2/q}/m_n)=o_\PP(1)$ and its cross term is
$o_\PP\{n^{1/q}\sqrt{\log n/m_n}\}=o_\PP(1)$.

For the Gaussian statistic, each uncentered term
\[
    \frac{nb}{2}
    (\bar Z_{i,b}^+-\bar Z_{i,b}^-)^2
\]
has a $\chi_1^2$ distribution. Since there are at most $nH\leq n^2$
terms and $c_b\geq0$, a union bound yields
$\omega_\alpha=O\{\log(nH)\}=O(\log n)$.

Choose $k_*$ attaining the maximum in \eqref{eq_power_signal_1d} and take
$m_*=\min\{\Delta_{k_*},\lfloor(n-1)/2\rfloor\}$. Since
$\Delta_{k_*}\ge m_n$ and $m_n=o(n)$, the bandwidth $b_*=m_*/n$
belongs to $\H_{\mathrm{exh}}$ for all sufficiently large $n$.
At $i=\tau_{k_*}$, each window lies within its adjacent constant-mean
segment because $m_*\le\Delta_{k_*}$. Thus the mean gap is
$\gamma_{k_*}$, and $m_*\asymp\Delta_{k_*}$ gives
\[
    \frac{m_*\gamma_{k_*}^2}{\sigma^2}\gg\log n.
\]
By \eqref{eq:noise_gap_power_1d},
$\Delta_\epsilon(\tau_{k_*},b_*)/\gamma_{k_*}=o_\PP(1)$.
Consequently,
\[
    T_{\tau_{k_*},b_*}
    =\frac{m_*}{2\sigma^2}
      \{\gamma_{k_*}+\Delta_\epsilon(\tau_{k_*},b_*)\}^2-c_{b_*}
    =\frac{m_*\gamma_{k_*}^2}{2\sigma^2}\{1+o_\PP(1)\}
    \gg\log n.
\]
This term exceeds $\omega_\alpha$ with probability tending to one, and
the stated power result follows.
\end{proof}

\subsubsection{Proofs of Theorem \ref{thm_consistent_1d} and Corollary \ref{cor_jump_1d}}

Note that $T_{i,b}$ can be expressed as
\begin{align}
\label{eq:Tibdecompose}
2\sigma^2 (T_{i,b} + c_b)
&=(nb) \big(\bar \epsilon_{i,b}^+-\bar \epsilon_{i,b}^-+
\bar \mu_{i,b}^+ -\bar \mu_{i,b}^- \big)^2\nonumber\\
&=(nb) \Big[\big(\bar \epsilon_{i,b}^+-\bar \epsilon_{i,b}^-\big)^2+
\big(\bar \mu_{i,b}^+-\bar \mu_{i,b}^- \big)^2+2\big(\bar \epsilon_{i,b}^+-\bar \epsilon_{i,b}^-\big)\big(
\bar \mu_{i,b}^+ -\bar \mu_{i,b}^-\big)\Big]\nonumber\\
&=\II_1(i)+\II_2(i)+\II_3(i),
\end{align}
where $\bar \epsilon_{i,b}^+$ (resp. $\bar \mu_{i,b}^+$) is
$\bar Y_{i,b}^+$ with $Y_t$ replaced by $\epsilon_t$ (resp.
$\mu(t/n)$). By the coupling and Gaussian maximal bound in the proof of
Theorem~\ref{thm_GA_1d},
\begin{align}
\label{eq:epsilonUnifbdd}
\sqrt{nb} \cdot \bar \epsilon_{i,b}^+ = O_\PP \{ \sqrt{\log(n)} \}\quad
\textrm{and}\quad \sqrt{nb} \cdot \bar \epsilon_{i,b}^- = O_\PP \{ \sqrt{\log(n)} \}
\end{align} hold uniformly over $i$ and $b$.

\begin{lemma}[Uniform local increments]
\label{lemma:local_increment_1d}
Suppose that Assumptions~\ref{asm_moment_1d} and~\ref{asm_dep_1d}
hold and that \eqref{eq_thm_GA_o1_1d} is satisfied. Write $m=nb$ and
\[
    \Delta_\epsilon(i,b)
    =\bar\epsilon_{i,b}^+-\bar\epsilon_{i,b}^-.
\]
Uniformly over $b\in\H$, $i,j\in\mathcal I_b$, and
$\delta=|i-j|\leq m$,
\begin{equation}
\label{eq:local_increment_1d}
    |\Delta_\epsilon(i,b)-\Delta_\epsilon(j,b)|
    =O_\PP\left\{\frac{\sqrt{\delta\log(nH)}}{m}\right\}
    +o_\PP\left(\frac{n^{1/q}}{m}\right).
\end{equation}
\end{lemma}

\begin{proof}
Use the coupling from the proof of Theorem~\ref{thm_GA_1d}, with
$R_n=o_\PP(n^{1/q})$. By \eqref{eq:gap_coupling_1d}, the noise gap
increment between $i$ and $j$ differs from
$\sigma\{\Delta_Z(i,b)-\Delta_Z(j,b)\}$ by at most $8R_n/m$.
The Gaussian gap increment is a linear combination of sums over
intervals of length at most $\delta$, divided by $m$. A Gaussian union
bound over the at most $O(n^2H)$ relevant intervals gives
\[
    \max_{\substack{b\in\H,\ i,j\in\mathcal I_b\\
                    1\leq |i-j|\leq nb}}
    \frac{nb|\Delta_Z(i,b)-\Delta_Z(j,b)|}
         {\sqrt{|i-j|}}
    =O_\PP\{\sqrt{\log(nH)}\}.
\]
Combining these two bounds proves \eqref{eq:local_increment_1d}; the
same result holds for the original process because the coupled process
has the same distribution.
\end{proof}

\begin{proof}[Proof of Theorem~\ref{thm_consistent_1d}]
We may take $0<\eta\le1$. For each true change $\tau_j$, define
\[
    m_j^\dagger=\left\lfloor\frac{\Delta_j}{1+\eta}\right\rfloor.
\]
The spacing assumption ensures that
$m_j^\dagger/n\in\H_{\mathrm{exh}}$.
We follow Algorithm~\ref{algo_1d} through the integer
window sizes $m=nb$ and every inner-loop selection.
For $C>0$, let $E_n(C)$ be the event that the bounds
\begin{align*}
    \sqrt m\,|\Delta_\epsilon(i,b)| &\le C\sqrt{\log n},\\
    m\,|\Delta_\epsilon(i,b)-\Delta_\epsilon(j,b)|
    &\le C\{\sqrt{|i-j|\log n}+n^{1/q}\}
\end{align*}
hold simultaneously for all $b\in\H_{\mathrm{exh}}$ and
$i,j\in\mathcal I_b$ with $|i-j|\le m=nb$.
Fix $\varepsilon>0$. By \eqref{eq:epsilonUnifbdd},
Lemma~\ref{lemma:local_increment_1d}, and $H\le n$, we can choose
$C$ so that $\PP\{E_n(C)\}\ge 1-\varepsilon$ for all sufficiently
large $n$. We work on $E_n(C)$ throughout the induction.
All bounds are uniform over window sizes and inner-loop selections.
Also, $0\le c_b\lesssim1$ by the covariance bound in the proof of
Corollary~\ref{cor_power_1d}.

At the start of each window size $m$, we maintain that
every change with $m_j^\dagger<m$ has already been
detected and that the nearest-change indices of all
previous estimates are distinct.
For each previous estimate $\hat\tau_r$, write
\[
    m_r=n\hat b_r,
    \qquad
    \delta_r=|\hat\tau_r-\tau_{r^*}|.
\]
We also maintain
\begin{equation}
    \label{eq:recorded_window_1d}
    m_r\le m_{r^*}^\dagger,
    \qquad
    \frac{m_r\gamma_{r^*}^2}{\sigma^2}
    \ge\omega,
\end{equation}
and
\begin{equation}
    \label{eq:induction_rate_1d}
    \delta_r
    \le C_0\left\{
        \frac{\log n}{\gamma_{r^*}^2}
        +\frac{n^{1/q}}{|\gamma_{r^*}|}
    \right\}.
\end{equation}
Here $C_0$ is a fixed constant chosen below, independent of $n$
and the selection step. Initially these statements are vacuous because no
estimate has been selected and $m_j^\dagger\ge m_n$.

The preceding bounds imply
\[
    \frac{\delta_r}{m_r}
    =
    O\left\{
        \frac{\log n}{\omega}
        +\frac{n^{1/q}}{\sqrt{m_n\omega}}
    \right\}
    =o(1),
\]
using \eqref{eq_mn_exhaustive} and $\omega\gg\log n$.
Consequently, $\delta_r=o(\Delta_{r^*})$.

Fix a current window size $m$.
Every undetected change has $m_j^\dagger\ge m$,
so its distance from every other true change is at
least $(1+\eta)m$. Its true center is admissible and remains outside all
removal neighborhoods because each previous estimation error is
$o(m_r)$ and $m_r\le m$ uniformly.
Consider a center $i$ that has not been removed.
If a previously detected change satisfies
$|i-\tau_{r^*}|<m$, then
\[
    d_r(i):=m-|i-\tau_{r^*}|
    \le|\hat\tau_r-\tau_{r^*}|=\delta_r,
\]
because $|i-\hat\tau_r|>m$.
Its contribution to the mean window gap is
$d_r(i)\gamma_{r^*}/m$.
Since $m\ge m_r$, equations
\eqref{eq:recorded_window_1d} and
\eqref{eq:induction_rate_1d} give
\begin{equation}
    \label{eq:boundary_signal_1d}
    \frac{d_r(i)^2\gamma_{r^*}^2}{m}
    =
    O\left\{
        \frac{\log^2 n}{m\gamma_{r^*}^2}
        +\frac{n^{2/q}}{m}
    \right\}
    =o(\log n).
\end{equation}

At most one such change can lie near each boundary
$i-m$ and $i+m$.
Otherwise, the change closer to $i$ would have
$d_r(i)\ge\Delta_{r^*}$, contradicting
$d_r(i)\le\delta_r=o(\Delta_{r^*})$.
Thus at most two residual contributions need to be
combined.
If $i$ is unaffected by any undetected change,
\eqref{eq:boundary_signal_1d} implies
\[
    \sqrt m\,
    |\bar\mu_{i,m/n}^+-\bar\mu_{i,m/n}^-|
    =o(\sqrt{\log n}).
\]
Together with the uniform noise bound, this gives
$T_{i,m/n}=O(\log n)=o(\omega)$.
Thus every selected center $i=\hat\tau_k$ lies within distance $m$ of
an undetected change. By separation there are at most two such changes.
Let $A$ be the largest of their absolute jumps and let $\tau_j$ attain
it. At $\tau_j$ the absolute mean gap equals $A$. Since this center
remains available, selecting the largest eligible score gives
$T_{i,m/n}\ge T_{\tau_j,m/n}$, including when the latter is below
threshold. Hence $|\hat J_{i,m/n}|\ge A-O(s_m)$, where
$s_m=\sqrt{\log n/m}$. By \eqref{eq:boundary_signal_1d} and the uniform
noise bound, the observed gap at $i$ equals the sum of the undetected
jumps weighted by $(1-|i-\tau_j|/m)_+$, up to $O(s_m)$.

If two undetected changes contribute at $i$, their weights sum to
$2-|\tau_{j_1}-\tau_{j_2}|/m\le1-\eta$. With one change its weight
is at most one. Thus $|\hat J_{i,m/n}|\le A+O(s_m)$ in either
case. Since $T_{i,m/n}>\omega$ and $c_{m/n}\ge0$,
\[
    \sqrt m\,A\ge \sigma\sqrt{2\omega}-O(\sqrt{\log n})
    \ge \sigma\sqrt{\omega}
\]
for all sufficiently large $n$. Thus $s_m=o(A)$. Two contributors
would give $|\hat J_{i,m/n}|\le(1-\eta)A+O(s_m)$, contradicting
the lower bound because $\eta$ is fixed. For the unique contributing
change $\tau_{k^*}$, comparison with its true center gives
$A|i-\tau_{k^*}|/m=O(s_m)$. Thus $|i-\tau_{k^*}|=o(m)$
uniformly. In particular, this is the nearest true change and
$m+|i-\tau_{k^*}|\le\Delta_{k^*}$ for all sufficiently large $n$.

To verify \eqref{eq:induction_rate_1d} with the same $C_0$ at every
selection, write $\tau=\tau_{k^*}$, $\gamma=\gamma_{k^*}$ and
$\delta=|i-\tau|$. The mean gaps at $\tau$ and $i$ are $\gamma$
and $(1-\delta/m)\gamma$, respectively. Since $\delta=o(m)$ and
$s_m=o(|\gamma|)$, both observed gaps have the sign of $\gamma$.
Thus $T_{i,m/n}\ge T_{\tau,m/n}$ implies
\[
    \delta|\gamma|
    \le m|\Delta_\epsilon(i,m/n)-\Delta_\epsilon(\tau,m/n)|
    \le C\{\sqrt{\delta\log n}+n^{1/q}\}.
\]
Multiplying by $|\gamma|$ and applying Young's inequality gives
\[
    \delta\gamma^2
    \le \tfrac12\delta\gamma^2+\tfrac12 C^2\log n
       +C|\gamma|n^{1/q}.
\]
Hence $C_0=\max\{C^2,2C\}$ suffices in \eqref{eq:induction_rate_1d}
for every selection. Since $m_k=m\le m_{k^*}^\dagger$ and
$mA^2/\sigma^2\ge\omega$, \eqref{eq:recorded_window_1d} also holds.
Thus each selection preserves
\eqref{eq:recorded_window_1d}--\eqref{eq:induction_rate_1d}
and extends the matching to a previously undetected
change.

At the end of window size $m$, every change with
$m_j^\dagger=m$ must have been detected.
Indeed, an undetected change of this kind would have
an available true center satisfying
\[
    T_{\tau_j,m_j^\dagger/n}
    =
    \frac{m_j^\dagger\gamma_j^2}{2\sigma^2}
    \{1+o(1)\}
    \gg\omega,
\]
uniformly over these changes, by the signal assumption.
The inner loop could not terminate while this candidate
remained. This establishes the induction statement
for the next window size.

All true changes are therefore detected exactly once
by window size $\max_j m_j^\dagger$.
The same noise and boundary bounds exclude further
detections at subsequent windows.
Thus on $E_n(C)$, for all sufficiently large $n$, we have
$\hat K=K$, the indices $k^*$ are all distinct, and
\eqref{eq:induction_rate_1d} gives
\[
    \max_{1\le k\le K}
    \frac{
        |\hat\tau_k-\tau_{k^*}|\gamma_{k^*}^2
    }{
        \log n+n^{1/q}|\gamma_{k^*}|
    }
    \le C_0.
\]
Since $\PP\{E_n(C)\}\ge1-\varepsilon$ and $\varepsilon>0$ was
arbitrary, the theorem follows.
\end{proof}

\begin{proof}[Proof of Corollary~\ref{cor_jump_1d}]
Write $m_k=n\hat b_k$ and
$\delta_k=|\hat\tau_k-\tau_{k^*}|$.
The proof of Theorem~\ref{thm_consistent_1d} gives, uniformly over
the matched changes,
\[
    m_k\ge m_n,
    \qquad
    (1+\eta)m_k\le\Delta_{k^*},
    \qquad
    \delta_k=o_{\PP}(m_k),
    \qquad
    \frac{m_k\gamma_{k^*}^2}{\sigma^2}
    \gtrsim\omega\gg\log n.
\]
With probability tending to one, the selected windows
therefore contain no other change, and
\[
    \hat\gamma_k-\gamma_{k^*}
    =
    \Delta_\epsilon(\hat\tau_k,\hat b_k)
    -\frac{\delta_k}{m_k}\gamma_{k^*}.
\]
By the uniform localization rate in Theorem~\ref{thm_consistent_1d},
\begin{equation}
    \label{eq:mean_bias_revised}
    \frac{\delta_k|\gamma_{k^*}|}{m_k}
    =
    O_{\PP}\left\{
        \frac{\log n}{m_k|\gamma_{k^*}|}
        +\frac{n^{1/q}}{m_k}
    \right\}
    =
    o_{\PP}\left\{
        \sqrt{\frac{\log n}{m_k}}
    \right\},
\end{equation}
where the last step uses
$m_k\gamma_{k^*}^2\gg\log n$ and
$m_k\ge m_n\gg n^{2/q}\log n$.
The uniform noise bound also gives
\[
    |\Delta_\epsilon(\hat\tau_k,\hat b_k)|
    =
    O_{\PP}\left\{
        \sqrt{\frac{\log n}{m_k}}
    \right\}.
\]
Combining these bounds and using $m_k\ge m_n$ yields
\[
    \max_{1\le k\le K}
    |\hat\gamma_k-\gamma_{k^*}|
    =
    O_{\PP}\left\{
        \sqrt{\frac{\log n}{m_n}}
    \right\},
\]
as required.
\end{proof}

\section{Proofs for High-Dimensional A-MOSUM}\label{app:hd-proofs}
\subsection{Auxiliary Inequalities}
\begin{lemma}[\cite{burkholder1988,rio_moment_2009}]
    \label{lemma_burkholder}
    Let $q>1$, $q'=\min\{q,2\}$, and $M_T=\sum_{t=1}^{T}\xi_t$,
    where $\xi_t$ are real-valued martingale differences in $L^q$. Then
    \[
        \lVert M_T\rVert_q^{q'}\le K_{q}^{q'}\sum_{t=1}^{T}\lVert \xi_t\rVert_q^{q'},
        \quad K_q=\max\{(q-1)^{-1},\sqrt{q-1}\}.
    \]
\end{lemma}

\begin{lemma}[\cite{chen_inference_2022}]
    \label{lemma_chen2019}
    Let $X,Y\in\RR^v$ be centered Gaussian vectors with $v\ge2$, and let
    $d\in\RR^v$ be deterministic. Put
    $\Delta=\max_{1\le i,j\le v}|\EE[X_iX_j]-\EE[Y_iY_j]|$.
    If $\EE Y_i^2=\sigma^2>0$ for every $i$, then
    $$\sup_{x\in\RR}\Big|\PP\big(|X+d|_{\infty}\le x) - \PP\big(|Y+d|_{\infty}\le x)\Big|\lesssim \Delta^{1/3}\log^{2/3}(v),$$
    where the constant in $\lesssim$ only depends on $\sigma$.
\end{lemma}

\subsection{Auxiliary Lemmas for Cross-Sectionally Independent Components}
\label{app:indep-lemmas}
This subsection collects Gaussian approximation and comparison lemmas for mutually independent component processes. They give a direct proof of the rate in Corollary~\ref{cor_GA_indep}, and the temporal projection arguments in their proofs are also used for the coordinatewise bounds on the capped normalization in Appendix~\ref{app:implementation}. Recall the test statistic
\begin{align*}
    T(\H) = \max_{b\in\H}\max_{i\in\mathcal I_b}\frac{1}{\sqrt{|\L_n|}}\sum_{\bbell\in\L_n}[V_{i,b}(\bbell) / \sigma^2(\bbell) - c_b(\bbell)],
\end{align*}
where
\begin{align*}
    V_{i,b}(\bbell) = \frac{nb}{2} \big[ \bar Y_{i,b}^+(\bbell) - \bar Y_{i,b}^-(\bbell) \big]^2, \quad c_b(\bbell)
    =\frac{nb}{2\sigma^2(\bbell)}
    \EE\left[
        (\bar\epsilon_{i,b}^+(\bbell)
              -\bar\epsilon_{i,b}^-(\bbell))^2
    \right].
\end{align*}
Let $\I(\H)$ be $T(\H)$ under the null, that is
\begin{align}
    \label{eq_In_hd}
    \I(\H) = \max_{b\in\H}\max_{i\in\mathcal I_b}\frac{1}{2\sqrt{|\L_n|}}\sum_{\bbell\in\L_n}\EE_0\big[ nb(\bar\epsilon_{i,b}^+(\bbell) - \bar\epsilon_{i,b}^-(\bbell))^2/\sigma^2(\bbell)\big] =: \max_{b,i}\frac{1}{2\sqrt{|\L_n|}}\sum_{\bbell\in\L_n}x_{i,b}(\bbell),
\end{align}
where 
\begin{align}
    \label{eq_x_hd_def}
    x_{i,b}(\bbell) = \frac{nb}{\sigma^2(\bbell)}
    \EE_0\!\left[(\bar\epsilon_{i,b}^+(\bbell) - \bar\epsilon_{i,b}^-(\bbell))^2\right].
\end{align}
Denote the random vector
\begin{align}
    \label{eq_x_long_vector}
    \bm x(\bbell)
    =\bigl(x_{i,b}(\bbell)\bigr)_{b\in\H,\ i\in\mathcal I_b}
    \in\RR^{\sum_{b\in\H}(n-2nb+1)}.
\end{align}
Let
\[
    \bm y(\bbell)
    =\bigl(y_{i,b}(\bbell)\bigr)_{b\in\H,\ i\in\mathcal I_b}
    \in\RR^{\sum_{b\in\H}(n-2nb+1)},
    \qquad \bbell\in\L_n,
\]
be independent centered Gaussian vectors satisfying
\[
    \operatorname{Cov}\{\bm y(\bbell)\}
    =\EE\{\bm x(\bbell)\bm x(\bbell)^\top\}.
\]
The coordinates are ordered in the same way as those
of $\bm x(\bbell)$.

Moreover, for another Gaussian counterpart $T^z(\H)$ of $T(\H)$ under the null defined in~\eqref{eq_Tz}, we introduced i.i.d. Gaussian random variables $Z_t(\bbell)$ with $\EE[Z_t(\bbell)]=0$ and $\EE[Z_t^2(\bbell)]=1$ for all $t=1,\ldots,n$ and $\bbell\in\L_n$. Recall weighted sums $\bar Y_{i,b}^+(\bbell)$ and $\bar Y_{i,b}^-(\bbell)$ in (\ref{eq_J_hat}). We similarly define $\bar Z_{i,b}^+(\bbell)$ and $\bar Z_{i,b}^-(\bbell)$ respectively as $\bar Y_{i,b}^+(\bbell)$ and $\bar Y_{i,b}^-(\bbell)$ with $Y_t(\bbell)$ therein replaced by $Z_t(\bbell)$. We write $T^z(\H)$ into
\begin{align*}
    T^z(\H) = \max_{b\in\H}\max_{i\in\mathcal I_b}\frac{nb}{2\sqrt{|\L_n|}}\sum_{\bbell\in\L_n}\EE_0\!\left[(\bar Z_{i,b}^+(\bbell) - \bar Z_{i,b}^-(\bbell))^2\right] =\max_{b\in\H}\max_{i\in\mathcal I_b}
    \frac{1}{2\sqrt{|\L_n|}}
    \sum_{\bbell\in\L_n}w_{i,b}(\bbell),
\end{align*}
where 
\begin{align}
    \label{eq_w_def_GS}
    w_{i,b}(\bbell) = nb \EE_0\!\left[(\bar Z_{i,b}^+(\bbell) - \bar Z_{i,b}^-(\bbell))^2\right].
\end{align}
We further write $\bm{w}(\bbell)= \bigl(w_{i,b}(\bbell)\bigr)_{b\in\H,\ i\in\mathcal I_b}
    \in\RR^{\sum_{b\in\H}(n-2nb+1)}$.
Let $\bm w^G(\bbell)$, $\bbell\in\L_n$, be independent
centered Gaussian vectors with
$\operatorname{Cov}\{\bm w^G(\bbell)\}
=\operatorname{Cov}\{\bm w(\bbell)\}$,
and denote their coordinates by $w^G_{i,b}(\bbell)$.

For the proof, write the bound in Corollary~\ref{cor_GA_indep} as
\[
 \mathcal R^{\mathrm{ind}}(\H)
 =\rho_q(|\L_n|)+\mathcal R_{\mathrm{cov}}^{0},
 \qquad
 \mathcal R_{\mathrm{cov}}^{0}
 =\left\{\frac{\log^2(2nH)}{n\underline b_{\H}}\right\}^{1/3}.
\]
Here $\rho_q(M)$, defined in~\eqref{tf:rho}, bounds the Gaussian
approximation error for the sum of $M$ independent vectors.

Under the null hypothesis, $T(\H)=\I(\H)$.
For mutually independent components and $n\underline b_{\H}\ge m_0$
as in Lemma~\ref{lemma_GA0}, the lemmas below yield three comparisons.
In the displays below, all maxima are taken over
$b\in\H$ and $i\in\mathcal I_b$, and $\approx$ denotes
approximation in Kolmogorov distance.

First, Lemma~\ref{lemma_GA0} gives the Gaussian approximation
\[
    \I(\H)
    =\max_{b,i}\frac{1}{2\sqrt{|\L_n|}}
        \sum_{\bbell\in\L_n}x_{i,b}(\bbell)
    \approx
    \max_{b,i}\frac{1}{2\sqrt{|\L_n|}}
        \sum_{\bbell\in\L_n}y_{i,b}(\bbell),
\]
with error at most $C\rho_q(|\L_n|)$.

Second, Lemma~\ref{lemma_gs_cov} compares the two Gaussian maxima
\[
    \max_{b,i}\frac{1}{2\sqrt{|\L_n|}}
        \sum_{\bbell\in\L_n}y_{i,b}(\bbell)
    \approx
    \max_{b,i}\frac{1}{2\sqrt{|\L_n|}}
        \sum_{\bbell\in\L_n}w^G_{i,b}(\bbell),
\]
with error at most $C\mathcal R_{\mathrm{cov}}^{0}$.

Finally, the independent vectors $\bm w(\bbell)$ have coordinates
distributed as $2(Z^2-1)$ for $Z\sim N(0,1)$. They have variance
eight and uniformly bounded $(q/2)$th moments. Applying
Lemma~\ref{tf:lemma-independent} with $M=|\L_n|$ gives
\[
    \max_{b,i}\frac{1}{2\sqrt{|\L_n|}}
        \sum_{\bbell\in\L_n}w^G_{i,b}(\bbell)
    \approx
    \max_{b,i}\frac{1}{2\sqrt{|\L_n|}}
        \sum_{\bbell\in\L_n}w_{i,b}(\bbell)
    =T^z(\H),
\]
with error at most $C\rho_q(|\L_n|)$. The triangle inequality gives
Corollary~\ref{cor_GA_indep}. For $n\underline b_{\H}<m_0$, the same
bound follows since $\mathcal R_{\mathrm{cov}}^{0}$ is bounded below
by a positive constant.

For the middle comparison, the covariance matching between
$\bm w^G(\bbell)$ and $\bm w(\bbell)$ allows us to use
the following covariance entries: 
\begin{align}
    \label{eq_sigma_y_w}
    \Sigma_{i,i',b,b'}^y = \frac{1}{|\L_n|}\EE\Big[\sum_{\bbell}y_{i,b}(\bbell)\sum_{\bbell'}y_{i',b'}(\bbell')\Big], \quad \Sigma_{i,i',b,b'}^w = \frac{1}{|\L_n|}\EE\Big[\sum_{\bbell}w_{i,b}(\bbell)\sum_{\bbell'}w_{i',b'}(\bbell')\Big].
\end{align}

\begin{lemma}[Gaussian approximation]\label{lemma_GA0}
Suppose that Assumptions~\ref{asm_finite_moment_hd}
and~\ref{asm_nonli_temp_dep} hold, and that the component
noise processes $\{\epsilon_t(\bbell)\}_{t\in\ZZ}$,
$\bbell\in\L_n$, are mutually independent.
There exists a constant $m_0\ge1$, independent of
$n,H,\L_n$, such that, whenever
$n\underline b_{\H}\ge m_0$, we have
\begin{align*}
    &\quad \sup_{u\in\RR}\Big|\PP\Big(\max_{b,i}\frac{1}{\sqrt{|\L_n|}}\sum_{\bbell\in\L_n}x_{i,b}(\bbell)\le u\Big) - \PP\Big(\max_{b,i}\frac{1}{\sqrt{|\L_n|}}\sum_{\bbell\in\L_n}y_{i,b}(\bbell)\le u\Big) \Big| \\
    & \lesssim \rho_q(|\L_n|),
\end{align*}
where the constants in $\lesssim$ are independent of $n,|\L_n|$ and $H$.
\end{lemma}

\begin{proof}[Proof of Lemma~\ref{lemma_GA0}]
Let
\[
    \F_k=\sigma\{\eta_{s,\bm u}:s\le k,\ \bm u\in\ZZ^v\},
    \qquad k\in\ZZ.
\]
For an integrable random variable $X$, define
\begin{equation}
    \label{def:projection_temporal}
    \P_kX=\EE(X\mid\F_k)-\EE(X\mid\F_{k-1}).
\end{equation}
Then, for $k\le t$,
\[
    \|\P_k\epsilon_t(\bbell)\|_q
    \le\theta_{t-k,\bbell,q},
    \qquad
    \epsilon_t(\bbell)
    =\sum_{k\le t}\P_k\epsilon_t(\bbell)
    \quad\text{in }L^q.
\]

First, we establish the required uniform variance lower bound.
Fix $i,b,\bbell$, write $m=nb$, and define
\[
    U=\sum_{t=i-m+1}^{i}\frac{\epsilon_t(\bbell)}{\sigma(\bbell)},
    \qquad
    V=\sum_{t=i+1}^{i+m}\frac{\epsilon_t(\bbell)}{\sigma(\bbell)}.
\]
Then $x_{i,b}(\bbell)=m^{-1}\EE_0[(V-U)^2]$.
Throughout this argument, all constants are uniform over
$i,b,\bbell$ and $n$.
Let $a_j=\theta_{j,\bbell,4}/\sigma(\bbell)$.
Assumption~\ref{asm_nonli_temp_dep}, with $\beta>1$, implies
\[
    \sum_{j\ge0}(j+1)a_j
    =\sum_{h\ge0}\sum_{j\ge h}a_j
    \lesssim 1.
\]
Writing
$\Gamma_{\bbell}(h)
=\operatorname{Cov}\{\epsilon_0(\bbell),\epsilon_h(\bbell)\}
/\sigma^2(\bbell)$,
the martingale projection bound gives
\[
    |\Gamma_{\bbell}(h)|
    \le\sum_{j\ge0}a_j a_{j+|h|},
    \qquad
    \sum_{h\in\ZZ}(1+|h|)|\Gamma_{\bbell}(h)|
    \lesssim1.
\]
Since $\sum_{h\in\ZZ}\Gamma_{\bbell}(h)=1$, stationarity yields
\[
    \operatorname{Var}(U)=\operatorname{Var}(V)
    =\sum_{|h|<m}(m-|h|)\Gamma_{\bbell}(h)
    =m+O(1).
\]
Moreover, Lemma~\ref{lemma_burkholder} and
Assumption~\ref{asm_nonli_temp_dep} imply
$\|U\|_4+\|V\|_4\lesssim\sqrt m$.
Construct $V^\dagger$ by replacing all innovations
$\eta_{t,\bm s}$ with $t\le i$ and $\bm s\in\ZZ^v$
in the definition of $V$ by an independent copy of those
innovation layers, while retaining the original innovations
at times $t>i$.
Then $V^\dagger$ has the same distribution as $V$ and is
independent of $U$.
By replacing the past innovation layers successively and
applying the triangle inequality,
\[
    \|V-V^\dagger\|_4
    \lesssim
    \sum_{j=1}^{m}\sum_{r\ge j}
    \frac{\theta_{r,\bbell,4}}{\sigma(\bbell)}
    \lesssim\sum_{j=1}^{m}j^{-\beta}
    \lesssim1.
\]
Define $x^\dagger=m^{-1}\EE_0[(V^\dagger-U)^2]$.
Independence and centering of $U$ and $V^\dagger$ give
\[
    \EE[(x^\dagger)^2]
    =\frac{
        \operatorname{Var}(U^2)
        +\operatorname{Var}\{(V^\dagger)^2\}
        +4\operatorname{Var}(U)\operatorname{Var}(V^\dagger)
    }{m^2}
    \ge4-\frac{C}{m}.
\]
Since centering is a contraction in $L^2$, H\"older's
inequality yields
\begin{align*}
    \|x_{i,b}(\bbell)-x^\dagger\|_2
    &\le
    \frac{\|(V-V^\dagger)(V+V^\dagger-2U)\|_2}{m}\\
    &\le
    \frac{\|V-V^\dagger\|_4
    \bigl(\|V\|_4+\|V^\dagger\|_4+2\|U\|_4\bigr)}{m}
    \lesssim m^{-1/2}.
\end{align*}
Consequently, for sufficiently large $m$,
\[
    \|x_{i,b}(\bbell)\|_2
    \ge\|x^\dagger\|_2
       -\|x_{i,b}(\bbell)-x^\dagger\|_2
    \ge\sqrt{4-C/m}-Cm^{-1/2}
    \ge1.
\]
Therefore, provided that $n\underline b_{\H}$ is sufficiently
large,
\[
    \inf_{b,i}\frac{1}{|\L_n|}
    \sum_{\bbell\in\L_n}\EE x_{i,b}^2(\bbell)
    \ge1,
\]
which establishes the required uniform variance lower bound.

Next, we establish the upper-moment bounds for
$2\le s\le q/2$. By the definition of $x_{i,b}(\bbell)$,
\begin{align}
    \label{eq:bddfortildexib}
    \EE|x_{i,b}(\bbell)|^s
    &=
    \frac{1}{\{nb\,\sigma^2(\bbell)\}^s}
    \EE\left|
        \EE_0\left[
            \left\{
                \sum_{t=i+1}^{i+nb}\epsilon_t(\bbell)
                -
                \sum_{t=i-nb+1}^{i}\epsilon_t(\bbell)
            \right\}^2
        \right]
    \right|^s
    \nonumber\\
    &\le
    \frac{2^s}{\{nb\,\sigma^2(\bbell)\}^s}
    \EE\left|
        \sum_{t=i+1}^{i+nb}\epsilon_t(\bbell)
        -
        \sum_{t=i-nb+1}^{i}\epsilon_t(\bbell)
    \right|^{2s},
\end{align}
where we used $\|\EE_0[X]\|_s\le2\|X\|_s$.

For any interval $I$ of length $nb$, the projection decomposition,
Minkowski's inequality and Lemma~\ref{lemma_burkholder} give
\begin{align}
 \left\|\sum_{t\in I}\frac{\epsilon_t(\bbell)}{\sigma(\bbell)}\right\|_{2s}
 &\le \frac{1}{\sigma(\bbell)}\sum_{j\ge0}
       \left\|\sum_{t\in I}\P_{t-j}\epsilon_t(\bbell)\right\|_{2s}
       \nonumber\\
 &\lesssim \frac{\sqrt{nb}}{\sigma(\bbell)}
       \sum_{j\ge0}\theta_{j,\bbell,q}\lesssim\sqrt{nb},
 \label{eq:M2}
\end{align}
where $2s\le q$ and the last inequality follows from
Assumption~\ref{asm_nonli_temp_dep}. Apply~\eqref{eq:M2} to both
windows in~\eqref{eq:bddfortildexib} with $s=q/2$. This yields
$\max_{\bbell,i,b}\|x_{i,b}(\bbell)\|_{q/2}\le C$.
Together with the variance lower bound, this verifies the conditions
of Lemma~\ref{tf:lemma-independent} with $A=1$ and $M=|\L_n|$.
The Gaussian vector in that lemma has the law of
$|\L_n|^{-1/2}\sum_{\bbell\in\L_n}\bm y(\bbell)$, proving the claim.
\end{proof}

\begin{lemma}[Gaussian comparison]\label{lemma_gs_cov} Under Assumptions~\ref{asm_finite_moment_hd}
and~\ref{asm_nonli_temp_dep}, and mutual independence of
the component noise processes
$\{\epsilon_t(\bbell)\}_{t\in\ZZ}$, $\bbell\in\L_n$,
we have
\begin{align*}
    \sup_{u\in\RR}\Big|
    \PP\Big(\max_{b,i}\frac{1}{\sqrt{|\L_n|}}
        \sum_{\bbell\in\L_n}y_{i,b}(\bbell)\le u\Big)
    -
    \PP\Big(\max_{b,i}\frac{1}{\sqrt{|\L_n|}}
        \sum_{\bbell\in\L_n}w^G_{i,b}(\bbell)\le u\Big)
    \Big|
    \lesssim \mathcal R_{\mathrm{cov}}^{0},
\end{align*}
where $\mathcal R_{\mathrm{cov}}^{0}$ is the covariance term in
Corollary~\ref{cor_GA_indep} and the constant is independent of
$n,H,|\L_n|$.
\end{lemma}

\begin{proof}[Proof of Lemma~\ref{lemma_gs_cov}]
Recall the covariance entries in~\eqref{eq_sigma_y_w}.
The Gaussian reference has common coordinate variance eight.
To apply Lemma~\ref{lemma_chen2019} to ordinary maxima, duplicate
one coordinate if $|\mathcal A_n|=1$, shift both vectors by $c\One$, and take
the threshold $u+c$. As $c\to\infty$, the lower constraints
$X_a\ge -u-2c$ disappear, leaving $\max_a X_a\le u$, and likewise
for the second vector. Since $\log(2|\mathcal A_n|)\le\log(2nH)$, it suffices to show
\begin{align}
    \max_{i,i',b,b'}|\Sigma_{i,i',b,b'}^y - \Sigma_{i,i',b,b'}^w| = O\{1/(\underline{b}_{\H}n)\}.
\end{align}

For notation simplicity, denote the normalized $\epsilon_t(\bbell)$ by
\begin{align}
    \tilde\epsilon_t(\bbell)=\epsilon_t(\bbell)/\sigma(\bbell),\quad \bbell\in\L_n.
\end{align}
W.l.o.g., assume $b'\le b$ and denote $b'=rb$, $0<r\le 1$. Let $i\in\mathcal I_b$ and $i'\in\mathcal I_{rb}$.  Define the weights
\begin{align}
    a_{t,i,b} = \One_{\{i-nb+1\le t\le i\}}
    -
    \One_{\{i+1\le t\le i+nb\}}, \quad b_{t,i',rb} = \One_{\{i'-rnb+1\le t\le i'\}}
    -
    \One_{\{i'+1\le t\le i'+rnb\}}.
\end{align}
For a fixed pair $\bbell,\bbell'\in\L_n$, by the definition in~\eqref{eq_x_hd_def}, we rewrite $x_{i,b}(\bbell)$ and $x_{i',rb}(\bbell')$ into
\begin{align}
    x_{i,b}(\bbell) = \frac{S_{i,b}^2(\bbell) - \EE[S_{i,b}^2(\bbell)]}{bn}, \quad x_{i',rb}(\bbell') = \frac{T_{i',rb}^2(\bbell') - \EE[T_{i',rb}^2(\bbell')]}{rbn},
\end{align}
where the weighted sums $S_{i,b}(\bbell)$ and $T_{i',rb}(\bbell')$ are defined as
\begin{align}
    S_{i,b}(\bbell) = \sum_{t\in\ZZ}a_{t,i,b}\epsilon_t(\bbell)/\sigma(\bbell),\quad T_{i',rb}(\bbell') = \sum_{t\in\ZZ}b_{t,i',rb}\epsilon_t(\bbell')/\sigma(\bbell').
\end{align}
Following Lemma~\ref{lemma_cov_quad_sum}, for $\bbell_1,\bbell_2,\bbell_3,\bbell_4\in\L_n$ and $h,h_1,h_2,h_3\in\ZZ$, we similarly define the second and fourth-order cumulants
\begin{align}
    \label{eq_cov_2and4order}
    \Gamma_{\bbell_1\bbell_2}(h) & = \mathrm{Cov}\big(\epsilon_0(\bbell_1)/\sigma(\bbell_1),\epsilon_h(\bbell_2)/\sigma(\bbell_2)\big),\nonumber \\
    \kappa_{\bbell_1\bbell_2\bbell_3\bbell_4}(h_1,h_2,h_3) & = \mathrm{Cum}\big(\epsilon_0(\bbell_1)/\sigma(\bbell_1),\epsilon_{h_1}(\bbell_2)/\sigma(\bbell_2),\epsilon_{h_2}(\bbell_3)/\sigma(\bbell_3),\epsilon_{h_3}(\bbell_4)/\sigma(\bbell_4)\big).
\end{align}
Following similar notation in Lemma~\ref{lemma_cov_quad_sum}, define 
\begin{align*}
    Q_{i,i',b,rb}(h_1,h_2,h_3) & =\sum_ta_{t,i,b}a_{t+h_1,i,b}b_{t+h_2,i',rb}b_{t+h_3,i',rb}, \\
    \phi_{i,i',b,rb}(h) & = \sum_ub_{u,i',rb}a_{u+h,i,b}.
\end{align*}
By Assumption~\ref{asm_finite_moment_hd} and Lemma~\ref{lemma_cov_quad_sum}, we obtain
\begin{align}
    \label{eq_cov_mid_goal}
    \mathrm{Cov}(S_{i,b}^2(\bbell),T_{i',rb}^2(\bbell')) = \sum_{h_1,h_2,h_3\in\ZZ}\kappa_{\bbell\bbell\bbell'\bbell'}(h_1,h_2,h_3)Q_{i,i',b,rb}(h_1,h_2,h_3) + 2\Big(\sum_{h\in\ZZ}\Gamma
    _{\bbell\bbell'}(h)\phi_{i,i',b,rb}(h)\Big)^2.
\end{align}
Here Lemma~\ref{lemma_cov_quad_sum} is applied with $\bbell=\bbell'$. For $\bbell\ne\bbell'$, both sides vanish since the components are independent.
Denote all the counterparts of quantities above for the i.i.d. Gaussian (i.e., replace $\epsilon_t(\bbell)/\sigma(\bbell)$ by standard Gaussian random variables) with ``$*$'' superscript. For the Gaussian counterparts,
\[
    \Gamma_{\bbell\bbell'}^*(h)
    =\One_{\{\bbell=\bbell'\}}\One_{\{h=0\}},
    \qquad
    \kappa_{\bbell\bbell\bbell'\bbell'}^*(h_1,h_2,h_3)=0
\]
for all $\bbell,\bbell'\in\L_n$ and
$h,h_1,h_2,h_3\in\ZZ$. By expression~\eqref{eq_cov_mid_goal}, we have
\begin{align}
    \Sigma_{i,i',b,b'}^y - \Sigma_{i,i',b,b'}^w & = \frac{1}{r(bn)^2|\L_n|}\sum_{\bbell,\bbell'\in\L_n}\big[\mathrm{Cov}(S_{i,b}^2(\bbell),T_{i',rb}^2(\bbell')) - \mathrm{Cov}(S_{i,b}^{*2}(\bbell),T_{i',rb}^{*2}(\bbell')) \big] \nonumber \\
    & = \frac{1}{r(bn)^2|\L_n|}\sum_{\bbell,\bbell'} \sum_{h_1,h_2,h_3}\kappa_{\bbell\bbell\bbell'\bbell'}(h_1,h_2,h_3) Q_{i,i',b,rb}(h_1,h_2,h_3) \nonumber\\
    &\quad - \frac{1}{r(bn)^2|\L_n|}\sum_{\bbell,\bbell'} \kappa^*_{\bbell\bbell\bbell'\bbell'}(0,0,0)Q_{i,i',b,rb}(0,0,0) \nonumber \\
    & \quad + \frac{2}{r(bn)^2|\L_n|}\sum_{\bbell,\bbell'} \Bigg\{\Big(\sum_{h\in\ZZ}\Gamma
    _{\bbell\bbell'}(h)\phi_{i,i',b,rb}(h)\Big)^2 - \Big(\sum_{h\in\ZZ}\Gamma^*
    _{\bbell\bbell'}(h)\phi_{i,i',b,rb}(h)\Big)^2\Bigg\} \nonumber \\
    & =: \III_1 + \III_2 + \III_3.
\end{align}
Next, we bound $|\III_1|$, $|\III_2|$, and $|\III_3|$ separately.

We bound $\III_1$ directly through the cumulants of the
weighted sums. Fix $\bbell\in\L_n$ and write
\[
    X_t=\frac{\epsilon_t(\bbell)}{\sigma(\bbell)},
    \qquad
    \delta_k=\frac{\theta_{k,\bbell,4}}{\sigma(\bbell)},
    \qquad
    \Delta=\sum_{k\ge0}\delta_k.
\]
Since $q\ge8$, Assumption~\ref{asm_nonli_temp_dep} implies,
uniformly in $n$ and $\bbell$,
\[
    \sum_{k\ge0}(k+1)\delta_k
    =\sum_{h\ge0}\sum_{k\ge h}\delta_k
    \lesssim 1+\sum_{h\ge1}h^{-\beta}
    \lesssim1.
\]

Let $\bm\eta_t=(\eta_{t,\bm s})_{\bm s\in\ZZ^v}$ denote
the innovation layer at time $t$, and define
\[
    X_t^{(k)}
    =\EE(X_t\mid\bm\eta_t,\ldots,\bm\eta_{t-k}),
    \qquad
    D_{t,k}=X_t^{(k)}-X_t^{(k-1)},
    \qquad k\ge0,
\]
where $X_t^{(-1)}=0$. The coupling definition gives
$\|D_{t,k}\|_4\le\delta_k$. Moreover, for each fixed $k$,
$D_{t,k}$ is a reverse martingale difference with respect to
$\mathcal G_{t-k}$, where
$\mathcal G_s=\sigma(\bm\eta_u:u\ge s)$.
Thus, Burkholder's inequality and the triangle inequality
yield, for every finitely supported sequence $c=(c_t)$,
\[
    \left\|\sum_t c_tD_{t,k}\right\|_4
    \lesssim\delta_k\|c\|_2,
    \qquad
    \left\|\sum_t c_tX_t^{(k)}\right\|_4
    \lesssim\Delta\|c\|_2.
\]

Suppress the window indices in the weights and write
$a_t=a_{t,i,b}$ and $b_t=b_{t,i',b'}$. Define
\[
    S_k=\sum_ta_tX_t^{(k)},
    \qquad
    T_k=\sum_tb_tX_t^{(k)},
    \qquad
    K_k=\mathrm{Cum}(S_k,S_k,T_k,T_k),
\]
with $K_{-1}=0$. By multilinearity, $K_k-K_{k-1}$ is a
sum of four cumulants, each containing one increment
$S_k-S_{k-1}$ or $T_k-T_{k-1}$.

Partition $\ZZ$ into consecutive blocks $I_{j,k}$ of
length $k+1$, and set
\[
    A_{j,k}
    =\left(\sum_{t\in I_{j,k}}a_t^2\right)^{1/2},
    \qquad
    B_{j,k}
    =\left(\sum_{t\in I_{j,k}}b_t^2\right)^{1/2}.
\]
Each block sum formed from $X_t^{(k)}$, $X_t^{(k-1)}$,
or $D_{t,k}$ depends only on innovations in that block
and the preceding block. A cumulant of four such block
sums therefore vanishes unless their block indices form
a connected group; in particular, their largest and
smallest indices differ by at most three.
The preceding moment bounds and H\"older's inequality
consequently give
\begin{align*}
    |K_k-K_{k-1}|
    &\lesssim
    \Delta^3\delta_k
    \sum_{\substack{j_1,j_2,j_3,j_4\in\ZZ\\
        \max_\nu j_\nu-\min_\nu j_\nu\le3}}
    A_{j_1,k}A_{j_2,k}B_{j_3,k}B_{j_4,k}\\
    &\lesssim
    \Delta^3(k+1)\delta_k
    \min\left\{\sum_ta_t^2,\sum_tb_t^2\right\}.
\end{align*}
For the last inequality, use $A_{j,k},B_{j,k}\le\sqrt{k+1}$,
bound the two $A$ factors by $k+1$, and apply
Cauchy--Schwarz to the remaining products of $B$ factors;
interchanging $A$ and $B$ gives the other bound.

Since $X_t^{(k)}\to X_t$ in $L^4$, telescoping over $k$
yields
\begin{align*}
    &\left|\mathrm{Cum}\bigl(
        S_{i,b}(\bbell),S_{i,b}(\bbell),
        T_{i',b'}(\bbell),T_{i',b'}(\bbell)
    \bigr)\right|\\
    &\qquad\le\sum_{k\ge0}|K_k-K_{k-1}|\\
    &\qquad\lesssim
    \Delta^3\left\{\sum_{k\ge0}(k+1)\delta_k\right\}
    \min\left\{\sum_ta_t^2,\sum_tb_t^2\right\}.
\end{align*}
Writing $m=nb$ and $m'=nb'$, and taking $m'\le m$,
we have $\sum_ta_t^2=2m$ and $\sum_tb_t^2=2m'$.
The last display is therefore bounded by $Cm'$,
uniformly in the component and window indices.
By cross-sectional independence,
\begin{align*}
    |\III_1|
    &\le
    \frac{1}{mm'|\L_n|}
    \sum_{\bbell\in\L_n}
    \left|\mathrm{Cum}\bigl(
        S_{i,b}(\bbell),S_{i,b}(\bbell),
        T_{i',b'}(\bbell),T_{i',b'}(\bbell)
    \bigr)\right|\\
    &\lesssim \frac1m
    \le \frac{1}{n\underline{b}_{\H}}.
\end{align*}

For part $\III_2$, since all fourth-order cumulants of jointly Gaussian
random variables vanish, $\III_2=0$.

For part $\III_3$, cross-sectional independence gives
$\Gamma_{\bbell\bbell'}(h)=0$ when $\bbell\ne\bbell'$.
For each $\bbell\in\L_n$, standardization by the
long-run variance yields
\[
    \sum_{h\in\ZZ}\Gamma_{\bbell\bbell}(h)=1,
    \qquad
    \Gamma_{\bbell\bbell}^*(h)=\One_{\{h=0\}}.
\]
For brevity, write
$\phi(h)=\phi_{i,i',b,rb}(h)$.
Then
\[
    \sum_{h\in\ZZ}\Gamma_{\bbell\bbell}(h)\phi(h)
    -\phi(0)
    =
    \sum_{h\in\ZZ}\Gamma_{\bbell\bbell}(h)
    \{\phi(h)-\phi(0)\}.
\]
The weights satisfy
\[
    |\phi(h)|\le2rbn,
    \qquad
    |\phi(h)-\phi(0)|\le4|h|.
\]
Indeed,
\[
    |\phi(h+1)-\phi(h)|
    \le
    \sum_{t\in\ZZ}|a_{t+1,i,b}-a_{t,i,b}|
    =4.
\]
Consequently,
\begin{align*}
    &\left|
        \left\{
            \sum_{h\in\ZZ}\Gamma_{\bbell\bbell}(h)\phi(h)
        \right\}^2
        -\phi(0)^2
    \right|\\
    &\quad\le
    \left\{
        \sum_{h\in\ZZ}
        |\Gamma_{\bbell\bbell}(h)|\,|\phi(h)|
        +|\phi(0)|
    \right\}
    \sum_{h\in\ZZ}
        |\Gamma_{\bbell\bbell}(h)|\,|\phi(h)-\phi(0)|\\
    &\quad\le
    8rbn
    \left\{
        \sum_{h\in\ZZ}|\Gamma_{\bbell\bbell}(h)|+1
    \right\}
    \sum_{h\in\ZZ}|h|\,|\Gamma_{\bbell\bbell}(h)|.
\end{align*}
As established in the proof of Lemma~\ref{lemma_GA0},
Assumption~\ref{asm_nonli_temp_dep} implies
\[
    \max_{\bbell\in\L_n}
    \sum_{h\in\ZZ}(1+|h|)
    |\Gamma_{\bbell\bbell}(h)|
    \lesssim1.
\]
Therefore,
\begin{align*}
    |\III_3|
    &\le
    \frac{16}{bn|\L_n|}
    \sum_{\bbell\in\L_n}
    \left\{
        \sum_{h\in\ZZ}|\Gamma_{\bbell\bbell}(h)|+1
    \right\}
    \sum_{h\in\ZZ}|h|\,|\Gamma_{\bbell\bbell}(h)|\\
    &\lesssim
    \frac{1}{bn}
    \le
    \frac{1}{n\underline b_{\H}}.
\end{align*}
Combining this bound with the bound for $\III_1$
and the identity $\III_2=0$ yields the required
uniform covariance bound and completes the proof.
\end{proof}

\begin{lemma}[Covariance of quadratic weighted sums]\label{lemma_cov_quad_sum}
Let $(U_t)_{t\in\ZZ}$ be a stationary process in $\RR$ with $\EE[U_t]=0$ and finite $q$-th moment for some $q>4$. For finite real sequences $(a_t)$ and $(b_t)$, define the sums
\begin{align*}
    S=\sum_t a_tU_t, \quad T=\sum_tb_tU_t.
\end{align*}
For $h,h_1,h_2,h_3\in\ZZ$, denote the covariance and the fourth-order cumulants respectively by
\begin{align*}
    \Gamma(h) & = \mathrm{Cov}(U_0,U_h)=\EE[U_0U_h], \\
    \kappa(h_1,h_2,h_3) & = \mathrm{Cum}(U_0,U_{h_1},U_{h_2},U_{h_3}) \\
    & =  \EE[U_0U_{h_1}U_{h_2}U_{h_3}] - \EE[U_0U_{h_1}]\EE[U_{h_2}U_{h_3}] - \EE[U_0U_{h_2}]\EE[U_{h_1}U_{h_3}] - \EE[U_0U_{h_3}]\EE[U_{h_1}U_{h_2}].
\end{align*}
Let $\phi(h) = \sum_ta_tb_{t-h} = \sum_u b_ua_{u+h}$ and $Q(h_1,h_2,h_3)=\sum_ta_ta_{t+h_1}b_{t+h_2}b_{t+h_3}$. Then,
\begin{align}
    \mathrm{Cov}(S^2,T^2) = \sum_{h_1,h_2,h_3\in\ZZ}\kappa(h_1,h_2,h_3)Q(h_1,h_2,h_3) + 2\Big(\sum_{h\in\ZZ}\Gamma(h)\phi(h)\Big)^2.
\end{align}
\end{lemma}

\begin{proof}[Proof of Lemma~\ref{lemma_cov_quad_sum}]
First note that $S^2 = \sum_{t,s}a_ta_sU_tU_s$ and $T^2 = \sum_{u,v}b_ub_vU_uU_v$, which leads to
\begin{align}
    \label{eq_cov_quad_goal}
    \mathrm{Cov}(S^2,T^2)=\sum_{t,s,u,v}a_ta_sb_ub_v\mathrm{Cov}(U_tU_s,U_uU_v).
\end{align}
For centered random variables $A,B,C,D$, we have
\begin{align*}
    \mathrm{Cum}(A,B,C,D)=\EE[ABCD] - \EE[AB]\EE[CD] - \EE[AC]\EE[BD] - \EE[AD]\EE[BC].
\end{align*}
Hence, $\mathrm{Cov}(AB,CD)=\mathrm{Cum}(A,B,C,D) + \EE[AC]\EE[BD] + \EE[AD]\EE[BC]$. Applying this to~\eqref{eq_cov_quad_goal} gives
\begin{align*}
    \mathrm{Cov}(S^2,T^2) & = \sum_{t,s,u,v}a_ta_sb_ub_v \mathrm{Cum}(U_t,U_s,U_u,U_v) \\
    &\quad + \sum_{t,s,u,v}a_ta_sb_ub_v\Gamma(t-u)\Gamma(s-v)
       + \sum_{t,s,u,v}a_ta_sb_ub_v\Gamma(t-v)\Gamma(s-u) \\
    & = \sum_{t,s,u,v}a_ta_sb_ub_v \mathrm{Cum}(U_t,U_s,U_u,U_v) + 2\Big(\sum_{h\in\ZZ}\Gamma(h)\phi(h)\Big)^2 
\end{align*}
Since $(U_t)_{t\in\ZZ}$ is a stationary process, $\mathrm{Cum}(U_t,U_s,U_u,U_v) = \kappa(h_1,h_2,h_3)$ with $h_1=s-t$, $h_2=u-t$, $h_3=v-t$. As a direct consequence,
\begin{align*}
    \mathrm{Cov}(S^2,T^2) & = \sum_{h_1,h_2,h_3}\kappa(h_1,h_2,h_3)Q(h_1,h_2,h_3) + 2\Big(\sum_{h\in\ZZ}\Gamma(h)\phi(h)\Big)^2.
\end{align*}
This completes the proof.
\end{proof}

\subsection{Proof of Theorem~\ref{thm_GA_hd}}
\label{app:GA-terms}

\noindent\textbf{Proof strategy.}
Under the null hypothesis, each window statistic is a normalized sum of
centered squared MOSUM gaps over the spatial locations. We approximate
the distribution of the maximum of these sums using independent spatial
blocks. The key observation is that the covariance of any two window
statistics is, to leading order, $\chi_n$ times their covariance under
i.i.d.\ standard Gaussian noise. Thus the same factor $\sqrt{\chi_n}$
applies to the entire scan.

In Steps~1--2 we truncate the noise in space and form sums over
separated blocks. We approximate the sum of these independent block
vectors by a Gaussian vector. In Step~3 we restore
the covariance of the full sum and compare it with the leading
covariance. Step~4 combines these comparisons with Gaussian
anti-concentration to give a bound for any fixed choice of blocks.
In Step~5 we choose the blocks and use Lemma~\ref{tf:lemma-spatial-maxima}
to control the maximum over windows directly. This refinement gives
the dependence on $M_\xi$ in~\eqref{tf:dimension-bound}.

\medskip\noindent\textbf{Notation.}
We work under $\mathscr H_0$ and write $p=|\L_n|$ and
$X_t(\bbell)=\epsilon_t(\bbell)/\sigma(\bbell)$. The scan is indexed by
\begin{equation}
 \mathcal A_n=\{(i,b):b\in\H,\ i\in\mathcal I_b\},
 \qquad |\mathcal A_n|\le nH.
 \label{tf:indices}
\end{equation}
For $a=(i,b)\in\mathcal A_n$, define
\begin{equation}
 w_a(t)=\frac{\mathbf1_{\{i+1\le t\le i+nb\}}
                  -\mathbf1_{\{i-nb+1\le t\le i\}}}{\sqrt{2nb}},
 \qquad D_a(\bbell)=\sum_t w_a(t)X_t(\bbell).
 \label{tf:weights}
\end{equation}
Thus $\sum_t w_a(t)^2=1$. Set
\begin{equation}
 Q_a(\bbell)=D_a(\bbell)^2-\EE D_a(\bbell)^2,
 \qquad S_a=p^{-1/2}\sum_{\bbell\in\L_n}Q_a(\bbell),
 \qquad K(a,a')=\sum_t w_a(t)w_{a'}(t).
 \label{tf:statistic}
\end{equation}
By the definitions of $V_{i,b}$ and $c_b$ in Section~\ref{subsec_hd_model},
$Q_a(\bbell)=V_{i,b}(\bbell)/\sigma^2(\bbell)-c_b(\bbell)$ under the null.
Consequently $S_a=T_{i,b}$ and $T(\H)=\max_{a\in\mathcal A_n}S_a$.
The inner product $K(a,a')$ is the covariance of the two weighted gaps under
i.i.d.\ standard Gaussian noise. For the original series, write
\begin{equation}
 \Gamma_{\bbell\bbell'}(h)=\Cov\{X_0(\bbell),X_h(\bbell')\},
 \qquad R_{\bbell\bbell'}=\sum_{h\in\ZZ}\Gamma_{\bbell\bbell'}(h).
 \label{tf:A}
\end{equation}
For real random variables $U,V$, write
$d_K(U,V)=\sup_u|\PP(U\le u)-\PP(V\le u)|$.
All constants are uniform in $n,p,H$ and the window indices.

\medskip\noindent\textbf{Spatial truncation and blocking.}
For an integer $r\ge0$, define
\begin{equation}
 X_t^{(r)}(\bbell)=
 \EE\left[X_t(\bbell)\,\middle|
 \sigma\{\eta_{u,z}:u\le t,\ |z-\bbell|_2\le r/2\}\right].
 \label{tf:truncation}
\end{equation}
Define $D_a^{(r)}$, $Q_a^{(r)}$, and $S_a^{(r)}$ by the same formulas with
$X$ replaced by $X^{(r)}$, centering each square by its own expectation.
We retain nonempty, disjoint blocks $B_1,\ldots,B_N\subseteq\L_n$ satisfying
\begin{equation}
 \mathcal N_r(B_j)\cap\mathcal N_r(B_k)=\emptyset\quad(j\ne k),
 \qquad
 \max_{1\le j\le N}|B_j|\le C_B|\L_n|/N,
 \label{tf:geometry}
\end{equation}
where $\mathcal N_r(B)=\bigcup_{\bbell\in B}\{z\in\ZZ^v:|z-\bbell|_2\le r/2\}$
and $C_B$ is a fixed constant. We call $(r,B_1,\ldots,B_N)$ a
\emph{spatial blocking construction} and write
$E_n=\L_n\setminus\bigcup_{j=1}^NB_j$.
The first condition in~\eqref{tf:geometry} holds whenever distinct
blocks are more than $r$ apart. Since the truncated variables in $B_j$
depend only on innovation columns in $\mathcal N_r(B_j)$, the retained
block sums are mutually independent.

Truncation can change the noise at each location, and blocking discards
the locations in $E_n$. To bound the combined effect, define
\begin{align}
 h_n&=\bar\kappa(r)+\sqrt{|E_n|/|\L_n|},
 \label{tf:block-parameters}\\
 \bar\kappa(r)&=
 \begin{cases}
 0,&\text{if } d_q(k,u)=0 \text{ for all } k\ge0 \text{ and } |u|_2>r/2,\\
 (1\vee r)^{v/2-\xi},&\text{otherwise}.
 \end{cases}
 \label{tf:kappa}
\end{align}
We say that \emph{spatial truncation is exact at radius $r$} when
$\bar\kappa(r)=0$.\par
\medskip\noindent\textbf{Moment bounds and spatial approximation.}
Lemmas~\ref{tf:lemma-inputs}--\ref{tf:lemma-quadratic} control the
truncation error first for a single MOSUM gap and then for a sum of
centered squared gaps. For a normalized spatial sum, the resulting
$L^{q/2}$ bound is $C\bar\kappa(r)$. Including the discarded locations
gives the bound $Ch_n$ in Lemma~\ref{tf:lemma-blocking}.

The temporal replacement coefficient of $X_k(\bbell)$ is
$\theta_{k,\bbell,q}/\sigma(\bbell)$, with $\theta$ as in
Section~\ref{subsec_hd_dependent}. The cell replacement coefficient is
bounded by~\eqref{tf:primitive-coefficient}.
Assumptions~\ref{asm_finite_moment_hd} and~\ref{asm_nonli_temp_dep} imply
$\sup_{n,\bbell}\|X_0(\bbell)\|_q\le C$ by
Lemma~\ref{tf:lemma-temporal}. No additional uniform-moment assumption
is needed.

\begin{lemma}[Conditional localization for independent inputs]
\label{tf:lemma-inputs}
Let $W\in L^u$, $2\le u<\infty$, be a function of a countable family of
independent inputs $(\zeta_j)_{j\in I}$. Let $W^{[j]}$ replace only input
$j$ by a copy with the same marginal distribution, independent of the
original family. For any set $J\subseteq I$ of retained indices,
\begin{equation}
 \|W-\mathbb E(W\mid\zeta_j,j\in J)\|_u
 \le C_u\left\{\sum_{j\notin J}\|W-W^{[j]}\|_u^2\right\}^{1/2}
 \le C_u\sum_{j\notin J}\|W-W^{[j]}\|_u.
 \label{tf:input-localization}
\end{equation}
\end{lemma}
\begin{proof}
Work on a product extension carrying copies $(\zeta_j')_{j\in I}$
independent of the entire original family. Write
$W=f((\zeta_j)_{j\in I})$, and use the same map $f$ to define $W^{[j]}$.
The copies are used for coupling only; they are not included in the
filtration constructed below.

Enumerate $I\setminus J=\{j_1,j_2,\ldots\}$ without repetitions. If the
complement is finite, stop the enumeration after its last element; if it
is empty, the assertion is immediate. Define the increasing filtration
\begin{equation}
 \mathcal G_0=\sigma(\zeta_j:j\in J),\qquad
 \mathcal G_k=\mathcal G_0\vee
             \sigma(\zeta_{j_1},\ldots,\zeta_{j_k}),\quad k\ge1.
 \label{tf:localization-filtration}
\end{equation}
Thus every retained input is already known at stage zero, even when
$J$ is infinite. Only the inputs outside $J$ are revealed successively.
Let
\begin{align}
 M_k&=\mathbb E(W\mid\mathcal G_k)-\mathbb E(W\mid\mathcal G_0),
 \qquad M_0=0,\nonumber\\
 \Delta_k&=M_k-M_{k-1}
 =\mathbb E(W\mid\mathcal G_k)-\mathbb E(W\mid\mathcal G_{k-1}).
 \label{tf:localization-differences}
\end{align}
Each $\Delta_k$ is $\mathcal G_k$-measurable and belongs to $L^u$.
The tower property verifies the martingale-difference condition:
\[
 \mathbb E(\Delta_k\mid\mathcal G_{k-1})
 =\mathbb E(W\mid\mathcal G_{k-1})
  -\mathbb E(W\mid\mathcal G_{k-1})=0.
\]
Consequently $(M_k,\mathcal G_k)$ is a martingale starting at zero.

The key replacement identity is
\begin{equation}
 \mathbb E(W^{[j_k]}\mid\mathcal G_k)
 =\mathbb E(W\mid\mathcal G_{k-1}).
 \label{tf:replacement-identity}
\end{equation}
Indeed, $W^{[j_k]}$ is a function of the other original inputs and the
copy $\zeta_{j_k}'$, so the original input $\zeta_{j_k}$ is independent
of the pair $(W^{[j_k]},\mathcal G_{k-1})$. Adding this input to the
conditioning sigma-field therefore changes nothing:
\[
 \mathbb E(W^{[j_k]}\mid\mathcal G_k)
 =\mathbb E(W^{[j_k]}\mid\mathcal G_{k-1}).
\]
Moreover, $\mathcal G_{k-1}$ contains neither $\zeta_{j_k}$ nor its copy.
Given the already revealed inputs, replacing $\zeta_{j_k}$ by an
independent input with the same distribution preserves the conditional
law of $W$. Hence
$\mathbb E(W^{[j_k]}\mid\mathcal G_{k-1})
=\mathbb E(W\mid\mathcal G_{k-1})$, proving
\eqref{tf:replacement-identity}. It follows that
\begin{equation}
 \Delta_k=\mathbb E(W-W^{[j_k]}\mid\mathcal G_k),\qquad
 \|\Delta_k\|_u\le\|W-W^{[j_k]}\|_u,
 \label{tf:replacement-projection-bound}
\end{equation}
where the norm bound is conditional Jensen's inequality.

For each finite $N$, apply Burkholder's square-function inequality to
the martingale $(M_k)_{k=0}^N$:
\begin{equation}
 \left\|\sum_{k=1}^N\Delta_k\right\|_u
 \le C_u\left\|\left(\sum_{k=1}^N|\Delta_k|^2\right)^{1/2}\right\|_u.
 \label{tf:localization-burkholder}
\end{equation}
Since $u/2\ge1$, Minkowski's inequality in $L^{u/2}$ gives
\begin{align*}
 \left\|\left(\sum_{k=1}^N|\Delta_k|^2\right)^{1/2}\right\|_u^2
 &=\left\|\sum_{k=1}^N|\Delta_k|^2\right\|_{u/2}\\
 &\le\sum_{k=1}^N\||\Delta_k|^2\|_{u/2}
 =\sum_{k=1}^N\|\Delta_k\|_u^2.
\end{align*}
Combining this with \eqref{tf:replacement-projection-bound} and
\eqref{tf:localization-burkholder}, we obtain
\begin{equation}
 \|\mathbb E(W\mid\mathcal G_N)-\mathbb E(W\mid\mathcal G_0)\|_u
 \le C_u\left\{\sum_{k=1}^N\|W-W^{[j_k]}\|_u^2\right\}^{1/2}.
 \label{tf:localization-finite-bound}
\end{equation}

For an infinite complement,
$\mathcal G_\infty=\sigma(\bigcup_{N\ge0}\mathcal G_N)
=\sigma(\zeta_j:j\in I)$, with respect to which $W$ is measurable.
Conditional martingale convergence therefore gives
$\mathbb E(W\mid\mathcal G_N)\to W$ in $L^u$.
Letting $N\to\infty$ in \eqref{tf:localization-finite-bound} proves the
first bound in \eqref{tf:input-localization}; if the series on the right
diverges, the claimed inequality is trivially true. For a finite
complement, the last sigma-field already contains all original inputs,
so the same conclusion follows without a limit. The second bound follows
from the inequality between the $\ell^2$ and $\ell^1$ norms.
This construction uses only independence of the input family; no
stationarity or independence of the increments $\Delta_k$ is required.
For the related projection argument in physical-dependence moment bounds,
see the proof of Proposition~1 of \textcite{el_machkouri_central_2013}.
\end{proof}

\begin{lemma}[Weighted temporal sums and approximation]
\label{tf:lemma-temporal}
Let $Y_t$ be a centered stationary causal process driven by i.i.d.
time-indexed inputs, and let $\theta_j(Y)$ be its $L^u$ time-zero
replacement coefficient, where $u\ge2$. For finitely supported weights,
\begin{equation}
 \left\|\sum_t a_tY_t\right\|_u
 \le C_u\left(\sum_t a_t^2\right)^{1/2}
                    \sum_{j\ge0}\theta_j(Y).
 \label{tf:temporal-weight-bound}
\end{equation}
In particular, suppose $\|Y_0\|_u\le C\varepsilon$, $0<\varepsilon\le1$,
and $\theta_j(Y)\le C\theta_j$, where
$\sum_{j\ge h}\theta_j\le C(1\vee h)^{-\beta}$. Then
\begin{equation}
 \sum_{j\ge0}\theta_j(Y)\le C\varepsilon^{\beta/(\beta+1)},
 \qquad
 \left\|\sum_t a_tY_t\right\|_u
 \le C\|a\|_2\varepsilon^{\beta/(\beta+1)}.
 \label{tf:temporal-interpolation}
\end{equation}
\end{lemma}
\begin{proof}
For the natural temporal filtration let
$\mathcal P_kY_t=\mathbb E(Y_t\mid\mathcal F_k)
-\mathbb E(Y_t\mid\mathcal F_{k-1})$.
The causal representation and the trivial remote-past tail imply
$Y_t=\sum_{j\ge0}\mathcal P_{t-j}Y_t$ in $L^u$.
Coupling gives $\|\mathcal P_{t-j}Y_t\|_u\le\theta_j(Y)$.
For fixed $j$, the variables $a_t\mathcal P_{t-j}Y_t$ form a sequence
of martingale differences as $t$ increases. Apply Burkholder's inequality
and sum over $j$ to obtain \eqref{tf:temporal-weight-bound}.

For the second assertion, $\theta_j(Y)\le2\|Y_0\|_u\le C\varepsilon$.
For any integer $J\ge1$,
\[
 \sum_{j\ge0}\theta_j(Y)
 \le C\{J\varepsilon+J^{-\beta}\}.
\]
Take $J=\lceil\varepsilon^{-1/(\beta+1)}\rceil$, then use
\eqref{tf:temporal-weight-bound}.
\end{proof}

\begin{lemma}[Spatial approximation of a normalized MOSUM gap]
\label{tf:lemma-spatial-gap}
Under Assumptions~\ref{asm_finite_moment_hd}, \ref{asm_nonli_temp_dep}, and~\ref{asm_nonli_sec_dep}, uniformly in integers $r\ge0$, $t$,
$\bbell$, and the window coordinate $a$,
\begin{align}
 \|X_t(\bbell)-X_t^{(r)}(\bbell)\|_q
 &\le C (1\vee r)^{-\xi},\label{tf:noise-localization}\\
 \|D_a(\bbell)\|_q+\|D_a^{(r)}(\bbell)\|_q
 &\le C,\label{tf:gap-moment}\\
 \|D_a(\bbell)-D_a^{(r)}(\bbell)\|_q
 +\|Q_a(\bbell)-Q_a^{(r)}(\bbell)\|_{q/2}
 &\le C (1\vee r)^{-\xi},\label{tf:gap-localization}
\end{align}
If spatial truncation is exact at radius $r$, then
$X_t^{(r)}(\bbell)=X_t(\bbell)$, $D_a^{(r)}(\bbell)=D_a(\bbell)$, and
$Q_a^{(r)}(\bbell)=Q_a(\bbell)$ almost surely.
In particular, the normalized-gap bound preserves the spatial exponent
$\xi$ and does not lose a factor $\beta/(\beta+1)$.
The bounds for $D_a$ and $Q_a$ use only $\sum_tw_a(t)^2=1$. Hence, they hold
with $w_a$ replaced by any finitely supported weight sequence with unit
$\ell^2$ norm.
\end{lemma}
\begin{proof}
For $X_t(\bbell)$, retain the innovations with $|z-\bbell|_2\le r/2$ in
Lemma~\ref{tf:lemma-inputs}. By time stationarity, the replacement
coefficient of $\eta_{t-k,z}$ is at most $d_q(k,\bbell-z)$. Therefore
\[
 \|X_t(\bbell)-X_t^{(r)}(\bbell)\|_q
 \le C\left\{\sum_{k\ge0}\sum_{|u|_2>r/2}d_q(k,u)^2\right\}^{1/2}
 \le C\sum_{k\ge0}
       \left\{\sum_{|u|_2>r/2}d_q(k,u)^2\right\}^{1/2}
 \le C(1\vee r)^{-\xi}.
\]
For $r=0$, the non-retained cells have displacements $|u|_2\ge1$, and
\eqref{tf:spatial-condition} with $m=1$ gives the bound $C$.
This proves \eqref{tf:noise-localization}. If spatial truncation is
exact at radius $r$, every non-retained replacement coefficient is zero,
so Lemma~\ref{tf:lemma-inputs} gives $X_t^{(r)}(\bbell)=X_t(\bbell)$ almost
surely; the identities for $D_a^{(r)}$ and $Q_a^{(r)}$ follow.

For the weighted gap, retain the complete innovation columns
\[
 \mathcal C_{\bbell,r}
 =\sigma\{\eta_{\tau,z}:\tau\in\mathbb Z,\ |z-\bbell|_2\le r/2\}.
\]
Causality and independence of future innovations imply
$D_a^{(r)}(\bbell)=\mathbb E\{D_a(\bbell)\mid\mathcal C_{\bbell,r}\}$.
Replacing a single innovation $\eta_{\tau,z}$ changes the gap by at
most $\sum_{k\ge0}|w_a(\tau+k)|d_q(k,\bbell-z)$ in $L^q$.
Apply Lemma~\ref{tf:lemma-inputs}, then Minkowski's inequality in the
sequence space indexed by $(\tau,z)$:
\begin{align*}
 \|D_a(\bbell)-D_a^{(r)}(\bbell)\|_q
 &\le C\left\{\sum_{\tau\in\mathbb Z}\sum_{|z-\bbell|_2>r/2}
       \left[\sum_{k\ge0}|w_a(\tau+k)|d_q(k,\bbell-z)\right]^2
       \right\}^{1/2}\\*
 &\le C\sum_{k\ge0}
       \left\{\sum_\tau |w_a(\tau+k)|^2
                      \sum_{|u|_2>r/2}d_q(k,u)^2\right\}^{1/2}\\*
 &=C\|w_a\|_2\sum_{k\ge0}
           \left\{\sum_{|u|_2>r/2}d_q(k,u)^2\right\}^{1/2}
 \le C(1\vee r)^{-\xi}.
\end{align*}
Here $\|w_a\|_2=1$; the spatial assumption justifies the infinite sum.
Taking no retained columns gives the same bound for $\|D_a(\bbell)\|_q$
with the spatial sum over all $u$, hence $\|D_a(\bbell)\|_q\le C$.
Conditional contraction gives $\|D_a^{(r)}(\bbell)\|_q\le C$.
This proves \eqref{tf:gap-moment}.

Centering and H\"older's inequality now yield
\[
 \|Q_a(\bbell)-Q_a^{(r)}(\bbell)\|_{q/2}
 \le2\|D_a(\bbell)-D_a^{(r)}(\bbell)\|_q
        \{\|D_a(\bbell)\|_q+\|D_a^{(r)}(\bbell)\|_q\}
 \le C(1\vee r)^{-\xi},
\]
proving \eqref{tf:gap-localization} without temporal interpolation.

We also need that spatial truncation does not increase temporal
row-replacement coefficients. On the common coupling space, let
$\H_{\bbell,r}=\mathcal C_{\bbell,r}\vee
\sigma\{\eta'_{0,z}:|z-\bbell|_2\le r/2\}$.
Conditional integration of the unretained innovations gives
\[
 X_k^{(r)}(\bbell)-(X_k^{(r)})^{\{0\}}(\bbell)
 =\mathbb E\{X_k(\bbell)-X_k^{\{0\}}(\bbell)\mid\H_{\bbell,r}\}.
\]
Conditional contraction bounds this difference by $\frac{\theta_{k,\bbell,q}}{\sigma(\bbell)}$
in $L^q$. The same argument works for individual-cell replacements.
\end{proof}

\begin{lemma}[Derived quadratic-field moments and truncation]
\label{tf:lemma-quadratic}
Under Assumptions~\ref{asm_finite_moment_hd}, \ref{asm_nonli_temp_dep}, and~\ref{asm_nonli_sec_dep},
uniformly in integers $r\ge0$, $a$, and finite $A\subseteq\L_n$,
\begin{align}
 \left\|\sum_{\bbell\in A}Q_a^{(r)}(\bbell)\right\|_{q/2}
 +\left\|\sum_{\bbell\in A}Q_a(\bbell)\right\|_{q/2}
 &\le C|A|^{1/2},\label{tf:moment-assumption}\\
 \left\|\sum_{\bbell\in A}\{Q_a(\bbell)-Q_a^{(r)}(\bbell)\}\right\|_{q/2}
 &\le C|A|^{1/2}\bar\kappa(r).\label{tf:truncation-assumption}
\end{align}
Both bounds also hold with $w_a$ replaced by any finitely supported weight
sequence with unit $\ell^2$ norm.
\end{lemma}
\begin{proof}
The assertion is immediate if $A$ is empty. Otherwise, first consider
centered variables $W_{\bbell}\in L^{q/2}$ measurable with respect to the local-column sigma-fields
\[
 \mathcal C_{\bbell}(R)
 =\sigma\{\eta_{t,z}:t\in\mathbb Z,\ |z-\bbell|_2\le R\}.
\]
Choose $L_R=\lfloor2R\rfloor+1>2R$. For each residue vector
$b\in\{0,\ldots,L_R-1\}^v$, put
\[
 A_b=\{\bbell\in A:\bbell_i\equiv b_i\pmod{L_R},\ i=1,\ldots,v\}.
\]
These classes partition $A$. Two distinct sites in the same class differ
by at least $L_R$ in one coordinate, and hence have Euclidean distance
at least $L_R>2R$. Their radius-$R$ neighborhoods are disjoint. Since the
underlying innovations are independent, the sigma-fields
$\mathcal C_{\bbell}(R)$ within each fixed class are mutually independent.

To specify the moment argument, enumerate a nonempty class as
$A_b=\{\bbell_{b,1},\ldots,\bbell_{b,|A_b|}\}$, and define
\[
 \H_{b,0}=\{\varnothing,\Omega\},\qquad
 \H_{b,h}=\bigvee_{i=1}^{h}\mathcal C_{\bbell_{b,i}}(R),
 \quad 1\le h\le |A_b|.
\]
The variable $W_{\bbell_{b,h}}$ is $\H_{b,h}$-measurable and
independent of $\H_{b,h-1}$. By centering,
\[
 \mathbb E(W_{\bbell_{b,h}}\mid\H_{b,h-1})
 =\mathbb EW_{\bbell_{b,h}}=0.
\]
Thus these variables form a martingale-difference sequence within the
class. Burkholder's inequality and Minkowski's inequality in $L^{q/4}$
give
\[
 \left\|\sum_{\bbell\in A_b}W_{\bbell}\right\|_{q/2}
 \le C_q\left\{\sum_{\bbell\in A_b}\|W_{\bbell}\|_{q/2}^2\right\}^{1/2}
 \le C_q |A_b|^{1/2}\sup_{\bbell\in A}\|W_{\bbell}\|_{q/2}.
\]
We combine the classes by the triangle inequality, followed by
Cauchy--Schwarz for the deterministic numbers $|A_b|^{1/2}$:
\begin{align*}
 \left\|\sum_{\bbell\in A}W_{\bbell}\right\|_{q/2}
 &\le C_q\sup_{\bbell\in A}\|W_{\bbell}\|_{q/2}\sum_b |A_b|^{1/2}\\*
 &\le C_q L_R^{v/2}|A|^{1/2}\sup_{\bbell\in A}\|W_{\bbell}\|_{q/2}.
\end{align*}
There are exactly $L_R^v$ possible residue classes, including empty ones,
and $L_R\le2(1+R)$. Consequently, with a constant also depending on the
fixed dimension $v$,
\begin{equation}
 \left\|\sum_{\bbell\in A}W_{\bbell}\right\|_{q/2}
 \le C_q(1+R)^{v/2}|A|^{1/2}\sup_{\bbell\in A}\|W_{\bbell}\|_{q/2}.
 \label{tf:coloring-bound}
\end{equation}

Now fix $r\ge1$ and a window coordinate $a$. Define
\[
 r_j=2^jr,\qquad
 V_{j,\bbell}=Q_a^{(r_{j+1})}(\bbell)-Q_a^{(r_j)}(\bbell),
 \quad j\ge0.
\]
Each $Q_a^{(\rho)}(\bbell)$ is centered by its own expectation and depends
only on innovation columns within distance $\rho/2$ of $\bbell$.
Therefore $\mathbb EV_{j,\bbell}=0$, and $V_{j,\bbell}$ is measurable with
respect to $\mathcal C_{\bbell}(r_j)$, because $r_{j+1}/2=r_j$.
Furthermore, Lemma~\ref{tf:lemma-spatial-gap} gives
\begin{align*}
 \|V_{j,\bbell}\|_{q/2}
 &\le\|Q_a^{(r_{j+1})}(\bbell)-Q_a(\bbell)\|_{q/2}
      +\|Q_a(\bbell)-Q_a^{(r_j)}(\bbell)\|_{q/2}\\
 &\le C(r_{j+1}^{-\xi}+r_j^{-\xi})
 \le C r_j^{-\xi}.
\end{align*}
Apply \eqref{tf:coloring-bound} at this fixed scale with
$W_{\bbell}=V_{j,\bbell}$ and $R=r_j$, using this moment bound.
Since $r_j\ge1$, this yields
\begin{align*}
 \left\|\sum_{\bbell\in A}V_{j,\bbell}\right\|_{q/2}
 &\le C|A|^{1/2}r_j^{-\xi}(1+r_j)^{v/2}\\
 &\le C|A|^{1/2}r_j^{-(\xi-v/2)}
 = C|A|^{1/2}r^{v/2-\xi}2^{j(v/2-\xi)}.
\end{align*}
This is the source of the loss of $v/2$ in the exponent.

For every integer $J\ge1$, the finite telescoping identity is
\[
 \sum_{\bbell\in A}\{Q_a^{(2^Jr)}(\bbell)-Q_a^{(r)}(\bbell)\}
 =\sum_{j=0}^{J-1}\sum_{\bbell\in A}V_{j,\bbell}.
\]
The triangle inequality across scales, followed by $\xi>v/2$, gives
\begin{align*}
 \left\|\sum_{\bbell\in A}
        \{Q_a^{(2^Jr)}(\bbell)-Q_a^{(r)}(\bbell)\}\right\|_{q/2}
 &\le C|A|^{1/2}r^{v/2-\xi}\sum_{j=0}^{J-1}2^{j(v/2-\xi)}\\
 &\le \frac{C}{1-2^{v/2-\xi}}|A|^{1/2}r^{v/2-\xi}.
\end{align*}
For every fixed finite set $A$, Lemma~\ref{tf:lemma-spatial-gap} also gives
\[
 \left\|\sum_{\bbell\in A}
       \{Q_a(\bbell)-Q_a^{(2^Jr)}(\bbell)\}\right\|_{q/2}
 \le C|A|(2^Jr)^{-\xi}\longrightarrow0.
\]
Thus the left side of the finite telescoping bound converges to the norm
in \eqref{tf:truncation-assumption}. Taking $J\to\infty$ proves that
equation, absorbing $(1-2^{v/2-\xi})^{-1}$ into the constant. The bound is
uniform in $A$ because the finite telescoping estimate has the same
constant for every finite $A$. The martingale differences used above are
the spatial terms within each fixed scale and residue class; no
martingale-difference or independence assertion is made across scales.

The sum of $Q_a^{(1)}$ is bounded by $C|A|^{1/2}$ using
\eqref{tf:coloring-bound} and \eqref{tf:gap-moment}. Taking $r=1$ in the
truncation bound proves the untruncated moment bound. The triangle
inequality then proves the bound for arbitrary $Q_a^{(r)}$ with $r\ge1$.

The preceding argument proves \eqref{tf:truncation-assumption} for
$r\ge1$ when spatial truncation is not exact at radius $r$, since then
$\bar\kappa(r)=r^{v/2-\xi}$. For $r=0$, the variables $Q_a^{(0)}(\bbell)$
are centered, bounded in $L^{q/2}$ by conditional contraction, and
measurable with respect to distinct single innovation columns, so
\eqref{tf:coloring-bound} with $R=0$ gives the moment bound for
$Q_a^{(0)}$. The triangle inequality then gives
\eqref{tf:truncation-assumption} with $\bar\kappa(0)=1$. If spatial
truncation is exact at radius $r$, the left side of
\eqref{tf:truncation-assumption} is zero by
Lemma~\ref{tf:lemma-spatial-gap}.
\end{proof}

\medskip\noindent\textbf{Covariance approximation.}
We first consider a pair of locations. Summing the leading terms over
all pairs gives the factor $\chi_n$ in
Lemma~\ref{tf:lemma-covariance}.

\begin{lemma}[Temporal covariance approximation for a pair of components]
\label{tf:lemma-temporal-covariance}
Assumptions~\ref{asm_finite_moment_hd} and~\ref{asm_nonli_temp_dep} imply
\begin{equation}
 \sup_{\bbell,\bbell'}\sum_{h\in\mathbb Z}(1+|h|)
     |\Gamma_{\bbell\bbell'}(h)|\le C.
 \label{tf:temporal-covariance-sum}
\end{equation}
For finitely supported deterministic weights $u,u'$ with
$\|u\|_2=\|u'\|_2=1$, put $U=\sum_tu(t)X_t(\bbell)$ and
$V=\sum_tu'(t)X_t(\bbell')$. Then
\begin{equation}
 \sup_{\bbell,\bbell'}|\operatorname{cum}(U,U,V,V)|
 \le C\min\big(\|u\|_\infty^2,\|u'\|_\infty^2\big).
 \label{tf:cumulant-bound}
\end{equation}
Consequently,
\begin{equation}
 \sup_{\bbell,\bbell',a,a'}
 \left|\operatorname{Cov}\{Q_a(\bbell),Q_{a'}(\bbell')\}
             -2R_{\bbell\bbell'}^2K(a,a')^2\right|
 \le \frac{C}{n\underline b_{\H}}.
 \label{tf:pair-covariance-bound}
\end{equation}
More generally, if $Q_a,Q_{a'}$ are formed from MOSUM contrasts with
half-window lengths $M,M'$ in place of $nb,nb'$, the left side
of~\eqref{tf:pair-covariance-bound} is at most $C/\sqrt{MM'}$.
All statements hold uniformly for every spatially truncated field
$X^{(r)}$, $r\ge0$, using its own long-run covariance matrix.
Only $\beta>1$ is used, and Assumption~\ref{asm_nonli_sec_dep} is not used.
\end{lemma}
\begin{proof}
The conditional expectation identity for row replacement at the end of
the proof of Lemma~\ref{tf:lemma-spatial-gap} uses only independence of
the innovations. By conditional Jensen's inequality, the row-replacement
coefficients of $X^{(r)}$ are bounded by those of $X$ for every $r\ge0$.
It therefore suffices to prove the bounds for $X$.
For a pair $\bbell,\bbell'$, put
\[
 \vartheta_k=\frac{\theta_{k,\bbell,q}}{\sigma(\bbell)}
            +\frac{\theta_{k,\bbell',q}}{\sigma(\bbell')},
 \qquad
 \Theta_0=\sum_{k\ge0}\vartheta_k,
 \qquad
 \Theta_1=\sum_{k\ge0}(1+k)\vartheta_k .
\]
Assumption~\ref{asm_nonli_temp_dep} gives
$\sum_{k\ge h}\vartheta_k\le2c_1(1\vee h)^{-\beta}$, hence
$\Theta_0\le2c_1$ and
\[
 \Theta_1=\sum_{h\ge0}\sum_{k\ge h}\vartheta_k
 \le2c_1\Big(1+\sum_{h\ge1}h^{-\beta}\Big)\le C,
\]
because $\beta>1$. Since $q\ge8$, the $L^4$ replacement coefficients are
bounded by the $L^q$ coefficients.

Consider the martingale projections of $X_0(\bbell)$ and $X_h(\bbell')$
with respect to the filtration generated by the innovation rows.
Only rows $-j\le\min(0,h)$ contribute to both expansions. Replacing row
$-j$ by an independent copy bounds the $L^2$ norms of the two projections
by $\vartheta_j$ and $\vartheta_{j+h}$, respectively. Orthogonality and
the Cauchy--Schwarz inequality give
\[
 |\Gamma_{\bbell\bbell'}(h)|
 \le\sum_{j\ge\max(0,-h)}\vartheta_j\vartheta_{j+h}.
\]
Setting $i=j+h$ and using $1+|i-j|\le(1+i)+(1+j)$, we obtain
\[
 \sum_{h\in\ZZ}(1+|h|)|\Gamma_{\bbell\bbell'}(h)|
 \le\sum_{i,j\ge0}(1+|i-j|)\vartheta_i\vartheta_j
 \le 2\Theta_0\Theta_1\le C,
\]
which proves~\eqref{tf:temporal-covariance-sum}.

\medskip\noindent\textbf{Whole-row projections.}
Write $\boldsymbol\eta_t=(\eta_{t,z})_{z\in\mathbb Z^v}$, and suppress
the spatial index temporarily. For $k\ge0$, put
\[
 H_{t,k}=\mathbb E(X_t\mid
          \boldsymbol\eta_{t-k},\ldots,\boldsymbol\eta_t),
 \qquad H_{t,-1}=\mathbb EX_t=0,
 \qquad A_{t,k}=H_{t,k}-H_{t,k-1}.
\]
Let $X_t^{\{t-k\}}$ replace the whole row $\boldsymbol\eta_{t-k}$ by
an independent copy, excluded from all conditioning sigma-fields. By
independence of the original rows and the copy,
\[
 \mathbb E(X_t^{\{t-k\}}\mid
       \boldsymbol\eta_{t-k},\ldots,\boldsymbol\eta_t)=H_{t,k-1}.
\]
Conditional contraction and stationarity therefore imply
$\|A_{t,k}\|_4\le\vartheta_k$, for both components.
Define the future sigma-fields
$\mathcal G_u=\sigma(\boldsymbol\eta_j:j\ge u)$.
For fixed $k$, $A_{t,k}$ is $\mathcal G_{t-k}$-measurable and
$\mathbb E(A_{t,k}\mid\mathcal G_{t-k+1})=0$, because integrating out
$\boldsymbol\eta_{t-k}$ changes $H_{t,k}$ to $H_{t,k-1}$ while rows after
$t$ are independent of these variables. Ordering the times downward, the
variables $A_{t,k}$ therefore form martingale differences.
Burkholder's inequality and Minkowski's inequality in $L^2$ give, for
finitely supported deterministic weights $c$,
\begin{equation}
 \Big\|\sum_tc_tA_{t,k}\Big\|_4\le C\vartheta_k\|c\|_2,
 \qquad
 \Big\|\sum_tc_tH_{t,k}\Big\|_4\le C\Theta_0\|c\|_2,
 \label{tf:row-projection-bounds}
\end{equation}
where the second bound uses $H_{t,k}=\sum_{j\le k}A_{t,j}$.
The filtration is generated by entire innovation rows, so these bounds
do not depend on which component is projected.

\medskip\noindent\textbf{Telescoping the cumulant.}
Write $H^{\bbell}_{t,k}$ and $A^{\bbell}_{t,k}$ for the quantities above
computed from $X_t(\bbell)$, and put
\[
 U_k=\sum_tu(t)H^{\bbell}_{t,k},\qquad
 V_k=\sum_tu'(t)H^{\bbell'}_{t,k},\qquad
 \mathsf K_k=\operatorname{cum}(U_k,U_k,V_k,V_k),
\]
with $\mathsf K_{-1}=0$. Since $X_t(\bbell)$ is measurable with respect to
$\sigma(\boldsymbol\eta_s:s\le t)$ and lies in $L^q$, martingale
convergence gives $H^{\bbell}_{t,k}\to X_t(\bbell)$ in $L^4$. The weights
have finite support, so $U_k\to U$ and $V_k\to V$ in $L^4$. For centered
variables,
\[
 \operatorname{cum}(W_1,W_2,W_3,W_4)
 =\mathbb E W_1W_2W_3W_4-\mathbb E W_1W_2\,\mathbb E W_3W_4
  -\mathbb E W_1W_3\,\mathbb E W_2W_4-\mathbb E W_1W_4\,\mathbb E W_2W_3
\]
is continuous on $(L^4)^4$ by H\"older's inequality. Hence
$\operatorname{cum}(U,U,V,V)=\sum_{k\ge0}(\mathsf K_k-\mathsf K_{k-1})$.
By multilinearity,
\begin{align*}
 \mathsf K_k-\mathsf K_{k-1}
 &=\operatorname{cum}(\delta U_k,U_k,V_k,V_k)
  +\operatorname{cum}(U_{k-1},\delta U_k,V_k,V_k)\\
 &\quad+\operatorname{cum}(U_{k-1},U_{k-1},\delta V_k,V_k)
  +\operatorname{cum}(U_{k-1},U_{k-1},V_{k-1},\delta V_k),
\end{align*}
where $\delta U_k=\sum_tu(t)A^{\bbell}_{t,k}$ and
$\delta V_k=\sum_tu'(t)A^{\bbell'}_{t,k}$.

Consider one of these four terms, $\operatorname{cum}(W_1,\ldots,W_4)$.
Each entry has the form $W_i=\sum_tc_i(t)\zeta_{i,t}$, where two entries
carry the weights $u$ and two carry $u'$, and each $\zeta_{i,t}$ is
centered and measurable with respect to the rows
$\boldsymbol\eta_{t-k},\ldots,\boldsymbol\eta_t$. Partition $\mathbb Z$
into the blocks $I_j=\{j(k+1),\ldots,j(k+1)+k\}$, and write
$W_i=\sum_jW_i^{(j)}$ with $W_i^{(j)}=\sum_{t\in I_j}c_i(t)\zeta_{i,t}$.
Then $W_i^{(j)}$ is measurable with respect to the rows indexed by
$I_{j-1}\cup I_j$, whichever component it comes from. Expanding,
\[
 \operatorname{cum}(W_1,\ldots,W_4)
 =\sum_{j_1,\ldots,j_4}
  \operatorname{cum}\big(W_1^{(j_1)},\ldots,W_4^{(j_4)}\big).
\]
If the ordered indices $j_{(1)}\le\cdots\le j_{(4)}$ have a consecutive
gap $j_{(s+1)}-j_{(s)}\ge2$, the entries with index at most $j_{(s)}$ use
rows no later than $\max I_{j_{(s)}}$, whereas the remaining entries use
rows no earlier than $\min I_{j_{(s+1)}-1}>\max I_{j_{(s)}}$. The two
groups are independent, so the joint cumulant vanishes. Only index tuples
in $\mathcal J=\{\max_\nu j_\nu-\min_\nu j_\nu\le3\}$ contribute.

For centered variables,
$|\operatorname{cum}(W_1,\ldots,W_4)|\le4\prod_i\|W_i\|_4$ by H\"older's
inequality. Write $\alpha_j=\|u\mathbf 1_{I_j}\|_2$ and
$\beta_j=\|u'\mathbf 1_{I_j}\|_2$. By \eqref{tf:row-projection-bounds},
the increment entry contributes a factor $C\vartheta_k$ and the other
three entries contribute factors $C\Theta_0$, so that
\[
 |\mathsf K_k-\mathsf K_{k-1}|
 \le C\Theta_0^3\vartheta_k
     \sum_{(j_1,\ldots,j_4)\in\mathcal J}
     \alpha_{j_1}\alpha_{j_2}\beta_{j_3}\beta_{j_4}.
\]
Given $j_3$, there are at most $49$ choices of $(j_1,j_2)$, and
$\alpha_j^2\le(k+1)\|u\|_\infty^2$. The Cauchy--Schwarz inequality gives
$\sum_{|j_3-j_4|\le3}\beta_{j_3}\beta_{j_4}\le7\sum_j\beta_j^2=7$.
Thus the last sum is at most $343(k+1)\|u\|_\infty^2$; exchanging the
roles of $u$ and $u'$ gives $343(k+1)\|u'\|_\infty^2$. Summing over $k$,
\[
 |\operatorname{cum}(U,U,V,V)|
 \le C\Theta_0^3\Theta_1\min\big(\|u\|_\infty^2,\|u'\|_\infty^2\big),
\]
which proves \eqref{tf:cumulant-bound}.

\medskip\noindent\textbf{Covariance of the squares.}
Let $u,u'$ be MOSUM contrasts with half-window lengths $M,M'$, so that
$\|u\|_\infty^2=(2M)^{-1}$ and $\|u'\|_\infty^2=(2M')^{-1}$. For centered
$U,V$, $\operatorname{Cov}(U^2,V^2)=2\operatorname{Cov}(U,V)^2
+\operatorname{cum}(U,U,V,V)$. Moreover,
$\operatorname{Cov}(U,V)=\sum_h\Gamma_{\bbell\bbell'}(h)K_h$ with
$K_h=\sum_tu(t)u'(t+h)$, and
$R_{\bbell\bbell'}=\sum_h\Gamma_{\bbell\bbell'}(h)$. By
Lemma~\ref{tf:lemma-weights} and \eqref{tf:temporal-covariance-sum},
\[
 |\operatorname{Cov}(U,V)-R_{\bbell\bbell'}K_0|
 \le\sum_h|\Gamma_{\bbell\bbell'}(h)|\,|K_h-K_0|
 \le\frac{C}{\sqrt{MM'}}.
\]
Since $|\operatorname{Cov}(U,V)|\le\|U\|_2\|V\|_2\le C$ by
\eqref{tf:row-projection-bounds}, $|R_{\bbell\bbell'}|\le C$, and
$|K_0|\le1$, we obtain
$|2\operatorname{Cov}(U,V)^2-2R_{\bbell\bbell'}^2K_0^2|\le C/\sqrt{MM'}$.
By \eqref{tf:cumulant-bound}, the cumulant is at most
$C/\max(M,M')\le C/\sqrt{MM'}$. Taking $M=nb$ and $M'=nb'$, and using
$\sqrt{bb'}\ge\underline b_{\H}$, proves
\eqref{tf:pair-covariance-bound}.
\end{proof}

\begin{lemma}[Uniform bounds for MOSUM weights]
\label{tf:lemma-weights}
For $a=(i,b),a'=(i',b')\in\mathcal A_n$, let
$K_h(a,a')=\sum_t w_a(t)w_{a'}(t+h)$. Then
\begin{gather}
 |K_h(a,a')|\le1,\qquad
 |K_h(a,a')-K_0(a,a')|
 \le C\frac{|h|}{n\sqrt{bb'}},\label{tf:weight-shift}\\
 \sum_t|w_a(t)w_a(t+h_1)w_{a'}(t+h_2)w_{a'}(t+h_3)|
 \le\frac{C}{n\max(b,b')}
 \le\frac{C}{(n\underline b_{\H})}.\label{tf:weight-product}
\end{gather}
\end{lemma}
\begin{proof}
The first inequality follows from Cauchy--Schwarz and
$\sum_t w_a(t)^2=\sum_t w_{a'}(t)^2=1$.
Each weight sequence is the difference of two interval indicators divided by
$\sqrt{2nb}$. The symmetric difference of an integer interval and its
translate by $h$ has at most $2|h|$ elements. Hence
\[
 \sum_t|w_{a'}(t+h)-w_{a'}(t)|
 \le C|h|(nb')^{-1/2}.
\]
Multiplying by $\|w_a\|_\infty=(2nb)^{-1/2}$ proves
\eqref{tf:weight-shift}. For \eqref{tf:weight-product}, each nonzero product
is at most $(4n^2bb')^{-1}$ and its support contains at most
$2n\min(b,b')$ integers. This proves the claim. The same argument applies
to MOSUM contrasts with arbitrary half-window lengths $M,M'$, with
$nb,nb'$ replaced by $M,M'$.
\end{proof}

To sum the pairwise errors we truncate at an auxiliary radius $R_0$,
which can differ from the blocking radius $r$. Increasing $R_0$ reduces
the truncation error but increases the number of pairs that can
contribute to the covariance. Write
\begin{equation}
 \Delta_n=\min_{R_0\in\{0,1,2,\ldots\}}
 \left\{\bar\kappa(R_0)+\frac{(1+R_0)^v}{n\underline b_{\H}}\right\},
 \qquad
 \mathcal R_{\mathrm{cov}}=\log^{2/3}(2nH)\,\Delta_n^{1/3}.
 \label{tf:Rcov}
\end{equation}
The next lemma bounds the covariance error by $C\Delta_n$.
Lemma~\ref{tf:lemma-reference} translates this into a bound of order
$\mathcal R_{\mathrm{cov}}$ for the Gaussian maxima.

\begin{lemma}[Scalar form of the leading covariance]
\label{tf:lemma-covariance}
Under Assumptions~\ref{asm_finite_moment_hd}, \ref{asm_nonli_temp_dep}, and~\ref{asm_nonli_sec_dep}, $1\le\chi_n\le C$ and
\begin{equation}
 \max_{a,a'\in\mathcal A_n}
 \left|\operatorname{Cov}(S_a,S_{a'})-2\chi_nK(a,a')^2\right|
 \le C_{\mathrm{cov}}\,\Delta_n,
 \label{tf:covariance-bound}
\end{equation}
where $\Delta_n$ is defined in~\eqref{tf:Rcov}. In particular,
$\operatorname{Var}(S_a)\ge2\chi_n-C_{\mathrm{cov}}\Delta_n$ for every $a$.
\end{lemma}
\begin{proof}
All spatial sums below are over $\L_n$.
Use an auxiliary spatial radius $R_0\in\{0,1,2,\ldots\}$, which can differ
from the blocking radius $r$. Superscripts $(R_0)$ on $S,R,$ and $\chi_n$
mean that their existing definitions use $X^{(R_0)}$ instead of $X$.
The truncated field is centered but is not rescaled to have unit
long-run variance.

\medskip\noindent\textbf{Spatial approximation.}
Apply Lemma~\ref{tf:lemma-quadratic} with $A=\L_n$ and multiply
its bounds by $p^{-1/2}$. The factor $\sqrt{|A|}=\sqrt p$ cancels,
giving
\begin{equation}
 \begin{gathered}
 \sup_a\{\|S_a\|_{q/2}+\|S_a^{(R_0)}\|_{q/2}\}\le C,\\
 \sup_a\|S_a-S_a^{(R_0)}\|_{q/2}\le C\bar\kappa(R_0).
 \end{gathered}
 \label{tf:full-spatial-approximation}
\end{equation}
For centered variables, Cauchy--Schwarz now gives
\begin{align*}
 &\left|\operatorname{Cov}(S_a,S_{a'})
       -\operatorname{Cov}(S_a^{(R_0)},S_{a'}^{(R_0)})\right|\\*
 &\quad\le\|S_a-S_a^{(R_0)}\|_2\|S_{a'}\|_2
       +\|S_a^{(R_0)}\|_2\|S_{a'}-S_{a'}^{(R_0)}\|_2
 \le C\bar\kappa(R_0).
\end{align*}

\medskip\noindent\textbf{Bounds on the long-run covariance factor.}
We next prove
\begin{equation}
 1\le\chi_n\le C,\qquad
 |\chi_n-\chi_n^{(R_0)}|\le C\bar\kappa(R_0).
 \label{tf:chi-truncation}
\end{equation}
Fix $n$, the $p$ observed sites, and $R_0$. For an auxiliary integer
half-window length $M\ge1$, define
\[
 D_M(\bbell)=
 \frac{\sum_{t=1}^M X_t(\bbell)-\sum_{t=-M+1}^{0}X_t(\bbell)}{\sqrt{2M}},
 \qquad
 S_M=\frac1{\sqrt p}\sum_{\bbell}
       \{D_M(\bbell)^2-\mathbb ED_M(\bbell)^2\}.
\]
Define $S_M^{(R_0)}$ in the same way using $X^{(R_0)}$.
Here $M$ plays the role of $nb$ for a single contrast, but it varies
independently of the observed bandwidths. The underlying stationary
field exists at all integer times, so this auxiliary contrast need
not fit inside the sample.

The weights defining $D_M$ have squared sum one. Applying
Lemma~\ref{tf:lemma-temporal-covariance} with half-window lengths
$M=M'$ and summing over $p^2$ pairs gives
\[
 |\operatorname{Var}(S_M)-2\chi_n|
 +|\operatorname{Var}(S_M^{(R_0)})-2\chi_n^{(R_0)}|
 \le CpM^{-1}\longrightarrow0
 \quad(M\to\infty).
\]
The limit holds because $p$ is fixed here. The bounds
\eqref{tf:full-spatial-approximation} also hold uniformly for these
auxiliary windows. In particular, $\operatorname{Var}(S_M)\le C$ and
\[
 |\operatorname{Var}(S_M)-\operatorname{Var}(S_M^{(R_0)})|
 \le\|S_M-S_M^{(R_0)}\|_2
       \{\|S_M\|_2+\|S_M^{(R_0)}\|_2\}
 \le C\bar\kappa(R_0).
\]
Take $M\to\infty$ to obtain the upper and difference bounds in
\eqref{tf:chi-truncation}. Its lower bound follows from
$\chi_n=p^{-1}\sum_{\bbell,\bbell'}R_{\bbell\bbell'}^2
\ge p^{-1}\sum_{\bbell} R_{\bbell\bbell}^2=1$.
All constants are uniform in $n,p,R_0$, so the resulting inequalities
hold uniformly even though the auxiliary limit was taken at fixed
$n,p,R_0$.

\medskip\noindent\textbf{Count the remaining pairs and choose the radius.}
For $|\bbell-\bbell'|_2>R_0$, the truncated processes
$X^{(R_0)}(\bbell)$ and $X^{(R_0)}(\bbell')$ depend on disjoint innovation
columns, by Lemma~\ref{tf:lemma-spatial-gap}, and are therefore
independent. Both their quadratic covariance and
$R^{(R_0)}_{\bbell\bbell'}$ are zero. There are at most
$Cp(1+R_0)^v$ remaining ordered pairs; for $R_0=0$ these are the $p$
diagonal pairs. For each of them,
Lemma~\ref{tf:lemma-temporal-covariance}, applied to $X^{(R_0)}$, bounds
the pairwise covariance error by $C/(n\underline b_{\H})$.
After summing and dividing by $p$,
\[
 \left|\operatorname{Cov}(S_a^{(R_0)},S_{a'}^{(R_0)})
                 -2\chi_n^{(R_0)}K(a,a')^2\right|
 \le \frac{C(1+R_0)^v}{n\underline b_{\H}}.
\]
No temporal truncation is needed: the pairwise bound holds for every
$\beta>1$. Combining this with the two approximation bounds above and
$|K(a,a')|\le1$ gives
\[
 \max_{a,a'}|\operatorname{Cov}(S_a,S_{a'})-2\chi_nK(a,a')^2|
 \le C\left\{\bar\kappa(R_0)+\frac{(1+R_0)^v}{n\underline b_{\H}}\right\}.
\]
The truncation error costs $\bar\kappa(R_0)$ because it controls a
centered spatial sum; the last term costs $(1+R_0)^v$ because it counts
pairs. Minimizing over $R_0$ proves \eqref{tf:covariance-bound}. Setting
$a'=a$ and using $K(a,a)=1$ gives the variance conclusion.
\end{proof}

\medskip\noindent\textbf{Spatial blocking and Gaussian approximation.}
Lemma~\ref{tf:lemma-blocking} constructs the independent block vectors
used in Step~1. Lemmas~\ref{tf:lemma-independent}--\ref{tf:lemma-reference}
give the Gaussian approximations and comparisons used in Steps~2--4.

\begin{lemma}[Spatial blocking and its approximation error]
\label{tf:lemma-blocking}
Suppose Assumptions~\ref{asm_finite_moment_hd}, \ref{asm_nonli_temp_dep}, and~\ref{asm_nonli_sec_dep}
hold and suppose the blocks satisfy~\eqref{tf:geometry}.
Define
\begin{equation}
 U_j=\left(\sum_{\bbell\in B_j}Q_a^{(r)}(\bbell)\right)_{a\in\mathcal A_n},
 \qquad S^B=p^{-1/2}\sum_{j=1}^N U_j.
 \label{tf:block-vector}
\end{equation}
Then $U_1,\ldots,U_N$ are independent centered vectors and
\begin{align}
 \max_a\|S_a-S_a^B\|_{q/2}&\le C h_n,\label{tf:block-Ls}\\
 \mathbb P(\|S-S^B\|_\infty>\delta)
 &\le C |\mathcal A_n|(h_n/\delta)^{q/2},\label{tf:block-tail}\\
 \max_{j,a}\|\sqrt{N/p}\,U_{j,a}\|_{q/2}&\le C.
 \label{tf:block-moment}
\end{align}
Let $C_h$ denote the constant in \eqref{tf:block-Ls}. If
$\inf_a\operatorname{Var}(S_a)\ge1$ and $C_hh_n\le1/2$, then
\begin{equation}
 \inf_a\operatorname{Var}(S_a^B)\ge1/4.
 \label{tf:block-variance}
\end{equation}
\end{lemma}
\begin{proof}
Each $U_j$ is measurable with respect to the innovations in
\[
 \bigcup_{\bbell\in B_j}\{(t,z):t\in\mathbb Z,\ |z-\bbell|_2\le r/2\}.
\]
These sets are disjoint for different blocks by \eqref{tf:geometry}; the
underlying innovations are independent. This proves joint independence
of the block vectors, including all time and bandwidth coordinates.
Centering follows from the definition of $Q_a^{(r)}$.
The exact decomposition
\[
 S_a-S_a^B
 =\frac1{\sqrt p}\sum_{\bbell\in\L_n}
           \{Q_a(\bbell)-Q_a^{(r)}(\bbell)\}
  +\frac1{\sqrt p}\sum_{\bbell\in E_n}Q_a^{(r)}(\bbell)
\]
and Lemma~\ref{tf:lemma-quadratic} give \eqref{tf:block-Ls}.
Markov's inequality and a union bound give \eqref{tf:block-tail}.
Also,
\[
 \|\sqrt{N/p}\,U_{j,a}\|_{q/2}
 \le C\sqrt{N|B_j|/p}\le C\sqrt{C_B},
\]
which proves \eqref{tf:block-moment}. Since $q/2\ge4$,
$\|S_a-S_a^B\|_2\le C_h h_n\le1/2$ under the stated conditions. The
reverse triangle inequality then gives $\inf_a\|S_a^B\|_2\ge1/2$,
proving \eqref{tf:block-variance}.
\end{proof}

For the sum of $M$ independent vectors, the Gaussian approximation
based on coordinatewise moment bounds in the next lemma has rate
\begin{equation}
 \rho_q(M)=\left(\frac{D^{q/(q-4)}}{M}\right)^{1/4},
 \qquad D=|\mathcal A_n|^{4/q}\log(e|\mathcal A_n|).
 \label{tf:rho}
\end{equation}
In Step~5 we use the same lemma with a bound on the maximum over
coordinates to sharpen the rate for the block sums.

\begin{lemma}[Independent-vector Gaussian approximation]
\label{tf:lemma-independent}
Let $V_1,\ldots,V_M$ be independent centered vectors with at most
$C_0|\mathcal A_n|$ coordinates. Write $\sigma_a^2=M^{-1}\sum_j\EE V_{j,a}^2$ and
let $W$ be centered Gaussian with the covariance of
$M^{-1/2}\sum_jV_j$. For fixed $q\ge8$, $\varepsilon>0$ and
$B\ge |\mathcal A_n|^\varepsilon$, suppose
\[
 \min_a\sigma_a^2\ge c_0>0,\qquad
 \max_j\big\|\,\|V_j\|_\infty\big\|_{q/2}\le C_0 B,\qquad
 \max_a\frac1M\sum_{j=1}^M\EE V_{j,a}^4\le C_0 B^2.
\]
Put $L=\log(e|\mathcal A_n|)$, $K_M=B(M/L)^{4/q-1/2}$, and
\[
 F_q(M,B)=
 \left(\frac{B^2L^5}{M}\right)^{1/4}
 +\frac{B L^{3/2-2/q}}{M^{1/2-2/q}\log^{1-2/q}(e+K_M)}.
\]
Then
\begin{equation}
 d_K\left(\max_a M^{-1/2}\sum_j V_{j,a},\ \max_a W_a\right)
 \lesssim \min\{1,F_q(M,B)\}
 \lesssim \left\{\frac{(B^2 L)^{q/(q-4)}}{M}\right\}^{1/4}.
 \label{tf:independent-GA}
\end{equation}
The constants depend only on $q$, $\varepsilon$, $c_0$ and $C_0$.
In particular, suppose that $\min_a\sigma_a^2\ge c_0>0$ and that,
for some $A\ge1$,
\[
 \max_{j,a}\|V_{j,a}\|_{q/2}\le C_0 A,\qquad
 \max_a M^{-1}\sum_j\EE V_{j,a}^4\le C_0 A^2.
\]
Taking $B=A |\mathcal A_n|^{2/q}$ gives the bound $C A^{q/\{2(q-4)\}}\rho_q(M)$.
For $A=1$ the fourth-moment bound follows from the coordinate
moment bound after enlarging $C_0$.
\end{lemma}
\begin{proof}
Duplicate coordinates if necessary so that the dimension lies between
$|\mathcal A_n|$ and $(1+C_0)|\mathcal A_n|$. This preserves both maxima and makes the logarithm
of $e$ times the dimension comparable to $L$. Set
$X_{j,a}=V_{j,a}/\sigma_a$. Each coordinate has unit average variance,
and the event that the original maximum is at most $u$ becomes a
rectangle with upper endpoints $u/\sigma_a$. We have
\[
 \max_j\EE\|X_j\|_\infty^{q/2}\le C B^{q/2},
 \qquad
 \max_a\frac1M\sum_j\EE X_{j,a}^4\le C B^2.
\]
Thus Theorem~2(ii) of \textcite{chernozhukov2026sharp} applies with
moment index $q/2$ and envelope $CB$ for a sufficiently large constant
$C$. The Gaussian union bound gives
$\EE\max_a|W_a/\sigma_a|\lesssim\sqrt L$. Substitution in their
inequality (10b) yields the first bound in~\eqref{tf:independent-GA}.

For the second, put $M_B=(B^2L)^{q/(q-4)}$.
If $M\le M_B$, use $1\le(M_B/M)^{1/4}$. For $M\ge M_B$, write
\[
 M^{1/4} F_q(M,B)=(B^2L^5)^{1/4}
 \left\{1+\frac{\sqrt{K_M}}{\log^{1-2/q}(e+K_M)}\right\}.
\]
This is nonincreasing in $M$ since $q\ge8$, $K_M$ is nonincreasing,
and $t\mapsto\sqrt t/\log^{1-2/q}(e+t)$ is increasing by
$(e+t)\log(e+t)\ge2t$. At $M=M_B$,
\[
 B^2L^5\lesssim M_B,\quad
 M_B^{1/2-2/q}=B L^{1/2},\quad
 K_{M_B}=B^{4/(q-4)}L^{-2(q-8)/\{q(q-4)\}}.
\]
Indeed, $B\ge |\mathcal A_n|^\varepsilon$, so $B^{8/(q-4)}$ dominates any fixed
power of $L$ up to a constant, and $\log(e+K_{M_B})\gtrsim L$.
Hence $F_q(M_B,B)\lesssim1$ and $F_q(M,B)\lesssim(M_B/M)^{1/4}$
for $M\ge M_B$. For the coordinate version, summing the $(q/2)$th
moments over the coordinates gives
$\max_j\EE\|V_j\|_\infty^{q/2}\le C |\mathcal A_n| A^{q/2}$, so we can take
$\varepsilon=2/q$ and $M_B=A^{2q/(q-4)}D^{q/(q-4)}$.
\end{proof}

\begin{lemma}[Joint Gaussian restoration of the discarded contribution]
\label{tf:lemma-restoration}
Let $S,S^B$ be the centered vectors in \eqref{tf:statistic} and
\eqref{tf:block-vector}. There is a jointly centered Gaussian pair
$(G,G_B)$ with the same joint covariance as $(S,S^B)$. Its marginals satisfy
\[
 G\sim N\{0,\operatorname{Cov}(S)\},\qquad
 G_B\sim N\{0,\operatorname{Cov}(S^B)\}.
\]
Under the conditions of Lemma~\ref{tf:lemma-blocking}, for every
$x>0$ and fixed $t\ge2$,
\begin{equation}
 \PP\{\|G-G_B\|_\infty>x\}\le C_t |\mathcal A_n|(h_n/x)^t.
 \label{tf:restoration-tail}
\end{equation}
\end{lemma}
\begin{proof}
The covariance matrix of $(S,S^B)$ is positive semidefinite, so a Gaussian
vector with this covariance exists, even when the matrix is singular.
Moreover,
\[
 \operatorname{Var}(G_a-G_{B,a})
 =\mathbb E(S_a-S_a^B)^2\le C^2h_n^2
\]
by~\eqref{tf:block-Ls}. Thus
$\EE|G_a-G_{B,a}|^t\le C_t h_n^t$ by Gaussianity. Markov's inequality
and a union bound give~\eqref{tf:restoration-tail}.
\end{proof}

\begin{lemma}[Simplified Gaussian reference and the iid reference]
\label{tf:lemma-reference}
Let $G^\circ$ be a centered Gaussian vector indexed by $\mathcal A_n$ with
\begin{equation}
 \operatorname{Cov}(G_a^\circ,G_{a'}^\circ)=2\chi_nK(a,a')^2.
 \label{tf:reference-covariance}
\end{equation}
Under Assumptions~\ref{asm_finite_moment_hd}, \ref{asm_nonli_temp_dep}, and~\ref{asm_nonli_sec_dep} with $\xi>v/2$, if
$G\sim N\{0,\operatorname{Cov}(S)\}$, then
\begin{align}
 d_K(\max_aG_a,\max_aG_a^\circ)
 &\le C\mathcal R_{\mathrm{cov}},\label{tf:Gaussian-comparison}\\
 \sup_u\mathbb P(|\max_aG_a^\circ-u|\le t)
 &\le Ct\sqrt{\log(2|\mathcal A_n|)},\qquad t>0,
 \label{tf:anti-concentration}\\
 d_K\{\sqrt{\chi_n}\,T^z(\H),\max_aG_a^\circ\}
 &\le C\rho_q(|\L_n|).
 \label{tf:iid-GA}
\end{align}
\end{lemma}
\begin{proof}
The covariance in \eqref{tf:reference-covariance} is positive semidefinite
because $K(a,a')^2$ is the Gram matrix of $w_a\otimes w_a$.
Moreover, $\operatorname{Var}(G_a^\circ)=2\chi_n\in[2,2C]$.

Write $d=|\mathcal A_n|$ and let $\Delta$ denote the left-hand side
of~\eqref{tf:covariance-bound}. If $\Delta=0$, then $G$ and $G^\circ$
have the same law. For $\Delta>0$, Theorem~2 of
\textcite{chernozhukov_comparison_2015} gives
\[
 d_K(\max_aG_a,\max_aG_a^\circ)
 \le C\Delta^{1/3}\{1\vee\log(d/\Delta)\}^{2/3}.
\]
For $0<x\le de^{-2}$, the derivative of $x\log^2(d/x)$ is
$\log(d/x)\{\log(d/x)-2\}\ge0$. Thus replacing $1$ by $2$ in the maximum
gives a bound that is nondecreasing in $\Delta$. Taking $C_{\mathrm{cov}}\ge1$
in~\eqref{tf:covariance-bound}, we obtain
\[
 d_K(\max_aG_a,\max_aG_a^\circ)
 \le C\Delta_n^{1/3}\{2\vee\log(d/\Delta_n)\}^{2/3}
 \lesssim \mathcal R_{\mathrm{cov}}.
\]
The last inequality follows from $\Delta_n\ge1/(n\underline b_{\H})\ge1/n$,
$d\le nH$ and~\eqref{tf:Rcov}. This proves~\eqref{tf:Gaussian-comparison}.

Since the coordinates of $G^\circ$ have common variance $2\chi_n\ge2$,
the Gaussian case of \textcite[Lemma~1, (15)]{chernozhukov2026sharp}
with common threshold $u$ and shift $t$ gives~\eqref{tf:anti-concentration}.

For the last assertion, apply Lemma~\ref{tf:lemma-independent} with $A=1$ to
\[
 V_{\bbell,a}=\sqrt{\chi_n}
       \left[\left\{\sum_t w_a(t)Z_t(\bbell)\right\}^2-1\right],
 \qquad \bbell\in\L_n.
\]
These vectors are independent across $\bbell$, have uniformly bounded
coordinate $(q/2)$th moments, and have coordinate variances $2\chi_n$.
The Gaussian identity
$\operatorname{Cov}(U^2,V^2)=2\operatorname{Cov}(U,V)^2$ gives
\[
 \operatorname{Cov}(V_{\bbell,a},V_{\bbell,a'})=2\chi_nK(a,a')^2.
\]
Thus the covariance-matched Gaussian vector is $G^\circ$, whereas
\[
 \max_a|\L_n|^{-1/2}\sum_{\bbell}V_{\bbell,a}
 =\sqrt{\chi_n}\,T^z(\H).
\]
Taking $M=|\L_n|$ proves \eqref{tf:iid-GA}.
\end{proof}

\medskip\noindent\textbf{Maximal inequalities for the scan.}
The union bound in~\eqref{tf:block-tail} introduces a factor
$|\mathcal A_n|$. For Step~5 we sharpen this estimate by exploiting
cancellation in the spatial sums before taking the maximum over windows.

\begin{lemma}[Maxima over the scanned windows]
\label{tf:lemma-spatial-maxima}
Under the conditions of Lemma~\ref{tf:lemma-blocking}, let
$u=q/2$, $L=\log(e|\mathcal A_n|)$ and $\theta=1/2-1/u$. Put
\[
 \delta=\min\{\theta,\xi/v-1/2\},\qquad
 \Phi(k)=
 \begin{cases}
 \log(ek),&\xi=v(1-1/u),\\
 1,&\text{otherwise}.
 \end{cases}
\]
With $p=|\L_n|$ and $V_j=\sqrt{N/p}\,U_j$,
\begin{align*}
 \max_j\big\|\,\|V_j\|_\infty\big\|_u
 &\lesssim \sqrt L+|\mathcal A_n|^{1/u}(N/p)^\delta\Phi(p),\\
 \big\|\,\|S-S^B\|_\infty\big\|_u
 &\lesssim h_n\sqrt L+|\mathcal A_n|^{1/u}p^{-\delta}\Phi(p).
\end{align*}
\end{lemma}
\begin{proof}
First consider independent centered vectors $Y_1,\ldots,Y_k$ in
$\RR^{|\mathcal A_n|}$ with
$\max_{i,a}\|Y_{i,a}\|_u\le1$. Then
\[
 \left\|\max_a\left|\sum_{i=1}^kY_{i,a}\right|\right\|_u
 \lesssim_u \sqrt{kL}+(k|\mathcal A_n|)^{1/u}.
\]
Indeed, split each coordinate at absolute value $b=k^{1/u}$ and
recenter both parts. For the bounded parts, Bernstein's inequality
and a union bound give a maximum at most
$C\{\sqrt{k(L+t)}+b(L+t)\}$ except on a set of probability at most
$2e^{-t}$ for each $t\ge0$. Integration gives an $L^u$ bound of
$C_u(\sqrt{kL}+bL)$. For the remaining parts, the sum of the variances
in each coordinate is at most $kb^{2-u}=b^2$, and the sum of their
$u$th absolute moments is at most $2^uk$. Rosenthal's inequality gives
an $L^u$ bound of $C_u b$ per coordinate. Taking the maximum costs at
most $|\mathcal A_n|^{1/u}$, and $L\lesssim_u |\mathcal A_n|^{1/u}$.

Now fix $A\subseteq\L_n$ with $k=|A|\ge1$. As in
Lemma~\ref{tf:lemma-quadratic}, consider an increment
$Q^{(2R)}-Q^{(R)}$ with $R\ge1$, writing
$Q^{(R)}=(Q_a^{(R)})_{a\in\mathcal A_n}$.
Each coordinate has $L^u$ norm at most $CR^{-\xi}$ by
\eqref{tf:gap-localization}. Partition $A$ into the $J\lesssim\min(k,R^v)$
nonempty residue classes used in~\eqref{tf:coloring-bound}. Each
increment uses only columns within distance $R$, so the vectors are
independent within each class. Applying the preceding inequality
class by class and summing gives
\[
 \left\|\,\left\|k^{-1/2}\sum_{\bbell\in A}
 (Q^{(2R)}-Q^{(R)})(\bbell)\right\|_\infty\right\|_u
 \lesssim R^{-\xi}
 \left\{\sqrt{JL}+|\mathcal A_n|^{1/u}k^{-\theta}J^{1-1/u}\right\}.
\]
Here the class sizes $k_j$ satisfy
$\sum_j k_j^b\le J^{1-b}k^b$ for $b=1/2,1/u$.

Sum over successive doublings of $R$, starting at $R=1$ for the full
sum and at $R=r\ge1$ for the truncation error. The first term sums to
$O(\sqrt L)$ and $O(r^{v/2-\xi}\sqrt L)$, respectively.
For $R\le k^{1/v}$ the second term is bounded by
\[
 C |\mathcal A_n|^{1/u} k^{-\theta}R^{v(1-1/u)-\xi}.
\]
Its geometric sum is $O(|\mathcal A_n|^{1/u}k^{-\delta}\Phi(k))$, with the logarithm
arising when the exponent of $R$ is zero. For $R>k^{1/v}$, use
$J\le k$ to bound the remaining sum by
$C |\mathcal A_n|^{1/u}k^{1/2-\xi/v}$. The initial field $Q^{(1)}$ obeys the same
bound as the scale $R=1$ by~\eqref{tf:gap-moment}. The telescoping
limits hold in $L^u$ for each finite $|\mathcal A_n|$ and $k$ by~\eqref{tf:gap-localization}.
For $r=0$, use the independent columns of $Q^{(0)}$ and the triangle
inequality. Exact truncation gives zero error. Thus, writing $Q=(Q_a)_a$,
\begin{align*}
 \left\|\,\left\|\sum_{\bbell\in A} Q^{(r)}(\bbell)\right\|_\infty\right\|_u
 &\lesssim \sqrt{kL}+|\mathcal A_n|^{1/u}k^{1/2-\delta}\Phi(k),\\
 \left\|\,\left\|\sum_{\bbell\in A}(Q-Q^{(r)})(\bbell)\right\|_\infty\right\|_u
 &\lesssim \bar\kappa(r)\sqrt{kL}+|\mathcal A_n|^{1/u}k^{1/2-\delta}\Phi(k).
\end{align*}
The first bound follows by subtracting the truncation error from the
full sum. Apply it to $B_j$ and $E_n$, and the second to $\L_n$,
using the decomposition in Lemma~\ref{tf:lemma-blocking}.
Since $|B_j|\le C_B p/N$, $|E_n|\le p$ and $\delta<1/2$, these
bounds give both assertions, with an empty sum interpreted as zero.
\end{proof}

\begin{proof}[Proof of Theorem~\ref{thm_GA_hd}]
Fix a blocking construction satisfying~\eqref{tf:geometry} and a
threshold shift $x>0$. We first consider the case
$\Delta_n,h_n\le c_*$, where
\[
 c_*=\min\{(2C_{\mathrm{cov}})^{-1},(2C_h)^{-1}\}
\]
and $C_{\mathrm{cov}}$ and $C_h$ are the constants in
\eqref{tf:covariance-bound} and~\eqref{tf:block-Ls}, respectively.
Lemma~\ref{tf:lemma-covariance} and $\chi_n\ge1$ then give
$\inf_a\operatorname{Var}(S_a)\ge2-1/2\ge1$, and
Lemma~\ref{tf:lemma-blocking} gives \eqref{tf:block-variance}.

\medskip\noindent\textbf{Step 1. Independent spatial blocks.}
Lemma~\ref{tf:lemma-blocking} constructs independent centered block
vectors $U_j$ and $S^B=|\L_n|^{-1/2}\sum_{j=1}^N U_j$, with
\[
 \PP\{|T(\H)-\max_a S_a^B|>x\}
 \le\PP\{\|S-S^B\|_\infty>x\}\lesssim |\mathcal A_n|(h_n/x)^{q/2}.
\]

\medskip\noindent\textbf{Step 2. Gaussian approximation of the block sum.}
Apply Lemma~\ref{tf:lemma-independent} with $A=1$ to
$V_j=\sqrt{N/|\L_n|}\,U_j$. The moment and variance conditions follow
from Lemma~\ref{tf:lemma-blocking}, so
\begin{equation}
 d_K(\max_aS_a^B,\max_aG_{B,a})\le C\rho_q(N),
 \qquad G_B\sim N\{0,\operatorname{Cov}(S^B)\}.
 \label{tf:block-GA-proof}
\end{equation}
Equivalently, $G_B\stackrel{d}{=}|\L_n|^{-1/2}\sum_jY_j$ for independent
$Y_j\sim N\{0,\operatorname{Cov}(U_j)\}$.
This construction preserves all covariances within each block,
including those between different time and bandwidth coordinates.

\medskip\noindent\textbf{Step 3. Covariance comparison.}
Lemma~\ref{tf:lemma-restoration} couples $G_B$ with
$G\sim N\{0,\operatorname{Cov}(S)\}$. Taking $t=q/2$
in~\eqref{tf:restoration-tail} gives
$\PP\{\|G-G_B\|_\infty>x\}\lesssim |\mathcal A_n|(h_n/x)^{q/2}$.
Next, Lemma~\ref{tf:lemma-covariance} approximates
$\operatorname{Cov}(S_a,S_{a'})$ by $2\chi_nK(a,a')^2$.
Lemma~\ref{tf:lemma-reference} converts this into
\[
 d_K(\max_aG_a,\max_aG_a^\circ)\le C\mathcal R_{\mathrm{cov}}.
\]

\medskip\noindent\textbf{Step 4. Approximation error for specified blocks.}
Steps~1--3 bound $\PP\{T(\H)\le u\}$ above and below by
$\PP\{\max_a G_a^\circ\le u\pm2x\}$, respectively, up to the sum of
the errors in those steps. By~\eqref{tf:anti-concentration}, removing
either shift costs at most $Cx\sqrt{\log(2|\mathcal A_n|)}$. Finally,
\eqref{tf:iid-GA} compares $\max_aG_a^\circ$ with
$\sqrt{\chi_n}\,T^z(\H)$ at cost
$C\rho_q(|\L_n|)\le C\rho_q(N)$, since
$N\le|\L_n|$. Combining these bounds gives
\begin{equation}
 d_K\{T(\H),\sqrt{\chi_n}\,T^z(\H)\}
 \lesssim |\mathcal A_n|(h_n/x)^{q/2}+\rho_q(N)
       +\mathcal R_{\mathrm{cov}}+x\sqrt{\log(2|\mathcal A_n|)}.
 \label{tf:main-bound}
\end{equation}
This bound also holds when $\Delta_n>c_*$ or $h_n>c_*$. In the first
case $\mathcal R_{\mathrm{cov}}$ is bounded below by a positive
constant. In the second, either $x\le h_n$ or $x>h_n$, so the first
or last term on the right is bounded below. In both cases use $d_K\le1$.

For $h_n>0$, take $x=\{|\mathcal A_n|h_n^{q/2}/\sqrt{\log(2|\mathcal A_n|)}\}^{2/(q+2)}$.
The first and last terms in~\eqref{tf:main-bound} are then equal.
For $h_n=0$, let $x\downarrow0$. Thus, for every construction
satisfying~\eqref{tf:geometry},
\begin{equation}
 d_K\{T(\H),\sqrt{\chi_n}\,T^z(\H)\}
 \lesssim \rho_q(N)+\mathcal R_{\mathrm{cov}}
 +\left\{|\mathcal A_n| h_n^{q/2}\log^{q/4}(2|\mathcal A_n|)\right\}^{2/(q+2)}.
 \label{tf:optimized-bound}
\end{equation}
The implicit constant may also depend on $C_B$.

\medskip\noindent\textbf{Step 5. Choice of blocks and the dimension bound.}
The bound in~\eqref{tf:optimized-bound} suffices for
Corollary~\ref{cor_GA_indep}, where $r=0$ and singleton blocks give $h_n=0$.
For the dependent case we refine Steps~1--3. We first construct the
blocks for a given $N$ and then use Lemma~\ref{tf:lemma-spatial-maxima}
to control the maxima over windows of the approximation error $S-S^B$
and of each normalized block sum $V_j$.

For an integer $N$ with $N/|\L_n|$ sufficiently small, set
\[
 s=\left\lfloor\left(\frac{|\L_n|}{2N}\right)^{1/v}\right\rfloor,
 \qquad r=\left\lceil s^{1/(2\xi-v+1)}\right\rceil.
\]
In each coordinate, retain $s$ consecutive sites in each period of
length $s+r$. Averaging over the $(s+r)^v$ shifts of this grid gives a
shift for which
\[
 \frac{|E_n|}{|\L_n|}\le1-\left(\frac{s}{s+r}\right)^v\le\frac{vr}{s}.
\]
For large $s$, at least half the locations are retained. Each retained
cube contains at most $s^v\le|\L_n|/(2N)$ locations, so there are at
least $N$ occupied cubes. Assign their intersections with $\L_n$ one
at a time to a block of smallest current size. Each block then contains
at most $|\L_n|/N+s^v$ locations. Distinct cubes are more than $r$
apart, so~\eqref{tf:geometry} holds with $C_B=3/2$. Consequently,
\[
 h_n\lesssim r^{v/2-\xi}+\sqrt{r/s}
 \lesssim (N/|\L_n|)^{1/(2\nu)}.
\]

With the notation of Lemma~\ref{tf:lemma-spatial-maxima}, set
\[
 \eta=\{4+2\nu(1+1/u)\}^{-1},\qquad
 z=p/M_\xi,\qquad N=\lceil p^{4\eta}\rceil.
\]
This choice gives $N^{-1/4}\asymp p^{-\eta}$ and
$(N/p)^{1/(2\nu)}\asymp p^{-\eta(1+1/u)}$. We may assume
$z\ge1$ and $p$ sufficiently large, since otherwise
$z^{-\eta}$ is bounded below. Then $N/p$ is small enough for the
preceding construction. We may again assume $\Delta_n\le c_*$,
since otherwise $\mathcal R_{\mathrm{cov}}$ is bounded below.
The bound $h_n\lesssim (N/p)^{1/(2\nu)}$ ensures
\eqref{tf:block-variance} for large $p$.

By definition, $M_\xi^\delta=\sqrt D\,\Phi(|\mathcal A_n|)$ and
$\log(eM_\xi)\asymp L$. In particular, $\Phi(p)\lesssim
\Phi(|\mathcal A_n|)(1+\log z)$. Also,
\[
 \eta(1+1/u)<\min\{1/4,1/(2\nu)\}\le\delta,
 \qquad
 h_n\lesssim p^{-\eta(1+1/u)}.
\]
The first inequality uses $u\ge4$, $\nu>1$ and
$\xi/v-1/2=1/\{2(\nu-v)\}$. Lemma~\ref{tf:lemma-spatial-maxima}
and the Gaussian variance bound in Lemma~\ref{tf:lemma-restoration}
therefore give
\begin{align*}
 &\sqrt L\left\{\big\|\,\|S-S^B\|_\infty\big\|_u
              +\big\|\,\|G-G_B\|_\infty\big\|_u\right\}\\
 &\qquad\lesssim L h_n+\sqrt D\,p^{-\delta}\Phi(p)
 \lesssim Lp^{-\eta(1+1/u)}+z^{-\delta}(1+\log z)
 \lesssim z^{-\eta(1+1/u)}.
\end{align*}
Here we used $L\lesssim M_\xi^{\eta(1+1/u)}$ and
$\delta>\eta(1+1/u)$ to absorb the logarithmic factors.
The bound $\big\|\,\|G-G_B\|_\infty\big\|_u\lesssim h_n\sqrt L$
follows by integrating the Gaussian union bound. Taking $x=z^{-\eta}/\sqrt L$
in Steps~1 and~3, Markov's inequality bounds both exceptional
probabilities by $Cz^{-\eta}$. The shift in Step~4 has the same cost
by~\eqref{tf:anti-concentration}.

For the independent blocks, the other bound in
Lemma~\ref{tf:lemma-spatial-maxima} gives
\begin{align*}
 \sqrt L\max_j\big\|\,\|V_j\|_\infty\big\|_u
 &\lesssim L+\sqrt D\,\Phi(p)(N/p)^\delta\\
 &\lesssim L+M_\xi^{4\eta\delta}
              z^{-(1-4\eta)\delta}(1+\log z)
 \lesssim M_\xi^{4\eta\theta}.
\end{align*}
The last inequality uses $\delta\le\theta$, $4\eta<1$ and
$\log(eM_\xi)\asymp L$.

Take $B=C M_\xi^{4\eta\theta}/\sqrt L$.
Since $M_\xi\ge D^{q/(q-4)}=D^{1/(2\theta)}$ and $L=\log(e|\mathcal A_n|)$,
\[
 \frac{M_\xi^{4\eta\theta}}{\sqrt L}
 \ge \frac{D^{2\eta}}{\sqrt L}
 =|\mathcal A_n|^{8\eta/q}L^{2\eta-1/2}
 \gtrsim |\mathcal A_n|^{4\eta/q}.
\]
Thus, for $C$ sufficiently large, $B\ge|\mathcal A_n|^\varepsilon$
with $\varepsilon=4\eta/q>0$. By~\eqref{tf:block-moment}, the coordinate
fourth moments are uniformly bounded. The envelope bound in
Lemma~\ref{tf:lemma-independent} now gives
\[
 d_K(\max_a S_a^B,\max_a G_{B,a})
 \lesssim \left\{\frac{(B^2L)^{q/(q-4)}}{N}\right\}^{1/4}
 \lesssim \left(\frac{M_\xi^{4\eta}}{N}\right)^{1/4}
 \lesssim z^{-\eta},
\]
since $q/(q-4)=1/(2\theta)$. Finally, $D^{q/(q-4)}\le M_\xi$ gives
$\rho_q(p)\le z^{-1/4}\le z^{-\eta}$ for the reference in Step~4.
Combining these estimates as in Step~4 yields
\[
 d_K\{T(\H),\sqrt{\chi_n}\,T^z(\H)\}
 \lesssim (M_\xi/p)^\eta+\mathcal R_{\mathrm{cov}}.
\]

It remains to bound $\mathcal R_{\mathrm{cov}}$ in~\eqref{tf:Rcov}.
Write $m=n\underline b_{\H}\ge1$ and
$\gamma=(\xi-v/2)/(\xi+v/2)$. Taking
$R_0=\lceil m^{1/(\xi+v/2)}\rceil$ gives
\[
 \bar\kappa(R_0)\le R_0^{v/2-\xi}\le m^{-\gamma},
 \qquad
 \frac{(1+R_0)^v}{m}\le 4^v m^{v/(\xi+v/2)-1}=4^v m^{-\gamma}.
\]
It follows that $\Delta_n\lesssim m^{-\gamma}$ and
\begin{equation}
 \mathcal R_{\mathrm{cov}}
 \lesssim \left\{\frac{\log^2(2nH)}
 {(n\underline b_{\H})^{(2\xi-v)/(2\xi+v)}}\right\}^{1/3}.
 \label{tf:Rcov-rate}
\end{equation}
Since $p=|\L_n|$ and $u=q/2$, this proves~\eqref{tf:dimension-bound}.
\end{proof}

\medskip\noindent\emph{Comparison with the independent case.}
For a specified blocking construction, \eqref{tf:optimized-bound}
implies that the approximation error tends to zero if
\begin{equation}
 D^{q/(q-4)}=o(N),\qquad \mathcal R_{\mathrm{cov}}\longrightarrow0,
 \qquad |\mathcal A_n| h_n^{q/2}\log^{q/4}(2|\mathcal A_n|)\longrightarrow0.
\label{eq_thm_GA_o1_hd}
\end{equation}
To see how spatial dependence affects this bound, recall that
$\mathcal R^{\mathrm{ind}}(\H)=\rho_q(p)+\mathcal R_{\mathrm{cov}}^0$.
We can rewrite~\eqref{tf:optimized-bound} as
\begin{equation}
 d_K\{T(\H),\sqrt{\chi_n}\,T^z(\H)\}
 \lesssim \mathcal R^{\mathrm{ind}}(\H)+\mathcal P_n+\mathcal B_n,
 \label{eq_GA_decomposition}
\end{equation}
where
\begin{align*}
 \mathcal P_n&=\mathcal R_{\mathrm{cov}}-\mathcal R_{\mathrm{cov}}^{0}\ge0,\\
 \mathcal B_n&=\rho_q(N)-\rho_q(|\L_n|)
  +\left\{|\mathcal A_n| h_n^{q/2}\log^{q/4}(2|\mathcal A_n|)\right\}^{2/(q+2)}\ge0.
\end{align*}
Here $\mathcal P_n$ is the increase in the covariance comparison bound,
and $\mathcal B_n$ accounts for the reduction from $p$ locations to $N$
independent blocks and the error of replacing $S$ by $S^B$.
Both terms are nonnegative since $\Delta_n\ge1/(n\underline b_{\H})$
and $N\le p$. By~\eqref{tf:Rcov-rate},
$\mathcal R_{\mathrm{cov}}/\mathcal R_{\mathrm{cov}}^{0}\lesssim
(n\underline b_{\H})^{v/\{3(\xi+v/2)\}}$.
If spatial truncation is exact at a fixed radius $\varrho$, taking
$R_0=\varrho$ in~\eqref{tf:Rcov} gives
$\Delta_n\le(1+\varrho)^v/(n\underline b_{\H})$, so
$\mathcal R_{\mathrm{cov}}\lesssim\mathcal R_{\mathrm{cov}}^0$.
Under own-column dependence, singleton blocks with $r=0$ give
$\mathcal P_n=\mathcal B_n=0$.

\subsection{Proofs of Corollaries~\ref{cor_GA_indep}, \ref{cor_power_hd}, and~\ref{cor:subgaussian-GA}}
\label{app:thm5}

\begin{proof}[Proof of Corollary~\ref{cor_GA_indep}]
Under own-column dependence, $\epsilon_k(\bbell)$ is unaffected by
$\eta_{0,z}$ for $z\ne\bbell$, so $d_q(k,u)=0$ for $u\neq0$. Replacing the
single cell $\eta_{0,\bbell}$ has the same effect on $\epsilon_k(\bbell)$
as replacing the whole innovation field at time zero, so
$d_q(k,0)=\sup_{n,\bbell}\theta_{k,\bbell,q}/\sigma(\bbell)$.
Assumption~\ref{asm_nonli_temp_dep} gives
$\theta_{k,\bbell,q}/\sigma(\bbell)
\le\sigma(\bbell)^{-1}\sum_{j\ge k}\theta_{j,\bbell,q}
\le c_1(1\vee k)^{-\beta}$ uniformly in $n$ and $\bbell$. Hence the
left-hand side of~\eqref{tf:spatial-condition} is at most
$c_1\sum_{k\ge0}(1\vee k)^{-\beta}<\infty$ for $m=0$ and equals zero for
$m\ge1$. Assumption~\ref{asm_nonli_sec_dep} therefore holds with
$\xi=\max(1,v/2)+1$ and a constant depending only on $c_1$ and $\beta$,
so the constant in Theorem~\ref{thm_GA_hd} depends only on $q,v,c_1,\beta$.
Distinct components are independent, so $R$ is the identity and
$\chi_n=1$.

Spatial truncation is exact at radius zero. Taking $r=0$ and singleton
blocks gives $C_B=1$, $N=|\L_n|$, $E_n=\emptyset$, and $h_n=0$.
The choice $R_0=0$ in~\eqref{tf:Rcov} attains the minimum
$\Delta_n=1/(n\underline b_{\H})$, so that
$\mathcal R_{\mathrm{cov}}=\mathcal R_{\mathrm{cov}}^{0}$.
The claim follows from~\eqref{tf:optimized-bound}.
\end{proof}

\begin{remark}[Own-column representations of independent components]
\label{rem:own-column}
Suppose that the component processes of the form
\eqref{eq_innovation_field} are mutually independent and satisfy
Assumptions~\ref{asm_finite_moment_hd} and~\ref{asm_nonli_temp_dep}.
For each $\bbell\in\L_n$, let
$\{\boldsymbol\eta^{(\bbell)}_t\}_{t\in\ZZ}$ be an independent copy of the
whole innovation-row sequence, and place $\boldsymbol\eta^{(\bbell)}_t$ in
the single cell $(t,\bbell)$; a single uniform random variable can encode
such a countable family, so scalar innovations suffice. Define
$\tilde\epsilon_t(\bbell)=g_{\bbell}(\boldsymbol\eta^{(\bbell)}_s:s\le t)$.
Each $\tilde\epsilon(\bbell)$ has the law of $\epsilon(\bbell)$, and the
components are independent, so the joint laws coincide. Replacing the
innovation field at time zero in the new representation replaces
$\boldsymbol\eta^{(\bbell)}_0$, that is, the whole original innovation
row at time zero for component $\bbell$. Hence the temporal coefficients
are unchanged, and the new representation has own-column dependence.
Since $T(\H)$, $\sigma(\bbell)$, and $c_b(\bbell)$ depend only on the
joint law of the noise, Corollary~\ref{cor_GA_indep} applies to all
mutually independent component processes of the form
\eqref{eq_innovation_field} that satisfy
Assumptions~\ref{asm_finite_moment_hd} and~\ref{asm_nonli_temp_dep}.
\end{remark}

\begin{proof}[Proof of Corollary~\ref{cor_power_hd}]
By~\eqref{tf:dimension-conditions}, $D^{q/(q-4)}\le M_\xi=o(|\L_n|)$,
so~\eqref{tf:rho} gives $\rho_q(|\L_n|)=o(1)$. Under cross-sectional
independence, the same conclusion follows directly
from~\eqref{eq_thm_GA_o1_indep}. By~\eqref{tf:iid-GA},
$\sqrt{\chi_n}\,T^z(\H_{\mathrm{exh}})$ is within
$C\rho_q(|\L_n|)$ in Kolmogorov distance of
$\max_aG^\circ_a$, the maximum of at most $nH$ centered Gaussian
coordinates with variance $2\chi_n\le C$. For $u\ge0$, the Gaussian
tail bound gives
\[
 \PP\{\sqrt{\chi_n}\,T^z(\H_{\mathrm{exh}})>u\}
 \le nH\exp\{-u^2/(4\chi_n)\}+o(1).
\]
Using $H\le n$ and $\chi_n\le C$, we obtain
$\omega_n=\sqrt{\chi_n}\,\omega_{\alpha,n}\le C_\alpha\sqrt{\log n}$
for all sufficiently large $n$.

Choose a deterministic index $k$ maximizing
$\Delta_k|\Lambda^{-1}\gamma_k|_2^2$ and take $b=m/n$ with
$m=\min\{\Delta_k,\lfloor(n-1)/2\rfloor\}$.
Since $m_n\le\Delta_k\le n/2$ and $m_n=o(n)$, we have
$b\in\H_{\mathrm{exh}}$ and $nb\asymp\Delta_k$ for all sufficiently large $n$.
The bound $nb\le\Delta_k$ ensures that each window at $\tau_k$ lies
within its adjacent constant-mean segment, so the mean gap is $\gamma_k$.
Define
\[
    D(\bbell)=
    \sqrt{\frac{nb}{2}}\,
    \frac{\bar\epsilon_{\tau_k,b}^{+}(\bbell)
          -\bar\epsilon_{\tau_k,b}^{-}(\bbell)}
         {\sigma(\bbell)}.
\]
Then $\EE D(\bbell)=0$ and
$\EE D(\bbell)^2=c_b(\bbell)$. Expanding the squared gaps yields
\begin{align*}
    T_{\tau_k,b}
    &=
    \frac{nb}{2\sqrt{|\L_n|}}
        |\Lambda^{-1}\gamma_k|_2^2
    +\frac{1}{\sqrt{|\L_n|}}
        \sum_{\bbell\in\L_n}
        \{D(\bbell)^2-\EE D(\bbell)^2\}
    +
    \sqrt{\frac{2nb}{|\L_n|}}
        \sum_{\bbell\in\L_n}
        \frac{\gamma_{k,\bbell}}{\sigma(\bbell)}
        D(\bbell).
\end{align*}

By Lemma~\ref{tf:lemma-quadratic},
\[
    \left\|
        \frac{1}{\sqrt{|\L_n|}}
        \sum_{\bbell\in\L_n}
        \{D(\bbell)^2-\EE D(\bbell)^2\}
    \right\|_2
    \le C.
\]
For the signal--noise term, the spatial dependence
assumption and $\xi>v/2$ imply, by summing over dyadic
spatial shells,
\[
    \sum_{j\ge0}\sum_{u\in\ZZ^v}d_q(j,u)<\infty.
\]
Since the normalized gap weights have squared sum one,
Lemma~\ref{tf:lemma-inputs} and Young's convolution
inequality give
\[
    \left\|
        \sum_{\bbell\in\L_n}
        \frac{\gamma_{k,\bbell}}{\sigma(\bbell)}
        D(\bbell)
    \right\|_2
    \le
    C|\Lambda^{-1}\gamma_k|_2
    \sum_{j\ge0}\sum_{u\in\ZZ^v}d_q(j,u)
    \le C|\Lambda^{-1}\gamma_k|_2.
\]
Therefore
\[
    T_{\tau_k,b}
    =
    \frac{nb}{2\sqrt{|\L_n|}}
        |\Lambda^{-1}\gamma_k|_2^2
    +O_{\PP}(1)
    +O_{\PP}\left(
        \sqrt{\frac{nb}{|\L_n|}}
        |\Lambda^{-1}\gamma_k|_2
    \right).
\]
The signal condition and $nb\asymp\Delta_k$ imply
\[
    \frac{nb}{2\sqrt{|\L_n|}}
        |\Lambda^{-1}\gamma_k|_2^2
    \gg\sqrt{\log n}.
\]
Moreover, dividing the two random terms by this signal gives
\[
    O_{\PP}\left(
        \frac{\sqrt{|\L_n|}}
             {nb|\Lambda^{-1}\gamma_k|_2^2}
    \right)
    +
    O_{\PP}\left(
        \frac{1}{\sqrt{nb}\,|\Lambda^{-1}\gamma_k|_2}
    \right)
    =o_{\PP}(1).
\]
Thus $T_{\tau_k,b}$ exceeds $\omega_n$ with
probability tending to one. Finally,
$T(\H_{\mathrm{exh}})\ge T_{\tau_k,b}$, so
\[
    \PP\{T(\H_{\mathrm{exh}})>\omega_n\}
    \longrightarrow1.\qedhere
\]
\end{proof}
\goodbreak

\begin{corollary}[Gaussian approximation for sub-Gaussian contrasts]
\label{cor:subgaussian-GA}
Suppose the assumptions of Theorem~\ref{thm_GA_hd} hold. Assume further
that, uniformly over $n$, $a\in\mathcal A_n$, $\bbell\in\L_n$ and integers $r\ge0$,
\[
 \|D_a(\bbell)\|_{\psi_2}\le C,\qquad
 \|D_a(\bbell)-D_a^{(r)}(\bbell)\|_{\psi_2}\le C(1\vee r)^{-\xi},
\]
where $\|Y\|_{\psi_s}=\inf\{u>0:\EE\exp((|Y|/u)^s)\le2\}$.
Write $L=\log(e|\mathcal A_n|)$. Under $\mathscr H_0$, for any blocking construction
satisfying~\eqref{tf:geometry} and any $t\ge1$,
\[
 d_K\{T(\H),\sqrt{\chi_n}\,T^z(\H)\}
 \lesssim
 \left\{\frac{L^3\log^3(eN)}{N}\right\}^{1/2}
 +\mathcal R_{\mathrm{cov}}+h_n(L+t)\sqrt L+e^{-t}.
\]
Under own-column dependence, only the first sub-Gaussian bound is needed.
With singleton blocks the bound reduces to
$\{L^3\log^3(e|\L_n|)/|\L_n|\}^{1/2}+\mathcal R_{\mathrm{cov}}^0$.
\end{corollary}
\begin{proof}
Steps~1--4 for specified blocks in the proof of Theorem~\ref{thm_GA_hd}
carry over. Factoring the
difference of squares and using Bernstein's inequality within each
class in Lemma~\ref{tf:lemma-quadratic} yields~\eqref{tf:block-Ls}
and~\eqref{tf:block-moment} in the $\psi_1$ norm. In Steps~1 and~3,
take $x=C h_n(L+t)$ if $h_n>0$. If $h_n=0$, then $S=S^B$ and
$G=G_B$ almost surely, so we let $x\downarrow0$ in Step~4.
For the independent blocks we use
the sub-exponential bound of \textcite[Corollary~2, (6)]{chernozhukov2026sharp}
with the standardization in Lemma~\ref{tf:lemma-independent} and
Gaussian width $O(\sqrt L)$. This gives the first term, which also
bounds the error in Step~4 with $|\L_n|\ge N$ independent summands.
For Remark~\ref{rem:subgaussian-dimension}, choose $N$ with
$L^3\log^3(e|\L_n|)=o(N)$ and $NL^{3\nu}=o(|\L_n|)$.
The same block construction gives $h_nL^{3/2}=o(1)$, so $t$ can
diverge sufficiently slowly. For singleton blocks under own-column
dependence, $h_n=0$ and we let $t\to\infty$.
\end{proof}
\subsection{Proofs of Theorem \ref{thm_consistency_dep} and Corollary \ref{cor_jump_hd}}
\label{app:consistency-dep}

Write $m=nb$ and let $\Delta_{\epsilon,\bbell}(i)$ and
$\Delta_{\mu,\bbell}(i)$ denote the right minus left window averages
of $\epsilon_t(\bbell)$ and $\mu_{\bbell}(t/n)$, respectively,
suppressing the dependence on $b$. Expanding the square in
\eqref{eq_T} and using the definition of $c_b(\bbell)$ gives
\begin{align}
\label{eq:Tibdecompose_hdim}
    T_{i,b}
    &=\frac{m}{2\sqrt{|\L_n|}}\sum_{\bbell\in\L_n}
      \frac{1}{\sigma^2(\bbell)}
      \Big[
        \EE_0\{\Delta_{\epsilon,\bbell}(i)^2\}
        +\Delta_{\mu,\bbell}(i)^2
        +2\Delta_{\epsilon,\bbell}(i)\Delta_{\mu,\bbell}(i)
      \Big]\nonumber\\
    &=\II_1(i)+\II_2(i)+\II_3(i).
\end{align}
The projection argument and Burkholder's inequality give,
for any finitely supported deterministic sequence $(a_t)$,
\[
    \left\|
        \sum_t a_t\frac{\epsilon_t(\bbell)}{\sigma(\bbell)}
    \right\|_q
    \lesssim
    \left(\sum_t a_t^2\right)^{1/2}.
\]
In particular,
$\|\Delta_{\epsilon,\bbell}(i)/\sigma(\bbell)\|_q
\lesssim m^{-1/2}$,
uniformly over $i,b,\bbell$.
Lemma~\ref{lemma:uniform_noise_dep} controls the noise terms uniformly
by applying the maximal inequality from the proof of
Lemma~\ref{tf:lemma-spatial-maxima} to the full spatial sum.
Outside this step, we use the dimension requirement only through
$\log n/\sqrt{|\L_n|}\to0$. Indeed, $|\mathcal A_n|\ge n/2$ eventually
and
\[
 \log^2 n=o(|\mathcal A_n|^{4/(q-4)}),\qquad
 |\mathcal A_n|^{4/(q-4)}\le D^{q/(q-4)}\le M_\xi=o(|\L_n|).
\]
Under own-column dependence, Assumption~\ref{asm_nonli_sec_dep} holds
for arbitrarily large $\xi$, so we can take $M_\xi=D^{q/(q-4)}$
as in Remark~\ref{rem:indep-power-consistency}.

\begin{lemma}[Uniform noise bounds under spatial dependence]
\label{lemma:uniform_noise_dep}
Suppose that Assumptions~\ref{asm_finite_moment_hd}--\ref{asm_nonli_sec_dep}
and~\ref{asm_delocal} hold and that $M_\xi=o(|\L_n|)$.
Take $\H=\H_{\mathrm{exh}}$ with $m_n=o(n)$.

Use the decomposition
$T_{i,b}=\II_1(i)+\II_2(i)+\II_3(i)$ in
\eqref{eq:Tibdecompose_hdim}, where dependence on $b$
is suppressed, and write $m=nb$.
Then
\begin{equation}
\label{eq:dep_noise_uniform}
    \max_{b\in\H}\max_{i\in\mathcal I_b}
    |\II_1(i)|
    =O_{\PP}(\sqrt{\log n}).
\end{equation}

For every true change $\tau_k$, bandwidth $b\in\H$, and
$i\in\mathcal I_b$ with $1\le\delta=|i-\tau_k|<m$ and
$m+\delta\le\Delta_k$, we have
\begin{align}
    |\II_1(i)-\II_1(\tau_k)|
    &=
    O_{\PP}\left(
        \sqrt{\frac{\delta}{m}\log n}
    \right),
    \label{eq:dep_quadratic_increment}\\
    |\II_3(i)-\II_3(\tau_k)|
    &=
    O_{\PP}\left(
        \frac{\sqrt{\delta}\,
              |\Lambda^{-1}\gamma_k|_2}
             {\sqrt{|\L_n|}}
        \sqrt{\log n}
    \right).
    \label{eq:dep_linear_increment}
\end{align}
Moreover, writing
$\Delta_{\epsilon,\bbell}(i)
=\bar\epsilon_{i,b}^{+}(\bbell)
 -\bar\epsilon_{i,b}^{-}(\bbell)$, we have
\begin{equation}
\label{eq:dep_weighted_window}
    \left|
        \sum_{\bbell\in\L_n}
        \frac{\gamma_{k,\bbell}}{\sigma^2(\bbell)}
        \Delta_{\epsilon,\bbell}(i)
    \right|
    =
    O_{\PP}\left(
        \frac{|\Lambda^{-1}\gamma_k|_2}{\sqrt m}
        \sqrt{\log n}
    \right)
\end{equation}
for the triples satisfying
\[
    |i-\tau_k|\le\Delta_k
    \quad\text{or}\quad
    \bigl||i-\tau_k|-m\bigr|\le\Delta_k.
\]
All bounds hold simultaneously over their indicated indices.
\end{lemma}

\begin{proof}
Write $p=|\L_n|$, $A=|\mathcal A_n|$ and $L=\log(eA)$.
For the exhaustive grid with $m_n=o(n)$, we have $A\asymp nH$
and $L\asymp\log n$.
For finitely supported deterministic temporal weights $u$,
write
\[
    D_u(\bbell)
    =\sum_t u(t)\frac{\epsilon_t(\bbell)}{\sigma(\bbell)},
\]
and define $D_u^{(r)}$ using the spatially truncated
noise in~\eqref{tf:truncation} for each integer $r\ge0$.
The temporal projection argument and the proof of
Lemma~\ref{tf:lemma-spatial-gap} give
\[
    \|D_u(\bbell)\|_q+\|D_u^{(r)}(\bbell)\|_q
    \le C\|u\|_2,
    \qquad
    \|D_u(\bbell)-D_u^{(r)}(\bbell)\|_q
    \le C(1\vee r)^{-\xi}\|u\|_2.
\]
These bounds require only the squared sum of the weights
and therefore apply to normalized window increments
as well as full window gaps.

Consider a family of centered fields $F_a(\bbell)$,
with $O(nH)$ coordinates, of either form
\[
    a_{\bbell}D_u(\bbell),
    \qquad
    D_u(\bbell)D_{u'}(\bbell)
       -\EE\{D_u(\bbell)D_{u'}(\bbell)\},
\]
where
$\sup_{\bbell}|a_{\bbell}|\le C$ and
$\|u\|_2+\|u'\|_2\le C$.
The weights and coefficients may vary with the coordinate.
Define $F_a^{(r)}$ by spatially truncating the linear
factors and centering each product by its own expectation.
The preceding bounds and H\"older's inequality imply
\[
    \sup_{a,\bbell}
    \bigl\{\|F_a(\bbell)\|_{q/2}
          +\|F_a^{(r)}(\bbell)\|_{q/2}\bigr\}
    \le C,
    \qquad
    \sup_{a,\bbell}
    \|F_a(\bbell)-F_a^{(r)}(\bbell)\|_{q/2}
    \le C(1\vee r)^{-\xi}.
\]
These moment bounds allow us to repeat the argument for the full
sum in the proof of Lemma~\ref{tf:lemma-spatial-maxima}.
Indeed, at each dyadic scale $R\ge1$, the increment
$F_a^{(2R)}(\bbell)-F_a^{(R)}(\bbell)$ has $L^{q/2}$ norm
$O(R^{-\xi})$ and depends only on innovation columns within distance
$R$ of $\bbell$. The same partition into residue classes therefore
gives independence within each class. Summing over scales, including
the initial field $F_a^{(1)}$, yields
\[
 \left\|\max_a\left|p^{-1/2}\sum_{\bbell\in\L_n}F_a(\bbell)\right|
 \right\|_{q/2}
 \lesssim \sqrt L+A^{2/q}p^{-d}\Phi(p),
 \qquad d=\min\{1/2-2/q,\xi/v-1/2\},
\]
where $\Phi$ is defined in Lemma~\ref{tf:lemma-spatial-maxima}.
Here the number of coordinates is $O(A)$.
Since $M_\xi^d=A^{2/q}\sqrt L\,\Phi(A)$ and
$\log(eM_\xi)\asymp L$, setting $z=p/M_\xi\to\infty$ gives
\[
 A^{2/q}p^{-d}\Phi(p)
 =\frac{z^{-d}}{\sqrt L}\frac{\Phi(p)}{\Phi(A)}
 \lesssim \frac{z^{-d}(1+\log z)}{\sqrt L}
 =o(L^{-1/2}).
\]
Consequently,
\begin{equation}
\label{eq:dep_general_max}
    \max_a
    \left|
        \frac1{\sqrt{|\L_n|}}
        \sum_{\bbell\in\L_n}F_a(\bbell)
    \right|
    =O_{\PP}(\sqrt{\log n}).
\end{equation}

We now apply this bound to the required fields.
For \eqref{eq:dep_noise_uniform}, take the centered
square of the normalized gap.

For \eqref{eq:dep_quadratic_increment}, factor the
difference of squares and use the temporal weights
\[
    u=\sqrt{\frac m\delta}
        (w_{i,b}-w_{\tau_k,b}),
    \qquad
    u'=w_{i,b}+w_{\tau_k,b}.
\]
Here $w_{i,b}=w_a$ in~\eqref{tf:weights} with $a=(i,b)$. Shifting the center
by $\delta<m$ changes at most $3\delta$ coefficients of $w_a$, each by at most
$\sqrt{2/m}$, which gives
$\|u\|_2+\|u'\|_2\le C$.
Thus the normalized increment
$\sqrt{m/\delta}\{\II_1(i)-\II_1(\tau_k)\}$
has the form covered by \eqref{eq:dep_general_max}.

For the linear terms, use the spatial coefficients
\[
    a_{\bbell}
    =
    \frac{\sqrt{|\L_n|}\,\gamma_{k,\bbell}}
         {\sigma(\bbell)|\Lambda^{-1}\gamma_k|_2},
    \qquad
    \sup_{\bbell}|a_{\bbell}|\le\varkappa.
\]
Write $g_i$ for the temporal weights of $\Delta_{\epsilon,\bbell}(i)$.
For \eqref{eq:dep_weighted_window}, the normalized weights are
$\sqrt m\,g_i$. For \eqref{eq:dep_linear_increment}, the condition
$m+\delta\le\Delta_k$ ensures that only $\tau_k$ contributes to the
mean gap at $i$, with weight $1-\delta/m$. Thus the normalized weights are
\[
    \frac{(m-\delta)g_i-mg_{\tau_k}}{\sqrt{\delta}}
    =\frac{m(g_i-g_{\tau_k})}{\sqrt{\delta}}-\sqrt{\delta}\,g_i.
\]
Both families have bounded $\ell^2$ norms since
$\|g_i\|_2=\sqrt{2/m}$ and
$\|g_i-g_{\tau_k}\|_2\lesssim\sqrt{\delta}/m$.
Indeed, shifting the center by $\delta<m$ changes at most $3\delta$
coefficients, each by at most $2/m$.

For each $b$, the local increments at $\tau_k$ involve only indices
with $\delta\le\min\{m,\Delta_k-m\}\le\Delta_k/2$.
Thus their neighborhoods have disjoint interiors. Both the local
increments and the weighted full-window terms involve $O(nH)$
triples $(i,k,b)$ since $\sum_k\Delta_k\le n$.
Applying \eqref{eq:dep_general_max} to these families
proves all the stated uniform bounds.
\end{proof}

\begin{lemma}
\label{lemma:loc_consistency_hdim}
Suppose the conditions of Lemma~\ref{lemma:uniform_noise_dep} hold.
Let $\tau$ be a true change with jump vector $\gamma$ and local spacing
$\Delta$. For $b\in\H_{\mathrm{exh}}$, write $m=nb$ and let
$\hat\tau\in\mathcal I_b$ satisfy
\[
    |\hat\tau-\tau|<m,\qquad
    m+|\hat\tau-\tau|\le\Delta,\qquad
    T_{\hat\tau,b}\ge T_{\tau,b}.
\]
Then, uniformly over all such changes, bandwidths and centers,
\[
    |\hat\tau-\tau|\,|\Lambda^{-1}\gamma|_2^2
    =O_{\PP}\left\{
        \left(\frac{|\L_n|}{m|\Lambda^{-1}\gamma|_2^2}+1\right)\log n
    \right\}.
\]
If $m|\Lambda^{-1}\gamma|_2^2/\sqrt{|\L_n|}\gg\sqrt{\log n}$,
then $|\hat\tau-\tau|=o_{\PP}(m)$.
\end{lemma}

\begin{proof}[Proof of Lemma~\ref{lemma:loc_consistency_hdim}]
Write $\delta=|i-\tau|$ and consider $1\le\delta<m$ with
$m+\delta\le\Delta$. Both windows at $i$ lie within the two
segments adjacent to $\tau$, so their mean gap is
$(1-\delta/m)\gamma$.
Consequently,
\begin{align*}
    \II_2(\tau)-\II_2(i)
    &=
    \frac{m}{2\sqrt{|\L_n|}}
    \left\{1-\left(1-\frac{\delta}{m}\right)^2\right\}
    |\Lambda^{-1}\gamma|_2^2\\
    &=
    \left(
        \frac{\delta}{\sqrt{|\L_n|}}
        -\frac{\delta^2}{2m\sqrt{|\L_n|}}
    \right)|\Lambda^{-1}\gamma|_2^2
    \ge
    \frac{\delta|\Lambda^{-1}\gamma|_2^2}
         {2\sqrt{|\L_n|}}.
\end{align*}

Now set $i=\hat\tau$. The case $\delta=0$ is immediate.
Otherwise, $T_{\hat\tau,b}\ge T_{\tau,b}$ gives
\[
    \frac{\delta|\Lambda^{-1}\gamma|_2^2}
         {2\sqrt{|\L_n|}}
    \le
    |\II_1(\hat\tau)-\II_1(\tau)|
    +
    |\II_3(\hat\tau)-\II_3(\tau)|.
\]
Dividing by $\sqrt{\delta}$ and using
\eqref{eq:dep_quadratic_increment} and \eqref{eq:dep_linear_increment}
of Lemma~\ref{lemma:uniform_noise_dep} gives
\[
    \sqrt{\delta}\,|\Lambda^{-1}\gamma|_2^2
    =
    O_{\PP}\left\{
        \left(
            \sqrt{\frac{|\L_n|}{m}}
            +|\Lambda^{-1}\gamma|_2
        \right)\sqrt{\log n}
    \right\}.
\]
Squaring and dividing by $|\Lambda^{-1}\gamma|_2^2$
proves
\[
    |\hat\tau-\tau|\,|\Lambda^{-1}\gamma|_2^2
    =
    O_{\PP}\left\{
        \left(
            \frac{|\L_n|}
                 {nb|\Lambda^{-1}\gamma|_2^2}
            +1
        \right)\log n
    \right\}.
\]
Finally, the localization bound implies
\[
    \frac{|\hat\tau-\tau|}{nb}
    =
    O_{\PP}\left\{
        \frac{|\L_n|\log n}
             {(nb)^2|\Lambda^{-1}\gamma|_2^4}
        +
        \frac{\log n}
             {nb|\Lambda^{-1}\gamma|_2^2}
    \right\}
    =o_{\PP}(1).
\]
Here we used the stated signal condition and
$\log n/\sqrt{|\L_n|}\to0$, as established before
Lemma~\ref{lemma:uniform_noise_dep}.
\end{proof} 

\begin{proof}[Proof of Theorem~\ref{thm_consistency_dep}]
As in the proof of Theorem~\ref{thm_consistent_1d}, we may take
$0<\eta\le1$. For each true change $\tau_j$, define
\[
    m_j^\dagger=\left\lfloor\frac{\Delta_j}{1+\eta}\right\rfloor.
\]
By Assumption~\ref{asm_break_separation_hd} and $\Delta_j\le n/2$,
we have $m_n\le m_j^\dagger<n/2$, so
$m_j^\dagger/n\in\H_{\mathrm{exh}}$ and $m_j^\dagger\asymp\Delta_j$.
We follow Algorithm~\ref{algo_1d} through the integer
window sizes $m=nb$ in increasing order and through
every inner-loop selection.

At the start of each window size $m$, we maintain that
every change with $m_j^\dagger<m$ has already been
detected. All estimates selected so far have distinct
nearest-change indices
\[
    r^*=\arg\min_{1\le j\le K}|\hat\tau_r-\tau_j|.
\]
For each such estimate, write
$m_r=n\hat b_r$ and
$\delta_r=|\hat\tau_r-\tau_{r^*}|$.
We also maintain
\begin{equation}
    \label{eq:hd_recorded_window_properties}
    m_r\le m_{r^*}^\dagger,
    \qquad
    \frac{m_r|\Lambda^{-1}\gamma_{r^*}|_2^2}
         {\sqrt{|\L_n|}}
    \gtrsim\omega,
\end{equation}
and the uniform localization bound
\begin{equation}
    \label{eq:hd_induction_localization}
    \delta_r|\Lambda^{-1}\gamma_{r^*}|_2^2
    =
    O_{\PP}\left\{
        \left(
            \frac{|\L_n|}
                 {m_r|\Lambda^{-1}\gamma_{r^*}|_2^2}
            +1
        \right)\log n
    \right\}.
\end{equation}
The initial statement is vacuous because no estimate
has been selected and $m_j^\dagger\ge m_n$ for every $j$.

For the subsequent induction, we also use uniform bounds
for weighted full-window noise sums. Consider triples $(i,k,b)$ with
$b\in\H$, $i\in\mathcal I_b$, and $1\le k\le K$ satisfying
\begin{equation}
    \label{eq:weighted_window_indices}
    |i-\tau_k|\le\Delta_k
    \quad\text{or}\quad
    \bigl||i-\tau_k|-nb\bigr|\le\Delta_k.
\end{equation}
There are $O(nH)$ such triples because
$\sum_{k=1}^K\Delta_k\le n$.
Thus \eqref{eq:dep_weighted_window} in
Lemma~\ref{lemma:uniform_noise_dep} yields
\begin{equation}
    \label{eq:weighted_noise_full_window}
    \left|
        \sum_{\bbell\in\L_n}
        \frac{\gamma_{k,\bbell}}{\sigma^2(\bbell)}
        \Delta_{\epsilon,\bbell}(i)
    \right|
    =
    O_{\PP}\left\{
        \frac{|\Lambda^{-1}\gamma_k|_2}{\sqrt{nb}}
        \sqrt{\log n}
    \right\},
\end{equation}
uniformly over the triples in
\eqref{eq:weighted_window_indices}.

Fix $\varepsilon>0$. By Lemma~\ref{lemma:uniform_noise_dep}, we can
choose a constant so that all its bounds hold simultaneously with
probability at least $1-\varepsilon$ for all sufficiently large $n$.
On this event, the proof of Lemma~\ref{lemma:loc_consistency_hdim}
gives the same localization constant at every step of the induction.
We use stochastic order notation below for these uniform bounds.

Write $p=|\L_n|$ and $S_j(m)=m|\Lambda^{-1}\gamma_j|_2^2/\sqrt p$.
For a previous estimate, put $s_r=S_{r^*}(m_r)$. By
\eqref{eq:hd_recorded_window_properties} and
\eqref{eq:hd_induction_localization}, $s_r\gtrsim\omega$ and
\[
    \frac{\delta_r}{m_r}
    =O_{\PP}\left\{\frac{\log n}{s_r^2}
          +\frac{\log n}{s_r\sqrt p}\right\}=o_{\PP}(1)
\]
uniformly, since $\omega\gg\sqrt{\log n}$ and $\log n/\sqrt p\to0$.
In particular, $\delta_r=o_{\PP}(\Delta_{r^*})$.
At the current window size $m$, each undetected change $\tau_j$
satisfies $m_j^\dagger\ge m$, so $\Delta_j\ge(1+\eta)m$.
Its true center belongs to $\mathcal I_b$ and remains outside every
removal neighborhood, since
$|\tau_j-\hat\tau_r|\ge(1+\eta)m-\delta_r>m$
with probability tending to one, uniformly over $r$.

For a center $i$ outside the removal neighborhoods, put
\[
    w_j(i)=(1-|i-\tau_j|/m)_+,\qquad
    v_j=\frac{\sqrt m}{p^{1/4}}\Lambda^{-1}\gamma_j.
\]
By \eqref{eq_trend}, the mean gap at $i$ is
$\sum_j w_j(i)\gamma_j$. Hence $|v_j|_2^2=S_j(m)$ and
\[
    \II_2(i)=\frac12\left|\sum_j w_j(i)v_j\right|_2^2.
\]
Write $\II_{3,j}(i)$ for the contribution of $w_j(i)\gamma_j$
to $\II_3(i)$. By \eqref{eq:weighted_noise_full_window},
\begin{equation}
    \label{eq:hd_weighted_linear}
    |\II_{3,j}(i)|
    =O_{\PP}\left\{w_j(i)|v_j|_2
              \sqrt{\frac{\log n}{\sqrt p}}\right\}
\end{equation}
whenever $w_j(i)>0$ and \eqref{eq:weighted_window_indices} holds.

First consider a previously detected break with $w_{r^*}(i)>0$.
Since $|i-\hat\tau_r|>m$, we have
$m w_{r^*}(i)\le\delta_r=o_{\PP}(\Delta_{r^*})$,
so \eqref{eq:hd_weighted_linear} applies. Also, $m\ge m_r$ gives
\[
    |w_{r^*}(i)v_{r^*}|_2^2
    \le s_r\left(\frac{\delta_r}{m_r}\right)^2
    =O_{\PP}\left\{\frac{\log^2 n}{s_r^3}
                    +\frac{\log^2 n}{p s_r}\right\}
    =o_{\PP}(\omega).
\]
At most one such break can lie on each side of $i$. Otherwise the
nearer one would satisfy $m w_{r^*}(i)\ge\Delta_{r^*}$.
Thus the sum $R_i$ of the vectors $w_{r^*}(i)v_{r^*}$ over previous
detections satisfies $|R_i|_2=o_{\PP}(\sqrt\omega)$, and their total
contribution to $\II_3(i)$ is $o_{\PP}(\omega)$.

Let $J_i$ contain the indices of undetected changes with $w_j(i)>0$.
There are at most two, since each has spacing at least $(1+\eta)m$.
Put
\[
    U_i=\sum_{j\in J_i}w_j(i)v_j,\qquad
    B_i=\max_{j\in J_i} S_j(m),
\]
with $B_i=0$ if $J_i$ is empty. If $J_i=\{j_1,j_2\}$, then
\[
    w_{j_1}(i)+w_{j_2}(i)
    =2-\frac{|\tau_{j_1}-\tau_{j_2}|}{m}\le1-\eta.
\]
Here the two changes lie on opposite sides of $i$, since they are at
least $(1+\eta)m$ apart.
By the triangle inequality, $|U_i|_2\le\sqrt{B_i}$ in all cases,
and $|U_i|_2\le(1-\eta)\sqrt{B_i}$ when two changes contribute.
The linear term from undetected changes vanishes if $J_i$ is empty.
Otherwise $|i-\tau_j|<m\le\Delta_j$ for $j\in J_i$, so
\eqref{eq:hd_weighted_linear} bounds this term by
$O_{\PP}\{(B_i\log n/\sqrt p)^{1/2}\}=o_{\PP}(B_i+\omega)$.
Moreover,
$|U_i^\top R_i|\le\sqrt{B_i}|R_i|_2=o_{\PP}(B_i+\omega)$.
Together with \eqref{eq:dep_noise_uniform} and
$\II_2(i)=|U_i+R_i|_2^2/2$, this yields, uniformly over available centers,
\begin{equation}
    \label{eq:hd_overlap_score}
    T_{i,b}=\tfrac12|U_i|_2^2+o_{\PP}(B_i+\omega).
\end{equation}

Suppose Algorithm~\ref{algo_1d} selects $i=\hat\tau_k$.
If $B_i\le\omega$, then \eqref{eq:hd_overlap_score} gives
$T_{i,b}\le\omega/2+o_{\PP}(\omega)$.
Thus $T_{i,b}>\omega$ implies $B_i>\omega$ with probability
tending to one. Choose $j\in J_i$ attaining $B_i$.
At $\tau_j$ only this change contributes, so $B_{\tau_j}=B_i$
and $U_{\tau_j}=v_j$. The center $\tau_j$ has not been removed.
If its score exceeds $\omega$, the selected score is at least as
large by maximality. Otherwise $T_{i,b}>\omega\ge T_{\tau_j,b}$.
Applying \eqref{eq:hd_overlap_score} at both centers therefore gives
\[
    0\le 1-\frac{|U_i|_2^2}{B_i}=o_{\PP}(1).
\]
With two contributors the difference would be at least
$1-(1-\eta)^2>0$. Hence, with probability tending to one,
$J_i=\{j\}$, and we obtain $w_j(i)=1-o_{\PP}(1)$.
It follows that $|i-\tau_j|=o_{\PP}(m)$ and, uniformly over selections,
\[
    m+|i-\tau_j|\le(1+\eta)m\le\Delta_j
\]
with probability tending to one. Thus $j=k^*$ is the unique nearest
change and has not been matched before. Since
$S_j(m)=B_i\ge\omega\gg\sqrt{\log n}$ and $m\le m_j^\dagger$,
\eqref{eq:hd_recorded_window_properties} holds for the new estimate.
Lemma~\ref{lemma:loc_consistency_hdim} now gives
\eqref{eq:hd_induction_localization}, completing the induction
over inner-loop selections.

At the end of window size $m$, every change with
$m_j^\dagger=m$ must have been detected.
Indeed, if such a change remained undetected, its true
center would still be available and would satisfy
\[
    T_{\tau_j,m_j^\dagger/n}
    =
    \frac{m_j^\dagger
          |\Lambda^{-1}\gamma_j|_2^2}
         {2\sqrt{|\L_n|}}
    \{1+o_{\PP}(1)\}
    \gg\omega,
\]
uniformly over these changes, by the signal condition
in the theorem.
The inner loop could not terminate while this candidate
remained. This proves the induction statement for the
next window size.

All true changes are therefore detected exactly once
by window size $\max_j m_j^\dagger$.
At every subsequent window, the same noise and boundary
bounds rule out further detections.
Hence, with probability tending to one,
$\hat K=K$ and the nearest-change indices $k^*$ are
all distinct. Moreover,
\[
    \max_{1\le k\le K}
    \frac{
        |\hat\tau_k-\tau_{k^*}|
        |\Lambda^{-1}\gamma_{k^*}|_2^2
    }{
        1+|\L_n|/\bigl(n\hat b_k|\Lambda^{-1}\gamma_{k^*}|_2^2\bigr)
    }
    =
    O_{\PP}(\log n),
\]
which is~\eqref{eq:hd_loc_bound}. The simplified bound stated after
the theorem follows from
$n\hat b_k\ge m_n$.
\end{proof}

\begin{proof}[Proof of Corollary~\ref{cor_jump_hd}]
Write $m_k=n\hat b_k$ and
$\delta_k=|\hat\tau_k-\tau_{k^*}|$.
All bounds below hold uniformly over the matched changes.

By \eqref{eq:hd_recorded_window_properties} and the proof of
Theorem~\ref{thm_consistency_dep}, $(1+\eta)m_k\le\Delta_{k^*}$ and
$\delta_k=o_{\PP}(m_k)$ uniformly. Thus, with probability tending
to one, $\delta_k<m_k$ and $m_k+\delta_k\le\Delta_{k^*}$ for every
matched change. The selected windows then contain no other change, and
\[
    \hat\gamma_k-\gamma_{k^*}
    =
    \bar\epsilon_{\hat\tau_k,\hat b_k}^+
    -\bar\epsilon_{\hat\tau_k,\hat b_k}^-
    -\frac{\delta_k}{m_k}\gamma_{k^*}.
\]
Expanding the squared norm and retaining the noise
centering gives
\begin{align*}
    &m_k\left\{
        \bigl|\Lambda^{-1}
            (\hat\gamma_k-\gamma_{k^*})\bigr|_2^2
        -\bar c_{\hat b_k}
    \right\}\\
    &\qquad=
    2\sqrt{|\L_n|}\,\II_1(\hat\tau_k)
    +\frac{\delta_k^2}{m_k}
        |\Lambda^{-1}\gamma_{k^*}|_2^2
    -2\delta_k
        \sum_{\bbell\in\L_n}
        \frac{\gamma_{k^*,\bbell}}{\sigma^2(\bbell)}
        \Delta_{\epsilon,\bbell}(\hat\tau_k),
\end{align*}
where $\II_1$ and $\Delta_{\epsilon,\bbell}$ are evaluated
at bandwidth $\hat b_k$.

By \eqref{eq:dep_noise_uniform}, the first term is
$O_{\PP}\{\sqrt{|\L_n|\log n}\}$ uniformly.

For the second term, use $\delta_k<m_k$ together with
\eqref{eq:hd_induction_localization} and
\eqref{eq:hd_recorded_window_properties} to obtain,
uniformly over the matched changes,
\begin{align*}
    \frac{
        \delta_k^2|\Lambda^{-1}\gamma_{k^*}|_2^2/m_k
    }{
        \sqrt{|\L_n|\log n}
    }
    &\le
    \frac{
        \delta_k|\Lambda^{-1}\gamma_{k^*}|_2^2
    }{
        \sqrt{|\L_n|\log n}
    }\\
    &=
    O_{\PP}\left\{
        \frac{\sqrt{\log n}}{\omega}
        +\sqrt{\frac{\log n}{|\L_n|}}
    \right\}
    =o_{\PP}(1).
\end{align*}
Thus the second term is
$o_{\PP}\{\sqrt{|\L_n|\log n}\}$.
Since $\log n/|\L_n|\to0$, this also implies
\[
    \frac{\delta_k^2}{m_k}
    |\Lambda^{-1}\gamma_{k^*}|_2^2
    =o_{\PP}(|\L_n|).
\]

For the cross term,
\eqref{eq:weighted_noise_full_window} gives
\begin{align*}
    &\delta_k\left|
        \sum_{\bbell\in\L_n}
        \frac{\gamma_{k^*,\bbell}}{\sigma^2(\bbell)}
        \Delta_{\epsilon,\bbell}(\hat\tau_k)
    \right|\\
    &\qquad=
    O_{\PP}\left\{
        \left(
            \frac{\delta_k^2}{m_k}
            |\Lambda^{-1}\gamma_{k^*}|_2^2
            \log n
        \right)^{1/2}
    \right\}\\
    &\qquad=
    o_{\PP}\{\sqrt{|\L_n|\log n}\}.
\end{align*}
Combining these uniform bounds gives
\[
    \max_{1\le k\le K}
    m_k\left|
        \bigl|\Lambda^{-1}
            (\hat\gamma_k-\gamma_{k^*})\bigr|_2^2
        -\bar c_{\hat b_k}
    \right|
    =
    O_{\PP}\{\sqrt{|\L_n|\log n}\}.
\]
Since $m_k\ge n\underline b_{\H}$, the conclusion follows.
\end{proof}

\begin{proof}[Proof of Remark~\ref{rem:delocal}]
Only the linear fields in Lemma~\ref{lemma:uniform_noise_dep}
depend on $\varkappa$. For these fields the normalized sum
in~\eqref{eq:dep_general_max} is
\[
 \sum_{\bbell\in\L_n} w_{a,\bbell} D_u(\bbell),\qquad
 w_{a,\bbell}=\frac{\gamma_{k,\bbell}}
 {\sigma(\bbell)|\Lambda^{-1}\gamma_k|_2},
\]
where the break index $k$ and the temporal weights $u$ may depend
on $a$. We have $\|u\|_2\le C$,
$\sum_{\bbell}w_{a,\bbell}^2=1$ and
$\max_{\bbell}|w_{a,\bbell}|\le p_*^{-1/2}$ with
$p_*=p/\varkappa^2$. We show that the maximal bound in the proof
of Lemma~\ref{lemma:uniform_noise_dep} holds with $p$ replaced by $p_*$.

Retain $A,L,d,\Phi$ from that proof and write $s=q/2$ and
$\theta=1/2-1/s$. At each dyadic scale $R\ge1$, let
\[
 Y_{\bbell,a}=R^\xi w_{a,\bbell}
 \{D_u^{(2R)}(\bbell)-D_u^{(R)}(\bbell)\}.
\]
The initial field $w_{a,\bbell}D_u^{(1)}(\bbell)$ satisfies
the same bounds as the increment at $R=1$. Since
$\|Y_{\bbell,a}\|_s\lesssim |w_{a,\bbell}|$, uniformly in $a$ we have
\[
 \sum_{\bbell}\EE Y_{\bbell,a}^2\lesssim 1,\qquad
 \sum_{\bbell}\EE|Y_{\bbell,a}|^s
 \lesssim\sum_{\bbell}|w_{a,\bbell}|^s
 \le p_*^{-s\theta}.
\]

Partition the sites into $J\lesssim R^v$ residue classes as in
Lemma~\ref{tf:lemma-spatial-maxima}. Split each $Y_{\bbell,a}$ at
absolute value $b=p_*^{-\theta}J^{-1/s}$ and center both parts.
Write $B_{j,a}$ and $T_{j,a}$ for the sums of the bounded and tail
parts in class $j$, respectively. By H\"older's inequality across
classes and the Bernstein moment generating function bound within
each class,
\[
 \log\EE\exp\left(t\sum_j B_{j,a}\right)
 \le\frac1J\sum_j\log\EE\exp(Jt B_{j,a})
 \le CJt^2,\qquad |t|\le c/(Jb),
\]
since the sum of the variances of the bounded parts is $O(1)$.
A union bound and integration give
$\|\max_a|\sum_j B_{j,a}|\|_s\lesssim\sqrt{JL}+JbL$.

For each $a$, the tail parts have total variance at most
$Cb^{2-s}p_*^{-s\theta}=CJb^2$ and total $s$th absolute moment
at most $CJb^s$. Applying Rosenthal's inequality within each
class and summing over classes gives
\[
 \left\|\sum_j T_{j,a}\right\|_s
 \le\sum_j\|T_{j,a}\|_s
 \lesssim \sqrt{J\cdot Jb^2}+J^{1-1/s}(Jb^s)^{1/s}
 \lesssim Jb.
\]
Taking the maximum over $O(A)$ coordinates and using $L\lesssim A^{1/s}$
therefore yields
\[
 \left\|\max_a\left|\sum_{\bbell}Y_{\bbell,a}\right|\right\|_s
 \lesssim\sqrt{JL}+A^{1/s}J^{1-1/s}p_*^{-\theta}.
\]
For $R>p_*^{1/v}$ we instead use the bound $C A^{1/s}\sqrt J$,
obtained by applying Rosenthal's inequality within each class to
the unsplit variables and using $\sum_{\bbell}w_{a,\bbell}^2=1$.

Multiplying by $R^{-\xi}$ and summing over dyadic scales as in
Lemma~\ref{tf:lemma-spatial-maxima} now gives
\[
 \left\|\max_a\left|\sum_{\bbell} w_{a,\bbell}D_u(\bbell)
 \right|\right\|_s
 \lesssim\sqrt L+A^{1/s}p_*^{-d}\Phi(p_*)=O(\sqrt L),
\]
since $M_\xi=o(p_*)$. This proves~\eqref{eq:dep_general_max} for
the linear fields. The quadratic fields satisfy the original bound
because $p_*\le p$. The rest of the proofs of
Theorem~\ref{thm_consistency_dep} and Corollary~\ref{cor_jump_hd} are
unchanged.
\end{proof}

\subsection{Coordinatewise Bounds for the Capped Normalization}
\label{app:implementation}

This subsection collects bounds on the capped normalization
in~\eqref{imp:cap}--\eqref{eq_hat_vb} that involve one component series
at a time. They are used in Appendix~\ref{app:implementation-dep}.
Throughout this subsection, we take \(n\underline b_{\H}\ge m_0\)
for a sufficiently large constant \(m_0\). All constants are uniform
in the coordinate and window indices.
Under the null, let
\begin{equation}\label{imp:target}
 v_b(\bbell)=\EE V_{i,b}(\bbell),\qquad
 U_{i,b}(\bbell)=\frac{V_{i,b}(\bbell)}{v_b(\bbell)},\qquad
 h_b(\bbell)=\frac{\hat v_b(\bbell)}{v_b(\bbell)}.
\end{equation}
By stationarity, \(v_b(\bbell)\) does not depend on \(i\). For \(a>0\),
put \(L_a=|\mathcal I_b|^{-1}\sum_{j\in\mathcal I_b}(U_{j,b}(\bbell)-a)_+\).

\begin{lemma}[Coordinatewise bounds for the capped normalization]
\label{imp:lemma-coordinate}
Suppose Assumptions~\ref{asm_finite_moment_hd}
and~\ref{asm_nonli_temp_dep} hold, and work under the null hypothesis.
Let \(a_b=\tfrac12b^{-1/4}\) and
\(\widetilde h_b(\bbell)=h_b(\bbell)\vee\tfrac12\). There are constants
\(b_*>0\) and \(C\) such that the following hold uniformly in
\(b\in\H\) with \(b\le b_*\), \(i\in\mathcal I_b\), and
\(\bbell\in\L_n\).
\begin{itemize}
 \item[(a)] The averaging bound~\eqref{imp:averages} below holds for
 \(f(u)=u\), \(\min(u,a)\), and \((u-a)_+\), uniformly in \(a>0\), and
 \(\EE(U_{i,b}(\bbell)-a_b)_+\le Cb^{3/4}\).
 \item[(b)] \(\PP\{|\mathcal I_b|^{-1}\sum_{j}\min(U_{j,b}(\bbell),a_b)<3/4\}
 \le Cb^{q/2}\). On the complementary event,~\eqref{imp:cap} has a unique
 positive solution exceeding \(v_b(\bbell)a_b\),
 and~\eqref{imp:sandwich} below holds. Moreover,~\eqref{imp:den-control}
 below holds.
 \item[(c)] The covariance bounds~\eqref{imp:cov-sum}
 and~\eqref{imp:cov-average} below hold, and
 \(\EE\{U_{i,b}(\bbell)L_{a_b}\}\le C(b^{3/4}+b)\).
 \item[(d)] The score
 \(X_{i,b}(\bbell)=U_{i,b}(\bbell)/\widetilde h_b(\bbell)-1\)
 satisfies~\eqref{imp:mean} below.
\end{itemize}
\end{lemma}

\begin{proof}
Fix \(b\) and \(\bbell\). Every quantity below is a function of the
single component series \(\{X_t(\bbell)\}_{t}\). Under the
representation~\eqref{eq_innovation_field}, this series is causal in the
innovation rows \((\eta_{t,z})_{z\in\ZZ^v}\), and the coefficient
\(\theta_{k,\bbell,q}\) in Assumption~\ref{asm_nonli_temp_dep} controls the
replacement of one whole row. All temporal projections below are taken
with respect to the filtration generated by whole rows. Hence the
argument uses no independence across components.

\paragraph{Step 1: Denominator control.}
Let \(\mathcal E_{b,\bbell}\) be the event that \eqref{imp:cap} has a unique
positive solution,
\(\hat\varsigma_b(\bbell)\ge \tfrac12v_b(\bbell)b^{-1/4}\), and
\(h_b(\bbell)\ge1/2\). We first establish
\begin{equation}\label{imp:den-control}
 \PP(\mathcal E_{b,\bbell}^{\,c})\le Cb^{q/2},
 \qquad \left\lVert h_b(\bbell)-1\right\rVert_4\le C\sqrt b.
\end{equation}

The moment and covariance arguments in the proofs of
Lemmas~\ref{lemma_GA0} and~\ref{lemma_gs_cov} give
\[
 \frac{v_b(\bbell)}{\sigma^2(\bbell)}=1+O((nb)^{-1}),
 \qquad
 \sup_{i,b,\bbell}\left\lVert U_{i,b}(\bbell)\right\rVert_{q/2}\le C.
\]
Fix \(b,\bbell\) and suppress these indices. Denote by \(\mathcal P_k\)
the temporal martingale projection used in the proof of
Lemma~\ref{lemma_GA0}, and by \(U_i^{[k]}\) the version obtained by
independently replacing the innovation at time \(k\).
Factoring the difference of the squared normalized contrasts yields
\(\sum_k\left\lVert U_i-U_i^{[k]}\right\rVert_4\le C\sqrt{nb}\).
The same projection and convolution argument, using
Lemma~\ref{lemma_burkholder}, therefore gives
\begin{equation}\label{imp:averages}
 \left\lVert \frac1{|\mathcal I_b|}\sum_{i\in\mathcal I_b}
       \{f(U_i)-\EE f(U_i)\}\right\rVert_4\le C\sqrt b
\end{equation}
for \(f(u)=u,\min(u,a)\), or \((u-a)_+\), uniformly in \(a>0\).

For a sufficiently large fixed \(a\),
\(\EE\min(U_i,a)\ge1-\EE U_i^2/a\ge7/8\).
Since \(x\mapsto\min(x^2,a)\) is \(2\sqrt a\)-Lipschitz, applying the
same argument to the normalized contrasts in \(L^q\) gives
\[
 \left\lVert \frac1{|\mathcal I_b|}\sum_i
       \{\min(U_i,a)-\EE\min(U_i,a)\}\right\rVert_q\le C_a\sqrt b.
\]
Markov's inequality and monotonicity in the clipping level imply
\[
 \PP\left\{\frac1{|\mathcal I_b|}\sum_i\min(U_i,a)<\frac34\right\}
 \le Cb^{q/2}
\]
uniformly over all sufficiently large \(a\). Here the constant is
fixed at one sufficiently large constant clipping level before
monotonicity is applied.

Take \(a=\tfrac12b^{-1/4}\), and let \(F\) denote the left-hand side
of \eqref{imp:cap} as a function of the cap. Whenever the preceding
clipped average is at least \(3/4\),
\[
 \frac{F(v_b(\bbell)a)}{\sqrt b}
 =\frac4{|\mathcal I_b|}\sum_i\min(U_i,a)^2
 \ge4\left\{\frac1{|\mathcal I_b|}\sum_i\min(U_i,a)\right\}^2
 \ge\frac94.
\]
Since \(F\) is continuous, decreases strictly after its initial
plateau, and tends to zero, the equation \(F(\tau)=\sqrt b\) has a
unique positive solution exceeding
\(v_b(\bbell)a\). Hence
\begin{equation}\label{imp:sandwich}
 \frac1{|\mathcal I_b|}\sum_i\min(U_i,a)\le h_b(\bbell)
 \le\frac1{|\mathcal I_b|}\sum_iU_i,
\end{equation}
and \(\mathcal E_{b,\bbell}\) holds. This proves the probability bound
in \eqref{imp:den-control}.

On \(\mathcal E_{b,\bbell}\), the loss relative to the uncapped average
is at most \(|\mathcal I_b|^{-1}\sum_i(U_i-a)_+\); on its complement,
\(0\le h_b(\bbell)\le|\mathcal I_b|^{-1}\sum_iU_i\). Thus
\begin{align*}
 |h_b(\bbell)-1|
 &\le\left|\frac1{|\mathcal I_b|}\sum_i(U_i-1)\right|
   +\left|\frac1{|\mathcal I_b|}\sum_i
       \{(U_i-a)_+-\EE(U_i-a)_+\}\right|\\
 &\quad+\EE(U_i-a)_+
   +\mathbf1_{\mathcal E_{b,\bbell}^{\,c}}.
\end{align*}
Since \(\EE(U_i-a)_+\le a^{-3}\EE U_i^4\le Cb^{3/4}\),
\eqref{imp:averages} gives
\[
 \left\lVert h_b(\bbell)-1\right\rVert_4
 \le C\{\sqrt b+b^{3/4}
              +\PP(\mathcal E_{b,\bbell}^{\,c})^{1/4}\}
 \le C\sqrt b,
\]
proving \eqref{imp:den-control}.

For the remainder of the proof, define
\[
 \widetilde h_b(\bbell)=h_b(\bbell)\vee\tfrac12,\qquad
 X_{i,b}(\bbell)=\frac{U_{i,b}(\bbell)}{\widetilde h_b(\bbell)}-1.
\]
This floor bounds the reciprocal by two and satisfies
\(\left\lVert \widetilde h_b(\bbell)-1\right\rVert_4\le C\sqrt b\).
The auxiliary score equals the implemented score whenever
\(h_b(\bbell)\ge1/2\). Consequently, their maxima differ with probability
at most
\begin{equation}\label{imp:floor-error}
 \PP\{\exists\,b,\bbell:\ h_b(\bbell)<1/2\}
 \le C|\L_n|\sum_{b\in\H}b^{q/2}.
\end{equation}
The floor is used only in the proof. All statements also hold for
the Gaussian counterpart, whose quantities are denoted by a superscript \(z\).

\paragraph{Step 2: Mean bound.}
We establish, uniformly in \(i,b,\bbell\),
\begin{equation}\label{imp:mean}
 |\EE X_{i,b}(\bbell)|\le C(b^{3/4}+b).
\end{equation}
Fix \(b,\bbell\) and suppress them. With \(e=\widetilde h-1\),
\[
 X_i=(U_i-1)-U_ie+\frac{U_ie^2}{1+e},\qquad
 0\le\EE\frac{U_ie^2}{1+e}
 \le2\left\lVert U_i\right\rVert_2\left\lVert e\right\rVert_4^2\le Cb.
\]
Since \(\EE U_i=1\), it suffices to bound \(|\EE(U_ie)|\).
Write
\[
 \overline U=\frac1{|\mathcal I_b|}\sum_jU_j,\qquad
 L=\overline U-h,\qquad
 e=(\overline U-1)-L+(\widetilde h-h).
\]
The covariance projection argument used above yields
\begin{equation}\label{imp:cov-sum}
 \sum_{j\in\mathbb Z}|\Cov\{U_i,f(U_j)\}|\le Cnb,
 \qquad f(u)=u\ \text{or}\ (u-a)_+.
\end{equation}
Indeed, the sum is bounded by the product of two sums of \(L^2\)
projection norms, each \(O(\sqrt{nb})\). Since \(\EE\overline U=1\),
\begin{equation}\label{imp:cov-average}
 |\EE\{U_i(\overline U-1)\}|
 =|\Cov(U_i,\overline U)|\le Cb.
\end{equation}

For \(a=\tfrac12b^{-1/4}\), let
\(L_a=|\mathcal I_b|^{-1}\sum_j(U_j-a)_+\).
By \eqref{imp:cov-sum},
\[
 \EE(U_iL_a)=\EE L_a+\Cov(U_i,L_a)
 \le a^{-3}\EE U_i^4+Cb\le C(b^{3/4}+b).
\]
On \(\mathcal E_{b,\bbell}\), \(L\le L_a\), whereas \(L\le\overline U\)
always. Therefore
\begin{align*}
 \EE(U_iL)
 &\le\EE(U_iL_a)
   +\left\lVert U_i\overline U\right\rVert_2\PP(\mathcal E_{b,\bbell}^{\,c})^{1/2}\\
 &\le C(b^{3/4}+b+b^{q/4})
 \le C(b^{3/4}+b).
\end{align*}
Also, \(0\le\widetilde h-h\le
\tfrac12\mathbf1_{\{h<1/2\}}\) implies
\(\EE\{U_i(\widetilde h-h)\}\le Cb^{q/4}\le Cb\).
Combining these bounds proves \eqref{imp:mean}. In particular,
\begin{equation}\label{imp:total-mean}
 \max_{i,b}\left|
 \frac1{\sqrt{|\L_n|}}\sum_{\bbell\in\L_n}\EE X_{i,b}(\bbell)\right|
 \le C\sqrt{|\L_n|}\,\overline b_{\H}^{3/4}.
\end{equation}
The same bound holds for the Gaussian scores.

This completes the proof.
\end{proof}

\subsection{Proof of Theorem~\ref{thm_GA_implement_dep} and Remark~\ref{rem_GA_centered}}
\label{app:implementation-dep}

We compare $\hat T(\H)$ with $T(\H)$ on the same observations.
A pair of deterministic clipping rules bounds the random normalization
from either side. We control the resulting errors uniformly over the
scan before applying Theorem~\ref{thm_GA_hd}. This allows us to use its
full oracle bound, including the dimension dependence.

\medskip\noindent\textbf{Notation.}
Work under $\mathscr H_0$. Write $p=|\L_n|$, $m=|\mathcal A_n|$,
$L=\log(enH)$, $\bar b=\overline b_{\H}$ and $s=n\underline b_{\H}$.
Use the standardized series $X_t(\bbell)$, weights $w_a$, contrasts
$D_a(\bbell)$ and centered squares $Q_a(\bbell)$
from~\eqref{tf:weights}--\eqref{tf:statistic}, where $a=(i,b)$.
For a random variable $W$, write $W^\circ=W-\EE W$.
Since $\sum_h\Gamma_{\bbell\bbell}(h)=1$, Lemma~\ref{tf:lemma-weights}
and~\eqref{tf:temporal-covariance-sum} give
\begin{equation}
 |c_b(\bbell)-1|
 \le\sum_{h\in\ZZ}|\Gamma_{\bbell\bbell}(h)|\,|K_h(a,a)-1|
 \le\frac{C}{nb}.
 \label{impd:cb}
\end{equation}
For the lemmas below we take $\bar b$ sufficiently small and $s$
sufficiently large so that $|\I_b|\ge n/2$ and
$1/2\le c_b(\bbell)=\EE D_a(\bbell)^2\le2$ throughout the scan.
The proof of the theorem justifies this reduction.
Suppressing $\bbell$ when convenient, put
\[
 \widetilde D_{i,b}=\frac{D_a}{\sqrt{c_b}},\qquad
 U_a=\widetilde D_{i,b}^2=\frac{V_{i,b}}{v_b},\qquad
 \varphi_b=\frac{\hat v_b}{v_b}.
\]
In particular, $U_a-1=Q_a/c_b$.

\medskip\noindent\textbf{Bounds for the random denominator.}
Partition $\H$ into the nonempty sets
$\H_B=\H\cap(B/2,B]$ with $B=2^{-j}\bar b$, $j=0,1,\ldots$.
For $b\in\H_B$ set $A=B^{-1/4}/2$. With $\EE_t$ denoting the
average over $t$ uniformly distributed on $[1/2,1]$, define
\[
 f_B^+(u)=u,\qquad
 f_B^-(u)=\EE_t\min\{u,tA\},\qquad
 \varphi_b^\pm=\frac1{|\I_b|}\sum_{i\in\I_b} f_B^\pm(U_{(i,b)}).
\]
The lower rule averages clipping levels so that $x\mapsto f_B^-(x^2)$
has a Lipschitz derivative. Both rules are used only in the proof.
With $F(y)=1/(y\vee\tfrac12)-1$, write
\[
 \Upsilon_a^\pm=U_a F(\varphi_b^\pm),\qquad
 X_a^\pm=U_a-1+\Upsilon_a^\pm,\qquad
 S_a^\pm=p^{-1/2}\sum_{\bbell\in\L_n}X_a^\pm(\bbell).
\]
On the event
$\Omega=\{\min_{b,\bbell}\varphi_b^-(\bbell)\ge3/4\}$,
we have $\varphi_b^-\le\varphi_b\le\varphi_b^+$.
Indeed, $f_B^-(u)\le\min(u,A)$ and $A\le b^{-1/4}/2$, so the argument
for~\eqref{imp:sandwich} puts the cap in~\eqref{imp:cap} above $v_b A$.
Consequently, on $\Omega$,
\begin{equation}
 S_a^+\le\hat T_{i,b}\le S_a^-\qquad(a\in\mathcal A_n).
 \label{impd:bracket-bound}
\end{equation}

\begin{lemma}[Denominator averages across bandwidths]
\label{impd:lemma-denominator}
Under Assumptions~\ref{asm_finite_moment_hd}--\ref{asm_nonli_sec_dep},
let $\EE_R$ denote conditional expectation given the columns
$\{\eta_{\tau,z}:\tau\in\ZZ,\ |z-\bbell|_2\le R\}$ at the location
under consideration. Uniformly over locations, signs, $R\ge1$ and
nonempty $\H_B$,
\begin{align}
 \left\|\max_{b\in\H_B}|\varphi_b^\pm-1|\right\|_4
 &\le C\sqrt B,\label{impd:avg-max}\\
 \left\|\max_{b\in\H_B}|\varphi_b^\pm-\EE_R\varphi_b^\pm|\right\|_4
 &\le C\sqrt B\,R^{-\xi}.\label{impd:avg-local}
\end{align}
Moreover, $\PP(\Omega^c)\le Cp \bar b^2$ and
$\max_{a,\pm}|\EE S_a^\pm|\le C\sqrt p\,\bar b^{3/4}$.
\end{lemma}

\begin{proof}
Fix a sign and a band. Write $g(x)=f_B^\pm(x^2)$.
For the lower rule, $g'(x)=2x\min\{1,(2-2x^2/A)_+\}$.
Thus for either sign $|g'(x)|\le2|x|$ and
$|g'(x)-g'(y)|\le C|x-y|$ uniformly in $A$.

For $b,b'\in\H_B$ put $h=|b-b'|/B$.
Let $\lambda_b(i)=\mathbf1_{\{i\in\I_b\}}/|\I_b|$ and let $w_b$ be
the weights in~\eqref{tf:weights} centered at zero and divided by
$\sqrt{c_b}$. Extend the contrasts to all integer centers, so that
$\widetilde D_{i,b}=\sum_t w_b(t-i)X_t$. We use $\|\cdot\|_{\ell^j}$ for sequence
norms. We have
\begin{align*}
 \|\lambda_b\|_{\ell^2}&\lesssim n^{-1/2},&
 \|\lambda_b-\lambda_{b'}\|_{\ell^2}&\lesssim\sqrt{h/n},\\
 \|w_b\|_{\ell^1}&\lesssim\sqrt{nB},&
 \|w_b-w_{b'}\|_{\ell^1}&\lesssim\sqrt{nBh},\\
 \|w_b-w_{b'}\|_{\ell^2}&\lesssim\sqrt h,&
 \|\widetilde D_{i,b}-\widetilde D_{i,b'}\|_q&\lesssim\sqrt h .
\end{align*}
Indeed, the center sets differ by $2n|b-b'|$ indices. Before division
by $\sqrt{c_b}$, the weights differ on $O(nBh)$ boundary sites and
by $O(h/\sqrt{nB})$ on their common support. Thus the unscaled
contrasts differ by $O(\sqrt h)$ in $L^q$ by~\eqref{tf:temporal-weight-bound}.
It follows that $|c_b-c_{b'}|\lesssim\sqrt h$, giving the scaled
bounds as well.

Let $\Delta W=W-W^{[\tau,z]}$, where $W^{[\tau,z]}$ replaces the
innovation at $(\tau,z)$ by an independent copy.
The fundamental theorem of calculus applied along the segment between
a contrast and its copy gives
\begin{align*}
 \|\Delta g(\widetilde D_{i,b})\|_4
 &\lesssim\|\Delta \widetilde D_{i,b}\|_q,\\
 \|\Delta\{g(\widetilde D_{i,b})-g(\widetilde D_{i,b'})\}\|_4
 &\lesssim\|\Delta(\widetilde D_{i,b}-\widetilde D_{i,b'})\|_q
            +\sqrt h\,\|\Delta \widetilde D_{i,b'}\|_q .
\end{align*}
Here the two interpolated contrasts differ in $L^q$ by at most
$C\sqrt h$ when the same cell is replaced. We used the derivative
bounds, H\"older's inequality and $q\ge8$.

For $W=\varphi_b^\pm-\varphi_{b'}^\pm$, expand the difference of
the two averages by first changing the averaging weights and then the contrast.
By~\eqref{tf:primitive-coefficient}, for any finitely supported weights $w$,
\[
 \left\|\Delta\sum_t w(t-i)X_t\right\|_q
 \le\sum_{k\ge0}|w(\tau+k-i)|\,d_q(k,\bbell-z).
\]
Apply this bound with $w_b$, $w_{b'}$ and $w_b-w_{b'}$ to obtain
\[
 \|\Delta W\|_4\lesssim
 \sum_{k\ge0}G(\tau+k)d_q(k,\bbell-z),\qquad
 G=|\lambda_b-\lambda_{b'}|*|w_b|
    +\lambda_{b'}*(|w_b-w_{b'}|+\sqrt h\,|w_{b'}|),
\]
where $*$ denotes convolution on $\ZZ$. Young's inequality gives
$\|G\|_{\ell^2}\lesssim\sqrt{Bh}$. For $W=\varphi_b^\pm$ alone
we use $G=\lambda_b*|w_b|$ and obtain $\|G\|_{\ell^2}\lesssim\sqrt B$.
By~\eqref{tf:input-localization} and Minkowski's inequality over the
omitted cells,
\[
 \|W-\EE_RW\|_4
 \lesssim \|G\|_{\ell^2}
 \sum_{k\ge0}\left(\sum_{|u|_2>R}d_q(k,u)^2\right)^{1/2}
 \lesssim \|G\|_{\ell^2}R^{-\xi}.
\]
Omitting all cells instead gives $\|W^\circ\|_4\lesssim\|G\|_{\ell^2}$.

To take the maximum, bisect $(B/2,B]$ successively and choose one
bandwidth from each nonempty subinterval. Join each representative to
that of its parent. At level $j\ge1$ there are at most $2^j$ differences
with $h\le 2^{-j}$. Their maximum has $L^4$ norm bounded by
$C\sqrt B\,R^{-\xi}2^{j/4}2^{-j/2}$ for the projected errors, and by
the same bound without $R^{-\xi}$ for the centered averages.
Summing over levels and including the initial representative proves
\eqref{impd:avg-local} and the centered version of~\eqref{impd:avg-max}.

Since $0\le u-f_B^\pm(u)\le(u-A/2)_+$ and $\EE U_a^4\le C$,
$|1-\EE\varphi_b^\pm|\lesssim A^{-3}\lesssim b^{3/4}$.
This proves~\eqref{impd:avg-max}. Markov's inequality and a union
bound give $\PP(\Omega^c)\lesssim p\sum_B B^2\lesssim p \bar b^2$.
Finally, applying~\eqref{imp:cov-sum} to $u$ and $(u-tA)_+$,
dividing by $|\I_b|$ and averaging over $t$ gives
$|\Cov(U_a,\varphi_b^\pm)|\lesssim b$. For
$e=(\varphi_b^\pm\vee\tfrac12)-1$ we have $\|e\|_4\lesssim\sqrt b$
and $\PP(\varphi_b^\pm<1/2)\lesssim b^2$.
The floor therefore changes $\EE\{U_a(\varphi_b^\pm-1)\}$ by
$O(b)$ by Cauchy--Schwarz. Expanding
$\Upsilon_a^\pm=-U_a e+U_a e^2/(1+e)$ gives
$|\EE X_a^\pm|=|\EE\Upsilon_a^\pm|\lesssim b^{3/4}+b$,
as claimed.
\end{proof}

\begin{lemma}[Uniform effect of the estimated denominators]
\label{impd:lemma-local}
Under the conditions of Lemma~\ref{impd:lemma-denominator}, for either sign,
\begin{equation}
 \left\|\max_{a\in\mathcal A_n}\left|
 p^{-1/2}\sum_{\bbell\in\L_n}
 \{\Upsilon_a^\pm(\bbell)-\EE\Upsilon_a^\pm(\bbell)\}\right|\right\|_2
 \lesssim \bar b^{1/2-2/q}\sqrt L .
 \label{impd:sum-Upsilon}
\end{equation}
\end{lemma}

\begin{proof}
Fix a sign and a band, and let $\|\cdot\|_{\infty,B}$ denote the
maximum absolute value over $a=(i,b)$ with $b\in\H_B$ and $i\in\I_b$.
We first control each location. The argument
for~\eqref{tf:gap-localization} applies to arbitrary finitely supported
weights instead of $w_a$, with the bound multiplied by their $\ell^2$
norm. Conditioning on columns within distance $R$ corresponds to radius
$2R$ in that argument.
Hence for any finite interval $J$ of integers,
\[
 \left\|\sum_{t\in J}(X_t-\EE_RX_t)\right\|_q
 \lesssim\sqrt{|J|}\,R^{-\xi},\qquad
 \left\|\sum_{t\in J}X_t\right\|_q\lesssim\sqrt{|J|}.
\]
These estimates also hold for the maximum over initial subintervals of
$J$. Indeed, extend $J$ to the next power of two in length and decompose
each initial subinterval into at most one dyadic interval of each size.
At level $j$ the maximum over $2^j$ intervals costs a factor
$2^{j/q}$ while their lengths give a factor $2^{-j/2}$.
The sum over $j$ is finite.

Partition the centers into $O(1/B)$ consecutive groups of length at most
$\lceil nB\rceil$. All contrasts in a group are differences of sums on
a common interval of length $O(nB)$. Each is a linear combination of
three partial sums with coefficients of order $(nB)^{-1/2}$.
Taking the maximum over groups costs at most $CB^{-1/q}$ in $L^q$.
Consequently
\[
 \big\|\,\|\widetilde D\|_{\infty,B}\big\|_q\lesssim B^{-1/q},\qquad
 \big\|\,\|\widetilde D-\EE_R\widetilde D\|_{\infty,B}\big\|_q\lesssim B^{-1/q}R^{-\xi}.
\]
Let $U_{(i,b),R}=(\EE_R \widetilde D_{i,b})^2$ and
$\Upsilon_{(i,b),R}=U_{(i,b),R}F(\EE_R\varphi_b^\pm)$.
Since $q\ge8$, conditional Jensen's inequality and H\"older's inequality give
\[
 \big\|\,\|U_R\|_{\infty,B}\big\|_4\lesssim B^{-2/q},
 \qquad
 \big\|\,\|U-U_R\|_{\infty,B}\big\|_4\lesssim B^{-2/q}R^{-\xi}.
\]
The function $F$ is $4$-Lipschitz and $F(1)=0$. Applying
Lemma~\ref{impd:lemma-denominator} before taking the reciprocal gives
\begin{align*}
 \big\|\,\|\Upsilon^\pm\|_{\infty,B}\big\|_2
 &\lesssim B^{1/2-2/q},\\
 \big\|\,\|\Upsilon^\pm-\Upsilon_R\|_{\infty,B}\big\|_2
 &\lesssim B^{1/2-2/q}R^{-\xi}.
\end{align*}
For the second bound, split the difference into
$(U_a-U_{a,R})F(\varphi_b^\pm)$ and
$U_{a,R}\{F(\varphi_b^\pm)-F(\EE_R\varphi_b^\pm)\}$ and use
H\"older's inequality on each product.

We now sum over locations. For independent centered vectors $Y_j$
of dimension at most $m$, symmetrization gives
\begin{equation}
 \left\|\,\left\|\sum_jY_j\right\|_\infty\right\|_2
 \lesssim\sqrt L\left(\sum_j\big\|\,\|Y_j\|_\infty\big\|_2^2\right)^{1/2}.
 \label{impd:vector-max}
\end{equation}
Indeed, subtract independent copies by Jensen's inequality and multiply
each difference by an independent random sign. Conditional on the
vectors and their copies, each coordinate of the signed sum has
sub-Gaussian tails with variance proxy at most
$\sum_j\|Y_j-Y_j'\|_\infty^2$. A union bound and integration give
\eqref{impd:vector-max} since $\log(2m)\lesssim L$.

Telescope $\Upsilon^\pm$ from $\Upsilon_1$ through the differences
$\Upsilon_{2R}-\Upsilon_R$ for $R=1,2,4,\ldots$, centering each
vector. A difference at $\bbell$ uses only innovation columns within
distance $2R$ of $\bbell$. Partition the locations by their residues
modulo $4R+1$ in each spatial coordinate. Within each class the
vectors are independent. Apply~\eqref{impd:vector-max} in each class
and sum the bounds. Since the sum of the square roots of the class
sizes is at most $C R^{v/2}\sqrt p$, the contribution after division
by $\sqrt p$ is at most
\[
 C\sqrt L\,B^{1/2-2/q}R^{v/2-\xi}.
\]
The initial term satisfies the same estimate at $R=1$.
The series converges because $\xi>v/2$, and the local bounds justify
the telescoping limit in $L^2$. Finally
$\sum_B B^{1/2-2/q}\lesssim \bar b^{1/2-2/q}$, giving~\eqref{impd:sum-Upsilon}.
\end{proof}

\begin{proof}[Proof of Theorem~\ref{thm_GA_implement_dep}]
Let $\mathcal R_0=\mathcal R^{\mathrm{dep}}(\H)$, or
$\mathcal R_0=\mathcal R^{\mathrm{ind}}(\H)$ under own-column dependence.
Write $J_n=\mathcal R^{\mathrm{cap}}_n=\sqrt p\,\bar b^{3/4}\sqrt L$ and
$\mathcal E_n=\mathcal R_0+J_n$. It suffices to consider
$\mathcal E_n$ below a sufficiently small constant, since otherwise
the conclusion is immediate. The bandwidth term in $\mathcal R_0$
is at least a constant times $(L^2/s)^{1/3}$, and $J_n\ge \bar b^{3/4}$.
Thus $s$ is sufficiently large, $\bar b$ is sufficiently small,
$m\asymp nH$ and the preceding lemmas apply.
With $D$ in~\eqref{tf:scan-size} and $\rho_q$ in~\eqref{tf:rho},
\begin{equation}
 \rho_q(p)=\left(D^{q/(q-4)}/p\right)^{1/4}\le\mathcal R_0 .
 \label{impd:rho}
\end{equation}
Indeed, in the dependent case $p\ge M_\xi\ge D^{q/(q-4)}$ and the
exponent of $M_\xi/p$ in Theorem~\ref{thm_GA_hd} is at most $1/4$.
Under own-column dependence the inequality follows from
Corollary~\ref{cor_GA_indep}.

\medskip\noindent\textbf{Step 1. Comparison with the oracle scan.}
For $a=(i,b)$ the exact decomposition is
\begin{align*}
 S_a^\pm-T_{i,b}
 &=\EE S_a^\pm+
 p^{-1/2}\sum_{\bbell\in\L_n}
 \{\Upsilon_a^\pm(\bbell)-\EE\Upsilon_a^\pm(\bbell)\}+W_a,\\
 W_a&=p^{-1/2}\sum_{\bbell\in\L_n}
       \{c_b(\bbell)^{-1}-1\}Q_a(\bbell).
\end{align*}
We claim $\|\,\|W\|_\infty\|_2\lesssim\sqrt L/s$.
By~\eqref{impd:cb}, the deterministic multipliers
$s\{c_b(\bbell)^{-1}-1\}$ are uniformly bounded. The full-sum bound in
the proof of Lemma~\ref{tf:lemma-spatial-maxima} applies with these
multipliers, since multiplying each coordinate at each location by a
bounded constant preserves the moment and localization bounds and the
independence within each residue class. With $u=q/2$ and $d,\Phi$
denoting $\delta,\Phi$ in that lemma, it gives
\[
 s\big\|\,\|W\|_\infty\big\|_2
 \lesssim\sqrt L+m^{1/u}p^{-d}\Phi(p)\lesssim\sqrt L .
\]
For the last inequality, $p^{-d}\Phi(p)\lesssim
M_\xi^{-d}\Phi(M_\xi)$ for $p\ge M_\xi$,
$M_\xi^d=\sqrt D\,\Phi(m)$ and $\log(eM_\xi)\asymp\log(em)$.
In the own-column case, use the independent-vector inequality at the
start of the same proof, which gives the bound
$\sqrt L+m^{1/u}p^{1/u-1/2}\lesssim\sqrt L$
because $p\ge D^{q/(q-4)}$.

By Lemma~\ref{impd:lemma-local}, the maximum $Y$ over $a$ and both
signs of $|S_a^\pm-T_{i,b}-\EE S_a^\pm|$ satisfies
\[
 \|Y\|_2\lesssim\sqrt L\,(\bar b^{1/2-2/q}+s^{-1}).
\]
To compare this bound with the target rate, observe that
\begin{equation}
 \bar b^{1-4/q}L^2\lesssim J_n\rho_q(p)^2,\qquad
 s^{-2}L^2\lesssim\mathcal R_0^3.
 \label{impd:absorb}
\end{equation}
For the first inequality, the ratio of the left side to the right
side is
\[
 \frac{\bar b^{1/4-4/q}L^{3/2}}{D^{q/\{2(q-4)\}}}
 \lesssim m^{(4/q-1/4)_+-2/(q-4)}L^{3/2}\lesssim1,
\]
since $\bar b^{-1}\le n\lesssim m$, $L\asymp\log(em)$ and
$(4/q-1/4)_+<2/(q-4)$ for every $q\ge8$.
The second inequality follows from the bandwidth term in $\mathcal R_0$.
It follows that $L\|Y\|_2^2\lesssim J_n\rho_q(p)^2+\mathcal R_0^3
\lesssim\mathcal E_n^3$. Hence Markov's inequality gives
$\PP(Y>\mathcal E_n/\sqrt L)\lesssim\mathcal E_n$. By Lemma~\ref{impd:lemma-denominator},
$\PP(\Omega^c)\lesssim p \bar b^2\le J_n^2$ and
$\max_{a,\pm}|\EE S_a^\pm|\lesssim J_n/\sqrt L$.
The simultaneous bounds in~\eqref{impd:bracket-bound} now yield
\begin{equation}
 \PP\left\{\max_{a=(i,b)\in\mathcal A_n}|\hat T_{i,b}-T_{i,b}|
        >C\mathcal E_n/\sqrt L\right\}\lesssim\mathcal E_n .
 \label{impd:uniform}
\end{equation}

\medskip\noindent\textbf{Step 2. Gaussian approximation at the true scale.}
Put $Z_*=\sqrt{\chi_n}\,T^z(\H)$. By Theorem~\ref{thm_GA_hd}, or
Corollary~\ref{cor_GA_indep} under own-column dependence,
$d_K\{T(\H),Z_*\}\lesssim\mathcal R_0$.
Equations~\eqref{tf:anti-concentration} and~\eqref{tf:iid-GA} give
\[
 \sup_x\PP(|Z_*-x|\le t)\lesssim t\sqrt L+\rho_q(p),\qquad t>0.
\]
As the difference of the maxima is bounded by the maximum of the
differences, applying~\eqref{impd:uniform} and the last display with
$t=C\mathcal E_n/\sqrt L$ gives
\begin{equation}
 d_K\{\hat T(\H),\sqrt{\chi_n}\,T^z(\H)\}\lesssim\mathcal E_n.
 \label{impd:known-chi}
\end{equation}

\medskip\noindent\textbf{Step 3. Estimating the cross-sectional factor.}
The Gaussian coordinates in~\eqref{tf:reference-covariance} have common
variance $2\chi_n\le C$. A Gaussian tail bound and a union bound over
$m$ coordinates, followed by~\eqref{tf:iid-GA} and~\eqref{impd:known-chi},
give $\PP\{|\hat T(\H)|>C_0\sqrt L\}\lesssim (nH)^{-1}+\mathcal E_n
\lesssim\mathcal E_n$ for a sufficiently large $C_0$.
On the event $\{|\hat T(\H)|\le C_0\sqrt L,\ |\hat\chi_n-\chi_n|\le\delta\}$,
\[
 \left|\frac{\hat T(\H)}{\sqrt{\hat\chi_n}}-
       \frac{\hat T(\H)}{\sqrt{\chi_n}}\right|
 \le C_0\delta\sqrt L/2
\]
because $x\mapsto x^{-1/2}$ is $1/2$-Lipschitz on $[1,\infty)$.
Applying the concentration bound in Step~2 to $T^z(\H)$ with
$\chi_n=1$ in the Gaussian reference, we obtain
\[
 d_K\{\hat T(\H)/\sqrt{\hat\chi_n},T^z(\H)\}
 \lesssim\mathcal E_n+\delta L+\PP\{|\hat\chi_n-\chi_n|>\delta\}.
\]
This proves~\eqref{imp:dep-bound}. In the own-column case, all
spatial estimates above hold with a fixed decay exponent, for
example $\xi=v+1$, since only the local column is used.
\end{proof}

\phantomsection\label{impd:centered-proof}
\begin{proof}[Proof of Remark~\ref{rem_GA_centered}]
Assume the conditions of Theorem~\ref{thm_GA_implement_dep} hold.
We first replace $\mu_b^z$ in~\eqref{imp:centered-reference} by arbitrary
deterministic constants $\mu_b$. Write $K_n=\max_{b\in\H}|\mu_b|$ and
$\mathcal E_n=\mathcal R^{\mathrm{dep}}(\H)+\mathcal R_n^{\mathrm{cap}}$.
For any estimator $\hat\chi_n\ge1$, fixed $\alpha\in(0,1)$ and $\delta>0$,
we show that
\[
 \left|\PP_{\mathscr H_0}\left\{\hat T(\H)>
       \omega_\alpha^{\mathrm{ce}}(\hat\chi_n)\right\}-\alpha\right|
 \lesssim\mathcal E_n+K_n\sqrt L+\mathcal R_n^\chi(\delta).
\]
We then bound $K_n$ for the centring constants in~\eqref{imp:centered-reference}.

Write $f(\chi)=T^{\mathrm{ce}}(\chi)$, $F_\chi(x)=\PP\{f(\chi)\le x\}$
for deterministic $\chi\ge1$, and
$m_n^z=\max_{a=(i,b)\in\mathcal A_n}|\hat T_{i,b}^z-\mu_b|$.
Keep the notation of the preceding proof. We may assume
$\mathcal E_n+K_n\sqrt L$ is sufficiently small. In particular,
we may take $p\ge C_1L$ for a sufficiently large fixed $C_1$, by~\eqref{impd:rho}
and $D^{q/(q-4)}\gtrsim L$.

\medskip\noindent\textbf{Step 1. The capped and uncapped Gaussian statistics.}
The i.i.d.\ Gaussian data have own-column dependence, $\chi_n=1$ and
$c_b\equiv1$. Applying~\eqref{impd:known-chi} to these data gives
\[
 d_K\{\hat T^z(\H),T^z(\H)\}
 \lesssim \mathcal R^{\mathrm{ind}}(\H)+J_n\lesssim\mathcal E_n .
\]
The second bound follows from~\eqref{impd:rho} and comparison of the
bandwidth terms in Theorem~\ref{thm_GA_hd} and Corollary~\ref{cor_GA_indep}.

\medskip\noindent\textbf{Step 2. The centered reference at the true factor.}
Since $\chi_n^{1/2}\hat T^z(\H)=\max_{b,i}\chi_n^{1/2}\hat T^z_{i,b}$, we have
$|f(\chi_n)-\chi_n^{1/2}\hat T^z(\H)|\le(\chi_n^{1/2}-1)K_n\le CK_n$.
Step~1,~\eqref{tf:iid-GA}, and~\eqref{tf:anti-concentration} give
\[
 d_K\{f(\chi_n),\sqrt{\chi_n}\,T^z(\H)\}\le C\{\mathcal E_n+K_n\sqrt{\log(enH)}\},
\]
and, with~\eqref{impd:known-chi},
$d_K\{\hat T(\H),f(\chi_n)\}\le C\{\mathcal E_n+K_n\sqrt{\log(enH)}\}$.
For the same reason,
\begin{equation}
 \sup_u\PP\{|f(\chi_n)-u|\le t\}
 \le Ct\sqrt{\log(enH)}+C\{\mathcal E_n+K_n\sqrt{\log(enH)}\},
 \qquad t\ge0.
 \label{impd:ce-anti}
\end{equation}

\medskip\noindent\textbf{Step 3. The spread of the reference.}
For each $a=(i,b)$, $T^z_{i,b}$ is a sum of $p$ independent centered
$\chi^2_1$ variables divided by $\sqrt p$. Bernstein's inequality and
a union bound give
\[
 \PP\left(\max_{a=(i,b)\in\mathcal A_n}|T^z_{i,b}|>x\right)
 \le 2nH\exp\{-c\min(x^2,x\sqrt p)\}.
\]
Take $x=C_x\sqrt L$ with $C_x$ sufficiently large and $C_1\ge C_x^2$.
Applying~\eqref{impd:uniform} to the Gaussian data and using Step~1's
comparison of rates, we have, for $x_n=3x$,
\[
 \varepsilon_n:=\PP(m_n^z>x_n)\lesssim(nH)^{-1}+\mathcal E_n
 \lesssim\mathcal E_n.
\]

\medskip\noindent\textbf{Step 4. The reference with the estimated factor.}
For $\chi,\chi'\ge1$, realization by realization,
$|f(\chi)-f(\chi')|\le|\chi^{1/2}-\chi'^{1/2}|\,m_n^z
\le\frac12|\chi-\chi'|\,m_n^z$. For this conditional quantile argument, the reference Gaussian data
are independent of the observations and of any randomness used to
estimate $\chi_n$. Write $\PP^*$ for probability over the Gaussian data
given the observations and this auxiliary randomness. Thus, on $\{|\hat\chi_n-\chi_n|\le\delta\}$, with
$\eta_n=\delta x_n/2$,
\begin{equation}
 F_{\chi_n}(x-\eta_n)-\varepsilon_n
 \le\PP^*\{f(\hat\chi_n)\le x\}
 \le F_{\chi_n}(x+\eta_n)+\varepsilon_n
 \qquad\text{for all }x.
 \label{impd:ce-sandwich}
\end{equation}
By~\eqref{impd:ce-anti},
$\sup_x|\PP^*\{f(\hat\chi_n)\le x\}-F_{\chi_n}(x)|
\le C\{\delta\log(enH)+\mathcal E_n+K_n\sqrt{\log(enH)}\}$ on this event.
Combining with $d_K\{\hat T(\H),f(\chi_n)\}$ from Step~2 shows that, with
probability at least $1-\PP(|\hat\chi_n-\chi_n|>\delta)$,
\[
 \sup_{x\in\RR}\left|\PP\{\hat T(\H)\le x\}
      -\PP^*\{T^{\mathrm{ce}}(\hat\chi_n)\le x\}\right|
 \lesssim\mathcal E_n+K_n\sqrt{\log(enH)}+\delta\log(enH),
\]
that is, the centered reference approximates the null distribution of
$\hat T(\H)$.

\medskip\noindent\textbf{Step 5. The size.}
Let $Q_s=\inf\{x:F_{\chi_n}(x)\ge s\}$, and put
$\hat\omega=\omega_\alpha^{\mathrm{ce}}(\hat\chi_n)
=\inf\{u:\PP^*\{f(\hat\chi_n)\le u\}\ge1-\alpha\}$. We may assume
$2\varepsilon_n<\min(\alpha,1-\alpha)$. On
$\{|\hat\chi_n-\chi_n|\le\delta\}$,~\eqref{impd:ce-sandwich} gives
\[
 \omega_-:=Q_{1-\alpha-\varepsilon_n}-\eta_n
 \le\hat\omega
 \le Q_{1-\alpha+2\varepsilon_n}+\eta_n=:\omega_+.
\]
Indeed,
$\PP^*\{f(\hat\chi_n)\le\omega_+\}\ge F_{\chi_n}(Q_{1-\alpha+2\varepsilon_n})-\varepsilon_n
\ge1-\alpha$. If $u<\omega_-$, then
$F_{\chi_n}(u+\eta_n)<1-\alpha-\varepsilon_n$, so
$\PP^*\{f(\hat\chi_n)\le u\}<1-\alpha$. The bounds $\omega_\pm$ are
deterministic. Hence
\begin{align*}
 \PP\{\hat T(\H)>\hat\omega\}
 &\le\PP\{\hat T(\H)>\omega_-\}+\PP(|\hat\chi_n-\chi_n|>\delta)\\
 &\le1-F_{\chi_n}(\omega_-)+d_K\{\hat T(\H),f(\chi_n)\}
   +\PP(|\hat\chi_n-\chi_n|>\delta).
\end{align*}
Since $F_{\chi_n}(Q_s)\ge s$ for every $s$,
$1-F_{\chi_n}(\omega_-)\le\alpha+\varepsilon_n
+\sup_u\PP\{|f(\chi_n)-u|\le\eta_n\}$. Similarly,
\[
 \PP\{\hat T(\H)>\hat\omega\}
 \ge1-F_{\chi_n}(\omega_+)-d_K\{\hat T(\H),f(\chi_n)\}
   -\PP(|\hat\chi_n-\chi_n|>\delta),
\]
and $F_{\chi_n}(\omega_+)\le1-\alpha+2\varepsilon_n
+\sup_u\PP\{|f(\chi_n)-u|\le\eta_n\}$.
Indeed, $F_{\chi_n}(Q_s-)\le s$ and
$\PP\{Q_s\le f(\chi_n)\le Q_s+\eta_n\}
\le\sup_u\PP\{|f(\chi_n)-u|\le\eta_n\}$, including when there is an
atom at $Q_s$. Using
Step~2,~\eqref{impd:ce-anti} with $t=\eta_n$, and
$\varepsilon_n\le C\mathcal E_n$ proves the stated size bound.

\medskip\phantomsection\label{impd:centered-K}
\noindent\textbf{Step 6. The Gaussian centring constants.}
Take $\mu_b=\mu_b^z$ and suppose $\bar b$ is sufficiently small.
Fix a Gaussian component $\bbell$ and put $h=\hat v_b^z(\bbell)$.
By identical marginal laws and~\eqref{imp:statistic},
\[
 \mu_b^z=\sqrt p\,\EE\left\{\frac{\bar V_b^z(\bbell)}{h}-1\right\}
 \ge0,\qquad
 \bar V_b^z(\bbell)=\frac1{|\I_b|}\sum_{i\in\I_b} V_{i,b}^z(\bbell).
\]
If $h<t$, at most a quarter of the terms in~\eqref{eq_hat_vb}
exceed $4t$. By~\eqref{imp:cap}, capping reduces at most a fraction
$\sqrt b$ of the original values.
Thus at least a fraction $3/4-\sqrt b$ of the original values
$V_{i,b}^z(\bbell)$ are at most $4t$. For small $b$, a fixed positive
fraction of all ordered six-tuples of centres then have all six values
at most $4t$ and pairwise distances at least $2nb$, since each chosen
centre excludes at most $4nb$ others. For any fixed six centres this
far apart, the values are independent $\chi_1^2$ variables. Taking
expectations of the fraction gives
$\PP(h<t)\lesssim\PP(\chi_1^2\le4t)^6\lesssim t^3$,
so $\|h^{-1}\|_2\lesssim1$.

By H\"older's inequality and~\eqref{imp:den-control}, replacing
$h\vee\tfrac12$ by $h$ in Lemma~\ref{imp:lemma-coordinate}(d) changes
each component mean by at most
\[
 \|V_{i,b}^z(\bbell)\|_4\|h^{-1}\|_2\PP(h<1/2)^{1/4}
 \lesssim b^{q/8}.
\]
Together with~\eqref{imp:mean} and $q\ge8$, this gives
$K_n\lesssim\sqrt p\,\bar b^{3/4}$. Hence
$K_n\sqrt L\lesssim\mathcal R_n^{\mathrm{cap}}$.
Taking $\hat\chi_n=\hat\chi_n^{\mathrm{cap}}$ in the size bound
proves the claim for~\eqref{chi:final}.
\end{proof}

\phantomsection\label{impd:chi-consistency}
\begin{proof}[Verification of the sufficient condition for~\eqref{chi:cap}]
Under $\mathscr H_0$, write $L=\log(enH)$, $b=b_0$, $M=nb$, $N=|\I_b|$
and $r=r_\chi$. Take $\mathfrak g=M$ and $r^v\asymp L$. The
argument below applies to any gap $0\le\mathfrak g\lesssim M$, since
$\mathfrak g$ enters only through the number of omitted partners. Since the first
two terms in~\eqref{imp:dep-bound} vanish, $L^2=o(M)$, $pb^{3/2}L=o(1)$
and $L^a=o(p)$ for every fixed $a>0$, the last by
$|\mathcal A_n|\asymp nH$ and $D^{q/(q-4)}=o(p)$.
In particular, $b\to0$ and $L^2\sqrt b\to0$, since
$b^{3/2}=o\{(pL)^{-1}\}$ and $L^5=o(p)$.
By the safeguard in~\eqref{chi:cap}, we have
$|\W_{\mathrm{cap}}|\ge N/2$. Put $c=1/2$.
We show $L\sup_{|\W|\ge cN}|\hat\chi_n(\W)-\chi_n|\to0$ in probability,
where $\W$ ranges over subsets of $\I_b$. We may set undefined estimates
to one on the exceptional event controlled below.

Put $Z_{i\ell}=\hat J_{i,b}(\ell)/\{\EE\hat J_{i,b}(\ell)^2\}^{1/2}$,
$\rho_{\ell k}=\EE Z_{i\ell}Z_{ik}$ and
$Y_i(\ell,k)=Z_{i\ell}Z_{ik}-\rho_{\ell k}$ for locations $\ell,k$.
The scales cancel in~\eqref{chi:estimator}. For $f(u)=\sum_{h\ge0}d_q(h,u)$,
Assumption~\ref{asm_nonli_sec_dep} gives
$\{\sum_{|u|_2>r}f(u)^2\}^{1/2}\lesssim r^{-\xi}$.
Summing over dyadic shells gives $\|f\|_{\ell^1}\lesssim1$ since $\xi>v/2$.
For the difference $\Delta_{\tau,z}$ upon replacing cell $(\tau,z)$,
the proof of~\eqref{tf:gap-localization} gives
\[
 \|Z_{i\ell}\|_q\lesssim1,\qquad
 \left(\sum_\tau\|\Delta_{\tau,z}Z_{i\ell}\|_q^2\right)^{1/2}
 \lesssim f(\ell-z).
\]
Projecting onto successive independent cells and using Cauchy--Schwarz
in $\tau$ yields $|\rho_{\ell k}|\lesssim\sum_z f(\ell-z)f(k-z)$.
This bound is uniform in the half-window length $M$. For fixed $n$,
extend the contrasts to the stationary series on $\ZZ$ and let $M$
tend to infinity. By~\eqref{tf:temporal-covariance-sum} and
Lemma~\ref{tf:lemma-weights}, the contrast covariance for the standardized
series differs from $R_{\ell k}$ by $O(M^{-1})$ and each variance is
$1+O(M^{-1})$. Hence $|\rho_{\ell k}-R_{\ell k}|\lesssim M^{-1}$,
and the same convolution bound holds for $|R_{\ell k}|$ in the limit.
If $|\ell-k|_2>r$, at least one of $|\ell-z|_2$ and $|k-z|_2$
exceeds $r/2$. Applying Young's inequality with the corresponding
factor restricted to this tail gives
\[
 \sup_\ell\sum_{k:\,|\ell-k|_2>r}
 \bigl(\rho_{\ell k}^2+R_{\ell k}^2\bigr)
 \lesssim \|f\|_{\ell^1}^2\sum_{|u|_2>r/2}f(u)^2
 \lesssim r^{-2\xi}.
\]
On the $O(r^v)$ retained pairs per location, the squared correlations
differ by $O(M^{-1})$.
Thus the population error is $O(r^{-2\xi}+r^v/M)=o(L^{-1})$ since $2\xi>v$.

For a fixed offset $u$, write
$Y_{i\ell}=Y_i(\ell,\ell+u)$, summing over $\ell$ with both locations
observed. For each $i,j$,
\[
 \left\|\sum_\ell\{Y_{i\ell}Y_{j\ell}-\EE(Y_{i\ell}Y_{j\ell})\}\right\|_2
 \lesssim\sqrt p .
\]
Indeed, by H\"older's inequality and $q\ge8$, the $\ell^2$ norm over
$\tau$ of the $L^2$ cell effects of $Y_{i\ell}Y_{j\ell}$ is bounded by
$C\{f(\ell-z)+f(\ell+u-z)\}$. Sum over $\ell$ and apply
\eqref{tf:input-localization} with all cells omitted and Young's
inequality in $z$. Also $\sum_j|\EE(Y_{i\ell}Y_{j\ell})|\lesssim M$
by the argument for~\eqref{imp:cov-sum}, since factoring the product
gives a sum of time-row replacement norms of order at most $\sqrt M$.
Expanding the square before taking the supremum gives
\[
 \EE\sup_{|\W|\ge cN}\frac1p\sum_\ell
 \left(\frac1{|\W|}\sum_{i\in\W}Y_{i\ell}\right)^2
 \le\frac{1}{pc^2N^2}\sum_{i,j\in\I_b}
 \EE\left|\sum_\ell Y_{i\ell}Y_{j\ell}\right|
 \lesssim b+p^{-1/2}.
\]

Let $U_{\ell k}$ denote~\eqref{chi:Pi} computed with $Z$ on $\W$.
For $x_i=Z_{i\ell}Z_{ik}$, omitting the near-diagonal pairs changes
$(|\W|^{-1}\sum_{i\in\W}x_i)^2$ by at most
$CbN^{-1}\sum_{i\in\I_b}x_i^2$, since each center loses at most
$6M$ partners and $2|x_ix_j|\le x_i^2+x_j^2$.
Since $\EE x_i^2\lesssim1$, the last display and Cauchy--Schwarz
give, uniformly in $u$,
\[
 \EE\sup_{|\W|\ge cN}p^{-1}\sum_\ell
 |U_{\ell,\ell+u}-\rho_{\ell,\ell+u}^2|
 \lesssim\sqrt b+p^{-1/4}.
\]

Finally, $Z_{i\ell}$ converges in distribution to a standard normal
uniformly in $\ell$. Indeed, conditioning the standardized noise on its
last $s$ innovation rows gives an $L^q$ error $O(s^{-\beta})$ by
Assumption~\ref{asm_nonli_temp_dep}. By~\eqref{tf:temporal-interpolation}
the resulting contrast error tends to zero uniformly as $s$ grows.
For fixed large $s$, take blocks of length $\lfloor\sqrt M\rfloor$
separated by $s$ rows. By~\eqref{tf:temporal-weight-bound}, the gaps
have negligible variance and the independent block sums satisfy
Lyapunov's condition. Their total variance tends to one as $M$ and
then $s$ tend to infinity.

Choose $t>0$ so small that a Lipschitz majorant of
the indicator of $|Z_{i\ell}|\le t$, zero for $|Z_{i\ell}|\ge2t$, has mean below
$c/4$. As in the proof of~\eqref{imp:den-control}, its centered average
has $L^q$ norm $O(\sqrt b)$. Except with probability $O(pb^{q/2})$,
each eligible $\W$ thus contains at least $cN/2$ centers with
$|Z_{i\ell}|>t$ at each location $\ell$. Removing $O(NM)$ pairs leaves
$U_{\ell\ell}$ uniformly bounded below. On this event the ratio error in
\eqref{chi:estimator} is bounded by a constant times
$|U_{\ell k}-\rho_{\ell k}^2|+|U_{\ell\ell}-1|+|U_{kk}-1|$.
Summing over $O(r^v)$ offsets and applying Markov's inequality gives $O_{\PP}\{r^v(\sqrt b+p^{-1/4})\}=o_{\PP}(L^{-1})$, since $L^2\sqrt b\to0$ and $L^8=o(p)$.
Truncation at one cannot increase the error. Thus we can choose
$\varepsilon_n\downarrow0$ with
$\PP(L|\hat\chi_n^{\mathrm{cap}}-\chi_n|>\varepsilon_n)\to0$.
Set $\delta_n=\varepsilon_n/L$ in~\eqref{imp:R-chi}.
\end{proof}

\subsection{Proof of Theorem~\ref{thm_power_feasible}}
\label{app:power-feasible}

In this subsection, we prove the power result for the feasible test.
We first show that the cap in~\eqref{imp:cap} limits the effect of mean
shifts on the capped average, regardless of their sizes.

\begin{lemma}[Capped average under mean shifts]
\label{impd:lemma-contaminated}
Let $b\in(0,1)$, let $\I$ be a finite index set with $N=|\I|$, and let
$(V_i)_{i\in\I}$ and $(V_i^0)_{i\in\I}$ be nonnegative numbers with
$V_i=V_i^0$ for all $i\notin\mathcal S$, where $\mathcal S\subseteq\I$,
$|\mathcal S|\le\varrho N$ and $\varrho\le\sqrt b/2$. Suppose that, for some $t>0$, more than
$(\varrho+\sqrt b)N$ indices satisfy $V_i^0\ge t$. Then the equation
$N^{-1}\sum_{i\in\I}\min\{V_i^2/\tau^2,1\}=\sqrt b$ has a unique positive
solution $\hat\varsigma$, and
\begin{equation}
 \frac1N\sum_{i\in\I}\min\{V_i,\hat\varsigma\}
 \le\frac1N\sum_{i\in\I}V_i^0
 +\frac{\varrho}{b^{1/4}}
 \Bigl\{\frac2N\sum_{i\in\I}(V_i^0)^2\Bigr\}^{1/2}.
 \label{impd:contaminated-bound}
\end{equation}
\end{lemma}

\begin{proof}
For $\tau>0$, let $F(\tau)=N^{-1}\sum_{i\in\I}\min\{V_i^2/\tau^2,1\}$.
Note that $F$ is continuous and nonincreasing, and that $F(\tau)\to0$
as $\tau\to\infty$. Since at most $\varrho N$ indices lie in
$\mathcal S$, more than $\sqrt b\,N$ indices satisfy $V_i\ge t$, which
gives $F(t)>\sqrt b$. Hence, a solution exists and every solution
exceeds $t$. For $\tau<\tau'$, each term of $F(\tau)-F(\tau')$ is
nonnegative, and it is positive if and only if $0<V_i<\tau'$. Suppose
that $\tau<\tau'$ are two solutions. Then no $V_i$ lies in $(0,\tau')$,
so that every $V_i\ge t$ satisfies $V_i\ge\tau'$ and
$F(\tau')\ge F(t)>\sqrt b$, which is a contradiction. Thus the solution
$\hat\varsigma$ is unique.

Next, we bound $\hat\varsigma$. Since $V_i=V_i^0$ outside $\mathcal S$
and each term with $i\in\mathcal S$ is at most $\hat\varsigma^2$, we have
\[
 \sqrt b\,\hat\varsigma^2=\frac1N\sum_{i\in\I}\min\{V_i^2,\hat\varsigma^2\}
 \le\frac1N\sum_{i\in\I}(V_i^0)^2+\varrho\hat\varsigma^2 .
\]
It follows from $\varrho\le\sqrt b/2$ that
$\hat\varsigma^2\le2b^{-1/2}N^{-1}\sum_{i\in\I}(V_i^0)^2$. Similarly,
\[
 \frac1N\sum_{i\in\I}\min\{V_i,\hat\varsigma\}
 \le\frac1N\sum_{i\in\I}V_i^0+\varrho\hat\varsigma ,
\]
which gives~\eqref{impd:contaminated-bound}. This completes the proof.
\end{proof}

\begin{proof}[Proof of Theorem~\ref{thm_power_feasible}]
Write $p=|\L_n|$, $L=\log(enH)$, $\bar b=\overline b_{\H}$ and
$\mathcal E_n=\mathcal R^{\mathrm{dep}}(\H)+\mathcal R^{\mathrm{cap}}_n$.
Since $\mathcal E_n\to0$, the reductions in the proofs of
Theorem~\ref{thm_GA_implement_dep} and Remark~\ref{rem_GA_centered}
apply for all sufficiently large $n$. In particular, $|\I_b|\ge n/2$ and
$1/2\le c_b(\bbell)\le2$ throughout the scan, $L^2=o(p)$ and
$\sqrt p\,\bar b^{3/4}\sqrt L\to0$, which implies $L\sqrt{\bar b}\to0$.
Since $K\lesssim L$, we have
\begin{equation}
 K\sqrt{\bar b}\to0,\qquad K\sqrt p\,\bar b^{3/4}=o(\sqrt L).
 \label{impd:power-K}
\end{equation}

We first bound the threshold. Recall $m_n^z$, $x_n$ and
$\varepsilon_n$ from the proof of Remark~\ref{rem_GA_centered} with
$\mu_b=\mu_b^z$, and write $\bar\mu_n=\max_{b\in\H}|\mu_b^z|$. That proof
gives $x_n\asymp\sqrt L$,
$\varepsilon_n=\PP(m_n^z>x_n)\lesssim\mathcal E_n$ and
$\bar\mu_n\lesssim\sqrt p\,\bar b^{3/4}$. On the event $\{m_n^z\le x_n\}$, we
have $T^{\mathrm{ce}}(\chi)\le \bar\mu_n+\sqrt\chi\,x_n$ for every $\chi\ge1$.
Since $\varepsilon_n<\alpha$ for all sufficiently large $n$, it follows
that $\omega_\alpha^{\mathrm{ce}}(\chi)\le \bar\mu_n+\sqrt\chi\,x_n$ for every
$\chi\ge1$, which gives
\begin{equation}
 \omega_\alpha^{\mathrm{ce}}(\hat\chi_n)
 \le \bar\mu_n+\sqrt{\bar\chi_n}\,x_n\le C\sqrt{\bar\chi_n L}.
 \label{impd:power-threshold}
\end{equation}

Next, we consider the capped averages under the alternative. Choose
deterministic $k$ and $b\in\H$ with $nb\le\Delta_k$ attaining the maximum
in~\eqref{imp:power-signal}. Then $\tau_k\in\I_b$ and each window at
$\tau_k$ lies within a constant-mean segment. Denote by a superscript
$0$ the quantities computed from the noise field
$\{\epsilon_t(\bbell)\}$ in place of the observations. Write $N=|\I_b|$,
and let $\mathcal S_b$ be the set of centers $i\in\I_b$ whose two windows
contain a change. Then $V_{i,b}(\bbell)=V^0_{i,b}(\bbell)$ for
$i\notin\mathcal S_b$ and $|\mathcal S_b|<2nbK\le\varrho N$ with
$\varrho=4Kb$. By~\eqref{impd:power-K}, $\varrho\le\sqrt b/2$ for all
sufficiently large $n$. Put
$U_i^0(\bbell)=V^0_{i,b}(\bbell)/v_b(\bbell)$ and, for a sufficiently
large constant $a_0$,
\[
 \Omega_*=\bigcap_{\bbell\in\L_n}
 \Bigl\{\frac1N\sum_{i\in\I_b}\min\{U_i^0(\bbell),a_0\}\ge\frac34\Bigr\}.
\]
The proof of~\eqref{imp:den-control} gives
$\PP(\Omega_*^c)\le Cpb^{q/2}\le Cp\bar b^4\to0$. Moreover, on
$\Omega_*$, the event $\mathcal E_{b,\bbell}$ in that proof holds for
the noise field at every $\bbell$, and at least $N/(2a_0)$ centers
satisfy $U_i^0(\bbell)\ge1/4$, since the clipped average is at most
$1/4$ plus $a_0$ times the fraction of such centers.

Since $1/(2a_0)>\varrho+\sqrt b$ for all sufficiently large $n$, on
$\Omega_*$ we apply Lemma~\ref{impd:lemma-contaminated} with
$t=v_b(\bbell)/4$ at each $\bbell$ and obtain
\begin{equation}
 0<\hat v_b(\bbell)\le v_b(\bbell)\bar\varphi(\bbell),
 \qquad
 \bar\varphi(\bbell)=\overline U^0(\bbell)+\kappa M_2(\bbell)^{1/2},
 \label{impd:power-phi}
\end{equation}
where $\overline U^0(\bbell)=N^{-1}\sum_{i\in\I_b}U_i^0(\bbell)$,
$M_2(\bbell)=N^{-1}\sum_{i\in\I_b}U_i^0(\bbell)^2$ and
$\kappa=4\sqrt2\,Kb^{3/4}$. Write
$h^0(\bbell)=\hat v_b^0(\bbell)/v_b(\bbell)$. On $\Omega_*$,
\eqref{imp:sandwich} gives
$1/2\le h^0(\bbell)\le\overline U^0(\bbell)\le\bar\varphi(\bbell)$.
With $D(\bbell)$ in the proof of Corollary~\ref{cor_power_hd}, let
$\widetilde D(\bbell)=D(\bbell)/c_b(\bbell)^{1/2}$ and
$d(\bbell)=\{nb/(2v_b(\bbell))\}^{1/2}\gamma_{k,\bbell}$, so that
$V_{\tau_k,b}(\bbell)/v_b(\bbell)=\{\widetilde D(\bbell)+d(\bbell)\}^2$,
$U^0_{\tau_k}(\bbell)=\widetilde D(\bbell)^2$ and
\[
 S:=\sum_{\bbell\in\L_n}d(\bbell)^2\ge\frac{nb}4|\Lambda^{-1}\gamma_k|_2^2 .
\]
On $\Omega_*$, it follows from~\eqref{impd:power-phi} that
\begin{equation}
 \sqrt p\,\hat T_{\tau_k,b}\ge A_1+2A_2+A_3,
 \label{impd:power-decomp}
\end{equation}
where
$A_1=\sum_{\bbell}\{U^0_{\tau_k}(\bbell)/\bar\varphi(\bbell)-1\}$,
$A_2=\sum_{\bbell}\widetilde D(\bbell)d(\bbell)/\bar\varphi(\bbell)$ and
$A_3=\sum_{\bbell}d(\bbell)^2/\bar\varphi(\bbell)$.

We now bound $A_1$ from below. On $\Omega_*$, we have
$0\le\bar\varphi-h^0=(\overline U^0-h^0)+\kappa M_2^{1/2}$ and
$\bar\varphi h^0\ge1/4$, which gives
\[
 A_1\ge\sqrt p\,\hat T^0_{\tau_k,b}
 -4\sum_{\bbell\in\L_n}U^0_{\tau_k}(\bbell)
 \bigl\{\overline U^0(\bbell)-h^0(\bbell)
 +\kappa M_2(\bbell)^{1/2}\bigr\}.
\]
Note that the noise field satisfies $\mathscr H_0$. Hence,
\eqref{impd:uniform} and~\eqref{tf:moment-assumption} yield
$\hat T^0_{\tau_k,b}=O_{\PP}(1)$. The proof of~\eqref{imp:mean} shows
that
$\EE[U^0_{\tau_k}(\bbell)\{\overline U^0(\bbell)-h^0(\bbell)\}]\le Cb^{3/4}$,
and the Cauchy--Schwarz inequality gives
$\EE\{U^0_{\tau_k}(\bbell)M_2(\bbell)^{1/2}\}
\le\|U^0_{\tau_k}(\bbell)\|_2\{\EE M_2(\bbell)\}^{1/2}\le C$.
Since all summands in the last sum are nonnegative on $\Omega_*$,
Markov's inequality and~\eqref{impd:power-K} give
\begin{equation}
 A_1\ge-O_{\PP}(\sqrt p)-O_{\PP}\{p(1+K)b^{3/4}\}
 =-o_{\PP}(\sqrt{pL}).
 \label{impd:power-A1}
\end{equation}

It remains to bound the two terms involving the signal. Since
$1/x\ge2-x$ for $x>0$, on $\Omega_*$ we have
$A_3\ge S-\sum_{\bbell}d(\bbell)^2|\bar\varphi(\bbell)-1|$. By
\eqref{imp:averages} with $f(u)=u$ and $\EE M_2(\bbell)^2\le
\EE U_i^0(\bbell)^4\le C$, we obtain, uniformly in $\bbell$,
\[
 \|\bar\varphi(\bbell)-1\|_4\le C(\sqrt b+\kappa),
\]
where $\kappa\to0$ by~\eqref{impd:power-K}. Hence, Markov's inequality
gives $A_3\ge S\{1-o_{\PP}(1)\}$. For $A_2$, we write
$1/\bar\varphi=1-(\bar\varphi-1)/\bar\varphi$. The argument for the signal--noise
term in the proof of Corollary~\ref{cor_power_hd} uses the coefficient
vector only through its Euclidean norm, which gives
$\|\sum_{\bbell}\widetilde D(\bbell)d(\bbell)\|_2\le C\sqrt S$. On
$\Omega_*$, since $\bar\varphi\ge1/2$, the Cauchy--Schwarz inequality yields
\[
 \Bigl|\sum_{\bbell\in\L_n}\widetilde D(\bbell)d(\bbell)
 \frac{\bar\varphi(\bbell)-1}{\bar\varphi(\bbell)}\Bigr|
 \le2\sqrt S\Bigl\{\sum_{\bbell\in\L_n}U^0_{\tau_k}(\bbell)
 \{\bar\varphi(\bbell)-1\}^2\Bigr\}^{1/2},
\]
and $\EE[U^0_{\tau_k}(\bbell)\{\bar\varphi(\bbell)-1\}^2]
\le\|U^0_{\tau_k}(\bbell)\|_2\|\bar\varphi(\bbell)-1\|_4^2\le C(b+\kappa^2)$.
Therefore,
\begin{equation}
 A_2=O_{\PP}\bigl[\sqrt S\{1+\sqrt{p(b+\kappa^2)}\}\bigr].
 \label{impd:power-A2}
\end{equation}

Finally, we combine the bounds. Recall that $\bar\chi_n\ge1$, so
that~\eqref{imp:power-signal} gives
$S\gg\sqrt{\bar\chi_n pL}\ge\sqrt{pL}$. Then
$pb/S\le\sqrt p\,\bar b/\sqrt L\to0$ and, by~\eqref{impd:power-K},
$p\kappa^2/S\lesssim(K\sqrt p\,b^{3/4})(Kb^{3/4})/\sqrt L\to0$. It
follows from~\eqref{impd:power-decomp}--\eqref{impd:power-A2} that
$\sqrt p\,\hat T_{\tau_k,b}\ge S\{1-o_{\PP}(1)\}$. Since
$\hat T(\H)\ge\hat T_{\tau_k,b}$ and
$S/\sqrt p\gg\sqrt{\bar\chi_nL}$, the bound~\eqref{impd:power-threshold}
yields
$\PP\{\hat T(\H)>\omega_\alpha^{\mathrm{ce}}(\hat\chi_n)\}\to1$.
If $\hat\chi_n=O_{\PP}(1)$, the same argument applies with
$\bar\chi_n$ replaced by one, since
$\omega_\alpha^{\mathrm{ce}}(\hat\chi_n)\le \bar\mu_n+\hat\chi_n^{1/2}x_n
=O_{\PP}(\sqrt L)$. This completes the proof.
\end{proof}
\end{appendix}

\end{document}